\documentclass[aps,prx,twocolumn,superscriptaddress,nofootinbib,longbibliography,floatfix]{revtex4-2}

\usepackage{amsmath,amssymb,amsthm,mathtools,bm}
\usepackage{graphicx}
\usepackage{xcolor}
\usepackage{tikz}
\usetikzlibrary{arrows.meta,calc,positioning,decorations.pathreplacing}
\usepackage[colorlinks=true,linkcolor=blue!55!black,citecolor=blue!55!black,urlcolor=blue!55!black]{hyperref}

\newcommand{\CP}{\mathbb{CP}}
\newcommand{\RP}{\mathbb{RP}}
\newcommand{\C}{\mathbb{C}}
\newcommand{\Z}{\mathbb{Z}}
\newcommand{\Sym}{\operatorname{Sym}}
\newcommand{\fP}{\mathfrak{P}}
\newcommand{\pr}{\mathrm{pr}}
\newcommand{\sgn}{\operatorname{sgn}}
\newcommand{\cupone}{\cup_1}
\newcommand{\Zb}{\overline{Z}}
\newcommand{\Xb}{\overline{X}}
\newcommand{\Rb}{\overline{R}}
\newcommand{\Sb}{\overline{S}}
\newcommand{\Tb}{\overline{T}}
\newcommand{\ket}[1]{|#1\rangle}
\newcommand{\bra}[1]{\langle#1|}
\newcommand{\mult}[2]{\binom{#1}{#2}}
\newcommand{\tcell}[2]{\parbox[t]{#1}{\raggedright #2\strut}}
\newcommand{\dcell}[1]{\parbox[t]{0.46\columnwidth}{\raggedright #1\strut}}
\newcommand{\F}{\mathbb{F}}
\newcommand{\cF}{\mathcal{F}}
\newcommand{\cG}{\mathcal{G}}
\newcommand{\cL}{\mathcal{L}}
\newcommand{\cP}{\mathcal{P}}
\newcommand{\cR}{\mathcal{R}}
\newcommand{\cT}{\mathcal{T}}
\newcommand{\cQ}{\mathcal{Q}}
\newcommand{\cW}{\mathcal{W}}
\newcommand{\cI}{\mathcal{I}}
\newcommand{\cA}{\mathcal{A}}
\newcommand{\sC}{\mathsf{C}}
\newcommand{\St}{\operatorname{St}}
\newcommand{\Tr}{\operatorname{Tr}}
\newcommand{\RS}{\mathrm{RS}}
\newcommand{\GR}{\mathrm{GR}}
\newcommand{\bx}{\boxtimes}
\newcommand{\cK}{\mathcal{K}}
\newcommand{\cV}{\mathcal{V}}
\newcommand{\cM}{\mathcal{M}}
\newcommand{\cX}{\mathcal{X}}
\newcommand{\cE}{\mathcal{E}}
\newcommand{\cS}{\mathcal{S}}
\newcommand{\sG}{\mathsf{G}}
\newcommand{\sK}{\mathsf{K}}
\newcommand{\sS}{\mathsf{S}}
\newcommand{\sT}{\mathsf{T}}
\newcommand{\mo}{\mathfrak{m}}
\newcommand{\Pol}{\mathsf{Pol}}
\newcommand{\supp}{\operatorname{supp}}
\newcommand{\Sc}{\operatorname{Sc}}
\newcommand{\mass}{\operatorname{mass}}

\newtheorem{proposition}{Proposition}
\newtheorem{theorem}{Theorem}
\newtheorem{lemma}{Lemma}
\newtheorem{corollary}{Corollary}
\theoremstyle{definition}
\newtheorem{definition}{Definition}
\theoremstyle{plain}

\definecolor{acc}{RGB}{37,99,235}     
\definecolor{acc2}{RGB}{234,88,12}    
\definecolor{acc3}{RGB}{22,163,74}    
\definecolor{acc4}{RGB}{147,51,234}   
\definecolor{quiet}{RGB}{95,95,95}
\definecolor{edgec}{RGB}{140,140,130}
\tikzset{
  sph/.pic={
    \shade[inner color=white,outer color=black!11] (0,0) circle (1.25);
    \draw[black!55,line width=0.5pt] (0,0) circle (1.25);
    \draw[black!40,line width=0.4pt,dashed] (-1.25,0) arc (180:360:1.25 and 0.34);
    \draw[black!22,line width=0.4pt,densely dotted] (1.25,0) arc (0:180:1.25 and 0.34);},
  free/.style={circle,fill=acc,inner sep=0pt,minimum size=5.5pt},
  parked/.style={circle,fill=black!50,inner sep=0pt,minimum size=5.5pt},
  pin/.style={circle,draw=acc2,line width=1.1pt,inner sep=0pt,minimum size=10pt},
  mv/.style={acc,line width=0.55pt,-{Stealth[length=3.2pt]}},
  arr/.style={-{Stealth[length=4.5pt]},draw=quiet,line width=0.6pt},
  lab/.style={font=\footnotesize,text=quiet},
}

\begin{document}

\title{Classifying transversal non-Clifford gates on quantum LDPC codes via cohomology operations and topology:\\ generating the full diagonal Clifford hierarchy}
\thanks{The authors are listed in alphabetical order.}

\author{Po-Shen Hsin}
\affiliation{Department of Mathematics, King's College London, Strand, London WC2R 2LS, UK}
\author{Guanyu Zhu}
\affiliation{IBM Quantum, IBM T.J. Watson Research Center, Yorktown Heights, NY 10598 USA}

\begin{abstract}
We develop a classification of the constant-depth logical gates of quantum low-density parity-check (qLDPC) codes that arise from cohomology operations and topology. Its guiding principle is that a gate is determined by two pieces of data: the cohomology operation, which fixes the operator and the type of intersection of logical membranes that it counts, and the underlying topology. The topology enters through a \emph{topological primitive}, a simple manifold on which the gate is read off, and a \emph{morphism}, an intersection-preserving map that carries the primitive into a code complex including a sheaf complex originated from category theory. We carry out the program for the higher Pontryagin powers discovered in Ref.~\cite{HKZ2024}, which count the self-intersection of a single logical membrane and whose primitive is the projective space $\CP^n=\Sym^n(S^2)$, equivalent to the symmetric product of $n$ spheres. Replacing the sphere by a product of two classical expander codes gives \emph{symmetric product codes}: qLDPC codes of length $N$ in which constant-depth circuits on a single code block implement every diagonal gate of level $k+1$ of the Clifford hierarchy on the set of encoded logical qubits and hence generate the full diagonal Clifford hierarchy. For $k=2$, this gives rise to individually addressable $T$, $CS$, and $CCZ$ gates on all $\Theta(N^{1/4})$ logical qubits, arbitrary pairs, and arbitrary triples with $X$-distance $d_X=\Theta(N^{3/4})$ and $Z$-distance $d_Z=\Theta(N^{1/4})$ which generates the full 3rd level of diagonal Clifford  hierarchy. When generalizing to a balanced symmetric product construction, we obtain, for every $\epsilon>0$, almost-good qLDPC codes with $N^{1-\epsilon}$ individually addressable logical $T$ and $CS$ gates and distances $d=\Omega(N/\log^3N)$. A similar generalization to asymptotically good codes is presented in a companion paper~\cite{HZ2026}. We call the above types of qLDPC codes with self-intersections of logical operators \textit{projective qLDPC codes}. 
\end{abstract}

\maketitle

\tableofcontents

\section{Introduction}
\label{sec:intro}

A central problem of fault-tolerant quantum computation is to find the smallest space-time overhead at which universal computation is possible. Quantum low-density parity-check (qLDPC) codes have changed the first half of this problem \cite{TillichZemor2014,HastingsHaahODonnell2021,PanteleevKalachev2022almost,BreuckmannEberhardt2021,PanteleevKalachev2022,LeverrierZemor2022,DHLV2023,BreuckmannEberhardtReview2021}. They encode a number of logical qubits that grows with the block length, at a distance that grows as well, up to constant rate and linear distance for the asymptotically good codes \cite{PanteleevKalachev2022,LeverrierZemor2022,DHLV2023}; they allow fault tolerance with constant space overhead \cite{Gottesman2014}; and instances with a few hundred physical qubits are competitive with the surface code \cite{BravyiEtAl2024}. The second half, how to compute on the encoded qubits at a comparable cost, is open. The codes with the best parameters are defined on complexes that are built from expander graphs and local codes and have no geometric description, and it is far from obvious which logical gates such a code supports.

The simplest fault-tolerant gates are transversal gates and, more generally, circuits of constant depth, which spread errors by a bounded amount. No error-detecting code has a universal set of transversal gates \cite{EastinKnill2009}, and in topological stabilizer codes in $D$ dimensions the gates of constant depth are confined to the $D$-th level of the Clifford hierarchy \cite{GottesmanChuang1999,BravyiKoenig2013,PastawskiYoshida2015}. The non-Clifford gates are the costly part of a computation. They are usually supplied by magic states \cite{BravyiKitaev2005}, which are distilled with codes that have a transversal non-Clifford gate \cite{BravyiHaah2012,Haah2018towers,WHY2025,GolowichGuruswami2025,Nguyen2025}, and the parameters of these codes set the overhead. For a long time the known codes with low-weight checks and such gates were the color codes and codes related to them \cite{Bombin2007,Bombin2015,KubicaBeverland2015,KYP2015,VasmerBrowne2019,JochymOConnorYoder2021}.

A systematic understanding came from topology. A CSS code is a chain complex, its code states are the states of a flat $\Z_2$ gauge field, and a diagonal gate of constant depth is a local, gauge-invariant functional of that field: a \emph{cohomology operation} paired with a cycle \cite{Yoshida2015,Yoshida2016,Yoshida2017,BarkeshliCodim2023,Barkeshli2024,BarkeshliHsinKobayashi2024,Zhu2023,HKZ2024}. In this language the transversal gates of the color codes are cup products, $(-1)^{\int\hat a^{(1)}\cup\dots\cup\hat a^{(r)}}$, which apply $C^{r-1}Z$ to the logical qubits of $r$ code blocks whose logical membranes intersect. The cup product makes sense on any complex with a suitable product structure. This led to non-Clifford gates on homological qLDPC codes of constant and almost constant rate, defined on manifolds \cite{Zhu2023}, and then to a rapid development on products of classical codes defined on more general chain complexes and on sheaf codes  \cite{Breuckmann2024,Lin2024,GolowichLin2024,Zhu2025,Zhu2025systolic,LLLN2025,TiewBreuckmann2026,LLL2026,GTZ2026,LLHL2026,BreuckmannII2026,TZ2026,ZTKH2026}; related constructions are given in Refs.~\cite{ScrubyPesahWebster2024,GulshenKaufman2025,MenonEtAl2026}. All of these gates belong to what Ref.~\cite{HKZ2024} calls the \emph{color-code paradigm}: the $r$-fold cup product of distinct cocycles.

Reference~\cite{HKZ2024} set out a program to classify logical gates by cohomology operations and symmetry, and showed that the cup product is only the first entry of a list \cite{MosherTangora}. Steenrod squares and, in particular, the \emph{higher Pontryagin powers} \cite{Whitehead1949,Thomas1956}, which are combinations of cup products and higher cup products \cite{Steenrod1947}, give logical gates beyond the color-code paradigm. On the complex projective space $\CP^n$ with $n=2^k$, a \emph{single} copy of the two-form homological code, on a closed manifold without boundaries, has a constant-depth logical gate $R_{k+1}=\mathrm{diag}(1,e^{2\pi i/2^{k+1}})$, and products of projective spaces give multicontrolled gates $C^mR_j$, at increasing levels of the Clifford hierarchy.  As codes, however, these examples are homological codes on manifolds: the code on $\CP^n$ has one logical qubit, and its $Z$-distance cannot exceed the order of $N^{1/n}$ for $N$ physical qubits \cite{Gromov1996}. Two questions were left for future work in Ref.~\cite{HKZ2024}: how to extend the classification from manifolds to the expander-based qLDPC codes, and how the level of the hierarchy that can be reached scales with the code parameters.

This paper addresses both. We show that the Pontryagin-power gates carry over to qLDPC codes built from classical expander codes; that on these codes they generate the \emph{entire} group of diagonal gates of any given level of the Clifford hierarchy, on a number of logical qubits of one code block that grows with the block length; and that for the third level the number of individually addressable gates and the distances can be made almost linear in the block length. Along the way we formulate the principle that organizes the construction and, we argue, the classification of the logical gates of qLDPC codes in general.

\subsection{Guiding principle: cohomology operation and topology}
\label{sec:introprinciple}

All gates considered in this paper have the form
\begin{equation}\label{eq:Uintro}
U=\exp\!\Big(\frac{2\pi i}{M}\,\big\langle\Omega(\hat a^{(1)},\dots,\hat a^{(r)}),\,\mu\big\rangle\Big),
\end{equation}
where the $\hat a^{(j)}$ are the operator-valued cochains (gauge fields) of $r$ code blocks, $\Omega$ is a cohomology operation with values modulo $M$, and $\mu$ is an \emph{integration cycle}, a chain that is closed modulo $M$. Our guiding principle is that such a gate is determined by two pieces of data.

\emph{(i) The cohomology operation.} It fixes the operator, the denominator $M$ of its phases and with it the level of the Clifford hierarchy, and the \emph{type of intersection} of logical membranes that the gate counts. The $r$-fold cup product counts the points in which $r$ distinct membranes meet transversally. The Pontryagin power $\fP_k$ counts the $n$-fold \emph{self-intersection} of a single membrane, $n=2^k$, and refines it from a parity to a number modulo $2^{k+1}$.

\emph{(ii) The underlying topology.} It enters in two steps. The gate is first understood on a \emph{topological primitive}, a small manifold on which the intersection number is non-trivial and the gate can be read off. For the cup product this is the torus $T^r=(S^1)^r$. For the Pontryagin power it is the projective space, which we describe as a symmetric product,
\begin{equation}\label{eq:cpnintro}
\CP^n=\Sym^n(S^2)=(S^2)^n/S_n ,
\end{equation}
the space of $n$ unordered points on a sphere. The gate is then transported to a code complex by a \emph{morphism}, a term that we borrow from category theory: a map of complexes that preserves the intersection structure responsible for the gate. Every image of the primitive is an integration cycle with its own logical gate (Proposition~\ref{prop:natural}).

The primitives are few, and their parameter scaling are poor. The targets are many, and they are chosen to improve the code parameters. The gate is computed once, on the simple space, and the complexity resides in the target: \emph{from simplicity to complexity}. For codes with local codes the preservation of intersections becomes a multiplication property of the local codes, so that the question of which gates a family of codes supports separates into a question of topology, answered on the primitive, and a question of coding theory.

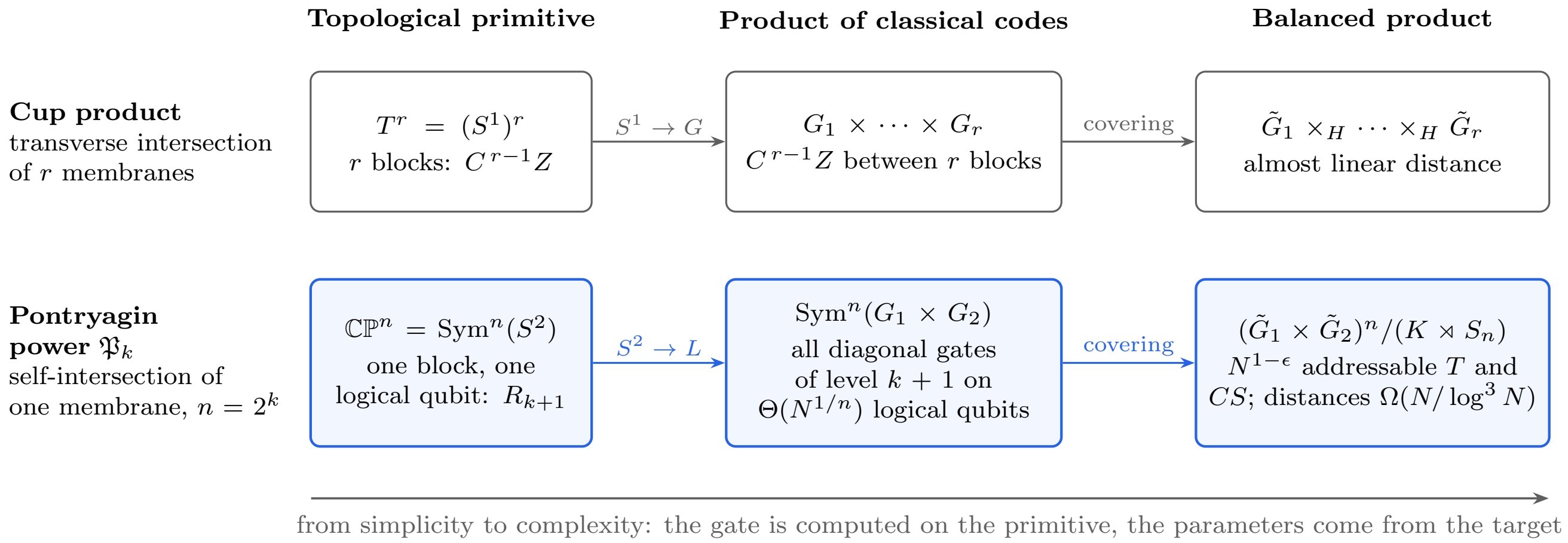
\begin{figure*}[t]
\centering
\begin{tikzpicture}[x=1cm,y=1cm,
  ovbox/.style={draw=quiet,line width=0.6pt,rounded corners=3pt,align=center,font=\footnotesize,inner sep=3pt,minimum height=1.55cm},
  ovboxb/.style={draw=acc,fill=acc!6,line width=0.8pt,rounded corners=3pt,align=center,font=\footnotesize,inner sep=3pt,minimum height=1.85cm},
  ovhdr/.style={font=\footnotesize\bfseries,align=center},
  ovrow/.style={font=\footnotesize,align=left,anchor=west,text width=3.15cm,inner sep=0pt},
  ovlab/.style={font=\scriptsize,align=center,text=quiet,inner sep=2pt}]
\node[ovhdr] at (4.9,1.35) {Topological primitive};
\node[ovhdr] at (9.8,1.35) {Product of classical codes};
\node[ovhdr] at (15.1,1.35) {Balanced product};
\node[ovrow] at (0,0) {\textbf{Cup product}\\ transverse intersection\\ of $r$ membranes};
\node[ovbox,text width=2.9cm] (a1) at (4.9,0) {$T^r=(S^1)^r$\\[2pt] $r$ blocks: $C^{\,r-1}Z$};
\node[ovbox,text width=3.5cm] (a2) at (9.8,0) {$G_1\times\dots\times G_r$\\[2pt] $C^{\,r-1}Z$ between $r$ blocks};
\node[ovbox,text width=3.7cm] (a3) at (15.1,0) {$\tilde G_1\times_H\dots\times_H\tilde G_r$\\[2pt] almost linear distance};
\draw[arr] (a1) -- node[ovlab,above] {$S^1\to G$} (a2);
\draw[arr] (a2) -- node[ovlab,above] {covering} (a3);
\node[ovrow] at (0,-2.45) {\textbf{Pontryagin power} $\fP_k$\\ self-intersection of\\ one membrane, $n=2^k$};
\node[ovboxb,text width=2.9cm] (b1) at (4.9,-2.45) {$\CP^n=\Sym^n(S^2)$\\[2pt] one block, one logical qubit: $R_{k+1}$};
\node[ovboxb,text width=3.5cm] (b2) at (9.8,-2.45) {$\Sym^n(G_1\times G_2)$\\[2pt] all diagonal gates of level $k+1$ on $\Theta(N^{1/n})$ logical qubits};
\node[ovboxb,text width=3.7cm] (b3) at (15.1,-2.45) {$(\tilde G_1\times\tilde G_2)^n/(K\rtimes S_n)$\\[2pt] $N^{1-\epsilon}$ addressable $T$ and $CS$; distances $\Omega(N/\log^3N)$};
\draw[arr,draw=acc] (b1) -- node[ovlab,above,text=acc] {$S^2\to L$} (b2);
\draw[arr,draw=acc] (b2) -- node[ovlab,above,text=acc] {covering} (b3);
\draw[-{Stealth[length=5pt]},draw=quiet,line width=0.7pt] (3.35,-3.95) -- (17.05,-3.95);
\node[font=\footnotesize,text=quiet,anchor=north] at (10.2,-4.02) {from simplicity to complexity: the gate is computed on the primitive, the parameters come from the target};
\end{tikzpicture}
\caption{The guiding principle. A logical gate from a cohomology operation is determined by the operation, which fixes the type of intersection (rows), and by the underlying topology (columns): a topological primitive on which the gate is read off, and morphisms, intersection-preserving maps, which carry it into the complex of a qLDPC code. Top row: the cup product, with the torus as primitive; replacing every circle by the graph $G$ of a classical code gives the $C^{r-1}Z$ gates on products of classical codes and on their balanced products, the color-code paradigm \cite{Zhu2023,Breuckmann2024,Lin2024,GolowichLin2024,GTZ2026,LLL2026,LLHL2026,TZ2026}. Bottom row (this work): the higher Pontryagin power, with the projective space $\CP^n=\Sym^n(S^2)$ as primitive; replacing the sphere by a product $L=G_1\times G_2$ of two classical expander codes gives the symmetric product codes (Sec.~\ref{sec:rs}), and a covering $\tilde L=\tilde G_1\times\tilde G_2$ with a group $H$ of sheets, of which only the product is retained ($K\subseteq H^{2n}$ consists of the tuples with product one), gives the balanced symmetric product codes (Sec.~\ref{sec:bal}; Theorem~\ref{thm:main} is proved for a variant with one marked point and $n=4$).}
\label{fig:overview}
\end{figure*}

Figure~\ref{fig:overview} shows the two cases. In both, the morphism replaces the building block of the primitive by a classical code. A circle is replaced by the graph of a classical code; this turns the torus into a product of classical codes and is the setting of the color-code paradigm. A sphere is replaced by the product $L=G_1\times G_2$ of the graphs of two classical expander codes, a two-dimensional sheaf complex; this turns $\CP^n$ into the symmetric product $\Sym^n(L)$. We call the codes on these complexes \emph{symmetric product codes}. One further morphism, a covering with a large abelian group of sheets, improves the parameters in the manner of balanced products \cite{BreuckmannEberhardt2021,PanteleevKalachev2022almost,PanteleevKalachev2022}, and gives \emph{balanced symmetric product codes}.

\subsection{Summary of main results}
\label{sec:introresults}

We carry out this program for the higher Pontryagin powers. The results are summarized in Table~\ref{tab:main}; we describe them in the order of the paper. Throughout, $n=2^k$, the code has $N$ physical qudits, and a logical gate is a circuit of constant depth on a single code block.

\emph{1.\ Self-intersection on the primitive (Sec.~\ref{sec:cpn}).} In the description \eqref{eq:cpnintro} the logical-$X$ membrane of the two-form code on $\CP^n$ is the set of configurations with one point pinned, and $n$ such membranes with different pins meet in exactly one configuration. On $(S^2)^n$ they meet in $n!$ points; the quotient by the symmetric group divides this number by $n!$, and this is what lifts a trivial or Clifford phase to the gate $R_{k+1}$ of Ref.~\cite{HKZ2024}. Partial symmetrizations give the controlled gates: on $\prod_i\CP^{\alpha_i}$ with $\sum_{i=1}^r\alpha_i=n$ the same operator acts as an odd power of $C^{\,r-1}R_{\,k+1-v_\alpha}$, where $2^{v_\alpha}$ is the power of two in the multinomial coefficient $n!/\prod_i\alpha_i!$ (Proposition~\ref{prop:alpha}). On the lattice the statement becomes an identity for cochains,
\begin{equation}\label{eq:introlattice}
\big\langle\sigma(x)^n,\Sym^n\eta\big\rangle=\langle x,\eta\rangle^{n},
\end{equation}
where $\sigma(x)$ is the symmetrization of a two-cochain $x$ and $\Sym^n\eta$ that of a two-chain $\eta$ (Proposition~\ref{prop:lattice}). It holds for every two-dimensional simplicial complex and not only for the sphere, which is what makes the morphism of Fig.~\ref{fig:overview} possible.

\emph{2.\ Morphisms and the classification by intersection type (Sec.~\ref{sec:morph}).} An order-preserving simplicial map preserves the pairing of every cohomology operation built from $d$, $\cup$, and $\cup_1$ with a cycle, so that the image of a primitive carries the gate of the primitive (Proposition~\ref{prop:natural}). For complexes with local codes this leads to a classification in three layers, the operation with its primitive, a multiplicative condition on the local codes, and the classical codes that are inserted (Table~\ref{tab:classify}).

\emph{3.\ Pontryagin powers on sheaf codes (Sec.~\ref{sec:sheaf}, Theorem~\ref{thm:sheafpont}).} For a single code block of a two-form sheaf code over $\F_q$, $q=2^u$, the multiplicative condition concerns the $n$-th Schur power of \emph{one} local code, lifted to the Galois ring $\GR(2^{k+1},u)$. We call a top chain that is orthogonal to these powers at every wall a \emph{Pontryagin cycle}, and show that every Pontryagin cycle $\mu$ defines a logical gate $U_\mu$ of constant depth, a product of commuting diagonal gates, one for each top simplex in the support of $\mu$.

\emph{4.\ Symmetric product codes (Sec.~\ref{sec:rs}, Theorems~\ref{thm:closed} and \ref{thm:rs}).} On $\Sym^n(L)$ the Pontryagin power of a symmetrized class is again the $n$-th power of a pairing on $L$, the sheaf version of Eq.~\eqref{eq:introlattice}. For $L=G_1\times G_2$ with $\Delta$-regular expander graphs and Reed--Solomon local codes of dimension $k_0$, the multiplicative condition is a degree budget, $n(k_0-1)+1<\Delta/2$. Within it we obtain qLDPC codes with $N=\Theta(E^{2n})$ qudits, where $E$ is the number of edges of each graph, in which $g=\Theta(N^{1/n})$ logical qudits are individually addressed by the gates of the $n$-th Pontryagin power. The sector of the code that contains them has $d_X=\Theta(N^{1-1/n})$, and $d_Z=\Theta(N^{1/n})$ if the second singular value of the graphs is below the relative dual distance of the local codes. The construction requires a condition on the edge labelings of the graphs, which we prove for random labelings when the field is sufficiently large and the budget is satisfied with a margin (Lemma~\ref{lem:Un}).

\emph{5.\ The full diagonal Clifford hierarchy (Sec.~\ref{sec:hierarchy}, Theorems~\ref{thm:cs} and \ref{thm:hier}).} The diagonal gates of level $\ell$ of the Clifford hierarchy on $g$ qubits form a group \cite{CGK2017},
\begin{equation}\label{eq:introgroup}
\mathcal D_\ell\cong\prod_{m=1}^{\ell}\big(\Z_{2^{\ell+1-m}}\big)^{\binom gm},
\end{equation}
generated by the gates $C^{\,m-1}R_{\,\ell+1-m}$ on all sets of $m\le\ell$ qubits: the number of qubits of a generator and the number of bits of its phase add up to $\ell+1$. We show that the symmetric product code on $\Sym^{2^k}(L)$ realizes \emph{all} of $\mathcal D_{k+1}$ on its $g=\Theta(N^{1/2^k})$ addressed logical qubits. For every element of the group there is an integration cycle whose circuit applies it, and the depth of the circuit is bounded independently of the element: the code fixes the operator, and the gate is chosen by the cycle alone. For $k=2$ these are logical $T$ gates on any set of qubits, $CS$ gates on the edges of any graph, and $CCZ$ gates on any set of triples, applied at the same time. The generators are the images of a chain of primitives, from $\CP^{2^k}$ to a product of $k+1$ projective spaces, obtained by successively halving the number of points on a membrane; each halving trades one bit of phase for one control.

\emph{6.\ A counting bound and balanced symmetric product codes (Sec.~\ref{sec:bal}).} No symmetric power can do better than the exponent $1/n$: in every symmetric product code the number of addressed logical qudits and $d_Z$ are $O(N^{1/n})$ (Proposition~\ref{prop:wall}). The balanced symmetric product removes this bound. Its logical qudits are labeled by the sheets of the covering, and each of them has its own gate (Theorems~\ref{thm:balgates} and \ref{thm:marked}). For the fourth power we prove (Theorem~\ref{thm:main} and Corollary~\ref{cor:csbal}): \emph{for every $\epsilon>0$ there are qLDPC codes of length $N$ with at least $N^{1-\epsilon}$ logical qubits that have individually addressable logical $T$ gates, with as many individually addressable $CS$ gates on disjoint pairs of logical qubits, and with distances $d_Z=\Theta(N/\log^3N)$ and $d_X=\Omega(N/\log^3N)$.} These are the distances of the full code, and after restriction of scalars the codes are qubit CSS codes with stabilizers of constant weight.

\begin{table*}[t]
\caption{Summary of the main results. $N$ is the number of physical qudits, $n=2^k$, and every gate is a circuit of constant depth on a single code block. For the symmetric product codes, $G_1$ and $G_2$ are expander graphs with Reed--Solomon local codes; the gates act on the principal qubits of the addressed logical qudits, with the other logical qubits in $\ket0$; the distances are those of the sector that contains the addressed qudits; and $d_Z$ assumes the spectral condition of Theorem~\ref{thm:rs}. For the balanced code the distances are those of the full code.}
\label{tab:main}
\renewcommand{\arraystretch}{1.3}
\begin{ruledtabular}
\begin{tabular}{lllll}
Code & Complex & Logical gates & Qubits addressed & Distances\\
\hline
\tcell{3.3cm}{Two-form homological code \cite{HKZ2024} (Sec.~\ref{sec:cpn})} & \tcell{2.7cm}{$\CP^n=\Sym^n(S^2)$} & \tcell{4.3cm}{$R_{k+1}$} & \tcell{2.3cm}{$1$} & \tcell{3.4cm}{$d_Z=\Theta(N^{1/n})$,\\ $d_X=\Theta(N^{1-1/n})$}\\
\tcell{3.3cm}{Symmetric product code (Theorems~\ref{thm:rs} and \ref{thm:hier})} & \tcell{2.7cm}{$\Sym^n(G_1\times G_2)$} & \tcell{4.3cm}{all diagonal gates of level $k+1$, generated by $C^{\,m-1}R_{\,k+2-m}$ on every set of $m\le k+1$ qubits} & \tcell{2.3cm}{$g=\Theta(N^{1/n})$} & \tcell{3.4cm}{$d_Z=\Theta(N^{1/n})$,\\ $d_X=\Theta(N^{1-1/n})$}\\
\tcell{3.3cm}{The same for $n=4$ (Theorem~\ref{thm:cs})} & \tcell{2.7cm}{$\Sym^4(G_1\times G_2)$} & \tcell{4.3cm}{$T$ on any set of qubits, $CS$ on any set of pairs, $CCZ$ on any set of triples} & \tcell{2.3cm}{$g=\Theta(N^{1/4})$} & \tcell{3.4cm}{$d_Z=\Theta(N^{1/4})$,\\ $d_X=\Theta(N^{3/4})$}\\
\tcell{3.3cm}{Balanced symmetric product code (Theorem~\ref{thm:main}, Corollary~\ref{cor:csbal})} & \tcell{2.7cm}{$Z_4$, a balanced fourth symmetric power} & \tcell{4.3cm}{$T$ on any subset of the qubits; $CS$ on any subset of $N^{1-\epsilon}$ disjoint pairs} & \tcell{2.3cm}{at least $N^{1-\epsilon}$} & \tcell{3.4cm}{$d_Z=\Theta(N/\log^3N)$,\\ $d_X=\Omega(N/\log^3N)$}\\
\end{tabular}
\end{ruledtabular}
\end{table*}

\emph{Scope.} Three limitations should be stated at the outset. First, the gates are diagonal. The title refers to the diagonal part of the Clifford hierarchy, all of which is generated at every level; non-diagonal gates, in particular the Clifford gates that complete a universal set, are not constructed here. Second, for the symmetric product codes the gates and the distances are established for the sector of the addressed logical qudits, with the other logical qudits in $\ket0$ [remark (iv) after Theorem~\ref{thm:cs}]; this restriction does not apply to the balanced codes of Theorem~\ref{thm:main}. Third, the level $k+1$ is reached on a complex of dimension $2^{k+1}$ and on $\Theta(N^{1/2^k})$ logical qubits, so that each further level halves the exponent, and the almost linear parameters are proved for the third level only. The theorems are asymptotic statements, and the constants in Theorem~\ref{thm:main} are far from practical.

\subsection{Relation to previous work}
\label{sec:introrelated}

\emph{Cup-product gates on qLDPC codes.} The gates of the color-code paradigm have been constructed on increasingly good codes. Products of classical codes with algebraic local codes give $N^{1-\epsilon}$ logical $C^{r-1}Z$ gates at distance $N^{1/r}/\mathrm{polylog}\,N$ with checks of polylogarithmic weight \cite{GolowichLin2024}, and at distance $N^{(1-\epsilon)/r}$ with checks of constant weight and with addressability \cite{GTZ2026}. There are almost good qLDPC codes with transversal multicontrolled-$Z$ gates \cite{LLL2026}, and balanced products of graph covers of distance $\Omega(N/\log^2N)$ with $N^{1-\epsilon}$ addressable $CCZ$ gates \cite{TZ2026}, as well as another  construction on good qLTC codes \cite{,LLHL2026}; see also Refs.~\cite{Zhu2023,Breuckmann2024,Lin2024,Zhu2025,Zhu2025systolic,LLLN2025} and, for addressability on codes that are not LDPC, Refs.~\cite{HVWZ2025a,HVWZ2025b}. These gates are multicontrolled-$Z$ gates between $r$ code blocks, or between $r$ sets of logical qubits of one block for the copy-cup gates \cite{Breuckmann2024,TiewBreuckmann2026,BreuckmannII2026}. The gates of this paper are of a different kind. The Pontryagin power is a refinement modulo $2^{k+1}$ of the $n$-fold cup power of a single class, and it gives the phase gates $T$ and $R_{k+1}$ and their controlled versions, which no cup product modulo two contains. The balanced codes of Theorem~\ref{thm:main} are built on a variant of the graph covers of Ref.~\cite{TZ2026}, and they reach a similar regime, $N^{1-\epsilon}$ addressable gates at almost linear distance, for $T$ and $CS$ gates within one code block.

\emph{Higher levels of the Clifford hierarchy.} Color codes in $D$ dimensions have a transversal $R_D$ \cite{Bombin2015,KubicaBeverland2015}, in agreement with the bound of Ref.~\cite{BravyiKoenig2013}; triorthogonal and divisible codes give transversal diagonal gates of the third level and of every level \cite{BravyiHaah2012,Haah2018towers,HuLiangCalderbank2022}; and non-Abelian generalizations of stabilizer codes reach levels beyond that bound \cite{KZH2026,WarmanSchaferNameki2025}. On qLDPC codes the cup product reaches level $r$ on a product of $r$ classical codes. The Pontryagin power is more expensive, since level $k+1$ requires the symmetric power of order $2^k$, as already noted for $\CP^n$ in Ref.~\cite{HKZ2024}. In return it produces, in one code block and from one operator, the small-angle rotations and the whole group \eqref{eq:introgroup}. The structure of the diagonal gates of the hierarchy is described in Ref.~\cite{CGK2017}. A classification of the diagonal logical gates of the hierarchy for general qubit CSS codes, by phase functions on the homology, was given recently \cite{EharaHaruna2026}; see also Refs.~\cite{Bauer2026,SLK2026} for methods to find such gates and Refs.~\cite{FZLL2025,Rowshan2026} for limitations. These results determine which diagonal circuits are logical for a given code. Our question is complementary: which of the gates have circuits of constant depth on families of qLDPC codes with good parameters, and why. The answer proposed here is topological, an intersection number on a primitive.

\emph{Limits on addressable gates.} Koh et~al.~\cite{KohEtAl2026} characterize the fundamental limits of transversal and automorphism logical gate groups, showing that realizing all addressable level-$\ell$ diagonal gates across $g$ logical qubits with physical single-qubit diagonal gates requires $\Theta(g^{\ell})$ physical qubits. These gates form the group \eqref{eq:introgroup}, which the symmetric product codes of Theorem~\ref{thm:hier} realize at a length $N=\Theta(g^{2^{\ell-1}})$. Our circuits consist of diagonal gates on several qubits, so that the bound does not apply to them directly. With this caveat, the two scalings agree at the second level, $N=\Theta(g^{2})$, and ours lies above the bound from the third level on, where $N=\Theta(g^{4})$ is to be compared with $g^{3}$. Read in the other direction, the bound limits a register that carries the whole group to $O(N^{1/\ell})$ qubits. The balanced codes of Theorem~\ref{thm:main} and the good codes of Ref.~\cite{HZ2026} address many more logical qubits, $N^{1-\epsilon}$ and $\Theta(N)$, which does not contradict such a bound because they realize only a part of the group: at the third level their multi-qubit gates act on disjoint pairs and within triples of logical qubits.

\emph{Techniques.} The sheaf formalism follows Refs.~\cite{Lin2024,PanteleevKalachev2024sheaf,ZTKH2026}, and the multiplication property of local codes is that of Refs.~\cite{GolowichLin2024,GTZ2026,Randriambololona2015}, here for the Schur powers of one code over a Galois ring. Symmetric products of surfaces and of two-dimensional complexes are classical objects of topology \cite{Macdonald1962,KallelSalvatore2006}. The balanced construction uses balanced products \cite{BreuckmannEberhardt2021,PanteleevKalachev2022} of the graph covers of Ref.~\cite{TZ2026}, and the distance proofs build on Refs.~\cite{PanteleevKalachev2022,LeverrierZemor2022,DLV2024,TZ2026,PolishchukSpielman1994}; the $Z$-distance requires a new argument, because the multiplication property that the gate needs is incompatible with the product expansion of the dual local codes on which these proofs rely (Sec.~\ref{sec:maincodes}).

\subsection{Organization}
\label{sec:introorg}

Section~\ref{sec:cpn} introduces the operator-valued cochain formalism, describes $\CP^n$ as a symmetric product, and derives the Pontryagin-power gates, in the continuum and on the lattice, from self-intersection. Section~\ref{sec:morph} formulates the principle of topological primitives and morphisms and the resulting classification of gates by intersection type. Section~\ref{sec:sheaf} reviews sheaf codes over finite fields and establishes the multiplication property that a single code block needs for a higher Pontryagin power. Section~\ref{sec:rs} constructs the symmetric product codes with Reed--Solomon local codes, their $T$, $CS$, and $CCZ$ gates, and the full diagonal Clifford hierarchy. Section~\ref{sec:bal} proves the counting bound, introduces the balanced symmetric product codes, and proves Theorem~\ref{thm:main}. Section~\ref{sec:outlook} discusses open problems. Appendices~\ref{app:local}--\ref{app:pairs} contain the technical ingredients of the distance proofs.

\section{Projective space as a symmetric product: logical gates from self-intersection}
\label{sec:cpn}

Throughout this paper we describe quantum codes in the language of operator-valued cochains \cite{Barkeshli2024,Zhu2023,HKZ2024,Zhu2025}, which we introduce first. A CSS code with qubits on the $q$-cells of a cell complex $\mathcal L$, $Z$ checks on the $(q+1)$-cells, and $X$ checks on the $(q-1)$-cells is a three-term cochain complex
\begin{equation}\label{eq:cochaincomplex}
C^{q+1}(\mathcal L;\Z_2)\xleftarrow{\ d\ }C^{q}(\mathcal L;\Z_2)\xleftarrow{\ d\ }C^{q-1}(\mathcal L;\Z_2),
\end{equation}
and its logical qubits are labeled by the cohomology group $H^q(\mathcal L;\Z_2)$. We introduce the \emph{operator-valued cochain} $\hat a\in C^q(\mathcal L;\Z_2)$, where the hat indicates that $\hat a$ is a quantum operator and not a classical variable. On every $q$-cell $\sigma$ it has eigenvalues $0$ and $1$, and it is related to the Pauli operator on that cell by
\begin{equation}\label{eq:ahat}
(-1)^{\hat a(\sigma)}=Z(\sigma).
\end{equation}
Its eigenstates are the computational basis states $\ket{a}$, labeled by classical cochains $a\in C^q(\mathcal L;\Z_2)$, i.e., by bit strings on the $q$-cells:
\begin{equation}\label{eq:spectral}
\hat a\,\ket{a}=a\,\ket{a},\qquad \hat a=\sum_{a}a\,\ket{a}\!\bra{a} .
\end{equation}
A function $F(\hat a)$ of the operator-valued cochain is the diagonal operator with eigenvalues $F(a)$.

Physically, the operator-valued cochain $\hat a$ is a $\Z_2$ \emph{gauge field}, more precisely a $q$-form gauge field. Its coboundary $d\hat a$ is the flux, a $Z$ check on a $(q+1)$-cell $\tau$ is $(-1)^{d\hat a(\tau)}$, and the $Z$-check conditions impose that the gauge field is flat, $d\hat a=0$. The Pauli operator $X(\sigma)$ shifts the gauge field by the indicator cochain $\tilde\sigma$ of the cell,
\begin{equation}\label{eq:shift}
X(\sigma)\,F(\hat a)\,X(\sigma)=F(\hat a+\tilde\sigma),
\end{equation}
so that the $X$ check on a $(q-1)$-cell $\rho$ generates the gauge transformation $\hat a\mapsto\hat a+d\tilde\rho$; the $X$-check conditions are the Gauss law. The code space thus consists of the gauge-invariant states of a flat gauge field, and a diagonal logical gate is a gauge-invariant function $F(\hat a)$. We write a hat whenever a cochain is an operator; the same letter without a hat denotes one of its eigenvalues, a classical cochain.

Most known constant-depth logical gates of topological codes, and of their low-density parity-check (LDPC) generalizations, are intersection numbers in disguise. In the color-code paradigm \cite{Bombin2007,Bombin2015,KYP2015,Yoshida2015,Zhu2023,Breuckmann2024,Lin2024,GolowichLin2024,Zhu2025}, $r$ copies of a code carry gauge fields $\hat a^{(1)},\dots,\hat a^{(r)}$, and the unitary $(-1)^{\int\hat a^{(1)}\cup\cdots\cup\hat a^{(r)}}$ applies $C^{r-1}Z$ to those logical qubits whose logical-$X$ membranes meet in an odd number of points. The membranes are \emph{distinct}, and they belong to \emph{different} copies.

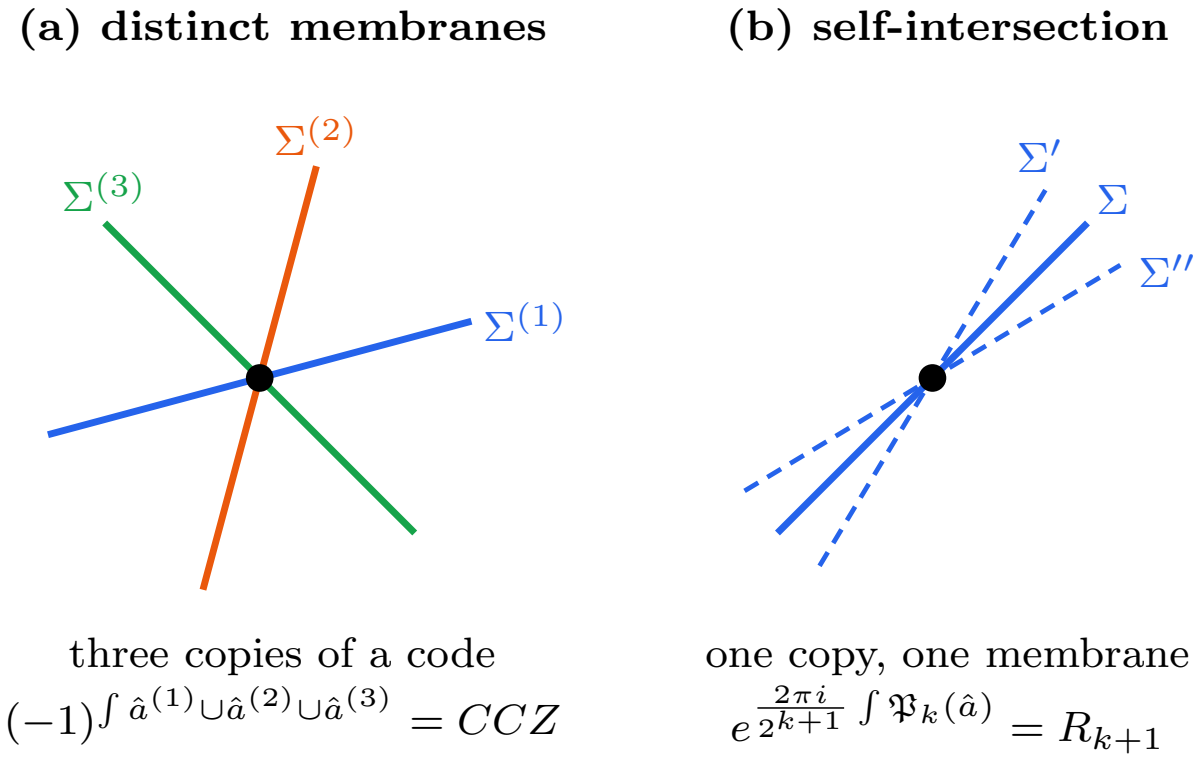
\begin{figure}[tb]
\centering
\begin{tikzpicture}[x=1cm,y=1cm,font=\footnotesize]
\begin{scope}
  \draw[acc,line width=1.3pt] (195:1.45) -- (15:1.45);
  \draw[acc2,line width=1.3pt] (255:1.45) -- (75:1.45);
  \draw[acc3,line width=1.3pt] (315:1.45) -- (135:1.45);
  \node[text=acc,anchor=west,inner sep=2pt] at (15:1.45) {$\Sigma^{(1)}$};
  \node[text=acc2,anchor=south,inner sep=2pt] at (75:1.45) {$\Sigma^{(2)}$};
  \node[text=acc3,anchor=south,inner sep=2pt] at (135:1.45) {$\Sigma^{(3)}$};
  \fill (0,0) circle (2.6pt);
  \node[font=\footnotesize\bfseries,anchor=south] at (0.15,2.05) {(a) distinct membranes};
  \node[align=center,anchor=north] at (0.15,-1.6) {three copies of a code\\[1pt] $(-1)^{\int\hat a^{(1)}\cup\hat a^{(2)}\cup\hat a^{(3)}}=CCZ$};
\end{scope}
\begin{scope}[shift={(4.45,0)}]
  \draw[acc,line width=0.9pt,densely dashed] (239:1.45) -- (59:1.45);
  \draw[acc,line width=0.9pt,densely dashed] (211:1.45) -- (31:1.45);
  \draw[acc,line width=1.3pt] (225:1.45) -- (45:1.45);
  \node[text=acc,anchor=south west,inner sep=1.5pt] at (45:1.45) {$\Sigma$};
  \node[text=acc,anchor=south,inner sep=2pt] at (61:1.47) {$\Sigma'$};
  \node[text=acc,anchor=west,inner sep=2pt] at (29:1.47) {$\Sigma''$};
  \fill (0,0) circle (2.6pt);
  \node[font=\footnotesize\bfseries,anchor=south] at (0.1,2.05) {(b) self-intersection};
  \node[align=center,anchor=north] at (0.1,-1.6) {one copy, one membrane\\[1pt] $e^{\frac{2\pi i}{2^{k+1}}\int\fP_k(\hat a)}=R_{k+1}$};
\end{scope}
\end{tikzpicture}
\caption{Two mechanisms for constant-depth diagonal logical gates; membranes of codimension two are drawn as lines. (a) Color-code paradigm: the logical-$X$ membranes $\Sigma^{(1)},\dots,\Sigma^{(r)}$ of $r$ different copies of a code meet in a point, and the $r$-fold cup product of the gauge fields gives $C^{r-1}Z$. (b) Self-intersection: one membrane $\Sigma$ of a single copy meets its own push-offs $\Sigma',\Sigma'',\dots$ (dashed). The higher Pontryagin power $\fP_k$ of Sec.~\ref{sec:pont} counts the intersection points of $2^k$ such copies modulo $2^{k+1}$ and gives $R_{k+1}$. On $\CP^{n}$ with $n=2^k$, $\Sigma$ is a hyperplane and the count is exactly one.}
\label{fig:two}
\end{figure}

Reference~\cite{HKZ2024} identified a second mechanism. A \emph{single} copy of the $\Z_2$ two-form homological code on the complex projective space $\CP^n$ encodes one logical qubit, and yet it admits a constant-depth logical gate
\begin{equation}
R_{k}=\mathrm{diag}\big(1,e^{2\pi i/2^{k}}\big)
\end{equation}
whenever $2^{k-1}\le n$: a logical $S$ on $\CP^2$, a logical $T$ on $\CP^4$, and so on. The operator is the integral of a higher Pontryagin power of the one gauge field $\hat a$ of the code, and the number it computes is the \emph{self-intersection} number of one membrane with itself. The two mechanisms are contrasted in Fig.~\ref{fig:two}.

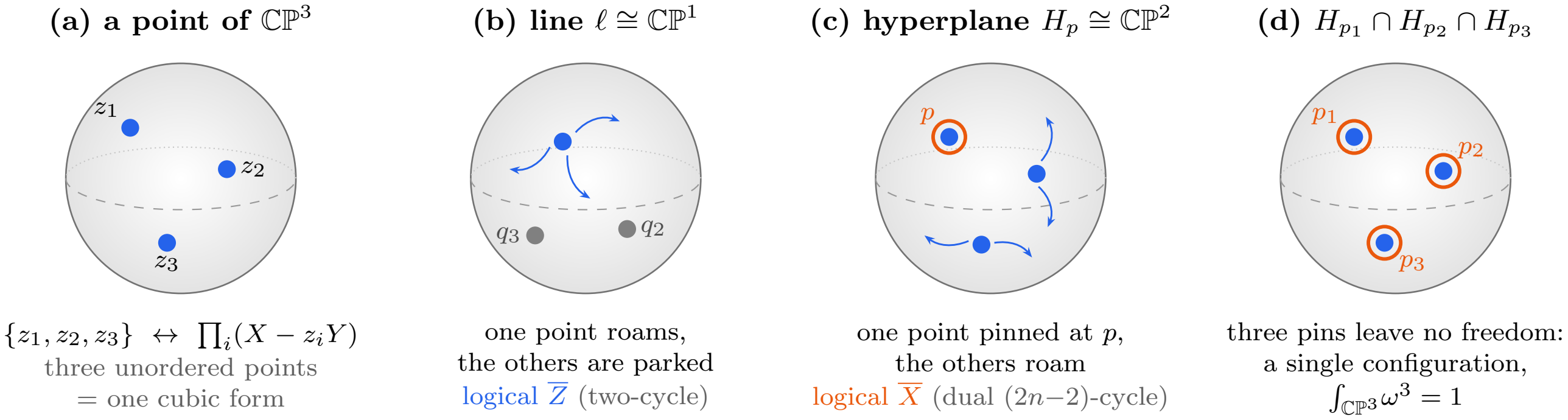
\begin{figure*}[t]
\centering
\begin{tikzpicture}[x=1cm,y=1cm,font=\small]
\begin{scope}[shift={(0,0)}]
  \pic{sph};
  \node[free,label={[font=\footnotesize,inner sep=1pt]above left:$z_1$}] at (-0.55,0.55) {};
  \node[free,label={[font=\footnotesize,inner sep=1pt]right:$z_2$}] at (0.50,0.10) {};
  \node[free,label={[font=\footnotesize,inner sep=1pt]below:$z_3$}] at (-0.15,-0.70) {};
  \node[font=\small\bfseries,anchor=south] at (0,1.42) {(a) a point of $\CP^3$};
  \node[align=center,anchor=north,font=\footnotesize,text width=4.0cm] at (0,-1.45)
     {$\{z_1,z_2,z_3\}\ \leftrightarrow\ \prod_i(X-z_iY)$\\[1pt]{\color{quiet}three unordered points\\ $=$ one cubic form}};
\end{scope}
\begin{scope}[shift={(4.4,0)}]
  \pic{sph};
  \node[free] (f) at (-0.25,0.40) {};
  \draw[mv] ($(f)+(0.14,0.10)$) to[bend left=35] ($(f)+(0.62,0.22)$);
  \draw[mv] ($(f)+(-0.14,-0.06)$) to[bend left=35] ($(f)+(-0.58,-0.30)$);
  \draw[mv] ($(f)+(0.05,-0.15)$) to[bend right=30] ($(f)+(0.30,-0.62)$);
  \node[parked,label={[font=\footnotesize,inner sep=1pt,text=black!70]right:$q_2$}] at (0.45,-0.55) {};
  \node[parked,label={[font=\footnotesize,inner sep=1pt,text=black!70]left:$q_3$}] at (-0.55,-0.62) {};
  \node[font=\small\bfseries,anchor=south] at (0,1.42) {(b) line $\ell\cong\CP^1$};
  \node[align=center,anchor=north,font=\footnotesize,text width=4.0cm] at (0,-1.45)
     {one point roams,\\ the others are parked\\[1pt]{\color{acc}logical $\Zb$} {\color{quiet}(two-cycle)}};
\end{scope}
\begin{scope}[shift={(8.8,0)}]
  \pic{sph};
  \node[pin] (p) at (-0.45,0.45) {};
  \node[free] at (p) {};
  \node[font=\footnotesize,text=acc2,anchor=south east,inner sep=1.5pt] at ($(p)+(-0.10,0.08)$) {$p$};
  \node[free] (f1) at (0.50,0.05) {};
  \node[free] (f2) at (-0.10,-0.72) {};
  \draw[mv] ($(f1)+(0.05,0.14)$) to[bend right=35] ($(f1)+(0.10,0.62)$);
  \draw[mv] ($(f1)+(0.02,-0.14)$) to[bend left=35] ($(f1)+(0.12,-0.58)$);
  \draw[mv] ($(f2)+(-0.14,0.04)$) to[bend left=30] ($(f2)+(-0.62,0.10)$);
  \draw[mv] ($(f2)+(0.14,0.02)$) to[bend left=30] ($(f2)+(0.55,-0.14)$);
  \node[font=\small\bfseries,anchor=south] at (0,1.42) {(c) hyperplane $H_p\cong\CP^{2}$};
  \node[align=center,anchor=north,font=\footnotesize,text width=4.0cm] at (0,-1.45)
     {one point pinned at $p$,\\ the others roam\\[1pt]{\color{acc2}logical $\Xb$} {\color{quiet}(dual $(2n{-}2)$-cycle)}};
\end{scope}
\begin{scope}[shift={(13.2,0)}]
  \pic{sph};
  \foreach \x/\y in {-0.45/0.45,0.52/0.08,-0.12/-0.70} {
    \node[pin] (q) at (\x,\y) {};
    \node[free] at (q) {};
  }
  \node[font=\footnotesize,text=acc2,anchor=south east,inner sep=1.5pt] at (-0.55,0.53) {$p_1$};
  \node[font=\footnotesize,text=acc2,anchor=south west,inner sep=1.5pt] at (0.62,0.16) {$p_2$};
  \node[font=\footnotesize,text=acc2,anchor=north west,inner sep=1.5pt] at (-0.02,-0.78) {$p_3$};
  \node[font=\small\bfseries,anchor=south] at (0,1.42) {(d) $H_{p_1}\cap H_{p_2}\cap H_{p_3}$};
  \node[align=center,anchor=north,font=\footnotesize,text width=4.0cm] at (0,-1.45)
     {three pins leave no freedom:\\ a single configuration,\\[1pt] \mbox{$\int_{\CP^3}\!\omega^3=1$}};
\end{scope}
\end{tikzpicture}
\caption{The symmetric-product picture of $\CP^n=\Sym^n(S^2)$, drawn for $n=3$. (a) A point of $\CP^n$ is an unordered $n$-tuple of points on the sphere, the root set of a binary form of degree $n$. (b) Letting one point roam over the sphere while the other $n-1$ are parked sweeps out a line $\ell\cong\CP^1$; it supports the logical $\Zb$ of the two-form code. (c) Pinning one point at a marked position $p$ (orange ring) and letting the other $n-1$ roam sweeps out a hyperplane $H_p\cong\CP^{n-1}$, which supports the logical $\Xb$. A line and a hyperplane meet once, when the roaming point of $\ell$ sits on the pin. (d) $n$ hyperplanes with distinct pins meet in a single configuration. Since all $H_p$ are homologous, this is the $n$-fold self-intersection number of the logical-$X$ membrane, and it equals $1$.}
\label{fig:sym}
\end{figure*}

The purpose of this section is to make this second mechanism transparent, in a form that does not rely on the manifold structure of $\CP^n$ and therefore generalizes. Our tool is the classical identification of $\CP^n$ with the $n$-th symmetric product of the two-sphere,
\begin{equation}\label{eq:symcp}
\CP^n\;\cong\;\Sym^n(S^2)=\underbrace{S^2\times\cdots\times S^2}_{n}\big/S_n ,
\end{equation}
the space of $n$ unordered points on a sphere. Three lessons will emerge. (i) The logical-$X$ membrane is the set of configurations in which one of the $n$ points is pinned at a prescribed position, and $n$ such membranes meet in exactly one configuration: the self-intersection number is $1$. (ii) On the product $(S^2)^n$ the same count gives $n!$; the quotient by $S_n$ divides it by $n!$, and this division is what turns a trivial or Clifford phase into $R_k$. Symmetrization is a generalized \emph{folding}. (iii) Every ingredient of the gate is a datum of the two-dimensional factor: a cohomology class, a fundamental cycle, and the unit. This last point is what the rest of the paper builds on.

\subsection{\texorpdfstring{$\CP^n$}{CPn} as the space of \texorpdfstring{$n$}{n} unordered points on a sphere}
\label{sec:sym}

For a topological space $X$, the symmetric product $\Sym^n(X)=X^n/S_n$ is the quotient of the $n$-fold product by the permutations of the factors. A point of $\Sym^n(X)$ is an unordered $n$-tuple $\{z_1,\dots,z_n\}$ of points of $X$, repetitions allowed.

For the sphere, Eq.~\eqref{eq:symcp} is the statement that a polynomial is determined, up to scale, by its roots \cite{Hatcher2002}. Write $S^2=\CP^1=\C\cup\{\infty\}$ and attach to a point $z$ the linear form $X-zY$ (and the form $Y$ to $z=\infty$). An unordered $n$-tuple then defines the binary form of degree $n$
\begin{equation}\label{eq:vieta}
\prod_{i=1}^{n}(X-z_iY)=\sum_{j=0}^{n}(-1)^j e_j(z_1,\dots,z_n)\,X^{n-j}Y^{j},
\end{equation}
where $e_j$ is the $j$-th elementary symmetric polynomial. Its $n+1$ coefficients, taken up to a common scalar, are a point $[1:-e_1:\dots:(-1)^ne_n]$ of $\CP^n$. By the fundamental theorem of algebra every nonzero binary form factorizes into linear forms, uniquely up to order and scale, so the map is a continuous bijection between compact Hausdorff spaces and hence a homeomorphism. For $n=1$ this is $\CP^1=S^2$; for $n=2$, a pair of points $\{z_1,z_2\}$ is the quadratic form with coefficients $[1:-(z_1+z_2):z_1z_2]\in\CP^2$ [Fig.~\ref{fig:sym}(a) shows $n=3$].

Two remarks are in order. First, $S_n$ does not act freely on $(S^2)^n$: configurations with coinciding points have nontrivial stabilizers. The quotient is nevertheless a smooth manifold, because Eq.~\eqref{eq:vieta} identifies $\Sym^n(\C)$ with $\C^n$ also near such configurations. The quotient map
\begin{equation}
\pi:(S^2)^n\to\CP^n
\end{equation}
is an $n!$-sheeted cover branched along the image of the diagonals, the discriminant hypersurface, which has real codimension two. Second, this is special to real dimension two: for $n\ge2$ the symmetric product of a $d$-manifold is a manifold only if $d\le2$. Two-dimensional building blocks will therefore play a distinguished role throughout.

\subsection{Lines, hyperplanes, and self-intersection}
\label{sec:selfint}

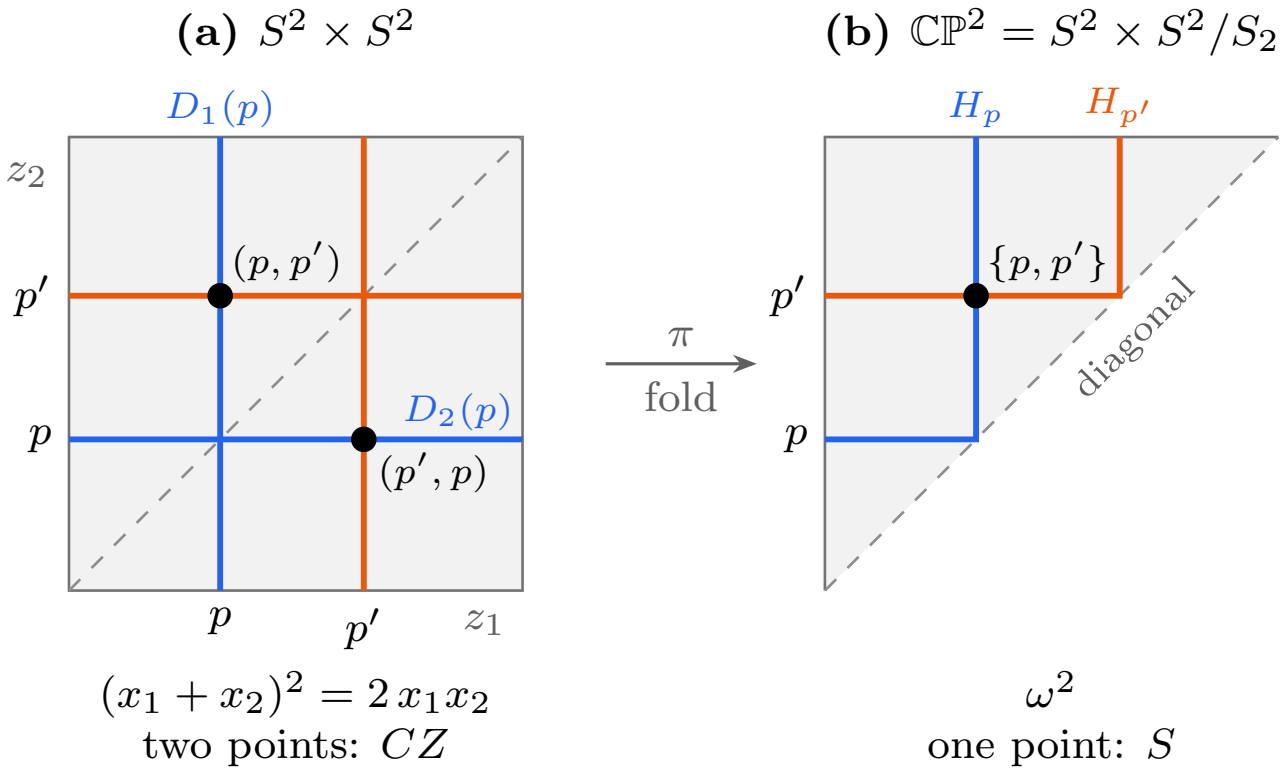
\begin{figure}[tb]
\centering
\begin{tikzpicture}[x=1cm,y=1cm,font=\footnotesize]
\begin{scope}
  \fill[black!5] (0,0) rectangle (3,3);
  \draw[black!55,line width=0.5pt] (0,0) rectangle (3,3);
  \draw[black!45,dashed,line width=0.5pt] (0,0) -- (3,3);
  \draw[acc,line width=1.1pt] (1,0) -- (1,3);
  \draw[acc,line width=1.1pt] (0,1) -- (3,1);
  \draw[acc2,line width=1.1pt] (1.95,0) -- (1.95,3);
  \draw[acc2,line width=1.1pt] (0,1.95) -- (3,1.95);
  \fill (1,1.95) circle (2.4pt);
  \fill (1.95,1) circle (2.4pt);
  \node[anchor=north] at (1,0) {$p$};
  \node[anchor=north] at (1.95,0) {$p'$};
  \node[anchor=east] at (0,1) {$p$};
  \node[anchor=east] at (0,1.95) {$p'$};
  \node[anchor=north,text=quiet] at (2.75,-0.02) {$z_1$};
  \node[anchor=east,text=quiet] at (-0.02,2.75) {$z_2$};
  \node[anchor=south west,inner sep=1pt] at (1.03,2.0) {\scriptsize$(p,p')$};
  \node[anchor=north west,inner sep=1pt] at (2.0,0.96) {\scriptsize$(p',p)$};
  \node[text=acc,anchor=south,inner sep=1pt] at (1,3.02) {\scriptsize$D_1(p)$};
  \node[text=acc,anchor=south east,inner sep=1.5pt] at (3.0,1.0) {\scriptsize$D_2(p)$};
  \node[font=\footnotesize\bfseries,anchor=south] at (1.5,3.42) {(a) $S^2\times S^2$};
  \node[align=center,anchor=north] at (1.5,-0.42) {$(x_1+x_2)^2=2\,x_1x_2$\\ two points: $CZ$};
\end{scope}
\draw[arr] (3.55,1.5) -- node[above,text=quiet] {$\pi$} node[below,text=quiet] {fold} (4.55,1.5);
\begin{scope}[shift={(5.0,0)}]
  \fill[black!5] (0,0) -- (0,3) -- (3,3) -- cycle;
  \draw[black!55,line width=0.5pt] (0,0) -- (0,3) -- (3,3);
  \draw[black!45,dashed,line width=0.5pt] (0,0) -- (3,3);
  \draw[acc,line width=1.1pt] (0,1) -- (1,1) -- (1,3);
  \draw[acc2,line width=1.1pt] (0,1.95) -- (1.95,1.95) -- (1.95,3);
  \fill (1,1.95) circle (2.4pt);
  \node[anchor=east] at (0,1) {$p$};
  \node[anchor=east] at (0,1.95) {$p'$};
  \node[text=acc,anchor=south,inner sep=1pt] at (1,3.02) {\scriptsize$H_p$};
  \node[text=acc2,anchor=south,inner sep=1pt] at (1.95,3.02) {\scriptsize$H_{p'}$};
  \node[anchor=south west,inner sep=1pt] at (1.03,2.0) {\scriptsize$\{p,p'\}$};
  \node[text=quiet,anchor=north west,rotate=45,inner sep=1pt] at (1.55,1.38) {\scriptsize diagonal};
  \node[font=\footnotesize\bfseries,anchor=south] at (1.5,3.42) {(b) $\CP^2=S^2\times S^2/S_2$};
  \node[align=center,anchor=north] at (1.5,-0.42) {$\omega^2$\\ one point: $S$};
\end{scope}
\end{tikzpicture}
\caption{Self-intersection in $\CP^2=\Sym^2(S^2)$; each axis stands for a sphere. (a) On $S^2\times S^2$ the preimage of the hyperplane $H_p$ is the union of $D_1(p)=\{z_1=p\}$ and $D_2(p)=\{z_2=p\}$ (blue); a pushed-off copy with pin $p'$ is shown in orange. Parallel lines do not meet ($x_i^2=0$), and the two families cross at the two points $(p,p')$ and $(p',p)$. (b) The quotient by the swap folds the square along the diagonal (dashed) and identifies the two points: $H_p$ and its push-off $H_{p'}$ meet once. On the code, the fold turns the logical $CZ$ between the two logical qubits of $S^2\times S^2$ into a logical $S$ on the single logical qubit of $\CP^2$ (Sec.~\ref{sec:Rk}).}
\label{fig:fold}
\end{figure}

The integral cohomology ring of projective space is the truncated polynomial ring
\begin{equation}\label{eq:ring}
H^*(\CP^n;\Z)=\Z[\omega]/(\omega^{n+1}),\qquad \int_{\CP^n}\omega^n=1,
\end{equation}
generated by the hyperplane (K\"ahler) class $\omega\in H^2$. In the symmetric-product picture the cycles behind Eq.~\eqref{eq:ring} acquire a concrete meaning, illustrated in Fig.~\ref{fig:sym}.

\emph{Lines: one point roams.} Fix $n-1$ ``parked'' points $q_2,\dots,q_n$ and let the remaining point range over the sphere,
\begin{equation}\label{eq:line}
\ell_q=\big\{\{z,q_2,\dots,q_n\}:z\in S^2\big\}\;\cong\;\CP^1 .
\end{equation}
In terms of Eq.~\eqref{eq:vieta} these are the forms $(X-zY)\,g$ with $g$ fixed, a projective line. It generates $H_2(\CP^n;\Z)=\Z$.

\emph{Hyperplanes: one point is pinned.} Fix a position $p\in S^2$ and consider the configurations that contain it,
\begin{align}\label{eq:hyper}
H_p&=\big\{\{p,z_2,\dots,z_n\}:z_i\in S^2\big\}\nonumber\\
&\cong\Sym^{n-1}(S^2)=\CP^{n-1}.
\end{align}
These are the forms that vanish at $p$, one linear condition on the coefficients: a hyperplane. It generates $H_{2n-2}(\CP^n;\Z)$ and is Poincar\'e dual to $\omega$. A line and a hyperplane meet in the single configuration $\{p,q_2,\dots,q_n\}$, which is the statement $\int_\ell\omega=1$.

\emph{Self-intersection.} Hyperplanes with different pins intersect in the configurations that contain all the pins:
\begin{align}
H_{p_1}\cap\dots\cap H_{p_j}&=\big\{\{p_1,\dots,p_j,z_{j+1},\dots,z_n\}\big\}\nonumber\\
&\cong\CP^{n-j},
\end{align}
which represents $\omega^j$. For $j=n$ no freedom is left,
\begin{equation}\label{eq:selfint}
\#\big(H_{p_1}\cap\dots\cap H_{p_n}\big)=1=\int_{\CP^n}\omega^n ,
\end{equation}
because $n$ marked positions on the sphere determine exactly one unordered $n$-tuple [Fig.~\ref{fig:sym}(d)]. The intersection is transverse (the $n$ linear conditions are independent) and positive (the $H_p$ are complex submanifolds). All $H_p$ are homologous, since the pin can be moved, so Eq.~\eqref{eq:selfint} is the \emph{$n$-fold self-intersection number} of the hyperplane class: one computes the intersection of a membrane with itself by pushing copies of it off, and here the push-off simply moves the pin. There is a distinction between repeating a class and repeating a constraint: imposing the same condition $F(p)=0$ twice leaves $H_p$ unchanged, whereas $\omega^2$ is computed by moving one representative to $H_{p'}$ with $p'\neq p$. Equivalently, the normal bundle of $H_p$ is the hyperplane bundle $\mathcal O(1)$ restricted to $H_p$, so that a generic normal displacement of $H_p$ meets it along a representative of $\omega|_{H_p}$.

The pins can also be grouped. For $n=4$, the first two pins select a middle-dimensional plane $\CP^2\subset\CP^4$ dual to $\omega^2$, the last two select a homologous plane, and the two planes meet in the same single configuration,
\begin{equation}\label{eq:planes}
[\CP^2]\cdot[\CP^2]=\int_{\CP^4}(\omega^2)^2=1 .
\end{equation}
This is the form in which the self-intersection enters the logical $T$ gate: an inner Pontryagin square produces the class dual to the plane, and an outer one takes its self-intersection.

\emph{The view from the product.} The same count on the product $(S^2)^n$, with ordered points $(z_1,\dots,z_n)$, gives a different answer. The preimage of a hyperplane is a union of $n$ divisors,
\begin{equation}
\pi^{-1}(H_p)=\bigcup_{i=1}^{n}D_i(p),\qquad D_i(p)=\{z_i=p\},
\end{equation}
according to \emph{which} of the labeled points sits on the pin. With $x\in H^2(S^2;\Z)$ the generator and $x_i=\pr_i^*x$ its pullback along the $i$-th projection, $D_i(p)$ is dual to $x_i$, and therefore
\begin{equation}\label{eq:sigma}
\pi^*\omega=x_1+x_2+\dots+x_n\eqqcolon\sigma(x) .
\end{equation}
The class lives in one factor at a time: $\sigma(x)$ is $x$ in the $i$-th factor and the unit in all the others, summed over $i$. In the ring $H^*((S^2)^n;\Z)=\Z[x_1,\dots,x_n]/(x_i^2)$ one has $x_i^2=0$, because a single point cannot sit on two different pins, $D_i(p)\cap D_i(p')=\emptyset$. Hence
\begin{equation}\label{eq:divided}
\sigma(x)^j=j!\,e_j(x_1,\dots,x_n),\qquad \sigma(x)^n=n!\,x_1x_2\cdots x_n .
\end{equation}
The $n!$ intersection points upstairs are the ordered tuples $(p_{\tau(1)},\dots,p_{\tau(n)})$, $\tau\in S_n$: the ways of distributing $n$ labeled points over $n$ pins. They form a single $S_n$ orbit, and since $\pi$ has degree $n!$,
\begin{equation}\label{eq:oneovernfact}
\int_{\CP^n}\omega^n=\frac{1}{n!}\int_{(S^2)^n}\sigma(x)^n=\frac{n!}{n!}=1 .
\end{equation}
Figure~\ref{fig:fold} shows the case $n=2$. Equation~\eqref{eq:divided} also says that $\omega^j$ is the \emph{divided power} $\sigma(x)^j/j!$. That this division is possible over the integers is the topological content of the quotient, and it is invisible upstairs: modulo $2$, for instance, $\pi^*(\omega^j)=j!\,e_j$ vanishes for every $j\ge2$. We will see that this factor is precisely the difference between a trivial gate and a gate deep in the Clifford hierarchy.

\subsection{The two-form code on \texorpdfstring{$\CP^n$}{CPn}}
\label{sec:code}

Let $K$ be a triangulation of $\CP^n$ with a global ordering of its vertices and bounded local degree; an explicit family is constructed in Sec.~\ref{sec:lattice}. The $\Z_2$ two-form homological code on $K$ \cite{DKLP2002,HKZ2024} has one qubit on every two-simplex $f$, an $X$ stabilizer on every edge $e$ and a $Z$ stabilizer on every three-simplex $t$,
\begin{equation}
A_e=\prod_{f\supset e}X_f,\qquad B_t=\prod_{f\subset\partial t}Z_f .
\end{equation}
It encodes $\dim H^2(\CP^n;\Z_2)=1$ logical qubit.

This is the case $q=2$ of Eq.~\eqref{eq:cochaincomplex}. The operator-valued cochain is a $\Z_2$ two-form gauge field $\hat a\in C^2(K;\Z_2)$ with $Z_f=(-1)^{\hat a(f)}$, the condition $B_t=1$ is flatness, $d\hat a=0$, and $A_e$ acts as the gauge transformation $\hat a\mapsto\hat a+d\tilde e$, with $\tilde e$ the indicator one-cochain of $e$. Code states are therefore uniform superpositions of the eigenstates $\ket{a}$ of $\hat a$ over the representatives of a cohomology class,
\begin{equation}\label{eq:codestate}
\ket{b}_L\;\propto\sum_{\chi\in C^1(K;\Z_2)}\ket{b\,\tilde\omega+d\chi},\qquad b\in\{0,1\},
\end{equation}
where $\tilde\omega$ is a fixed (classical) cocycle representing $\omega$, reduced modulo $2$. The logical Pauli operators are the two membranes of Fig.~\ref{fig:sym}:
\begin{equation}
\Zb=\prod_{f\in\ell}Z_f=(-1)^{\int_\ell\hat a},\qquad \Xb=\prod_{f}X_f^{\tilde\omega(f)} .
\end{equation}
$\Zb$ is supported on a line $\ell$ (one point roams), and $\Xb$ on the cocycle $\tilde\omega$, which is Poincar\'e dual to a hyperplane $H_p$ (one point pinned); they anticommute because $\int_\ell\omega=1$.

\emph{Diagonal gates and gauge invariance.} A real function $F$ of the gauge field defines a diagonal unitary $U_F=e^{iF(\hat a)}=\sum_a e^{iF(a)}\ket{a}\!\bra{a}$. By Eq.~\eqref{eq:codestate}, $U_F$ preserves the code space, and acts on it as a diagonal logical gate, if and only if \cite{HKZ2024}
\begin{equation}\label{eq:gaugeinv}
F(a+d\chi)=F(a)\ \ (\mathrm{mod}\ 2\pi)\quad\text{for all flat $a$ and all $\chi$,}
\end{equation}
that is, if $F$ restricted to cocycles is a function of the class $[a]\in H^2(K;\Z_2)$ only. If moreover $F$ is a sum of terms, one for each top simplex and depending only on the qubits of that simplex, then $U_F$ is a circuit of constant depth. Logical gates of this kind are thus local, gauge-invariant functionals of a two-cocycle: cohomology operations paired with the fundamental cycle.

The simplest candidates give nothing new. $F=\pi\int_\ell\hat a$ is $\Zb$, and on $\CP^2$ the cup square $F=\pi\int\hat a\cup\hat a$ gives $(-1)^{b^2}=\Zb$ again. Modulo $2$ the self-intersection number \eqref{eq:selfint} is merely a parity. To exploit that it equals $1$, and not just an odd number, one has to refine the cup power modulo $4$, $8,\dots$; this is what Pontryagin powers do.

\emph{Parameters.} For the triangulations $\Sym^n(L)$ of Sec.~\ref{sec:lattice}, built from a triangulated sphere $L$ with $A$ triangles, the number of qubits is $N=\Theta(A^n)$ at fixed $n$. The lines $\ell_q$ of Eq.~\eqref{eq:line}, with the parked points at vertices, consist of $A$ two-cells each, and any nontrivial two-cycle contains at least $A/n$ two-cells, since its transfer to $L$ is the whole sphere and a cell projects to at most $n$ triangles. Lines with different parked vertices are disjoint and homologous, and a logical-$X$ operator must overlap each of them, so its weight is $\Omega(A^{n-1})$; the cocycle $\sigma(x)$ of Sec.~\ref{sec:lattice} attains this order. The code is therefore
\begin{equation}\label{eq:params}
[[N,1,d_Z=\Theta(N^{1/n})]],\qquad d_X=\Theta(N^{1-1/n}),
\end{equation}
and by Gromov's systolic inequality no geometry on $\CP^n$ improves the exponent of $d_Z$ \cite{Gromov1996,HKZ2024}. In the symmetric-product picture the origin of the exponent $1/n$ is plain: the logical information is carried by one roaming point, while the other $n-1$ parked points multiply the volume.

\subsection{Higher Pontryagin powers}
\label{sec:pont}

In this subsection all cochains are classical; the operations are applied to the gauge field $\hat a$ through its eigenvalues, as in Eq.~\eqref{eq:spectral}. Let $K$ be a simplicial complex with ordered vertices. For integer cochains $\alpha\in C^p(K;\Z)$ and $\beta\in C^q(K;\Z)$, the cup and cup-1 products \cite{Steenrod1947} are
\begin{align}
(\alpha\cup\beta)(v_0\cdots v_{p+q})&=\alpha(v_0\cdots v_p)\,\beta(v_p\cdots v_{p+q}),\label{eq:cup}\\
(\alpha\cupone\beta)(v_0\cdots v_{p+q-1})&=\sum_{j=0}^{p-1}(-1)^{(p-j)(q+1)}\nonumber\\
&\hspace{-6.2em}\times\,\alpha(v_0\cdots v_j\,v_{j+q}\cdots v_{p+q-1})\,\beta(v_j\cdots v_{j+q}) .\label{eq:cupone}
\end{align}
We identify a $\Z_{2^j}$-valued cochain with its integer lift with entries in $\{0,\dots,2^j-1\}$, and $d$ denotes the integer coboundary. For a $\Z_{2^j}$ cocycle $u$ of even degree, so that $du\in2^j\Z$, the \emph{Pontryagin square} is \cite{Whitehead1949,HKZ2024}
\begin{equation}\label{eq:P}
P(u)=u\cup u+u\cupone du\pmod{2^{j+1}} .
\end{equation}
It has three properties (Appendix~B of Ref.~\cite{HKZ2024}): (i) $P(u)$ is a cocycle modulo $2^{j+1}$; (ii) a change of the lift, $u\mapsto u+2^jy$, and (iii) a gauge transformation, $u\mapsto u+d\chi$, each change $P(u)$ by a coboundary modulo $2^{j+1}$. $P$ is therefore a cohomology operation that doubles the degree and refines the cup square by one binary digit,
\begin{align}
P:\ H^{2r}(K;\Z_{2^j})&\to H^{4r}(K;\Z_{2^{j+1}}),\nonumber\\
P(u)&\equiv u\cup u\pmod{2^j}.
\end{align}
Unlike the cup square modulo $2$, it can be iterated. We write
\begin{equation}\label{eq:fPk}
\fP_k=\underbrace{P\circ\cdots\circ P}_{k}:\ H^{2}(K;\Z_2)\to H^{2^{k+1}}(K;\Z_{2^{k+1}}),
\end{equation}
with $\fP_0=\mathrm{id}$, $\fP_1=P$, and $\fP_2=P\circ P$, and call it the $k$-th \emph{higher Pontryagin power}; it is the operation $P^k(\,\cdot\,;2)$ of Ref.~\cite{HKZ2024}, which also treats the $\ell$-th power $P(\,\cdot\,;\ell)$ of $\Z_N$ cocycles for every divisor $\ell$ of $N$ \cite{Thomas1956}.

The only property of $\fP_k$ that we shall need, besides (i)--(iii), follows at once from Eq.~\eqref{eq:P}: when $du=0$ exactly, the correction term is absent. Hence, if a $\Z_2$ class has an \emph{integral} cocycle representative $\tilde a$,
\begin{equation}\label{eq:power}
[a]=[\tilde a\bmod 2],\ d\tilde a=0\ \ \Longrightarrow\ \ \fP_k(a)=\tilde a^{\,2^k}\!\!\pmod{2^{k+1}} .
\end{equation}

\emph{Self-intersection modulo $2^{k+1}$.} On a closed oriented manifold $M$ of dimension $2^{k+1}$, let $\tilde a$ be Poincar\'e dual to an oriented cycle $\Sigma$ of codimension two. Equation~\eqref{eq:power} gives
\begin{equation}\label{eq:selfintmod}
\int_M\fP_k(a)=\underbrace{\Sigma\cdot\Sigma\cdots\Sigma}_{2^k}\pmod{2^{k+1}},
\end{equation}
the $2^k$-fold self-intersection number of $\Sigma$, now remembered modulo $2^{k+1}$ instead of modulo $2$. For $k=1$ this is the familiar statement that the Pontryagin square is the quadratic refinement of the intersection form of a four-manifold, $P(a+a')=P(a)+P(a')+2\,a\cup a'$ \cite{Whitehead1949,KapustinSeiberg2014,GKSW2015}: the cross term is the intersection of two \emph{different} membranes, defined modulo $2$ and responsible for $CZ$-type gates, whereas the diagonal term is a self-intersection, defined modulo $4$ \cite{Chen2021loops,HKZ2024nonabelian}. At the cochain level the two terms of Eq.~\eqref{eq:P} have a simple reading. The cup product evaluates $u$ on the front and on the back face of each simplex, which is the intersection of the dual membrane with a copy of itself pushed off along the vertex ordering; the cup-1 term corrects for the fact that the integer lift of $u$ is closed only modulo $2^j$.

\subsection{\texorpdfstring{$R_k$}{Rk} gates from self-intersection}
\label{sec:Rk}

Let $n=2^k$ and consider, on the two-form code on $\CP^n$, the diagonal operator \cite{HKZ2024}
\begin{equation}\label{eq:Uk}
U_k=\exp\!\Big(\frac{2\pi i}{2^{k+1}}\int_{\CP^{n}}\fP_k(\hat a)\Big),\qquad n=2^k .
\end{equation}

\emph{It is a logical gate.} By property (i), $\fP_k(a)$ is a $\Z_{2^{k+1}}$-valued cocycle of top degree $2n$ whenever $a$ is flat. Since $\CP^n$ is orientable, it has a fundamental cycle over $\Z$, and the pairing of a cocycle with a cycle depends only on the cohomology class. By properties (ii) and (iii) that class depends only on $[a]\in H^2(\CP^n;\Z_2)$. This is the gauge invariance \eqref{eq:gaugeinv}.

\emph{It is $R_{k+1}$.} On the logical state $\ket{b}_L$ the gauge field $\hat a$ takes the values $a=b\,\tilde\omega$ up to gauge transformations, and $\omega$ is an integral class. Equations~\eqref{eq:power} and \eqref{eq:selfint} give
\begin{equation}\label{eq:value}
\int_{\CP^n}\fP_k(a)=b^{n}\int_{\CP^n}\omega^{n}=b^{n}\pmod{2^{k+1}},
\end{equation}
and $b^n=b$ for $b\in\{0,1\}$ [consistently, the value is unchanged modulo $2^{k+1}$ under $b\mapsto b+2$]. Therefore
\begin{equation}\label{eq:Rk}
U_k\ket{b}_L=e^{2\pi i\,b/2^{k+1}}\ket{b}_L,\qquad U_k=\Rb_{k+1}.
\end{equation}
The first members of the family are
\begin{align}
\CP^1:&\quad (-1)^{\int\hat a}=\Zb,\\
\CP^2:&\quad i^{\int P(\hat a)}=\Sb,\\
\CP^4:&\quad e^{\frac{2\pi i}{8}\int P(P(\hat a))}=\Tb .
\end{align}
The entire content of Eq.~\eqref{eq:Rk} is the self-intersection number $H^n=1$ of the logical-$X$ membrane, Eq.~\eqref{eq:selfint}: by Eq.~\eqref{eq:selfintmod}, on a general host the same operator applies $R_{k+1}$ raised to the self-intersection number, and an even self-intersection would lose one level of the hierarchy.

\emph{The role of $n!$.} It is instructive to apply the same operator to the two-form code on the product $(S^2)^n$, which has $n$ logical qubits, $[a]=\sum_ib_i[x_i]$. Equations~\eqref{eq:power} and \eqref{eq:divided} give $\int\fP_k(a)=n!\,b_1\cdots b_n$, and $n!$ is divisible by $2^{n-1}$:
\begin{equation}\label{eq:upstairs}
(S^2)^n:\quad U_k=
\begin{cases}
(-1)^{b_1b_2}=CZ, & k=1,\\[2pt]
1, & k\ge2 .
\end{cases}
\end{equation}
Upstairs the operator is a Clifford gate between \emph{distinct} logical qubits, or the identity. The quotient by $S_n$ identifies the $n$ logical qubits with one another, $b_i\to b$, and divides the phase by $n!$, Eq.~\eqref{eq:oneovernfact}; the result is $R_{k+1}$. For $k=1$ this is the two-form counterpart of a well-known fact about the surface code: folding a pair of copies along a diagonal turns the transversal $CZ$ between them into a logical $S$ of the folded code \cite{KYP2015,Moussa2016}. Here the fold is the quotient $S^2\times S^2\to\CP^2$ of Fig.~\ref{fig:fold}, and its higher analogs are the quotients by $S_n$.

\emph{Physical gates.} The integrand is a polynomial in the qubit variables of one top simplex, so $U_k$ is a product of commuting diagonal gates, one for each top simplex, and has constant depth for triangulations of bounded degree. For $k=1$, with $\hat a_{ijk}=\hat a(v_iv_jv_k)$ the qubit operators with eigenvalues $0$ and $1$ on a four-simplex $(v_0\cdots v_4)$, Eq.~\eqref{eq:P} reads
\begin{equation}\label{eq:Pexplicit}
P(\hat a)=\hat a_{012}\hat a_{234}+\hat a_{034}\,(d\hat a)_{0123}+\hat a_{014}\,(d\hat a)_{1234},
\end{equation}
with $(d\hat a)_{0123}=\hat a_{123}-\hat a_{023}+\hat a_{013}-\hat a_{012}$. Each monomial $i^{\pm\hat a_f\hat a_{f'}}$ is a $CS^{\pm1}$ gate, so the logical $S$ on $\CP^2$ is a circuit of nine two-qubit $CS^{\pm1}$ gates per four-simplex, and of no single-qubit gates. In general, if the integer polynomial \eqref{eq:P} itself is used as the lift at every stage of the iteration, which is allowed by property (ii), $\fP_k(\hat a)$ is a polynomial of degree $2^k$ in the qubit variables, and $U_k$ consists of multicontrolled phase gates $\exp(2\pi i\,c\prod_f\hat a_f/2^{k+1})$ on at most $2^k$ qubits of one simplex.

\emph{A tower on one code.} For $2^j\le n$, letting $2^j$ points roam and parking the others defines a subspace $\CP^{2^j}\subset\CP^n$ on which $\omega$ restricts to the hyperplane class. Hence
\begin{equation}
\exp\!\Big(\frac{2\pi i}{2^{j+1}}\int_{\CP^{2^j}}\fP_j(\hat a)\Big)=\Rb_{j+1},\qquad 2^j\le n,
\end{equation}
and the single logical qubit of $\CP^n$ carries $\Zb,\Sb,\Tb,\dots,\Rb_{\lfloor\log_2n\rfloor+1}$, supported on cycles of dimension $2,4,8,\dots$, i.e., as higher-form symmetries \cite{GKSW2015,Zhu2023,HKZ2024}. The levels are linked by the usual descent of the Clifford hierarchy \cite{GottesmanChuang1999},
\begin{equation}
\Rb_{k+1}\,\Xb\,\Rb_{k+1}^{\dagger}=e^{2\pi i/2^{k+1}}\,\Xb\,\Rb_{k}^{\dagger} ,
\end{equation}
which has a geometric origin: by Eq.~\eqref{eq:shift}, conjugation by $\Xb$ shifts $\hat a$ by the cocycle dual to a hyperplane $H_p$, and the resulting change of $\int\fP_k(\hat a)$ is supported where $H_p$ meets its push-offs. In this sense each level of the hierarchy uses up one self-intersection.

\emph{The price.} $R_k$ requires real dimension $2^k$, i.e., four dimensions for $S$ and eight for $T$: every level of the hierarchy doubles the dimension of the host. This is far from the bound of Bravyi and K\"onig \cite{BravyiKoenig2013}, which allows level $D$ in $D$ dimensions and is saturated by color codes with boundaries \cite{Bombin2015,KYP2015}. In exchange, the gate acts on a single copy of a code on a closed manifold \cite{HKZ2024}, the situation that is typical for high-rate LDPC codes.

\emph{Non-orientable hosts.} The real counterpart of Eq.~\eqref{eq:symcp} is $\Sym^n(\RP^2)\cong\RP^{2n}$ \cite{Arnold1996}, and it shows which property of the host is essential. With $\Z_2$ coefficients everything above goes through: $H^*(\RP^{2n};\Z_2)=\Z_2[w]/(w^{2n+1})$, the symmetrized class is $w^2$, and $\int w^{2n}=1$. But $\RP^{2n}$ is not orientable. Its top homology with $\Z_{2^{k+1}}$ coefficients is $\Z_2$, generated by $2^k$ times a mod-2 fundamental chain, and the pairing of a $\Z_{2^{k+1}}$-valued class with this generator retains only its reduction modulo $2$. The operator \eqref{eq:Uk}, with untwisted coefficients, then collapses to $(-1)^{\int\hat a^n}=\Zb$. A self-intersection number modulo $2^{k+1}$ needs an integration cycle over $\Z_{2^{k+1}}$. For manifolds this is orientability; for the codes of the later sections it becomes a lifting condition on cycles.

\emph{Qudits.} For $\Z_N$ qudits and a divisor $\ell$ of $N$, the $\ell$-th Pontryagin power on $\CP^{\ell}=\Sym^{\ell}(S^2)$ gives, by the same argument \cite{HKZ2024},
\begin{equation}
\exp\!\Big(\frac{2\pi i}{\ell N}\int_{\CP^{\ell}}P(\hat a;\ell)\Big)\ket{b}_L=e^{2\pi i\,b^{\ell}/(\ell N)}\ket{b}_L ,
\end{equation}
with $b\in\Z_N$; an example is the non-Clifford qutrit gate $\mathrm{diag}(1,\xi,\xi^{-1})$, $\xi=e^{2\pi i/9}$, on $\CP^3$. For $N=\ell=p$ prime, the operator on $(S^2)^p$ is $\exp[2\pi i\,(p-1)!\,b_1\cdots b_p/p]$, which by Wilson's theorem is the inverse of the $p$-qudit $C^{p-1}Z$ gate, and the quotient by $S_p$ turns it into a single-qudit gate with a phase that is $p$ times finer.

\subsection{Products of projective spaces and multicontrolled gates}
\label{sec:products}

Between the product $(S^2)^n$ and its full symmetrization $\CP^n$ lie the partial symmetrizations, and with them a family of controlled gates.

\subsubsection{One code block}

Let $\alpha=(\alpha_1,\dots,\alpha_r)$ be positive integers with $\alpha_1+\dots+\alpha_r=n=2^k$, and
\begin{equation}
M_\alpha=\CP^{\alpha_1}\times\cdots\times\CP^{\alpha_r}=(S^2)^n\big/S_{\alpha_1}\!\times\cdots\times S_{\alpha_r},
\end{equation}
the space of configurations of $n$ points of $r$ colors, $\alpha_i$ of color $i$, in which points of the same color are indistinguishable. Equivalently, $M_\alpha$ is the component of $\Sym^n(S^2_1\sqcup\dots\sqcup S^2_r)$ with $\alpha_i$ points on the $i$-th sphere. The two-form code on $M_\alpha$ has $r$ logical qubits, $[a]=\sum_ib_i[\omega_i]$, where $\omega_i$ is the hyperplane class of the $i$-th factor. Since $\sum_ib_i\omega_i$ is integral, Eq.~\eqref{eq:power} applies, and only the monomial $\omega_1^{\alpha_1}\cdots\omega_r^{\alpha_r}$ survives the integration:
\begin{equation}\label{eq:multinomial}
\int_{M_\alpha}\fP_k(a)=\mult{n}{\alpha_1,\dots,\alpha_r}\prod_{i=1}^rb_i^{\alpha_i}\pmod{2^{k+1}} .
\end{equation}
The multinomial coefficient $n!/\prod_i\alpha_i!$ is the number $n!$ of intersection points on $(S^2)^n$ divided by the order of the group that has been divided out, or, in the language of colored points, the number of ways of distributing the $n$ ordered slots of the cup power over the colors. Its divisibility by $2$ follows from Legendre's formula $v_2(j!)=j-s_2(j)$, where $v_2$ is the 2-adic valuation and $s_2(j)$ the number of ones in the binary expansion of $j$:
\begin{equation}\label{eq:valuation}
\mult{n}{\alpha_1,\dots,\alpha_r}=2^{v_\alpha}c_\alpha,\quad c_\alpha\ \text{odd},\quad v_\alpha=\sum_{i=1}^rs_2(\alpha_i)-1 .
\end{equation}
We denote by $C^{m}R_j$ the gate that multiplies $\ket{b_0b_1\cdots b_m}$ by $\exp(2\pi i\,b_0b_1\cdots b_m/2^j)$; it belongs to level $m+j$ of the Clifford hierarchy \cite{CGK2017}.

\begin{proposition}[One code block on a product of projective spaces]\label{prop:alpha}
Let $n=2^k$ and $\alpha$ as above. The constant-depth operator $U_\alpha=\exp\big(\tfrac{2\pi i}{2^{k+1}}\int_{M_\alpha}\fP_k(\hat a)\big)$ acts on the $r$ logical qubits of the two-form code on $M_\alpha$ as
\begin{equation}
U_\alpha=\big(C^{\,r-1}R_{\,k+1-v_\alpha}\big)^{c_\alpha},
\end{equation}
and as the identity if $v_\alpha\ge k+1$. For $v_\alpha\le k$ this gate belongs to level $k+1-\sum_i[s_2(\alpha_i)-1]$ of the Clifford hierarchy; it reaches the top level $k+1$ if and only if every $\alpha_i$ is a power of two.
\end{proposition}

For $n=4$ the five cases are listed in Table~\ref{tab:four}: the identity on $(S^2)^4$, $CCZ$ on $\CP^2\times S^2\times S^2$, $CS^\dagger$ on $\CP^2\times\CP^2$, $CZ$ on $\CP^3\times S^2$, and $T$ on $\CP^4$. The odd power is immaterial: raising $U_\alpha$ to the power $\gamma$, the inverse of $c_\alpha$ modulo $2^{k+1-v_\alpha}$, gives the gate itself, e.g., $U_\alpha^3=CS$ on $\CP^2\times\CP^2$. Equivalently, the integration cycle is weighted by $\gamma$ (for $\gamma=-1$, its orientation is reversed). For $n=8$ one finds, among others, $CT^3$ on $\CP^4\times\CP^4$, $CCS$ on $\CP^4\times\CP^2\times\CP^2$, and $C^3Z$ on $(\CP^2)^4$. In general, $C^mR_j$ is obtained in this way, for every $m\ge1$ and $j\ge1$, from the $m+1$ powers of two
\begin{equation}
\alpha=\big(2^{j+m-2},\,2^{j+m-3},\dots,2^{j},\,2^{j-1},\,2^{j-1}\big),
\end{equation}
on a host of complex dimension $2^{j+m-1}$. All these gates act within one copy of the code. They interpolate between the trivial gate without symmetrization and $R_{k+1}$ with full symmetrization, and the controlled gates arise because only points of the same color have been made indistinguishable.

\begin{table}[tb]
\caption{Logical gates from the single operator $\exp\big(\tfrac{2\pi i}{8}\int P(P(\hat a))\big)$ on the partial symmetrizations $M_\alpha=(S^2)^4/S_\alpha$ of $(S^2)^4$ (Proposition~\ref{prop:alpha}, $k=2$). The integral is the number $4!/|S_\alpha|$ of intersection points times the product of the logical bits. The last two columns give the weight $\gamma$ of the integration cycle that removes the odd factor, and the resulting gate.}
\label{tab:four}
\begin{ruledtabular}
\begin{tabular}{lccccc}
$\alpha$ & $M_\alpha$ & $|S_\alpha|$ & $4!/|S_\alpha|$ & $\gamma$ & Gate\\
\hline
$(4)$ & $\CP^4$ & 24 & 1 & 1 & $T$\\
$(2,2)$ & $\CP^2\times\CP^2$ & 4 & 6 & 3 & $CS$\\
$(3,1)$ & $\CP^3\times S^2$ & 6 & 4 & 1 & $CZ$\\
$(2,1,1)$ & $\CP^2\times S^2\times S^2$ & 2 & $12\equiv4$ & 1 & $CCZ$\\
$(1,1,1,1)$ & $(S^2)^4$ & 1 & $24\equiv0$ & 1 & identity\\
\end{tabular}
\end{ruledtabular}
\end{table}

\subsubsection{Several code blocks}

The mixed terms of Ref.~\cite{HKZ2024} couple $c$ copies of the two-form code on the same host, with gauge fields $\hat B^{(1)},\dots,\hat B^{(c)}$, through
\begin{equation}\label{eq:mixed}
U=\exp\!\Big(\frac{2\pi i}{2^{k+1}}\int_{M}\fP_k\big(\hat B^{(1)}\big)\cup\cdots\cup\fP_k\big(\hat B^{(c)}\big)\Big),
\end{equation}
on a host of complex dimension $c\,2^k$. The cup product of $\Z_{2^{k+1}}$ cocycles is a cocycle whose class depends only on the classes of the factors, so $U$ is again a constant-depth logical gate. On $M=M_\alpha$ with $\sum_i\alpha_i=c\,2^k$ and eigenvalues in the classes $[B^{(s)}]=\sum_ib^{(s)}_i[\omega_i]$, expanding each power and collecting the top monomial gives
\begin{align}\label{eq:master}
&\int_{M_\alpha}\prod_{s=1}^{c}\fP_k\big(B^{(s)}\big)\nonumber\\
&\quad=\sum_{\beta}\ \prod_{s=1}^{c}\mult{2^k}{\beta^{(s)}_1,\dots,\beta^{(s)}_r}\prod_{s,i}\big(b^{(s)}_i\big)^{\beta^{(s)}_i}
\end{align}
modulo $2^{k+1}$, where the sum runs over the $c\times r$ matrices $\beta$ of non-negative integers with row sums $2^k$ and column sums $\alpha_i$: $\beta^{(s)}_i$ is the number of slots of block $s$ that are assigned to color $i$. Equation~\eqref{eq:multinomial} is the case $c=1$. We list the main examples.

\emph{(a) $C^mR_{k+1}$ on $\CP^{(m+1)2^k}$.} For $r=1$ and $c=m+1$ blocks there is one term, and
\begin{equation}\label{eq:CmR}
U=\exp\!\Big(\frac{2\pi i}{2^{k+1}}\,b^{(1)}b^{(2)}\cdots b^{(m+1)}\Big)=C^{m}R_{k+1},
\end{equation}
a multicontrolled rotation between the logical qubits of $m+1$ blocks. This contains the $C^{m}Z$ gate of the cup product on $\CP^{m+1}$ ($k=0$), $CS$ on $\CP^4$, $CT$ on $\CP^8$ and $CR_4$ on $\CP^{16}$ \cite{HKZ2024}. The two constructions trade code blocks for dimension: $C^mR_j$ uses $m+1$ blocks in real dimension $(m+1)2^{j}$ here, and a single block in real dimension $2^{j+m}$ in Proposition~\ref{prop:alpha}; the two coincide for one control. These are the dimensions of the cycles used by the two constructions, not lower bounds for the gate.

\emph{(b) Two blocks on $\CP^\ell\times\CP^\ell$, $\ell=2^k$.} With $[B]=b_1[\omega_1]+b_2[\omega_2]$ and $[B']=b_1'[\omega_1]+b_2'[\omega_2]$, Eq.~\eqref{eq:master} becomes \cite{HKZ2024}
\begin{equation}\label{eq:twoblock}
\int\fP_k(B)\cup\fP_k(B')=\sum_{j=0}^{\ell}\binom{\ell}{j}^{\!2}(b_1b_2')^{j}(b_2b_1')^{\ell-j} .
\end{equation}
For $k=1$ the coefficients $(1,4,1)$ reduce to $(1,0,1)$ modulo $4$, and
\begin{equation}\label{eq:CSCS}
i^{\int_{\CP^2\times\CP^2}P(\hat B)\cup P(\hat B')}=CS_{1,2'}\,CS_{2,1'} ,
\end{equation}
a pair of $CS$ gates between the two blocks, with no additional four-qubit phase, because the mixed coefficient $4$ vanishes modulo $4$.\footnote{This agrees with Eq.~(50) of Ref.~\cite{HKZ2024} (arXiv version 3). The additional $C^3Z$ factor in Eq.~(52) there is not reproduced: for all four bits equal to one the integral is $6$, and the phase is $i^6=-1=i\cdot i$.} For $k=2$ the coefficients $(1,16,36,16,1)$ reduce to $(1,0,4,0,1)$ modulo $8$, which gives $CT_{1,2'}\,CT_{2,1'}\,C^3Z_{1,2,1',2'}$ on $\CP^4\times\CP^4$.

\emph{(c) Two blocks on $(\CP^4)^4$.} For $k=3$, $c=2$, and $\alpha=(4,4,4,4)$, the only matrices $\beta$ whose coefficient in Eq.~\eqref{eq:master} is nonzero modulo $16$ have rows $(4,4,0,0)$ and $(0,0,4,4)$ up to a permutation of the columns, with coefficient $\binom{8}{4}^2\equiv4$. The operator is the product of six $C^3S$ gates, one on the logical qubits $(b_i,b_j,b_k',b_l')$ for each of the six ways of splitting $\{1,2,3,4\}$ into $\{i,j\}$ and $\{k,l\}$, in agreement with Ref.~\cite{HKZ2024}.

The gates of this section are collected in Table~\ref{tab:gates}.

\begin{table*}[t]
\caption{Constant-depth logical gates from higher Pontryagin powers on projective spaces and their products. Here $n=2^k$, $\fP_k$ is the $k$-fold iterated Pontryagin square \eqref{eq:fPk}, the phase of the operator is $2\pi/2^{k+1}$ times the listed integral, and $s_2$ is the binary digit sum. Gates in the first group act within one copy of the two-form code; those in the second group couple several copies on the same host.}
\label{tab:gates}
\renewcommand{\arraystretch}{1.25}
\begin{ruledtabular}
\begin{tabular}{llll}
Host & Integral & Logical gate & Symmetric-product count\\
\hline
$\CP^{2^k}$ & $\int\fP_k(\hat a)$ & $R_{k+1}$ \ ($Z$, $S$, $T$ for $k=0,1,2$) & $n!/n!=1$\\
$\prod_i\CP^{\alpha_i}$, $\sum_i\alpha_i=2^k$ & $\int\fP_k(\hat a)$ & $\big(C^{\,r-1}R_{\,k+2-\sum_is_2(\alpha_i)}\big)^{\mathrm{odd}}$ & $n!/\prod_i\alpha_i!$\\
\quad$\CP^2\times\CP^2$ & $\int P(P(\hat a))$ & $CS^\dagger$ & $4!/(2!\,2!)=6$\\
\quad$\CP^2\times S^2\times S^2$ & $\int P(P(\hat a))$ & $CCZ$ & $4!/2!=12\equiv4$\\
\quad$\CP^4\times\CP^4$ & $\int\fP_3(\hat a)$ & $CT^{3}$ & $8!/(4!\,4!)=70\equiv6$\\
\hline
$\CP^{(m+1)2^k}$, $m+1$ blocks & $\int\prod_s\fP_k(\hat B^{(s)})$ & $C^{m}R_{k+1}$ \ ($CS$, $CT$, $CR_4$ for $m=1$) & $1$\\
$\CP^2\times\CP^2$, 2 blocks & $\int P(\hat B)\cup P(\hat B')$ & $CS_{1,2'}\,CS_{2,1'}$ & $(1,4,1)\equiv(1,0,1)$\\
$\CP^4\times\CP^4$, 2 blocks & $\int\fP_2(\hat B)\cup\fP_2(\hat B')$ & $CT_{1,2'}\,CT_{2,1'}\,C^3Z$ & $(1,16,36,16,1)\equiv(1,0,4,0,1)$\\
$(\CP^4)^4$, 2 blocks & $\int\fP_3(\hat B)\cup\fP_3(\hat B')$ & six $C^3S$ & $\binom84^2\equiv4$\\
\end{tabular}
\end{ruledtabular}
\end{table*}

\subsection{Lattice derivation from the symmetric product}
\label{sec:lattice}

So far the symmetric product has served to compute the intersection numbers that enter the gates. It also provides explicit triangulations on which the computation can be repeated cell by cell, and in this form it no longer refers to the manifold.

\subsubsection{Triangulating \texorpdfstring{$\Sym^n(S^2)$}{Sym n(S2)}}

Let $L$ be a triangulation of $S^2$ with a totally ordered vertex set $V$, set of triangles $T$, and fundamental cycle $[L]=\sum_{t\in T}\eta_t\,t$, $\eta_t=\pm1$. The simplest example is the boundary of a tetrahedron, $L=\partial\Delta^3$.

\begin{figure}[tb]
\centering
\begin{tikzpicture}[x=1.0cm,y=1.0cm,font=\footnotesize]
\begin{scope}
  \foreach \i in {0,1,2} {\draw[black!22,line width=0.4pt] (\i,0) -- (\i,2); \draw[black!22,line width=0.4pt] (0,\i) -- (2,\i);}
  \draw[black!40,dashed,line width=0.4pt] (0,0) -- (2,2);
  \draw[acc,line width=1.5pt,-{Stealth[length=5pt]}] (0,0) -- (2,0) -- (2,1.97);
  \draw[acc2,line width=1.5pt,-{Stealth[length=5pt]}] (0,0) -- (0,2) -- (1.97,2);
  \foreach \i in {0,1,2} \foreach \j in {0,1,2} \fill[black!60] (\i,\j) circle (1.6pt);
  \node[anchor=north east,inner sep=2pt] at (0,0) {$w^0$};
  \node[anchor=south west,inner sep=2pt] at (2,2) {$w^4$};
  \node[text=acc,anchor=north west,inner sep=2pt] at (2,0) {$w^2$};
  \node[text=acc2,anchor=south east,inner sep=2pt] at (0,2) {$w^2$};
  \node[text=acc,anchor=north] at (1,-0.08) {$x(t_1)$};
  \node[text=acc,anchor=west] at (2.08,1) {$x(t_2)$};
  \node[text=acc2,anchor=east] at (-0.08,1) {$x(t_2)$};
  \node[text=acc2,anchor=south] at (1,2.08) {$x(t_1)$};
  \node[font=\footnotesize\bfseries,anchor=south] at (1,2.62) {(a) block type};
  \draw[arr] (0.1,-0.78) -- node[below,text=quiet,inner sep=2pt] {point 1 crosses $t_1$} (1.9,-0.78);
  \draw[arr] (-0.98,0.1) -- node[above,text=quiet,rotate=90,inner sep=2pt] {point 2 crosses $t_2$} (-0.98,1.9);
  \node[align=center,anchor=north] at (1,-1.42) {{\color{acc}$s=1122$}, {\color{acc2}$s=2211$}\\ $\sigma(x)\cup\sigma(x)=x(t_1)\,x(t_2)$};
\end{scope}
\begin{scope}[shift={(4.25,0)}]
  \foreach \i in {0,1,2} {\draw[black!22,line width=0.4pt] (\i,0) -- (\i,2); \draw[black!22,line width=0.4pt] (0,\i) -- (2,\i);}
  \draw[black!40,dashed,line width=0.4pt] (0,0) -- (2,2);
  \draw[black!62,line width=1.3pt] (0,0) rectangle (1,1);
  \draw[black!62,line width=1.3pt] (1,1) rectangle (2,2);
  \draw[black!62,line width=1.3pt,-{Stealth[length=5pt]}] (2,1) -- (2,1.97);
  \draw[black!62,line width=1.3pt,-{Stealth[length=5pt]}] (1,2) -- (1.97,2);
  \foreach \i in {0,1,2} \foreach \j in {0,1,2} \fill[black!60] (\i,\j) circle (1.6pt);
  \draw[black,line width=0.8pt,fill=white] (1,1) circle (2.6pt);
  \node[anchor=north east,inner sep=2pt] at (0,0) {$w^0$};
  \node[anchor=south west,inner sep=2pt] at (2,2) {$w^4$};
  \node[anchor=north west,inner sep=2.5pt] at (1,1) {$w^2$};
  \node[font=\footnotesize\bfseries,anchor=south] at (1,2.62) {(b) mixed shuffles};
  \node[align=center,anchor=north] at (1,-1.42) {$s=1212,\,1221,\,2112,\,2121$\\ $\sigma(x)\cup\sigma(x)=0$};
\end{scope}
\end{tikzpicture}
\caption{Top simplices of the product of two triangles $t_1\times t_2$ are the six monotone lattice paths $w^0<w^1<\dots<w^4$: a step to the right (up) moves point 1 (point 2) to the next vertex of its triangle. The cup product $\sigma(x)\cup\sigma(x)$ evaluates $\sigma(x)$ on the first half $(w^0,w^1,w^2)$ and on the second half $(w^2,w^3,w^4)$ of a path. (a) On the two paths of block type the midpoint $w^2$ is a corner: one point completes its triangle in each half, and the value is $x(t_1)\,x(t_2)$. (b) The four mixed shuffles pass through the center: in each half both points move once, neither completes a triangle, and the cup product vanishes. The swap of the two points is the reflection in the diagonal (dashed). It exchanges the two paths of (a), so $\Sym^2$ contains one block-type simplex for each ordered pair of triangles where the product contains $2!$. This is the lattice form of the factor $1/n!$ in Eq.~\eqref{eq:oneovernfact}.}
\label{fig:shuffle}
\end{figure}
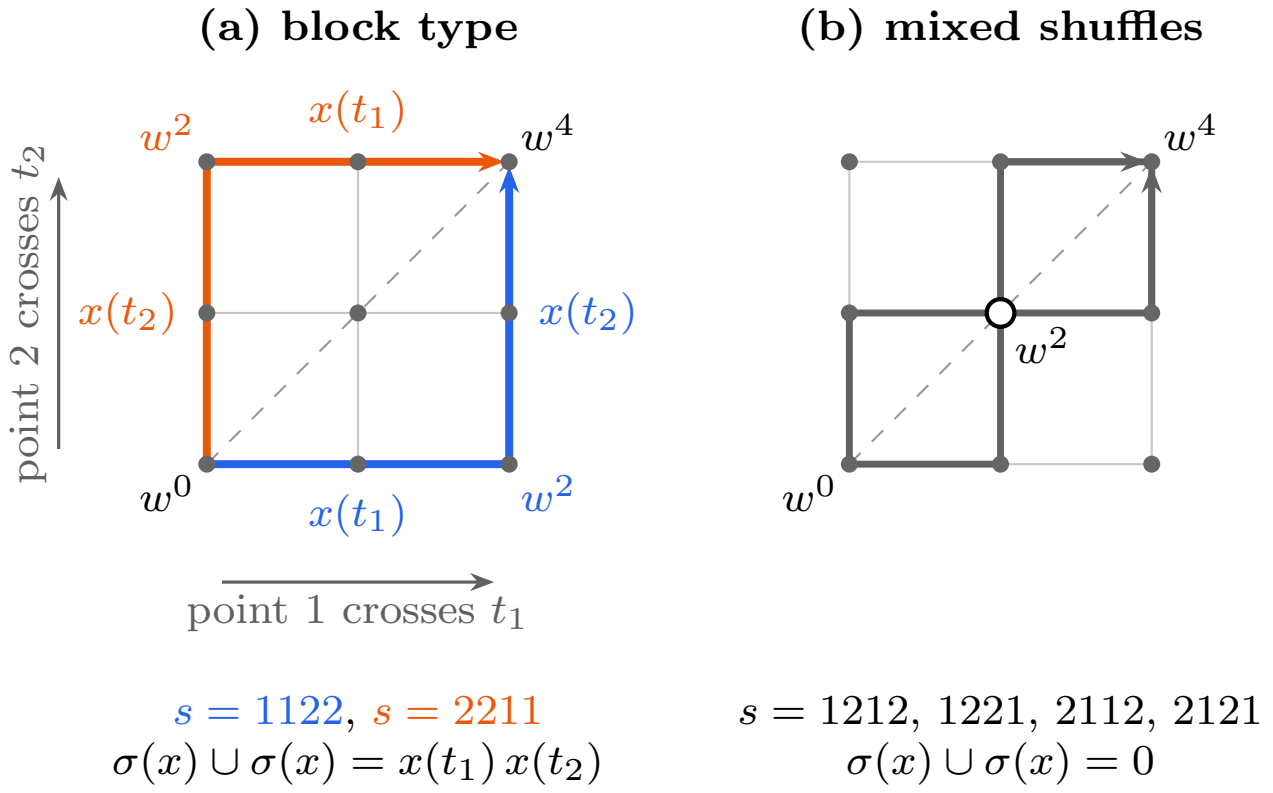

\emph{The product.} The $n$-fold product $L^n$ is triangulated in the standard way \cite{EilenbergZilber1953}: its vertex set is $V^n$ with the product partial order, and its $d$-simplices are the chains $w^0<w^1<\dots<w^d$ in $V^n$ such that, for every coordinate $i$, the entries $w^0_i\le\dots\le w^d_i$ span a simplex of $L$. We say that coordinate $i$ \emph{moves} at step $r$ if $w^r_i\neq w^{r-1}_i$. In a simplex of top dimension $2n$ every step moves exactly one coordinate, and every coordinate moves twice, sweeping a triangle $t_i$ of $L$. A top simplex is therefore a pair $(\mathbf t,s)$ of an $n$-tuple of triangles $\mathbf t=(t_1,\dots,t_n)$ and a \emph{shuffle} $s$: a word of length $2n$ in which every letter $i\in\{1,\dots,n\}$ occurs twice, recording the order of the moves (Fig.~\ref{fig:shuffle}). There are $(2n)!/2^n$ shuffles. We say that $s$ is of \emph{block type} if each point completes its triangle before the next one starts, $s=i_1i_1\,i_2i_2\cdots i_ni_n$; there are $n!$ of these. The fundamental cycle of the product is
\begin{equation}\label{eq:EZ}
[L^n]=\sum_{(\mathbf t,s)}\sgn(s)\,\eta_{t_1}\cdots\eta_{t_n}\,(\mathbf t,s),
\end{equation}
with $\sgn(s)$ the sign of $s$ as a permutation of the word $11\,22\cdots nn$.

\emph{The quotient.} $S_n$ permutes the coordinates and maps chains to chains. We define $\Sym^n(L)=L^n/S_n$ as the complex whose $d$-cells are the $S_n$ orbits of $d$-simplices, and whose cochains are the $S_n$-invariant cochains of $L^n$. A permutation that maps a simplex to itself fixes it pointwise, so the quotient is a $\Delta$-complex \cite{Hatcher2002}, and it triangulates $\Sym^n(S^2)=\CP^n$. Two facts will be used. (i) $S_n$ acts freely on the simplices of dimension $2n$ and $2n-1$: a permutation can fix a simplex only if two coordinates coincide along the whole chain, which costs two dimensions; the simplices with nontrivial stabilizer triangulate the diagonals. (ii) The cycle \eqref{eq:EZ} is $S_n$ invariant, since permuting blocks of two moves is an even permutation. Taking each orbit of top simplices once, it descends to a chain $\Sym^n[L]$, which by (i) is a cycle: the fundamental cycle of $\CP^n$.

For $L=\partial\Delta^3$, the complex $\Sym^2(L)$ has $10$ vertices, $110$ triangles, and $48$ four-simplices, and $\Sym^4(L)$ has $35$ vertices, $7460$ triangles, and $26\,880$ eight-simplices. The two-form codes on these complexes have $110$ and $7460$ qubits and one logical qubit each, and carry a logical $S$ and a logical $T$ gate, respectively. They are explicit test beds for the gate identity rather than useful codes; refining $L$ increases the distances as in Eq.~\eqref{eq:params}.

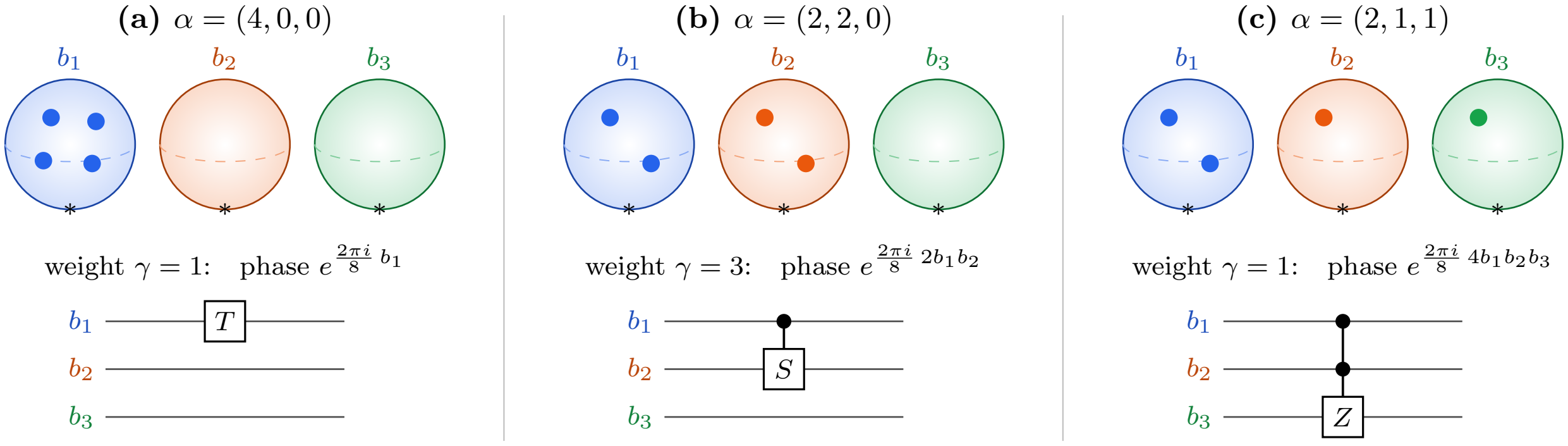
\begin{figure*}[t]
\centering
\begin{tikzpicture}[x=1cm,y=1cm,font=\small]
\foreach \panel/\lab/\part/\wgt/\expo in
  {0/a/{(4,0,0)}/1/{b_1},1/b/{(2,2,0)}/3/{2b_1b_2},2/c/{(2,1,1)}/1/{4b_1b_2b_3}}{
 \begin{scope}[shift={({5.85*\panel},0)}]
  \node[font=\small\bfseries] at (0,1.55) {(\lab) $\alpha=\part$};
  \foreach \j/\c in {0/acc,1/acc2,2/acc3}{
   \begin{scope}[shift={({1.62*(\j-1)},0.25)}]
    \shade[inner color=white,outer color=\c!22] (0,0) circle (0.68);
    \draw[\c!70!black,line width=0.5pt] (0,0) circle (0.68);
    \draw[\c!55,line width=0.35pt,dashed] (-0.68,0) arc (180:360:0.68 and 0.18);
    \node[font=\footnotesize,inner sep=0pt] at (0,-0.68) {$\ast$};
    \pgfmathtruncatemacro{\jj}{\j+1}
    \node[font=\footnotesize,text=\c!80!black] at (0,0.9) {$b_{\jj}$};
    \pgfmathtruncatemacro{\cnt}{(\panel==0 ? (\j==0 ? 4 : 0) : (\panel==1 ? (\j<2 ? 2 : 0) : (\j==0 ? 2 : 1)))}
    \foreach \id/\u/\v in {1/-0.20/0.28,2/0.23/-0.20,3/0.27/0.24,4/-0.28/-0.17}{
      \ifnum\id>\cnt\relax\else \fill[\c] (\u,\v) circle (2.6pt);\fi}
   \end{scope}}
  \node[font=\footnotesize] at (0,-0.98) {weight $\gamma=\wgt$:\quad phase $e^{\frac{2\pi i}{8}\,\expo}$};
  \begin{scope}[shift={(0,-1.6)}]
   \foreach \j/\c in {0/acc,1/acc2,2/acc3}{
    \pgfmathtruncatemacro{\jj}{\j+1}
    \draw[black!70,line width=0.5pt] (-1.25,{-0.5*\j}) -- (1.25,{-0.5*\j});
    \node[font=\footnotesize,text=\c!80!black,anchor=east,inner sep=3pt] at (-1.25,{-0.5*\j}) {$b_{\jj}$};}
   \ifnum\panel>0 \draw[black,line width=0.7pt] (0,0) -- (0,{-0.5*\panel}); \fill (0,0) circle (2.2pt);\fi
   \ifnum\panel=2 \fill (0,-0.5) circle (2.2pt);\fi
   \node[draw=black,fill=white,line width=0.6pt,inner sep=0pt,minimum size=12pt,font=\footnotesize] at (0,{-0.5*\panel})
      {\ifcase\panel $T$\or $S$\or $Z$\fi};
  \end{scope}
 \end{scope}}
\foreach \x in {2.92,8.77} {\draw[black!25,line width=0.4pt] (\x,1.6) -- (\x,-2.85);}
\end{tikzpicture}
\caption{Three gates on one logical register. The three spheres of each panel are joined at the base point $\ast$ into a bouquet $L$, and the two-form code on $\Sym^4(L)$ has one logical qubit $b_j$ for each sphere. A dot is one of the four points of a typical configuration on the selected integration cycle $\Gamma_\alpha$, which is (a) $\CP^4$, (b) $\CP^2\times\CP^2$, and (c) $\CP^2\times\CP^1\times\CP^1$. The same operator, the iterated square $P(P(\hat a))$, is integrated in all three cases; the intersection numbers $1$, $6$, $12$ times the weights $\gamma$ are $1$, $2$, $4$ modulo $8$, and give the logical $T$, $CS$, and $CCZ$ gates shown below. Only the qubits of occupied spheres are acted upon.}
\label{fig:register}
\end{figure*}

\subsubsection{The class and its powers}

The hyperplane class has a canonical lattice representative. For an integer two-cochain $x$ on $L$, automatically a cocycle because $L$ is two dimensional, let
\begin{equation}\label{eq:sigmalattice}
\sigma(x)(f)=\sum_{i=1}^{n}x(\pr_if)
\end{equation}
for a two-simplex $f$ of $L^n$, where $\pr_if$ is the projection of $f$ to the $i$-th coordinate and $x$ vanishes on degenerate simplices. This is the cochain $\sum_i\pr_i^*x$ of Eq.~\eqref{eq:sigma}: $x$ in one factor and the unit zero-cochain in all the others. It is an $S_n$-invariant integral cocycle, hence a cocycle of $\Sym^n(L)$, and it represents $\omega$ when $\langle x,[L]\rangle=1$. If $x$ is the indicator of a single triangle $t_0$, then $\sigma(x)$ is supported on the cells in which one point sweeps $t_0$: the lattice form of the hyperplane ``one point pinned inside $t_0$,'' and the support of $\Xb$.

\begin{proposition}[Self-intersection on the lattice]\label{prop:lattice}
For every integer two-cochain $x$ on $L$ and every top simplex $(\mathbf t,s)$ of $L^n$,
\begin{equation}\label{eq:block}
\sigma(x)^{n}(\mathbf t,s)=
\begin{cases}
x(t_1)\,x(t_2)\cdots x(t_n), & \text{$s$ of block type},\\
0, & \text{otherwise}.
\end{cases}
\end{equation}
Consequently
\begin{align}\label{eq:closedform}
\big\langle\sigma(x)^n,\Sym^n[L]\big\rangle&=\langle x,[L]\rangle^{n},\nonumber\\
\big\langle\sigma(x)^n,[L^n]\big\rangle&=n!\,\langle x,[L]\rangle^{n}.
\end{align}
\end{proposition}

\begin{proof}
The $j$-th factor of the cup power is evaluated on the face $(w^{2j-2},w^{2j-1},w^{2j})$, and by Eq.~\eqref{eq:sigmalattice} it is nonzero only if some coordinate moves at both steps $2j-1$ and $2j$, in which case it equals $x$ on the triangle swept by that coordinate. This must happen for every $j$, which is the definition of block type. Shuffles of block type are even, so each such simplex enters Eq.~\eqref{eq:EZ} with the sign $\eta_{t_1}\cdots\eta_{t_n}$. In $\Sym^n(L)$ the orbits of block-type simplices are in bijection with the \emph{ordered} $n$-tuples of triangles, listed in the order in which they are swept, and the sum over them factorizes: $\sum_{\mathbf t}\prod_jx(t_j)\eta_{t_j}=\langle x,[L]\rangle^n$. In $L^n$ every tuple occurs with each of the $n!$ block-type shuffles.
\end{proof}

Proposition~\ref{prop:lattice} is the cell-by-cell version of Sec.~\ref{sec:selfint}. A block-type simplex is a place where the $n$ pushed-off copies of the hyperplane meet: the $n$ factors of the cup power are evaluated on $n$ consecutive triangles, each of which moves one of the points across the triangle that carries its pin. The $n!$ orders in which the points can move are the $n!$ intersection points on $(S^2)^n$, and they form one orbit (Fig.~\ref{fig:shuffle}).

\emph{The gate.} Let $n=2^k$ and $\langle x,[L]\rangle=1$. The cocycle $b\,\sigma(x)$ is an integral representative of the class $b[\omega]$, so by Eq.~\eqref{eq:power} its Pontryagin power is the cup power, with value $b^n$ by Eq.~\eqref{eq:closedform}. Since $\Sym^n[L]$ is a cycle and $\fP_k$ is a cohomology operation, the same value is obtained on every representative:
\begin{equation}\label{eq:latticegate}
\big\langle\fP_k(a),\Sym^n[L]\big\rangle=b^{n}\pmod{2^{k+1}}
\end{equation}
for all $a=b\,\sigma(x)+d\chi+2y$, with arbitrary $S_n$-invariant cochains $\chi$ and $y$. This is Eq.~\eqref{eq:value}, and with it Eq.~\eqref{eq:Rk}, derived on the lattice from two-dimensional data only.

\emph{Partial symmetrization.} The same computation gives the gates of Sec.~\ref{sec:products}. On $L^n/S_\alpha$, which triangulates $M_\alpha$, the cocycle $\sum_ib_i\sigma_i(x)$, with $\sigma_i$ the sum \eqref{eq:sigmalattice} over the coordinates of color $i$, evaluates on a block-type simplex to $\prod_jb_{\kappa(j)}x(t_j)$, where $\kappa(j)$ is the color of the point that moves in the $j$-th block. The orbits of block-type simplices are now labeled by a tuple of triangles and a word in the colors with $\alpha_i$ letters $i$, and there are $n!/\prod_i\alpha_i!$ such words: Eq.~\eqref{eq:multinomial}. For several code blocks the slots of the word are divided among the blocks, which gives Eq.~\eqref{eq:master}.

\emph{Numerical check.} We verified these identities in exact integer arithmetic for $L=\partial\Delta^3$, with Eq.~\eqref{eq:P} evaluated on every top simplex and with random invariant $\chi$ and $y$. On $\Sym^2(L)$, $\langle P(a),\Sym^2[L]\rangle=b^2$ modulo $4$; on $\Sym^4(L)$, $\langle P(P(a)),\Sym^4[L]\rangle=b^4$ modulo $8$; on $L^4/(S_2\times S_2)$, a triangulation of $\CP^2\times\CP^2$ with $161\,280$ eight-simplices, the single-block integral is $6\,b_1b_2$ modulo $8$ ($CS^\dagger$), and the two-block integral of Eq.~\eqref{eq:CSCS} is $b_1b_2'+b_2b_1'$ modulo $4$, for all tested values of the logical bits.

\subsection{Selecting the gate by the integration cycle}
\label{sec:bouquet}

In Sec.~\ref{sec:products} every gate had its own host manifold $M_\alpha$. The lattice derivation suggests a more economical arrangement, in which the hosts $M_\alpha$ are cycles of one common space. The choice of the code is then separated from the choice of the gate.

\emph{A bouquet of spheres.} Let $L=S^2_1\vee\cdots\vee S^2_g$ be $g$ spheres joined at one base point $\ast$, and $Y_n=\Sym^n(L)$ the space of $n$ unordered points on the bouquet. An occupancy vector $\alpha=(\alpha_1,\dots,\alpha_g)$, now with zero entries allowed and $\sum_j\alpha_j=n$, prescribes how many of the points lie on each sphere, and
\begin{equation}\label{eq:iota}
\iota_\alpha:\ \prod_{j=1}^{g}\Sym^{\alpha_j}(S^2_j)\to Y_n,\qquad (D_j)_j\mapsto\sum_jD_j,
\end{equation}
collects them into one configuration. Its image carries the cycle $\Gamma_\alpha=(\iota_\alpha)_*[M_\alpha]$, a copy of the product of projective spaces of Sec.~\ref{sec:products} (a zero part contributes a point). Different cycles meet along configurations that contain the base point. $Y_n$ is not a manifold, but this is immaterial: when $L$ is triangulated as a two-dimensional simplicial complex, with the spheres glued at a vertex, $\Sym^n(L)$ is the complex of Sec.~\ref{sec:lattice}, and $\Gamma_\alpha$ is the chain obtained from Eq.~\eqref{eq:EZ} by distributing the $n$ slots over the fundamental cycles $\eta_j$ of the spheres, with $\alpha_j$ slots on $\eta_j$.

The two-form code on $Y_n$ has exactly $g$ logical qubits. Indeed, the bouquet is simply connected, and for a simply connected complex the second homology of a symmetric product is that of the complex itself \cite{Hatcher2002,KallelSalvatore2006}, so that $H^2(Y_n;\Z_2)=H^2(L;\Z_2)=\Z_2^g$, with basis the classes $\sigma_j=\sigma(x_j)$ of Eq.~\eqref{eq:sigmalattice}, where $x_j$ is the generator of the $j$-th sphere. The logical $\Zb_j$ is supported on the line on which one point roams over $S^2_j$ while the other $n-1$ are parked at $\ast$.

\emph{Addressing.} On $\Gamma_\alpha$ the class $\sigma_j$ restricts to the hyperplane class $\omega_j$ of the $j$-th factor if $\alpha_j>0$, and to zero otherwise. For $n=2^k$, Eq.~\eqref{eq:multinomial} therefore gives
\begin{equation}\label{eq:address}
\Big\langle\fP_k\Big(\sum_{j=1}^{g}b_j\sigma_j\Big),\Gamma_\alpha\Big\rangle=\mult{n}{\alpha_1,\dots,\alpha_g}\prod_{j:\,\alpha_j>0}b_j
\end{equation}
modulo $2^{k+1}$. The operator $\exp\big(\tfrac{2\pi i}{2^{k+1}}\langle\fP_k(\hat a),\Gamma_\alpha\rangle\big)$ acts only on the logical qubits of the occupied spheres, and the other qubits need not be initialized in any particular state. For $n=4$ the cycles with nonzero parts $(4)$, $(2,2)$, and $(2,1,1)$ give $T$, $CS$, and $CCZ$ on any one, two, or three chosen qubits of the register, with the weights of Table~\ref{tab:four} (Fig.~\ref{fig:register}). Since the pairing is linear in the cycle, weighted sums of cycles multiply the gates: for example
\begin{equation}\label{eq:examplecycle}
\Gamma=\Gamma_{(4,0,0)}+3\,\Gamma_{(2,2,0)}+\Gamma_{(2,1,1)}
\end{equation}
applies $T_1\,CS_{12}\,CCZ_{123}$, with phase $e^{\frac{2\pi i}{8}(b_1+2b_1b_2+4b_1b_2b_3)}$, in a single evaluation of the same operator.

More generally, fix a level $K$ of the Clifford hierarchy and let $n=2^{K-1}$. For every $m<K$ and every set of $m+1$ logical qubits, the occupancies of Proposition~\ref{prop:alpha} (powers of two on the chosen spheres) realize $C^mR_{K-m}$ on that set, and the powers of this gate give the lower rotations on the same set. All diagonal gates $\exp[2\pi i\,f(b)/2^{K}]$ generated by these monomials \cite{CGK2017} are thus obtained from one operator on one code by varying the integration cycle; Sec.~\ref{sec:hierarchy} carries this statement over to the symmetric product codes (Theorem~\ref{thm:hier}). We verified Eq.~\eqref{eq:address} on the lattice for bouquets of tetrahedron boundaries, with random gauge transformations and lifts as in Sec.~\ref{sec:lattice}: for $n=2$, $g=2$ modulo $4$, and for $n=4$, $g=3$ modulo $8$ on the cycles $(4,0,0)$, $(2,2,0)$, $(2,1,1)$, and $(3,1,0)$.

Two limitations should be kept in mind. The bouquet is the simplest complex with many classes and many cycles, but it is not a good code: all spheres meet at one point, so the local degree of $\Sym^n(L)$ grows with $g$, and the distance does not. The pairing \eqref{eq:address} by itself guarantees neither bounded check weight nor a distance.

\begin{table}[tb]
\caption{Dictionary between the geometry of $\CP^n=\Sym^n(S^2)$ and the two-form code ($n=2^k$).}
\label{tab:dict}
\begin{ruledtabular}
\begin{tabular}{ll}
\dcell{$n$ unordered points on $S^2$} & \dcell{Two-form code on $\CP^n$}\\
\hline
\dcell{One point roams, $n-1$ parked: line $\ell\cong\CP^1$} & \dcell{Logical $\Zb$}\\[2pt]
\dcell{One point pinned at $p$: hyperplane $H_p\cong\CP^{n-1}$} & \dcell{Logical $\Xb$, supported on the cocycle $\sigma(x)$}\\[2pt]
\dcell{$\ell$ and $H_p$ meet once} & \dcell{$\Zb\,\Xb=-\Xb\,\Zb$}\\[2pt]
\dcell{$n$ pins fix one configuration: $H^n=1$} & \dcell{Phase $e^{2\pi i/2^{k+1}}$ of $\Rb_{k+1}$}\\[2pt]
\dcell{$n!$ labeled configurations form one $S_n$ orbit} & \dcell{Trivial or Clifford gate on $(S^2)^n$ becomes $R_{k+1}$ on $\CP^n$}\\[2pt]
\dcell{Points on a bouquet of $g$ spheres; cycle $\Gamma_\alpha$} & \dcell{$g$ logical qubits; the cycle selects which gate acts on which qubits}\\[2pt]
\dcell{Points of $r$ colors, $\alpha_i$ of color $i$} & \dcell{$(C^{\,r-1}R_{j})^{\mathrm{odd}}$ on $\prod_i\CP^{\alpha_i}$, $j=k+2-\sum_is_2(\alpha_i)$}\\[2pt]
\dcell{$2^j$ points roam, the others parked: $\CP^{2^j}\subset\CP^n$} & \dcell{$\Rb_{j+1}$ as a higher-form symmetry}\\[2pt]
\dcell{Orientation: a cycle over $\Z_{2^{k+1}}$} & \dcell{Self-intersection defined modulo $2^{k+1}$}\\
\end{tabular}
\end{ruledtabular}
\end{table}

\subsection{What the gate needs}
\label{sec:needs}

Table~\ref{tab:dict} summarizes the dictionary between the geometry of $n$ points on a sphere and the logical structure of the two-form code. For what follows, the most important feature of the derivation of Sec.~\ref{sec:lattice} is what it does \emph{not} use. Proposition~\ref{prop:lattice} is an identity for every finite ordered two-dimensional simplicial complex $L$, every two-cochain $x$, and every two-chain $\eta=\sum_t\eta_t\,t$ in place of $[L]$: with $\Sym^n\eta$ defined from Eq.~\eqref{eq:EZ} as before,
\begin{equation}\label{eq:general}
\big\langle\sigma(x)^n,\Sym^n\eta\big\rangle=\langle x,\eta\rangle^{n} .
\end{equation}
The manifold enters the gate only through three properties of the sphere:
\begin{enumerate}
\item[(1)] a class $x\in H^2(L;\Z_2)$, a logical qubit of the two-form code on $L$ itself;
\item[(2)] a two-chain $\eta$ that is closed modulo $2^{k+1}$, with $\langle x,\eta\rangle$ odd; then $\Sym^n\eta$ is closed modulo $2^{k+1}$, and Eq.~\eqref{eq:latticegate} holds with $b^n\langle x,\eta\rangle^n$ on the right-hand side, which equals $b$ modulo $2^{k+1}$ for $b\in\{0,1\}$;
\item[(3)] the unit, a zero-cocycle that is nowhere zero, which parks the other $n-1$ points in the definition \eqref{eq:sigmalattice} of $\sigma(x)$.
\end{enumerate}
Given these, the two-form code on $\Sym^{n}(L)$, $n=2^k$, has a constant-depth logical $R_{k+1}$ on the class $\sigma(x)$; the partial symmetrizations and the polarized chains, obtained by distributing the slots of Eq.~\eqref{eq:EZ} over several cycles $\eta_1,\dots,\eta_r$, give the controlled gates of Proposition~\ref{prop:alpha} between the corresponding classes.

A sphere supplies one class and one cycle, and the $n-1$ parked points multiply the volume without carrying information, which is the origin of the exponent $1/n$ in Eq.~\eqref{eq:params}. The bouquet of Sec.~\ref{sec:bouquet} supplies many classes and cycles, but neither bounded degree nor distance. In Secs.~\ref{sec:sheaf}--\ref{sec:bal} the sphere is replaced by two-dimensional complexes that supply many classes and many cycles at once together with these properties, namely products of graphs with local codes, or sheaf codes \cite{GTZ2026,ZTKH2026,TZ2026}. There the role of orientability is played by a multiplication property of the local codes and the liftability of cycles modulo $2^{k+1}$, and the role of the unit by a global section of the sheaf. Section~\ref{sec:morph} first formulates this replacement as a general principle.

\section{From simplicity to complexity: topological primitive for LDPC codes}
\label{sec:morph}

Section~\ref{sec:cpn} derived a logical gate from the topology of one small space, the self-intersection of a membrane in $\CP^n$. The space is simple and the code on it is poor: one logical qubit at a distance $N^{1/n}$. The codes of interest, quantum LDPC codes with many logical qubits and a large distance, live on complexes that are not manifolds and have no geometric description: products of expander graphs with local codes. This section describes the strategy that connects the two. It organizes the rest of the paper and, we argue, the logical gates of quantum LDPC codes in general.

The strategy has two steps. A gate is first understood on a \emph{topological primitive}: a small manifold on which a cohomology operation computes an intersection number. It is then transported to an LDPC code by a \emph{morphism}, a term that we borrow from category theory: a map of complexes that preserves the structure responsible for the gate. The primitives are few and are distinguished by the type of intersection; the codes are many. We first make the two notions precise (Secs.~\ref{sec:primitive} and \ref{sec:morphdef}), then go through the oldest example, the three-torus and the $CCZ$ gate (Sec.~\ref{sec:torus}), and the example of this paper, projective space and the Pontryagin powers (Sec.~\ref{sec:cpnmorph}), and end with the resulting classification of gates by intersection types (Sec.~\ref{sec:classify}).

\subsection{Topological primitives}
\label{sec:primitive}

Recall from the beginning of Sec.~\ref{sec:cpn} that a diagonal gate of a homological code is a function of the gauge field, and that it is a logical gate when this function depends only on the cohomology class. All gates of this paper have the form
\begin{equation}\label{eq:Uprim}
U=\exp\!\Big(\frac{2\pi i}{M}\,\big\langle\Omega(\hat a^{(1)},\dots,\hat a^{(r)}),\,\mu\big\rangle\Big),
\end{equation}
where $\Omega$ is a \emph{cohomology operation}, a universal formula in the cochains built from $d$, the cup product, and the higher cup products, which sends $r$ cocycles of degree $q$ to a cocycle of a degree $D$ with coefficients in $\Z_M$; and $\mu$ is an \emph{integration cycle}, a $D$-chain that is closed modulo $M$.

\emph{Definition.} A \emph{topological primitive} is a triple $(P,\Omega,[P])$ of a closed combinatorial manifold $P$ of dimension $D$, a cohomology operation $\Omega$ as above, and the fundamental class $[P]$, such that the invariant
\begin{equation}\label{eq:IP}
I_P(a^{(1)},\dots,a^{(r)})=\big\langle\Omega(a^{(1)},\dots,a^{(r)}),[P]\big\rangle\in\Z_M
\end{equation}
is a non-trivial function of the classes $a^{(j)}\in H^q(P;\Z_2)$. The \emph{primitive code} consists of $r$ copies of the $q$-form homological code on $P$, and the \emph{primitive gate} is Eq.~\eqref{eq:Uprim} with $\mu=[P]$.

By Poincar\'e duality the classes $a^{(j)}$ are membranes of codimension $q$, the logical $\Xb$ operators, and the invariant $I_P$ counts their intersection points. What distinguishes the primitives is the \emph{type} of this intersection. The two basic examples are these.

\emph{Transverse intersection of distinct membranes.} On the $r$-torus $T^r$ with $r$ copies of the one-form code, the operation is the $r$-fold cup product, $I_{T^r}=\int\hat a^{(1)}\cup\dots\cup\hat a^{(r)}$ modulo $2$, and it counts the points in which $r$ hyperplanes, one from each copy, meet. The gates are $CZ$ for two copies of the two-dimensional toric code and $CCZ$ for three copies of the three-dimensional toric code \cite{KYP2015,Bombin2015,Zhu2023,Breuckmann2024}. This is the color-code paradigm of Fig.~\ref{fig:two}(a).

\emph{Self-intersection of one membrane.} On $\CP^n$, $n=2^k$, with a single copy of the two-form code, the operation is the Pontryagin power, $I_{\CP^n}=\int\fP_k(\hat a)$ modulo $2^{k+1}$, and it counts the points in which one hyperplane meets $n-1$ of its own displaced copies (Sec.~\ref{sec:pont}). The gates are $S$, $T$, and $R_{k+1}$ [Fig.~\ref{fig:two}(b)].

Both primitives are products of even simpler building blocks, in two different senses:
\begin{equation}\label{eq:blocks}
\begin{gathered}
T^r=\underbrace{S^1\times\dots\times S^1}_{r},\\
\CP^n=\Sym^n(S^2)=\big(\underbrace{S^2\times\dots\times S^2}_{n}\big)\big/S_n .
\end{gathered}
\end{equation}
In both cases the invariant is a power of the intersection number of the building block, the number $1$ of points in which a point meets a circle, or the sphere: $I_{T^r}=1^r$ and $I_{\CP^n}=1^n$ on the generators. The primitive codes are poor. The three-dimensional toric code on a torus of linear size $\ell$ has the parameters $[[3\ell^3,3,\ell]]$, and the two-form code on $\CP^n$ has one logical qubit (Sec.~\ref{sec:code}). Their value is that the gate is transparent.

\subsection{Morphisms}
\label{sec:morphdef}

In category theory a \emph{morphism} is a map between two objects that preserves their structure: a linear map between vector spaces, a chain map between chain complexes, a cellular map between cell complexes. A \emph{functor} is a construction that turns objects into objects and morphisms into morphisms. We need two elementary facts of this kind.

\emph{(i) Products and symmetric powers are functors.} Maps $\varphi_i:A_i\to B_i$ of the building blocks induce maps of the composite objects,
\begin{equation}\label{eq:functor}
\begin{gathered}
\varphi_1\times\dots\times\varphi_r:\ A_1\times\dots\times A_r\to B_1\times\dots\times B_r ,\\
\Sym^n\varphi:\ \Sym^n(A)\to\Sym^n(B).
\end{gathered}
\end{equation}
So a morphism of a primitive of the form \eqref{eq:blocks} is obtained from morphisms of circles or of spheres.

\emph{(ii) Cohomology operations are natural.} They commute with the pull-back along every morphism. This is the precise sense in which a morphism preserves intersections:

\begin{proposition}[Morphisms preserve intersection numbers]\label{prop:natural}
Let $\varphi:P\to X$ be an order-preserving simplicial map of finite ordered simplicial complexes, with the pull-back $\varphi^*$ of cochains and the push-forward $\varphi_*$ of chains. Let $\Omega$ be a cohomology operation built from $d$, $\cup$, and $\cupone$, and $\mu$ a chain of $P$ that is closed modulo $M$. Then $\varphi_*\mu$ is closed modulo $M$, and for all cochains $a^{(j)}$ of $X$
\begin{align}\label{eq:naturality}
&\big\langle\Omega(a^{(1)},\dots,a^{(r)}),\varphi_*\mu\big\rangle_X\nonumber\\
&\qquad=\big\langle\Omega(\varphi^*a^{(1)},\dots,\varphi^*a^{(r)}),\mu\big\rangle_P .
\end{align}
Consequently, if $(P,\Omega,[P])$ is a topological primitive, then
\begin{equation}\label{eq:Uphi}
U_\varphi=\exp\!\Big(\frac{2\pi i}{M}\big\langle\Omega(\hat a^{(1)},\dots,\hat a^{(r)}),\varphi_*[P]\big\rangle\Big)
\end{equation}
is a logical gate of the $r$ copies of the $q$-form code on $X$, and it acts on the code state of the classes $a^{(j)}$ as the primitive gate acts on the code state of the classes $\varphi^*a^{(j)}$.
\end{proposition}
\begin{proof}
The pull-back is $(\varphi^*a)(v_0,\dots,v_p)=a(\varphi v_0,\dots,\varphi v_p)$, which is zero if two of the images coincide. It commutes with $d$ because $\varphi_*$ commutes with $\partial$. The cup product of Eq.~\eqref{eq:cup} and the cup-1 product of Eq.~\eqref{eq:cupone} evaluate their arguments on faces that are spanned by subsets of the ordered vertices of a simplex, and $\varphi$ preserves the order; so $\varphi^*(a\cup b)=\varphi^*a\cup\varphi^*b$ and likewise for $\cupone$. Hence $\varphi^*\Omega(a)=\Omega(\varphi^*a)$, and Eq.~\eqref{eq:naturality} follows from $\langle c,\varphi_*\mu\rangle=\langle\varphi^*c,\mu\rangle$. The right-hand side depends only on the classes of the cocycles $\varphi^*a^{(j)}$, because the invariant of the primitive does, and $\varphi^*$ maps cocycles to cocycles and coboundaries to coboundaries. So the phase of $U_\varphi$ is a function of the classes of the $a^{(j)}$, and $U_\varphi$ is a logical gate.
\end{proof}

\begin{figure}[tb]
\centering
\begin{tikzpicture}[x=1cm,y=1cm,font=\footnotesize]
\node[font=\footnotesize\bfseries,anchor=west] at (-0.3,3.75) {(a) one primitive, many images};
\draw[acc,line width=1.2pt,fill=acc!10] (0.7,2.15) circle (0.52);
\node at (0.7,2.15) {$P$};
\node[anchor=north,align=center] at (0.7,1.5) {primitive\\ $(P,\Omega,[P])$};
\draw[black!55,line width=0.6pt,fill=black!4] plot[smooth cycle,tension=0.75] coordinates {(3.3,1.15) (5.0,0.8) (7.0,1.2) (7.55,2.5) (6.5,3.35) (4.5,3.3) (3.2,2.4)};
\node[text=black!60] at (7.05,1.0) {$X$};
\draw[acc,line width=1.2pt,fill=acc!10] (4.2,2.55) ellipse (0.58 and 0.4);
\node at (4.2,2.55) {$\varphi_1(P)$};
\draw[acc2,line width=1.2pt,fill=acc2!10] (5.35,1.55) ellipse (0.58 and 0.4);
\node at (5.35,1.55) {$\varphi_2(P)$};
\draw[acc3,line width=1.2pt,fill=acc3!10] (6.45,2.6) ellipse (0.58 and 0.4);
\node at (6.45,2.6) {$\varphi_3(P)$};
\draw[arr,line width=0.9pt] (1.35,2.15) -- node[above,text=black] {morphisms} node[below,text=black] {$\varphi_i$} (3.1,2.15);
\node[anchor=north,align=center] at (5.35,0.72) {code complex: every image is an integration\\ cycle $\varphi_{i*}[P]$ with its own logical gate};
\begin{scope}[shift={(0,-4.05)}]
\node[font=\footnotesize\bfseries,anchor=west] at (-0.3,3.05) {(b) the invariant is preserved};
\node (A) at (0.75,2.2) {$H^q(X)^{r}$};
\node (B) at (3.85,2.2) {$H^{D}(X;\Z_M)$};
\node (C) at (7.0,2.2) {$\Z_M$};
\node (A1) at (0.75,0.6) {$H^q(P)^{r}$};
\node (B1) at (3.85,0.6) {$H^{D}(P;\Z_M)$};
\node (C1) at (7.0,0.6) {$\Z_M$};
\draw[arr] (A) -- node[above,text=black] {$\Omega$} (B);
\draw[arr] (B) -- node[above,text=black] {$\langle\,\cdot\,,\varphi_*[P]\rangle$} (C);
\draw[arr] (A1) -- node[above,text=black] {$\Omega$} (B1);
\draw[arr] (B1) -- node[above,text=black] {$\langle\,\cdot\,,[P]\rangle$} (C1);
\draw[arr] (A) -- node[left,text=black] {$\varphi^*$} (A1);
\draw[arr] (B) -- node[left,text=black] {$\varphi^*$} (B1);
\draw[black!60,double,double distance=1.5pt,line width=0.5pt] (C) -- (C1);
\node[anchor=north,align=center] at (3.85,0.2) {classes of the code \quad$\longmapsto$\quad classes of the primitive};
\end{scope}
\end{tikzpicture}
\caption{The strategy. (a) A topological primitive is a small manifold $P$ with a cohomology operation $\Omega$ whose integral over $P$ is an intersection number. A morphism $\varphi_i$ maps it into the complex $X$ of an LDPC code, and its image is an integration cycle. One primitive has many images, and each of them gives a logical gate. (b) Cohomology operations commute with the pull-back along a morphism, so the gate of the image $\varphi_*[P]$ on a class of the code is the primitive gate on the pulled-back class (Proposition~\ref{prop:natural}): the intersection number is preserved.}
\label{fig:morphidea}
\end{figure}
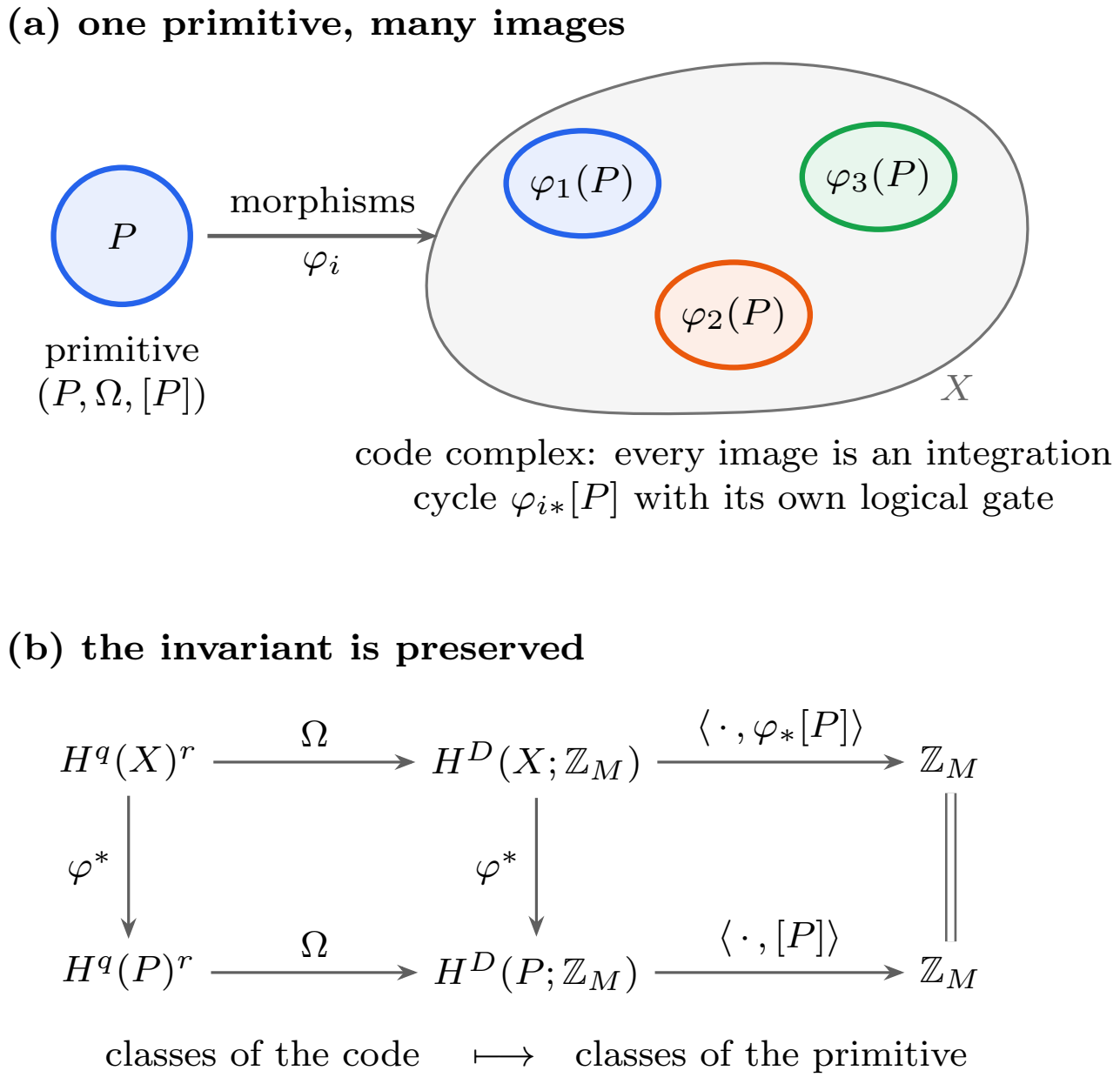

The proposition is elementary, and it contains the whole strategy (Fig.~\ref{fig:morphidea}). The complex $X$ need not be a manifold; it only has to receive a map from one. Every morphism $\varphi$ places one image of the primitive inside $X$, and this image is an integration cycle with its own logical gate. A complex with many logical qubits contains many homologically independent images of the same primitive, and the choice of the image is what addresses the gate. The simplicity is in the primitive, where the gate is computed once; the complexity is in $X$, which is chosen for its parameters.

\emph{Morphisms into codes with local codes.} A classical LDPC code is in general not the cycle code of a graph, and the complexes of good quantum LDPC codes are not complexes with constant coefficients: they are graphs, and products of graphs, with local codes at the vertices, or sheaves (Sec.~\ref{sec:sheaf}). A cycle of a sheaf is not the image of a circle under a map of spaces. What survives is the algebra. A cellular map $\varphi:P\to X$ enters Eq.~\eqref{eq:naturality} only through the chain map $\varphi_*$ that it induces from the cellular chains of $P$ to the chains of $X$, and a chain map from a primitive is a small amount of data. The circle with one vertex and one edge, and the sphere with one vertex and one two-cell, have chain complexes with zero differential, and
\begin{equation}\label{eq:chainmap}
\begin{aligned}
S^1\to(G,\cF)&:\quad\text{a one-cycle }z\text{ and a functional }\varepsilon,\\
S^2\to(L,\cF)&:\quad\text{a two-cycle }\eta\text{ and a functional }\varepsilon,
\end{aligned}
\end{equation}
is all that a chain map from the circle to a graph $G$ with a sheaf, or from the sphere to a two-dimensional complex $L$ with a sheaf, consists of: the cycle is the image of the top cell, and the functional, on the stalk of a vertex, is the image of the vertex. Dually, the unit of the primitive is pulled back from a global section $s$ of the sheaf with $\langle s,\varepsilon\rangle=1$. We call such data a morphism from the building block to the sheaf complex, and we extend it to products and symmetric powers by Eq.~\eqref{eq:functor}.

A chain map preserves the additive structure: it sends cycles to cycles, and the images of the cells of the primitive are logical Pauli operators of the code. It does not by itself preserve products, and the gate is made of products. For maps of spaces the compatibility with products is automatic; this is Proposition~\ref{prop:natural}. For chain maps into sheaf complexes it is a condition on the local codes: the image of the top cell has to be a cycle not only of the sheaf but of the \emph{product} of the sheaves that the operation multiplies. This is the \emph{multiplication property}, in the form \eqref{eq:multprop} for cup products of different code blocks and in the form of Definition~\ref{def:pcycle} for the Pontryagin powers of a single block. When it holds, the conclusion of Proposition~\ref{prop:natural} holds as well: the operation is a function of the classes (Theorem~\ref{thm:sheafpont}), and its value on the image is the invariant of the primitive (Theorems~\ref{thm:closed} and~\ref{thm:balgates}). In short:
\begin{align*}
&\text{morphism of complexes}\ \Longrightarrow\ \text{logical Pauli operators};\\
&\text{morphism compatible with products}\\
&\qquad\Longrightarrow\ \text{intersection numbers and non-Clifford gates}.
\end{align*}

\subsection{From the three-torus to products of classical codes}
\label{sec:torus}

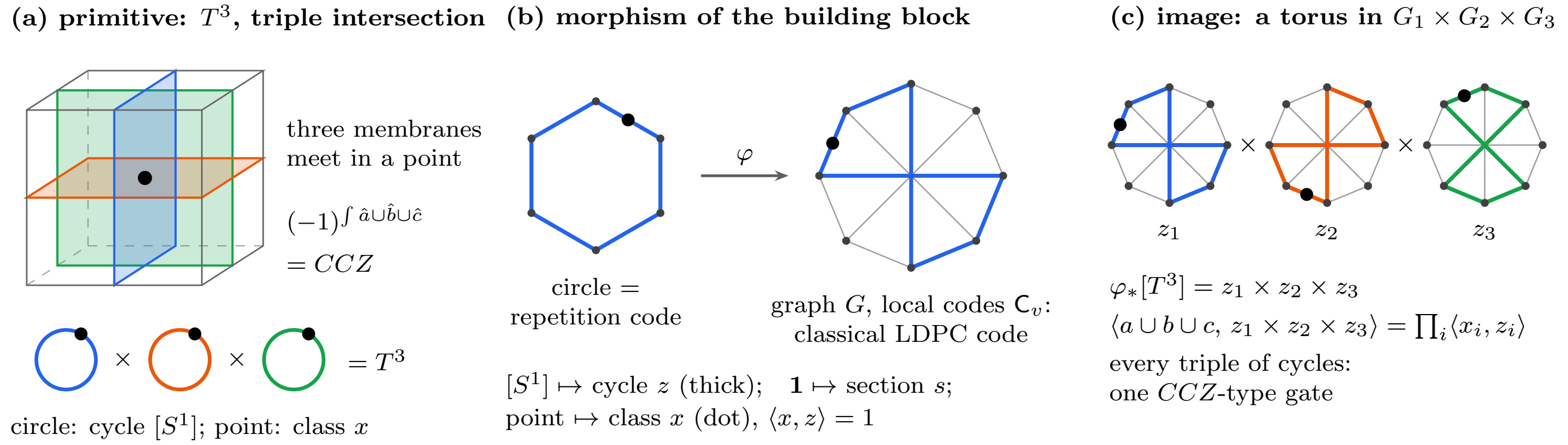
\begin{figure*}[t]
\centering
\begin{tikzpicture}[x=1cm,y=1cm,font=\footnotesize]
\tikzset{pics/wag/.style n args={2}{code={
  \foreach \k in {0,1,2,3,4,5,6,7} \coordinate (w\k) at ({90+45*\k}:#1);
  \foreach \a/\b in {0/1,1/2,2/3,3/4,4/5,5/6,6/7,7/0,0/4,1/5,2/6,3/7} \draw[black!38,line width=0.45pt] (w\a) -- (w\b);
  \draw[#2,line width=1.3pt,line join=round] (w0) -- (w1) -- (w2) -- (w6) -- (w5) -- (w4) -- cycle;
  \foreach \k in {0,1,2,3,4,5,6,7} \fill[black!75] (w\k) circle (1.3pt);
  \fill[black] ($(w1)!0.5!(w2)$) circle (2.1pt);
}}}
\begin{scope}
  \node[font=\footnotesize\bfseries,anchor=west] at (-0.3,4.35) {(a) primitive: $T^3$, triple intersection};
  \draw[black!35,line width=0.4pt,dashed] (0.7,1.75) -- (2.7,1.75) (0.7,1.75) -- (0.7,3.75) (0,1.3) -- (0.7,1.75);
  \fill[acc3,fill opacity=0.22] (0.35,1.525) rectangle (2.35,3.525);
  \draw[acc3,line width=0.7pt] (0.35,1.525) rectangle (2.35,3.525);
  \fill[acc2,fill opacity=0.22] (0,2.3) -- (2,2.3) -- (2.7,2.75) -- (0.7,2.75) -- cycle;
  \draw[acc2,line width=0.7pt] (0,2.3) -- (2,2.3) -- (2.7,2.75) -- (0.7,2.75) -- cycle;
  \fill[acc,fill opacity=0.22] (1,1.3) -- (1,3.3) -- (1.7,3.75) -- (1.7,1.75) -- cycle;
  \draw[acc,line width=0.7pt] (1,1.3) -- (1,3.3) -- (1.7,3.75) -- (1.7,1.75) -- cycle;
  \draw[black!60,line width=0.5pt] (0,1.3) rectangle (2,3.3);
  \draw[black!60,line width=0.5pt] (0,3.3) -- (0.7,3.75) -- (2.7,3.75) -- (2,3.3) (2.7,3.75) -- (2.7,1.75) -- (2,1.3);
  \fill[black] (1.35,2.525) circle (2.3pt);
  \node[anchor=west,align=left] at (2.85,2.9) {three membranes\\ meet in a point};
  \node[anchor=west] at (2.85,2.05) {$(-1)^{\int\hat a\cup\hat b\cup\hat c}$};
  \node[anchor=west] at (2.85,1.55) {$=CCZ$};
  \foreach \x/\col in {0.45/acc,1.75/acc2,3.05/acc3} {
    \draw[\col,line width=1.2pt] (\x,0.45) circle (0.34);
    \fill[black] ($(\x,0.45)+(60:0.34)$) circle (2.1pt);
  }
  \node at (1.1,0.45) {$\times$};
  \node at (2.4,0.45) {$\times$};
  \node[anchor=west] at (3.55,0.45) {$=T^3$};
  \node[anchor=north west,align=left] at (-0.3,-0.05) {circle: cycle $[S^1]$; point: class $x$};
\end{scope}
\begin{scope}[shift={(5.75,0)}]
  \node[font=\footnotesize\bfseries,anchor=west] at (-0.4,4.35) {(b) morphism of the building block};
  \foreach \k in {0,1,2,3,4,5} \coordinate (h\k) at ($(0.75,2.55)+({90+60*\k}:0.85)$);
  \draw[acc,line width=1.3pt,line join=round] (h0) -- (h1) -- (h2) -- (h3) -- (h4) -- (h5) -- cycle;
  \foreach \k in {0,1,2,3,4,5} \fill[black!75] (h\k) circle (1.3pt);
  \fill[black] ($(h5)!0.5!(h0)$) circle (2.1pt);
  \node[anchor=north,align=center] at (0.75,1.5) {circle $=$\\ repetition code};
  \draw[arr,line width=0.9pt] (1.95,2.55) -- node[above,text=black] {$\varphi$} (2.95,2.55);
  \pic at (4.35,2.55) {wag={1.05}{acc}};
  \node[anchor=north,align=center] at (4.35,1.3) {graph $G$, local codes $\sC_v$:\\ classical LDPC code};
  \node[anchor=north west,align=left] at (-0.4,0.42) {$[S^1]\mapsto$ cycle $z$ (thick);\quad $\mathbf 1\mapsto$ section $s$;\\[1pt] point $\mapsto$ class $x$ (dot), $\langle x,z\rangle=1$};
\end{scope}
\begin{scope}[shift={(12.75,0)}]
  \node[font=\footnotesize\bfseries,anchor=west] at (-0.5,4.35) {(c) image: a torus in $G_1\times G_2\times G_3$};
  \pic at (0.3,2.9) {wag={0.66}{acc}};
  \pic[rotate=90] at (2.1,2.9) {wag={0.66}{acc2}};
  \pic[rotate=-45] at (3.9,2.9) {wag={0.66}{acc3}};
  \node at (1.2,2.9) {$\times$};
  \node at (3.0,2.9) {$\times$};
  \node[anchor=north] at (0.3,2.1) {$z_1$};
  \node[anchor=north] at (2.1,2.1) {$z_2$};
  \node[anchor=north] at (3.9,2.1) {$z_3$};
  \node[anchor=north west,align=left] at (-0.5,1.55) {$\varphi_*[T^3]=z_1\times z_2\times z_3$\\[3pt] $\langle a\cup b\cup c,\,z_1\times z_2\times z_3\rangle=\prod_{i}\langle x_i,z_i\rangle$\\[3pt] every triple of cycles:\\ one $CCZ$-type gate};
\end{scope}
\end{tikzpicture}
\caption{The morphism for transverse intersections. (a) The primitive: three copies of the toric code on $T^3$; the three membranes dual to the classes $x_1,x_2,x_3$ meet in one point, and $(-1)^{\int\hat a\cup\hat b\cup\hat c}$ is a logical $CCZ$. The torus is a product of three circles, the membrane of the direction $i$ is a point on the $i$-th circle, and the triple intersection number is the product of three intersection numbers of a point with a circle. (b) The morphism of the building block: the circle, which is the repetition code, is mapped to the graph of a classical LDPC code; its fundamental cycle goes to a cycle $z$, its unit to a global section, and the class of a point to a class $x$. (c) The product of three such morphisms maps the torus into the three-dimensional hypergraph product of three classical codes. The image $z_1\times z_2\times z_3$ is an integration cycle, the triple intersection number is preserved, and every triple of cycles of the three codes gives a gate.}
\label{fig:torusmorph}
\end{figure*}

\emph{The primitive.} Take three copies of the three-dimensional toric code on $T^3$, with the gauge fields $\hat a,\hat b,\hat c\in C^1(T^3;\Z_2)$, and
\begin{equation}\label{eq:ccz}
U_{T^3}=(-1)^{\int_{T^3}\hat a\cup\hat b\cup\hat c}.
\end{equation}
The classes $x_1,x_2,x_3\in H^1(T^3;\Z_2)$ of the three directions are dual to three planes, and $x_1\cup x_2\cup x_3$ is the generator of $H^3$: three planes in general position meet in one point [Fig.~\ref{fig:torusmorph}(a)]. For $a=\sum_ia_ix_i$ and likewise for $b$ and $c$, the integral is $\sum_{\pi\in S_3}a_{\pi(1)}b_{\pi(2)}c_{\pi(3)}$ modulo $2$, so that $U_{T^3}$ is the product of the six gates $CCZ(a_{\pi(1)},b_{\pi(2)},c_{\pi(3)})$ on the nine logical qubits.

\emph{The building block.} The circle is the cycle graph $C_\ell$, and its cochain complex $\Z_2^\ell\to\Z_2^\ell$ is the parity-check matrix of the repetition code: the vertices are the checks and the edges are the bits. It has three ingredients, each one-dimensional: the unit $\mathbf 1\in H^0$, which is the repetition codeword; the fundamental cycle $[C_\ell]\in H_1$, the sum of all edges; and the class $x\in H^1$ of one edge, with $\langle x,[C_\ell]\rangle=1$. The torus $T^3=C_\ell\times C_\ell\times C_\ell$ is the three-dimensional hypergraph product of three repetition codes, and by the K\"unneth formula
\begin{equation}\label{eq:kunnethT3}
x_1=x\otimes\mathbf 1\otimes\mathbf 1,\quad x_2=\mathbf 1\otimes x\otimes\mathbf 1,\quad x_3=\mathbf 1\otimes\mathbf 1\otimes x:
\end{equation}
one circle carries the class and the other two carry the unit. The triple intersection number factorizes,
\begin{align}\label{eq:tripleT3}
\big\langle x_1\cup x_2\cup x_3,[T^3]\big\rangle&=\big\langle x\otimes x\otimes x,[C_\ell]^{\otimes3}\big\rangle\nonumber\\
&=\langle x,[C_\ell]\rangle^3=1 .
\end{align}

\emph{The morphism with constant coefficients.} Let $G_1,G_2,G_3$ be connected graphs and $\varphi_i:C_{\ell_i}\to G_i$ closed walks, with the cycles $z_i=\varphi_{i*}[C_{\ell_i}]$. The product $\varphi=\varphi_1\times\varphi_2\times\varphi_3$ maps $T^3$ to the product complex $X=G_1\times G_2\times G_3$, the three-dimensional hypergraph product of the three cycle codes, with $\varphi_*[T^3]=z_1\times z_2\times z_3$. By Proposition~\ref{prop:natural},
\begin{equation}\label{eq:cczimage}
U_\varphi=(-1)^{\langle\hat a\cup\hat b\cup\hat c,\ z_1\times z_2\times z_3\rangle}
\end{equation}
is a logical gate of three copies of the one-form code on $X$. A class of $X$ is $a=\sum_i\pr_i^*a_i$ with $a_i\in H^1(G_i;\Z_2)$, its pull-back to the torus is $\sum_i\langle a_i,z_i\rangle x_i$, and the phase is the sum over $\pi\in S_3$ of the products $\langle a_{\pi(1)},z_{\pi(1)}\rangle\langle b_{\pi(2)},z_{\pi(2)}\rangle\langle c_{\pi(3)},z_{\pi(3)}\rangle$. Each term is a product of three one-dimensional intersection numbers, as in Eq.~\eqref{eq:tripleT3}: the morphism has preserved the triple intersection. A graph with first Betti number $\beta_i$ has $\beta_i$ independent cycles, so $X$ contains $\beta_1\beta_2\beta_3$ independent images of the torus, and each of them is a gate [Fig.~\ref{fig:torusmorph}(c)].

\emph{General classical codes.} A general classical code is brought to this form by placing its bits on the edges of a graph and local codes at the vertices: for an expander code \cite{SipserSpielman1996} this is its definition, and the Tanner graph of any parity-check matrix can be subdivided into such a graph \cite{ZTKH2026}. The code is then a sheaf $\cF$ on a graph $G$ in the sense of Sec.~\ref{sec:sheafdef}, and the three ingredients of the circle become three spaces that are no longer one-dimensional: the sections $H^0(G,\cF)$, the Tanner code of the local codes, in place of the unit; the cycles $H_1(G,\cF)$, the Tanner code of the dual local codes, in place of the fundamental cycle; and the classes $H^1(G,\cF)$. A morphism from the circle is a choice of a cycle and a section, by Eq.~\eqref{eq:chainmap}. For three such codes, with the sheaves $\cF^{(1)},\cF^{(2)},\cF^{(3)}$ of the three code blocks on each graph, the classes of Eq.~\eqref{eq:kunnethT3} become $x_1\otimes s_2\otimes s_3$ and so on, the image of the torus is $z_1\otimes z_2\otimes z_3$, and
\begin{align}\label{eq:triplesheaf}
&\big\langle(x_1\otimes s_2\otimes s_3)\cup(s_1'\otimes x_2\otimes s_3')\nonumber\\
&\qquad\cup(s_1''\otimes s_2''\otimes x_3),\ z_1\otimes z_2\otimes z_3\big\rangle\nonumber\\
&\quad=\langle x_1s_1's_1'',z_1\rangle\,\langle s_2x_2s_2'',z_2\rangle\,\langle s_3s_3'x_3,z_3\rangle ,
\end{align}
where the products are taken entry by entry on the edges. The triple intersection number is again a product of three one-dimensional pairings. The compatibility with products is the condition that every $z_i$ is a cycle of the product of the three sheaves, which the local codes allow when $\sC^{(1)}*\sC^{(2)}\subseteq(\sC^{(3)})^\perp$ [Eq.~\eqref{eq:multprop}]. This is the mechanism of the transversal $CCZ$ gates on products of algebraic and expander codes \cite{GolowichLin2024,Lin2024,Zhu2025,GTZ2026,TZ2026}; with good classical codes the numbers of sections, cycles, and classes are all proportional to the length of the code, and so is the number of images of the torus.

The morphism preserves the intersection structure and nothing else. The parameters of the code on $X$ are not inherited from the primitive: the distance comes from the expansion of the graphs and from the local codes, and the number of gates from the rate. This division of labor is the point of the strategy.

\subsection{From projective space to symmetric products of classical codes}
\label{sec:cpnmorph}

\emph{The primitive.} By Sec.~\ref{sec:cpn}, $\CP^n=\Sym^n(S^2)$ with a single copy of the two-form code. The building block is the sphere, with its unit $\mathbf 1$, its fundamental cycle $[S^2]$, and the class $x$ of a point. The class of the hyperplane is $\sigma(x)=\sum_i\pr_i^*x\cup\prod_{j\ne i}\pr_j^*\mathbf 1$: one point carries the class and the other $n-1$ points carry the unit, in the same way as in Eq.~\eqref{eq:kunnethT3}. The self-intersection number is a power of the intersection number of the building block,
\begin{equation}\label{eq:selfcpn}
\big\langle\sigma(x)^n,[\Sym^n(S^2)]\big\rangle=\langle x,[S^2]\rangle^n=1 ,
\end{equation}
and the Pontryagin power refines it modulo $2^{k+1}$.

\emph{The morphism with constant coefficients.} Let $\varphi:\Sigma\to L$ be a map from a closed surface to a two-dimensional complex. It induces $\Sym^n\varphi:\Sym^n(\Sigma)\to\Sym^n(L)$, and a map $c:\Sigma\to S^2$ of degree one, which collapses the complement of a disk, induces $\Sym^nc:\Sym^n(\Sigma)\to\CP^n$, under which the hyperplane class pulls back to $\sigma(x)$. So the primitive is mapped into $\Sym^n(L)$ through the roof
\begin{equation}\label{eq:roof}
\CP^n\ \xleftarrow{\ \Sym^nc\ }\ \Sym^n(\Sigma)\ \xrightarrow{\ \Sym^n\varphi\ }\ \Sym^n(L),
\end{equation}
and by Proposition~\ref{prop:natural} the invariant of the image is $\langle\fP_k(\sigma(a)),\Sym^n\eta\rangle=\langle a,\eta\rangle^n$ with $\eta=\varphi_*[\Sigma]$. This is Eq.~\eqref{eq:general}, and the bouquet of Sec.~\ref{sec:bouquet} is the case of several spheres mapped into one complex. The self-intersection of the membrane is preserved because it is the $n$-th power of a two-dimensional intersection number, and a morphism of the building block preserves that number.

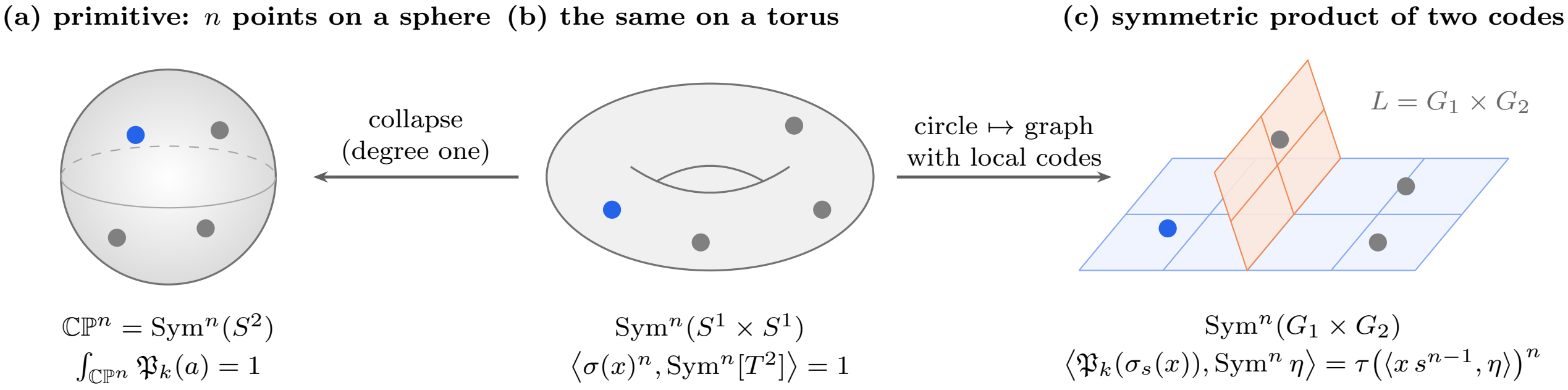
\begin{figure*}[t]
\centering
\begin{tikzpicture}[x=1cm,y=1cm,font=\footnotesize]
\begin{scope}
  \node[font=\footnotesize\bfseries,anchor=west] at (-0.3,3.65) {(a) primitive: $n$ points on a sphere};
  \shade[inner color=white,outer color=black!14] (1.6,1.95) circle (1.15);
  \draw[black!55,line width=0.6pt] (1.6,1.95) circle (1.15);
  \draw[black!35,line width=0.4pt] (0.45,1.95) arc (180:360:1.15 and 0.33);
  \draw[black!35,line width=0.4pt,dashed] (0.45,1.95) arc (180:0:1.15 and 0.33);
  \node[free] at (1.25,2.4) {};
  \node[parked] at (2.15,2.45) {};
  \node[parked] at (2.0,1.4) {};
  \node[parked] at (1.05,1.3) {};
  \node[anchor=north,align=center] at (1.6,0.6) {$\CP^n=\Sym^n(S^2)$\\[2pt] $\int_{\CP^n}\fP_k(a)=1$};
\end{scope}
\begin{scope}[shift={(5.4,0)}]
  \node[font=\footnotesize\bfseries,anchor=west] at (-0.3,3.65) {(b) the same on a torus};
  \draw[black!55,line width=0.6pt,fill=black!6] (2.0,1.95) ellipse (1.75 and 1.0);
  \draw[black!55,line width=0.6pt] (1.15,2.06) to[bend right=34] (2.85,2.06);
  \draw[black!55,line width=0.6pt] (1.42,1.9) to[bend left=30] (2.58,1.9);
  \node[free] at (0.95,1.6) {};
  \node[parked] at (2.9,2.5) {};
  \node[parked] at (3.2,1.6) {};
  \node[parked] at (1.9,1.25) {};
  \node[anchor=north,align=center] at (2.0,0.6) {$\Sym^n(S^1\times S^1)$\\[2pt] $\big\langle\sigma(x)^n,\Sym^n[T^2]\big\rangle=1$};
\end{scope}
\begin{scope}[shift={(11.35,0)}]
  \node[font=\footnotesize\bfseries,anchor=west] at (-0.3,3.65) {(c) symmetric product of two codes};
  \fill[acc!7] (0,0.95) -- (3.6,0.95) -- (4.6,2.15) -- (1.0,2.15) -- cycle;
  \foreach \i in {0,1,2,3,4} \draw[acc!55,line width=0.4pt] ({0.9*\i},0.95) -- ({0.9*\i+1.0},2.15);
  \foreach \j in {0,1,2} \draw[acc!55,line width=0.4pt] ({0.5*\j},{0.95+0.6*\j}) -- ({3.6+0.5*\j},{0.95+0.6*\j});
  \fill[acc2!14,fill opacity=0.9] (1.8,0.95) -- (2.8,2.15) -- (2.45,3.2) -- (1.45,2.0) -- cycle;
  \draw[acc2!70,line width=0.4pt] (1.8,0.95) -- (2.8,2.15) -- (2.45,3.2) -- (1.45,2.0) -- cycle;
  \draw[acc2!70,line width=0.4pt] (2.3,1.55) -- (1.95,2.6) (1.625,1.475) -- (2.625,2.675);
  \node[free] at (0.95,1.4) {};
  \node[parked] at (3.5,1.85) {};
  \node[parked] at (3.2,1.25) {};
  \node[parked] at (2.15,2.35) {};
  \node[anchor=west,text=black!60] at (3.0,2.75) {$L=G_1\times G_2$};
  \node[anchor=north,align=center] at (2.4,0.6) {$\Sym^n(G_1\times G_2)$\\[2pt] $\big\langle\fP_k(\sigma_s(x)),\Sym^n\eta\big\rangle=\tau\big(\langle x\,s^{n-1},\eta\rangle\big)^n$};
\end{scope}
\draw[arr,line width=0.9pt] (5.35,1.95) -- node[above,text=black,align=center] {collapse\\ (degree one)} (3.15,1.95);
\draw[arr,line width=0.9pt] (9.4,1.95) -- node[above,text=black,align=center] {circle $\mapsto$ graph\\ with local codes} (11.7,1.95);
\end{tikzpicture}
\caption{The morphism for self-intersections. In all three panels one point (blue) carries the class and the other $n-1$ points (gray) carry the unit, and the invariant is the $n$-th power of a two-dimensional intersection number. (a) The primitive $\CP^n$ as the space of $n$ unordered points on a sphere. (b) The symmetric power of a torus maps onto it by collapsing the torus to a sphere, and the hyperplane class pulls back to $\sigma(x)$. (c) Replacing the two circles of the torus by the graphs of two classical codes, as in Fig.~\ref{fig:torusmorph}(b), gives the symmetric product of the two codes, a complex that is not a manifold: several sheets meet along an edge. A two-cycle $\eta$ of $L$ is the image of the torus, $\Sym^n\eta$ is the image of the fundamental class of the primitive, and the Pontryagin power on it is the $n$-th power of the pairing of the class with $\eta$: the self-intersection is preserved (Theorem~\ref{thm:closed}).}
\label{fig:cpnmorph}
\end{figure*}

\emph{Symmetric products of classical codes.} For the two-dimensional complex we take what the first morphism provides: the product $L=G_1\times G_2$ of the graphs of two classical codes, which is the image of the torus $T^2=S^1\times S^1$ under the morphism of Sec.~\ref{sec:torus}. With $\Sigma=T^2$ the roof \eqref{eq:roof} reads
\begin{equation}\label{eq:roofcodes}
\CP^n\ \longleftarrow\ \Sym^n(S^1\times S^1)\ \longrightarrow\ \Sym^n(G_1\times G_2)
\end{equation}
[Fig.~\ref{fig:cpnmorph}]. The right-hand side is the \emph{symmetric product} of two classical codes. With the local codes of the two graphs it is the complex of the symmetric product codes of Sec.~\ref{sec:rs}. The data of the morphism are those of Eq.~\eqref{eq:chainmap}: a two-cycle $\eta=z_1\otimes z_2$ of $L$, a section $s=s_1\otimes s_2$ in place of the unit, and a class $x$. The images of the cells of $\CP^n$, which has one cell in every even dimension, are the chains in which $j$ points run over $\eta$ and $n-j$ points are parked: the image of the line $\CP^1$ is the logical $\Zb$ operator $\zeta(\eta)$ of Lemma~\ref{lem:sigmasector}, and the image of the fundamental class is the integration cycle $\Sym^n\eta$. The statement that the self-intersection is preserved is Theorem~\ref{thm:closed},
\begin{equation}\label{eq:selfpreserved}
\big\langle\fP_k(\sigma_s(x)),\Sym^n\eta\big\rangle=\tau\big(\langle x\,s^{n-1},\eta\rangle\big)^n ,
\end{equation}
the $n$-th power of a two-dimensional pairing, as in Eq.~\eqref{eq:selfcpn}. For $n=4$ this gives a logical $T$ gate for every cycle $\eta$, and the morphisms from the partially symmetrized primitives $\CP^2\times\CP^2$ and $\CP^2\times S^2\times S^2$ of Table~\ref{tab:four} give $CS$ and $CCZ$ gates (Theorem~\ref{thm:cs}).

\emph{What is harder for self-intersections.} The two examples differ in three respects, and each of them shapes a part of this paper. First, a transverse intersection multiplies the local codes of \emph{different} code blocks, which can be chosen to match; a self-intersection multiplies one local code with itself $n$ times. The compatibility with products then requires that the Schur powers of a single code remain proper subcodes, which holds for algebraic codes of low rate such as Reed--Solomon codes within a degree budget (Sec.~\ref{sec:pontsheaf}). Second, the transverse intersection number is needed modulo $2$, and the self-intersection number modulo $2^{k+1}$; the cycles and the local codes have to lift to a Galois ring (Sec.~\ref{sec:mult}). Third, the symmetric power has $n-1$ parked points, which are spectators and cost a factor in the length for each of them; this limits the symmetric product codes to $N^{1/n}$ gates (Proposition~\ref{prop:wall}). It is removed by one more morphism, a covering whose sheets are balanced over the $n$ points (Sec.~\ref{sec:bal}); a covering is a local isomorphism, and the intersection structure is again preserved.

\subsection{Intersection types and the classification of gates}
\label{sec:classify}

The two examples suggest a classification of the constant-depth diagonal gates of quantum LDPC codes that are obtained from cohomology operations. It has three layers. (i) The \emph{operation} and its primitive: the cohomology operation determines the type of intersection that it counts and the smallest manifold on which this intersection is non-trivial, and with it the gate and its level in the Clifford hierarchy. (ii) The \emph{multiplicative condition}: the property of the local codes that lets a morphism from the primitive into a sheaf complex be compatible with the products of the operation. (iii) The \emph{codes}: the classical codes that are inserted for the building blocks, which determine the parameters. Table~\ref{tab:classify} lists the cases that are known to us, including those of this paper. The first three rows are transverse intersections, for which the building block is the circle and the composite is the product; the last two are self-intersections, for which the building block is a two-dimensional complex and the composite is the symmetric power. Mixed cases, in which some membranes are distinct and some coincide, interpolate between them, as do the products of projective spaces in Table~\ref{tab:gates}.

\begin{table*}[t]
\caption{Logical gates from cohomology operations, classified by the type of intersection. The primitive is the smallest manifold on which the operation is non-trivial; a morphism replaces its building blocks, circles or spheres, by the graphs of classical codes with local codes $\sC$, and it is compatible with the products of the operation if the local chains $\mu$ of the integration cycle satisfy the listed condition. Here $n=2^k$, and $\tilde\sC^{*n}$ is the $n$-th Schur power of the lifted local code.}
\label{tab:classify}
\renewcommand{\arraystretch}{1.3}
\begin{ruledtabular}
\begin{tabular}{lllll}
Intersection & Primitive & Operator and gate & Local condition & LDPC codes\\
\hline
\tcell{2.8cm}{two membranes,\\ transverse} & $T^2=S^1\times S^1$ & \tcell{3.5cm}{$(-1)^{\int\hat a\cup\hat b}$:\ \ $CZ$} & \tcell{3.1cm}{$\mu\perp\sC^{(1)}*\sC^{(2)}$} & \tcell{3.5cm}{hypergraph products \cite{TillichZemor2014,Breuckmann2024,ZTKH2026}}\\
\tcell{2.8cm}{three membranes,\\ transverse} & $T^3=(S^1)^3$ & \tcell{3.5cm}{$(-1)^{\int\hat a\cup\hat b\cup\hat c}$:\ \ $CCZ$} & \tcell{3.1cm}{$\mu\perp\sC^{(1)}*\sC^{(2)}*\sC^{(3)}$} & \tcell{3.5cm}{products of three codes \cite{Zhu2023,GolowichLin2024,Lin2024,GTZ2026,TZ2026}}\\
\tcell{2.8cm}{$r$ membranes,\\ transverse} & $T^r=(S^1)^r$ & \tcell{3.5cm}{$(-1)^{\int\hat a^{(1)}\cup\dots\cup\hat a^{(r)}}$:\ \ $C^{\,r-1}Z$} & \tcell{3.1cm}{$\mu\perp\sC^{(1)}*\dots*\sC^{(r)}$} & \tcell{3.5cm}{products of $r$ codes}\\
\hline
\tcell{2.8cm}{one membrane, $n$-fold self-intersection} & $\CP^n=\Sym^n(S^2)$ & \tcell{3.5cm}{$e^{\frac{2\pi i}{2^{k+1}}\int\fP_k(\hat a)}$:\\ $R_{k+1}$ \ ($S$, $T$)} & \tcell{3.1cm}{$\mu\perp\tilde\sC^{*n}$\\ over $\GR(2^{k+1},u)$} & \tcell{3.5cm}{symmetric product codes (Secs.~\ref{sec:rs} and \ref{sec:bal})}\\
\tcell{2.8cm}{mixed: $\alpha_i$-fold self-intersections of $r$ membranes} & \tcell{2.6cm}{$\prod_i\CP^{\alpha_i}$,\\ $\sum_i\alpha_i=n$} & \tcell{3.5cm}{the same operator:\\ $C^{\,r-1}R$ \ ($CS$, $CCZ$)} & \tcell{3.1cm}{the same} & \tcell{3.5cm}{polarized cycles (Theorems~\ref{thm:cs} and \ref{thm:main})}\\
\end{tabular}
\end{ruledtabular}
\end{table*}

In this scheme the question of which gates a family of codes supports is separated into a question of topology, answered once on the primitive, and a question of coding theory, whether the local codes admit the multiplicative condition at a useful rate. The remainder of the paper carries this out for the Pontryagin powers: Sec.~\ref{sec:sheaf} formulates the multiplicative condition, Sec.~\ref{sec:rs} applies the morphism \eqref{eq:roofcodes} to Reed--Solomon expander codes, and Sec.~\ref{sec:bal} adds the covering that makes the parameters almost linear.

\section{Sheaf codes, finite fields, and the multiplication property}
\label{sec:sheaf}

Section~\ref{sec:cpn} ended with a list of what a higher Pontryagin power needs from the two-dimensional factor: a class, a cycle modulo $2^{k+1}$, and a unit. A sphere supplies one of each. To obtain many classes and many cycles on a complex of bounded degree, constant coefficients have to be replaced by a \emph{sheaf of local codes}, as in Sipser--Spielman codes \cite{SipserSpielman1996} and in the quantum LDPC codes built from them \cite{TillichZemor2014,PanteleevKalachev2022,Lin2024,GolowichLin2024,GTZ2026,ZTKH2026,TZ2026}.
In this section we set up the formalism, following Secs.~III, IV, VII, and VIII of Ref.~\cite{ZTKH2026}: sheaf cochain complexes and their codes, qudits over a finite field $\F_q$, cup products, and the multiplication property of the local codes that makes a cup product a logical gate. We then formulate the multiplication property that a \emph{single} code block needs for a higher Pontryagin power (Sec.~\ref{sec:pontsheaf}). There are three differences from the familiar case of several code blocks: the factors of the product are all the same local code, there are $2^k$ of them, and the property is required modulo $2^{k+1}$, over a Galois ring. The main result is Theorem~\ref{thm:sheafpont}.

\subsection{Sheaves on complexes and sheaf cohomology}
\label{sec:sheafdef}

Let $X$ be a finite complex whose cells are graded by their dimension, with $X(i)$ the set of $i$-cells and $\sigma\preceq\sigma'$ the face relation. All complexes in this paper are ordered simplicial complexes, or products and quotients of them as in Sec.~\ref{sec:lattice}. We work over a finite field $\F_q$ of characteristic two, so that the signs of boundary maps can be ignored over $\F_q$; in odd characteristic the incidence signs have to be inserted, and the graphs below have to be bipartite \cite{ZTKH2026,GTZ2026}.

\begin{definition}[Sheaf \cite{ZTKH2026}]\label{def:sheaf}
A sheaf (system of local coefficients) $\cF$ on $X$ assigns to every cell $\sigma$ a stalk $V_\sigma=\F_q^{m(\sigma)}$, and to every pair $\sigma\preceq\sigma'$ a linear \emph{co-restriction map} $\cF_{\sigma\sigma'}:V_\sigma\to V_{\sigma'}$ such that $\cF_{\sigma\sigma}=\mathrm{id}$ and $\cF_{\sigma'\sigma''}\cF_{\sigma\sigma'}=\cF_{\sigma\sigma''}$ for $\sigma\preceq\sigma'\preceq\sigma''$. The transposed maps $\bar\cF_{\sigma\sigma'}=\cF_{\sigma\sigma'}^{\mathsf T}:V_{\sigma'}\to V_\sigma$ are the \emph{restriction maps}.
\end{definition}

The cochain complex of $\cF$ has the spaces $C^i(X,\cF)=\bigoplus_{\sigma\in X(i)}V_\sigma$: an $i$-cochain $c$ has a component $c(\sigma)\in V_\sigma$ on every $i$-cell. The coboundary is
\begin{equation}\label{eq:sheafd}
(dc)(\sigma')=\sum_{\sigma\prec\sigma',\ \sigma\in X(i)}\cF_{\sigma\sigma'}\big(c(\sigma)\big),\qquad \sigma'\in X(i+1),
\end{equation}
so that every incidence is dressed by a co-restriction map, and $d^2=0$ by functoriality. The chain complex $C_\bullet(X,\cF)$ has the same spaces and the boundary map $\partial=d^{\mathsf T}$, which is built from the restriction maps. The pairing $\langle c,z\rangle=\sum_\sigma c(\sigma)^{\mathsf T}z(\sigma)$ satisfies $\langle dc,z\rangle=\langle c,\partial z\rangle$ and induces a non-degenerate pairing between $H^i(X,\cF)$ and $H_i(X,\cF)$ \cite{ZTKH2026}. For the constant sheaf, with all stalks $\F_q$ and all maps the identity, this is the complex of Eq.~\eqref{eq:cochaincomplex}.

A \emph{quantum sheaf code} is the CSS code of three consecutive terms,
\begin{equation}\label{eq:sheafcode}
C^{i-1}(X,\cF)\xrightarrow{\ d\ }C^{i}(X,\cF)\xrightarrow{\ d\ }C^{i+1}(X,\cF),
\end{equation}
with $H_X^{\mathsf T}=d^{\,i-1}$ and $H_Z=d^{\,i}$. Its qudits are labeled by the pairs $(\sigma,s)$ of an $i$-cell and a stalk index $s\in\{1,\dots,m(\sigma)\}$, and its logical qudits by $H^i(X,\cF)$. The code is LDPC when the complex has bounded degree and the stalks have bounded dimension. In this paper $i=2$: the codes are two-form codes, as in Sec.~\ref{sec:code}.

\begin{figure*}[t]
\centering
\begin{tikzpicture}[x=1cm,y=1cm,font=\footnotesize]
\tikzset{sbox/.style={draw=black!70,line width=0.4pt,fill=acc!18,minimum size=5.2pt,inner sep=0pt},
         vbox/.style={draw=black!70,line width=0.4pt,fill=acc2!25,minimum size=5.2pt,inner sep=0pt}}
\begin{scope}
  \node[font=\footnotesize\bfseries,anchor=west] at (-1.5,2.0) {(a) sheaf on a graph};
  \foreach \y in {1.2,0.4,-0.4,-1.2} {
    \draw[black!55,line width=0.6pt] (0.12,{0.12*\y}) -- (2.6,\y);
    \node[sbox] at (1.55,{0.62*\y}) {};
  }
  \node[vbox] at (0,0.095) {};
  \node[vbox] at (0,-0.095) {};
  \node[anchor=east] at (-0.2,0) {$V_v=\F_q^{m(v)}$};
  \node[anchor=west] at (2.65,1.2) {$e_1$};
  \node[anchor=west] at (2.65,0.4) {$e_2$};
  \node[anchor=west] at (2.65,-0.4) {$e_3$};
  \node[anchor=west] at (2.65,-1.2) {$e_4$};
  \draw[arr] (0.35,0.62) to[bend left=18] node[above,sloped,text=black,inner sep=1.5pt] {$\cF_{ve_1}$} (1.35,0.95);
  \node[align=center,anchor=north] at (0.9,-1.65) {stalk code\\ $\sC_v=\{(\cF_{ve}s)_e\}\subseteq\F_q^{E(v)}$};
\end{scope}
\begin{scope}[shift={(6.3,-0.95)}]
  \node[font=\footnotesize\bfseries,anchor=west] at (-1.25,2.95) {(b) product $L=G_1\times G_2$};
  \fill[acc!7] (0,0) rectangle (2.1,2.1);
  \draw[black!55,line width=0.6pt] (0,0) rectangle (2.1,2.1);
  \foreach \x/\y in {0/0,2.1/0,0/2.1,2.1/2.1} {
    \foreach \dx in {-0.095,0.095} \foreach \dy in {-0.095,0.095} \node[vbox] at ({\x+\dx},{\y+\dy}) {};
  }
  \foreach \y in {0,2.1} { \node[vbox] at (1.05,{\y-0.095}) {}; \node[vbox] at (1.05,{\y+0.095}) {}; }
  \foreach \x in {0,2.1} { \node[vbox] at ({\x-0.095},1.05) {}; \node[vbox] at ({\x+0.095},1.05) {}; }
  \node[sbox] at (1.05,1.05) {};
  \node[anchor=west] at (2.4,2.1) {$v\times v'$:\ $V_v\otimes V_{v'}$};
  \node[anchor=west] at (2.4,1.05) {$v\times e'$:\ $V_v$};
  \node[anchor=west] at (2.4,0.45) {$e\times e'$:\ $\F_q$};
  \draw[black!40,line width=0.4pt] (2.38,0.45) -- (1.2,0.98);
\end{scope}
\begin{scope}[shift={(13.6,0)}]
  \node[font=\footnotesize\bfseries,anchor=west] at (-2.3,2.0) {(c) multiplication property};
  \fill[acc!14] (0,-1.05) -- (0,1.05) -- (1.9,1.45) -- (1.9,-0.65) -- cycle;
  \fill[acc3!16] (0,-1.05) -- (0,1.05) -- (1.75,0.55) -- (1.75,-1.55) -- cycle;
  \fill[acc2!16] (0,-1.05) -- (0,1.05) -- (-1.8,1.4) -- (-1.8,-0.7) -- cycle;
  \fill[acc4!14] (0,-1.05) -- (0,1.05) -- (-1.7,0.5) -- (-1.7,-1.6) -- cycle;
  \draw[black!45,line width=0.4pt] (0,1.05) -- (1.9,1.45) -- (1.9,-0.65) -- (0,-1.05);
  \draw[black!45,line width=0.4pt] (0,1.05) -- (1.75,0.55) -- (1.75,-1.55) -- (0,-1.05);
  \draw[black!45,line width=0.4pt] (0,1.05) -- (-1.8,1.4) -- (-1.8,-0.7) -- (0,-1.05);
  \draw[black!45,line width=0.4pt] (0,1.05) -- (-1.7,0.5) -- (-1.7,-1.6) -- (0,-1.05);
  \draw[black,line width=1.4pt] (0,-1.05) -- (0,1.05);
  \node[anchor=south,inner sep=2pt] at (0,1.07) {$\varrho$};
  \node at (1.25,0.88) {$T_1$};
  \node at (1.2,-0.95) {$T_2$};
  \node at (-1.2,0.85) {$T_3$};
  \node at (-1.15,-1.0) {$T_4$};
  \node[align=center,anchor=north] at (0,-1.72) {$\sum_{T\ni\varrho}\mu_T\,s_1(T)\,s_2(T)\cdots s_n(T)=0$};
\end{scope}
\end{tikzpicture}
\caption{Sheaves of local codes. (a) A sheaf on a graph: the vertex $v$ carries the stalk $V_v$ (orange boxes), every edge a scalar (blue box), and the co-restriction maps $\cF_{ve}$ send an element of the vertex stalk to its values on the edges at $v$. These values form the stalk code $\sC_v$, and the global sections are the Tanner code of the stalk codes. (b) In the product of two graphs, the stalk of a product cell is the tensor product of the stalks: a tensor on a vertex, a vector on an edge, and a scalar on a face \cite{ZTKH2026}. The qudits of a two-form code on the symmetric powers of $L$ (Sec.~\ref{sec:rs}) sit on such stalks. (c) The multiplication property at a cell $\varrho$ of codimension one (a wall), with the top cells $T_1,T_2,\dots$ of its star. Elements $s_1,\dots,s_n$ of the stalk at $\varrho$ are multiplied on every top cell, where they are scalars. An integration chain $\mu$ gives a gauge-invariant power operation when it annihilates all such products, i.e., when its restriction to the star is orthogonal to the $n$-th Schur power of the stalk code, Eq.~\eqref{eq:pcycle}.}
\label{fig:sheaf}
\end{figure*}
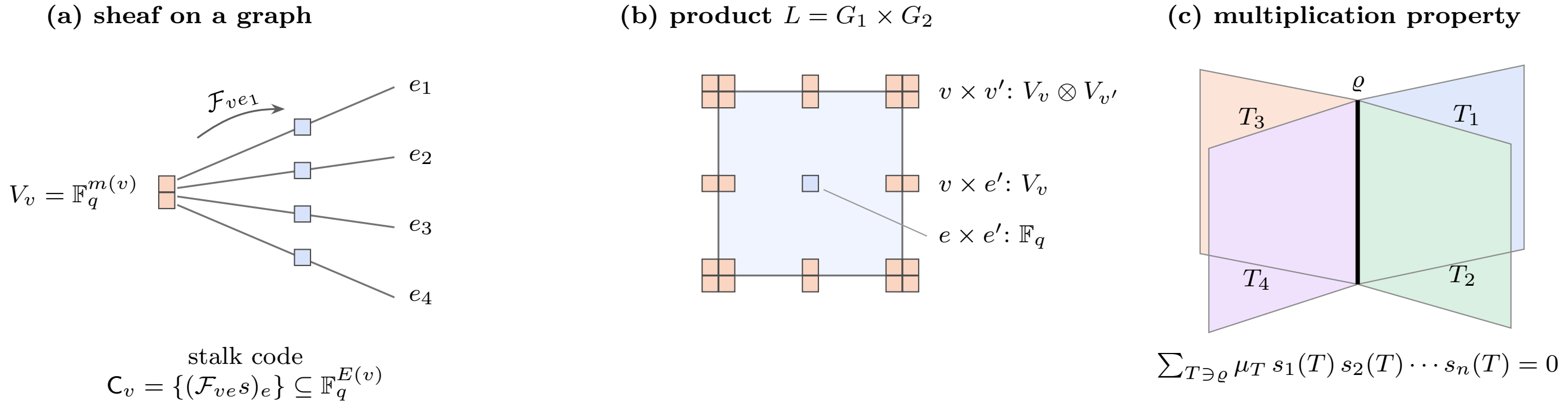

\emph{Example: Tanner codes.} Let $G=(V,E)$ be a graph. A sheaf on $G$ with scalar edge stalks, $V_e=\F_q$, is specified by the vertex stalks $V_v=\F_q^{m(v)}$ and the linear functionals $\cF_{ve}:V_v\to\F_q$ for the edges $e$ in the set $E(v)$ of edges at $v$ [Fig.~\ref{fig:sheaf}(a)]. Collecting the functionals at a vertex gives the map $V_v\to\F_q^{E(v)}$, $s\mapsto(\cF_{ve}s)_{e\in E(v)}$, which we assume to be injective. Its image
\begin{equation}\label{eq:stalkcodegraph}
\sC_v=\big\{(\cF_{ve}\,s)_{e\in E(v)}:\ s\in V_v\big\}\subseteq\F_q^{E(v)}
\end{equation}
is a local code of length $|E(v)|$ and dimension $m(v)$, the \emph{stalk code} at $v$ \cite{GTZ2026}. A $0$-cochain is a choice of a local codeword at every vertex, and it is a cocycle when the local codewords agree on every edge; a $1$-chain $z\in\F_q^{E}$ is a cycle when it is annihilated by all restriction maps. Hence \cite{ZTKH2026,GTZ2026}
\begin{align}\label{eq:tanner}
H^0(G,\cF)&=\cT\big(G,\{\sC_v\}\big),\nonumber\\
H_1(G,\cF)&=Z_1(G,\cF)=\cT\big(G,\{\sC_v^\perp\}\big),
\end{align}
where $\cT(G,\{C_v\})=\{c\in\F_q^E:\ c|_{E(v)}\in C_v\ \text{for all }v\}$ is the Tanner code with the local codes $C_v$. The global sections of the sheaf are the Tanner code of the stalk codes, and its one-cycles are the Tanner code of the dual stalk codes; moreover $H^1(G,\cF)\cong H_1(G,\cF)^*$ and
\begin{equation}\label{eq:euler}
\dim H^0(G,\cF)-\dim H^1(G,\cF)=\sum_v\dim\sC_v-|E| .
\end{equation}
In the description of Ref.~\cite{ZTKH2026}, the Sipser--Spielman code with local codes $C_v=\ker H_v$ is the one-cycle code $H_1(G,\cF)$, and the vertex stalk is the space of local checks; the two descriptions are related by $\sC_v=C_v^\perp$, the row space of $H_v$. We use the stalk codes throughout, because they are what is multiplied in a cup product.

\subsection{Stalk codes, views, and products}
\label{sec:views}

From now on $X$ is pure of dimension $D$, and the stalks on the top cells are scalars, $V_T=\F_q$ for $T\in X(D)$. This holds for the sheaf codes built from local codes that we consider: the local codes sit on the low-dimensional cells \cite{ZTKH2026}. For a cell $\sigma$ let $\St(\sigma)$ be its star, the set of top cells that contain it. As in Eq.~\eqref{eq:stalkcodegraph}, the co-restrictions to the top cells define the stalk code
\begin{equation}\label{eq:stalkcode}
\sC_\sigma=\big\{(\cF_{\sigma T}\,s)_{T\in\St(\sigma)}:\ s\in V_\sigma\big\}\subseteq\F_q^{\St(\sigma)},
\end{equation}
and we assume that $V_\sigma\to\sC_\sigma$ is injective. A stalk is then a code of functions on the star, and by functoriality $\cF_{\sigma\sigma'}$ is the restriction of functions from $\St(\sigma)$ to $\St(\sigma')\subseteq\St(\sigma)$.

This gives a concrete picture of a sheaf cochain. For $a\in C^i(X,\cF)$ and a top cell $T$, the scalars
\begin{equation}\label{eq:view}
a_T(\sigma)=\cF_{\sigma T}\big(a(\sigma)\big)\in\F_q,\qquad\sigma\preceq T,
\end{equation}
form an ordinary $\F_q$-valued cochain $a_T$ on the closed cell $T$, which we call the \emph{view} of $a$ from $T$. By Eq.~\eqref{eq:sheafd}, $(da)_T=d(a_T)$. A sheaf cochain is thus a family of ordinary cochains, one on every top cell, and the views from the top cells around a lower cell $\sigma$ are tied together by the stalk code: $(a_T(\sigma))_{T\in\St(\sigma)}\in\sC_\sigma$. Cup products and Pontryagin powers of sheaf cochains will be computed view by view, with the formulas of Sec.~\ref{sec:pont}.

\emph{Products.} For sheaves $\cF$ on $X$ and $\cF'$ on $X'$, the product sheaf $\cF\bx\cF'$ on $X\times X'$ has the stalk $V_\sigma\otimes V'_{\sigma'}$ on the product cell $\sigma\times\sigma'$ and the tensor products of the co-restriction maps; its stalk codes are the tensor product codes $\sC_\sigma\otimes\sC'_{\sigma'}$. Its cochain complex is the tensor product of the two complexes, so the K\"unneth formula holds, and the hypergraph product of two sheaf codes is a sheaf code \cite{TillichZemor2014,ZTKH2026}. When the product is triangulated as in Sec.~\ref{sec:lattice}, every simplex inherits the stalk of the product cell that contains it, and the cohomology is unchanged \cite{EilenbergZilber1953}. The main example is the product of two graphs with Tanner sheaves,
\begin{equation}\label{eq:L}
L=G_1\times G_2,\qquad\cF=\cF_1\bx\cF_2,
\end{equation}
a two-dimensional complex in which an edge can lie in more than two faces. Its faces carry scalars, its edges the vectors of one stalk code, and its vertices the tensors $\sC_v\otimes\sC_{v'}$ [Fig.~\ref{fig:sheaf}(b)]. By the K\"unneth formula and Eq.~\eqref{eq:tanner},
\begin{align}\label{eq:kunnethL}
H^0(L,\cF)&=H^0(G_1,\cF_1)\otimes H^0(G_2,\cF_2),\nonumber\\
H^2(L,\cF)&=H^1(G_1,\cF_1)\otimes H^1(G_2,\cF_2),\\
Z_2(L,\cF)&=Z_1(G_1,\cF_1)\otimes Z_1(G_2,\cF_2).\nonumber
\end{align}
When a finite group acts on $X$ compatibly with $\cF$, the cochains of the quotient are the invariant cochains, as in Sec.~\ref{sec:lattice}.

\subsection{Qudits over \texorpdfstring{$\F_q$}{Fq} and Galois rings}
\label{sec:fq}

\emph{Qudits and generalized Pauli operators.} Let $q=2^u$ and let $\Tr:\F_q\to\F_2$, $\Tr(y)=\sum_{l=0}^{u-1}y^{2^l}$, be the trace. It is $\F_2$-linear, and the form $(y,y')\mapsto\Tr(yy')$ is non-degenerate. An $\F_q$-qudit has the basis states $\ket{y}$, $y\in\F_q$; it is a block of $u$ qubits. Its generalized Pauli operators are \cite{ZTKH2026}
\begin{equation}\label{eq:fqpauli}
X(\epsilon)\ket{y}=\ket{y+\epsilon},\qquad Z(\vartheta)\ket{y}=(-1)^{\Tr(\vartheta y)}\ket{y},
\end{equation}
for $\epsilon,\vartheta\in\F_q$, with $Z(\vartheta)X(\epsilon)=(-1)^{\Tr(\epsilon\vartheta)}X(\epsilon)Z(\vartheta)$.

\emph{Operator-valued sheaf cochains.} The gauge field of a two-form sheaf code is an operator-valued sheaf cochain $\hat a\in C^2(X,\cF)$: its component $[\hat a(\sigma)]_s$ on the qudit $(\sigma,s)$ is the operator with eigenvalues in $\F_q$ for which
\begin{equation}
Z_{\sigma,s}(\vartheta)=(-1)^{\Tr(\vartheta\,[\hat a(\sigma)]_s)} .
\end{equation}
Its eigenstates $\ket{a}$ are labeled by the classical cochains $a\in C^2(X,\cF)$. The stabilizers are labeled by cochains as well: for $\chi\in C^1(X,\cF)$ and $\vartheta\in C_3(X,\cF)$,
\begin{align}\label{eq:sheafstab}
A(\chi)&=\prod_{(\sigma,s)}X_{\sigma,s}\big([d\chi(\sigma)]_s\big),\nonumber\\
B(\vartheta)&=(-1)^{\Tr\langle d\hat a,\vartheta\rangle} .
\end{align}
$A(\chi)$ implements the gauge transformation $\hat a\mapsto\hat a+d\chi$, $B(\vartheta)=1$ for all $\vartheta$ is the flatness $d\hat a=0$, and the two commute because $d^2=0$. They are generated by the $A(\chi)$ and $B(\vartheta)$ with $\chi$ supported on one stalk component of one edge and $\vartheta$ on one component of one three-cell. The code states and the logical Pauli operators are, for $a\in Z^2(X,\cF)$ and $\eta\in Z_2(X,\cF)$,
\begin{align}\label{eq:sheaflogical}
\ket{[a]}&\propto\sum_{\chi\in C^1(X,\cF)}\ket{a+d\chi},\nonumber\\
\Zb_\eta(\vartheta)&=(-1)^{\Tr(\vartheta\langle\hat a,\eta\rangle)},\qquad\Xb_a=\prod_{(\sigma,s)}X_{\sigma,s}\big([a(\sigma)]_s\big) .
\end{align}
The code has $\dim H^2(X,\cF)$ logical $\F_q$-qudits, i.e., $u\dim H^2(X,\cF)$ logical qubits. A diagonal unitary $e^{iF(\hat a)}$ is a logical gate if and only if $F$ is constant on cohomology classes modulo $2\pi$, as in Eq.~\eqref{eq:gaugeinv}.

Two remarks from Ref.~\cite{ZTKH2026} apply. First, the gauge group is $(\Z_2)^{u\dim C^1}$ and not a cyclic group: as a code on qubits, an $\F_q$-sheaf code is an $\F_2$-sheaf code with stalks that are $u$ times larger, and no qudit hardware is implied. Second, the multiplication of the field is extra structure on top of this, invisible to the stabilizers; it is what enters the multiplication property of the local codes below, and it is the reason for working over $\F_q$: the local codes that we need are algebraic and exist over large alphabets only.

\emph{Galois rings.} The Pontryagin power $\fP_k$ of a $\Z_2$ cocycle is computed from a lift to $\Z_{2^{k+1}}$. For cocycles with values in $\F_q$ the role of $\Z_{2^{j}}$ is played by the Galois ring \cite{HammonsEtAl1994}
\begin{equation}\label{eq:GR}
\cW_j=\GR(2^j,u)=\Z_{2^j}[\xi]/\big(h(\xi)\big),
\end{equation}
where $h$ is a monic polynomial of degree $u$ whose reduction modulo $2$ is irreducible. It is a free $\Z_{2^j}$-module of rank $u$ with $\cW_j/2\cW_j=\F_q$; $\cW_1=\F_q$, and $\cW_j=\Z_{2^j}$ for $u=1$. We need two of its structures. The \emph{Teichm\"uller lift} $\tau:\F_q\to\cW_j$ is the unique multiplicative section of the reduction, $\tau(yy')=\tau(y)\tau(y')$; the differences of distinct Teichm\"uller points are units. The \emph{trace} $\Tr:\cW_j\to\Z_{2^j}$ is $\Z_{2^j}$-linear and onto, reduces to the trace of $\F_q$, and its form $(w,w')\mapsto\Tr(ww')$ is non-degenerate. A phase is obtained from $w\in\cW_j$ as $e^{2\pi i\Tr(w)/2^j}$.

A \emph{lift} of a sheaf $\cF$ to $\cW_j$ is a sheaf $\tilde\cF$ of free $\cW_j$-modules, with stalk codes $\tilde\sC_\sigma\subseteq\cW_j^{\St(\sigma)}$ that are free direct summands, whose reduction modulo $2$ is $\cF$. Cochains lift: $C^i(X,\tilde\cF)\to C^i(X,\cF)$ is onto. As before, a tilde denotes a lift and a hat an operator.

\subsection{Cup products and the multiplication property}
\label{sec:mult}

\emph{Cup products.} For sheaves $\cF$, $\cF'$ on a simplicial complex $X$ and cochains $c\in C^{i}(X,\cF)$, $c'\in C^{i'}(X,\cF')$, the cup product is \cite{ZTKH2026}
\begin{equation}\label{eq:sheafcup}
(c\cup c')(\sigma)=\cF_{\sigma_{\rm f}\sigma}\big(c(\sigma_{\rm f})\big)\otimes\cF'_{\sigma_{\rm b}\sigma}\big(c'(\sigma_{\rm b})\big),
\end{equation}
where $\sigma_{\rm f}$ and $\sigma_{\rm b}$ are the front $i$-face and the back $i'$-face of the $(i+i')$-simplex $\sigma$: both factors are co-restricted to $\sigma$ and multiplied there. It is a cochain of the tensor sheaf $\cF\otimes\cF'$ and satisfies the Leibniz rule. In terms of views, the product is the ordinary cup product of the views, $(c\cup c')_T=c_T\cup c'_T$, and on a lower cell $\sigma$ the views from the star are multiplied pointwise. The values of the product therefore lie in the \emph{Schur product} of the stalk codes \cite{GTZ2026,Randriambololona2015},
\begin{equation}\label{eq:schur}
\sC_\sigma*\sC'_\sigma=\mathrm{span}\big\{(s(T)\,s'(T))_{T\in\St(\sigma)}:\ s\in\sC_\sigma,\ s'\in\sC'_\sigma\big\} .
\end{equation}

\emph{Invariant forms.} Let $c_1,\dots,c_r$ be cocycles of sheaves $\cF_1,\dots,\cF_r$ whose degrees add up to $D$, and let $\mu\in\F_q^{X(D)}$ be a top chain. The number
\begin{equation}\label{eq:invform}
\langle c_1\cup\dots\cup c_r,\mu\rangle=\sum_{T\in X(D)}\mu_T\,(c_{1,T}\cup\dots\cup c_{r,T})(T)
\end{equation}
is unchanged under $c_j\mapsto c_j+d\chi_j$ if $\mu$ is a cycle of the tensor sheaf $\cF_1\otimes\dots\otimes\cF_r$ \cite{ZTKH2026}. Since the top stalks are scalars, the cycle condition lives on the cells $\varrho$ of codimension one, which we call \emph{walls} [Fig.~\ref{fig:sheaf}(c)]:
\begin{equation}\label{eq:localcycle}
\sum_{T\in\St(\varrho)}\mu_T\,s_1(T)\cdots s_r(T)=0\quad\text{for all }s_j\in\sC^{(j)}_\varrho .
\end{equation}
This is the \emph{local cycle condition} of Ref.~\cite{ZTKH2026}: the restriction of $\mu$ to the star of every wall is orthogonal to the Schur product $\sC^{(1)}_\varrho*\dots*\sC^{(r)}_\varrho$. It is a finite linear system at every wall, with as many equations as the product of the stalk dimensions and with $|\St(\varrho)|$ unknowns, so that generic local codes admit no solution. For the fundamental class $\mu=\mathbf 1$ and three sheaves it becomes the \emph{multiplication property}
\begin{equation}\label{eq:multprop}
\sC^{(1)}_\varrho*\sC^{(2)}_\varrho\subseteq\big(\sC^{(3)}_\varrho\big)^{\perp},
\end{equation}
which in terms of the Sipser--Spielman local codes $C=\sC^\perp$ is the form $C^{(1)\perp}*C^{(2)\perp}\subseteq C^{(3)}$ of Ref.~\cite{ZTKH2026}. Conditions of this kind are behind the constant-depth $C^{r-1}Z$ gates of sheaf codes in Refs.~\cite{Lin2024,GolowichLin2024,GTZ2026,ZTKH2026,TZ2026}. In these constructions the $r$ factors belong to $r$ \emph{different} code blocks, and their local codes can be chosen freely. For instance, $(\sC,\sC^\perp,\mathrm{Rep})$ satisfies Eq.~\eqref{eq:multprop} for every code $\sC$, because $\langle s*s',\mathbf 1\rangle=\langle s,s'\rangle=0$ for $s\in\sC$, $s'\in\sC^\perp$; this choice is behind the gates on subdivided hypergraph products of arbitrary input codes in Ref.~\cite{ZTKH2026}.

\subsection{A single block: the multiplication property for higher Pontryagin powers}
\label{sec:pontsheaf}

For a power operation on a single code there is no such freedom: all factors are the gauge field of one code, and all local codes are the same. For the refinement of the power modulo $2^{k+1}$ the condition has, in addition, to hold for the lifted codes.

\begin{definition}[Pontryagin cycle]\label{def:pcycle}
Let $n=2^k$, let $X$ be an ordered simplicial complex of pure dimension $2n$, and let $\tilde\cF$ be a lift to $\cW_{k+1}$ of a sheaf $\cF$ on $X$. A top chain $\mu\in\cW_{k+1}^{X(2n)}$ is a \emph{Pontryagin cycle of level $k$} if for every wall $\varrho$
\begin{equation}\label{eq:pcycle}
\sum_{T\in\St(\varrho)}[T:\varrho]\,\mu_T\,s_1(T)\,s_2(T)\cdots s_n(T)=0
\end{equation}
in $\cW_{k+1}$ for all $s_1,\dots,s_n\in\tilde\sC_\varrho$, where $[T:\varrho]=(-1)^j$ if $\varrho$ is the $j$-th face of $T$.
\end{definition}

Equivalently, the restriction of $\mu$ to every star, with the incidence signs, is orthogonal to the $n$-th Schur power $\tilde\sC_\varrho^{*n}$ over $\cW_{k+1}$; or, $\mu$ is a cycle of the $n$-th tensor power of $\tilde\cF$. We write $\tilde\cF^{[n]}$ for the \emph{$n$-th Schur power} of the sheaf, the sheaf with the stalk codes $\tilde\sC_\sigma^{*n}$; the Pontryagin cycles are its cycles of top degree. We call Eq.~\eqref{eq:pcycle} the \emph{generalized multiplication property}. Compared with Eq.~\eqref{eq:localcycle} it has a single local code in all $n=2^k$ factors, and it is a condition over the Galois ring; in particular the signs matter. For $k=0$ it says that $\mu$ is a cycle of $\cF$, the support of a logical $Z$ operator. For a chain whose signed restriction to every star is the all-ones vector, a fundamental class, it reads $\tilde\sC^{*(n-1)}_\varrho\subseteq\tilde\sC_\varrho^{\perp}$ at every wall: the local code is orthogonal to its own Schur powers, over $\cW_{k+1}$.

\emph{The power operation.} Let $\tilde a\in C^2(X,\tilde\cF)$ be a lift of a cocycle, $d\tilde a\equiv0$ modulo $2$. For every top simplex $T$ the view $\tilde a_T$ is a $\cW_{k+1}$-valued cochain on the closed simplex $T$, closed modulo $2$. The cup and cup-1 products of Sec.~\ref{sec:pont} and the Pontryagin square \eqref{eq:P} are defined for cochains with values in any commutative ring, with the same properties: if $du\equiv0$ modulo $2^j$, then $dP(u)\equiv0$ modulo $2^{j+1}$, and $P(u)=u\cup u$ if $du=0$. We put
\begin{equation}\label{eq:Qmu}
\big\langle\fP_k(\tilde a),\mu\big\rangle=\sum_{T\in X(2n)}\mu_T\ \fP_k(\tilde a_T)(T)\ \in\cW_{k+1} .
\end{equation}

\begin{theorem}[Higher Pontryagin powers with sheaf coefficients]\label{thm:sheafpont}
Let $X$ be an ordered simplicial complex of pure dimension $2n$, $n=2^k$, or the quotient of one by a group that acts freely on the simplices of dimension $2n$ and $2n-1$. Let $\tilde\cF$ be a lift of $\cF$ to $\cW_{k+1}$ and $\mu$ a Pontryagin cycle of level $k$. Then $\langle\fP_k(\tilde a),\mu\rangle$ depends only on the cohomology class of $\tilde a\bmod2$ in $H^2(X,\cF)$.

Consequently, for every stalkwise lift $\ell:C^2(X,\cF)\to C^2(X,\tilde\cF)$ and every $\gamma\in\cW_{k+1}$, the diagonal unitary
\begin{equation}\label{eq:Umu}
U_\mu^\gamma=\exp\!\Big(\frac{2\pi i}{2^{k+1}}\Tr\Big[\gamma\,\big\langle\fP_k\big(\ell(\hat a)\big),\mu\big\rangle\Big]\Big)
\end{equation}
is a logical gate of the two-form sheaf code on $X$. It multiplies the code state $\ket{[a]}$ by the phase $\exp\big(\tfrac{2\pi i}{2^{k+1}}\Tr[\gamma\langle\fP_k(\ell(a)),\mu\rangle]\big)$, and it is a product of commuting diagonal gates, one for every top simplex in the support of $\mu$, each acting on the qudits of the two-faces of that simplex.
\end{theorem}

\begin{proof}
Let $\tilde a_0$, $\tilde a_1$ be lifts of cohomologous cocycles. Since cochains lift, $\tilde a_1=\tilde a_0+d\tilde\chi+2\tilde y$ with cochains $\tilde\chi$, $\tilde y$ of $\tilde\cF$. On the prism $X\times[0,1]$, triangulated as a product and with the pulled-back sheaf, there is a cochain $\tilde A$ with $d\tilde A\equiv0$ modulo $2$ that restricts to $\tilde a_0$ and $\tilde a_1$ at the two ends, namely $\tilde A=\pr^*\tilde a_0+d(\iota\tilde\chi)+2\iota\tilde y$, with $\pr$ the projection to $X$ and $\iota$ the extension by zero of a cochain of the end $X\times\{1\}$.
For every $(2n+1)$-simplex $S$ of the prism the view $\tilde A_S$ is closed modulo $2$, so $d\,\fP_k(\tilde A_S)\equiv0$ modulo $2^{k+1}$: the values of $\fP_k(\tilde A_S)$ on the faces of $S$ sum to zero with the incidence signs. Sum these identities with the coefficients of the prism chain $\mu\times[0,1]$ and collect the terms by $2n$-simplices.
The two ends contribute $\langle\fP_k(\tilde a_1),\mu\rangle-\langle\fP_k(\tilde a_0),\mu\rangle$. A face in the interior of the prism over a top simplex $T$ lies in two prism simplices, with opposite signs and equal values, because the views of a pulled-back sheaf depend only on $T$. A face in the prism over a wall $\varrho$ lies in one prism simplex over every $T\in\St(\varrho)$, and its total coefficient is $\sum_{T\in\St(\varrho)}[T:\varrho]\,\mu_T\,\varphi(T)$, where $\varphi(T)$ is the value of $\fP_k$ of the view from $T$ on that face.
Now $\fP_k$ is a sum of products of $n$ values of the cochain on cells that contain $\varrho$, and for every such cell the views from the top cells of $\St(\varrho)$ form an element of the stalk code $\tilde\sC_\varrho$. Hence $\varphi\in\tilde\sC_\varrho^{*n}$, and the coefficient vanishes by Eq.~\eqref{eq:pcycle}. For a quotient the computation is made with invariant cochains upstairs; the stars of the walls are the same upstairs and downstairs.
The statement on $U_\mu^\gamma$ follows: all basis states $\ket{a+d\chi}$ of a code state receive the same phase, and Eq.~\eqref{eq:Qmu} is a sum over top simplices of polynomials in the qudits of their two-faces.
\end{proof}

Theorem~\ref{thm:sheafpont} contains the gauge invariance of Sec.~\ref{sec:Rk}: for the constant sheaf the stalk codes are repetition codes, $\mathrm{Rep}^{*n}=\mathrm{Rep}$, and a Pontryagin cycle is a top cycle modulo $2^{k+1}$, i.e., the orientation that is required at the end of Sec.~\ref{sec:cpn}. In general it replaces orientability by a property of the local codes. We add four remarks.

\emph{(i) The condition is needed.} A cycle of $\tilde\cF$ that is not a cycle of its $n$-th tensor power supports a logical $Z$ operator, but it does not give a power gate: in the example of Sec.~\ref{sec:rscodes} the functional \eqref{eq:Qmu} of such a cycle changes under gauge transformations. The generalized multiplication property is thus the design principle for single-block power gates, as the multiplication property is for the gates of several blocks \cite{ZTKH2026,GTZ2026}.

\emph{(ii) The price is the rate of the local codes.} The Schur powers of a code grow, typically until they fill the whole space \cite{Randriambololona2015}, and Eq.~\eqref{eq:pcycle} has non-zero solutions at a wall only if $\dim\tilde\sC_\varrho^{*n}<|\St(\varrho)|$. Many independent cycles require local codes whose $n$-th Schur power still has a small rate.

\emph{(iii) Parity checks fail.} For the single-parity-check code, $\mathrm{SPC}(t)*\mathrm{SPC}(t)=\F_2^{\,t}$ for $t\ge3$, since $(e_i+e_j)*(e_j+e_l)=e_j$. A Pontryagin cycle with $n\ge2$ therefore vanishes on the star of every wall whose stalk code is a parity-check code of length at least three. The sheaves with repetition and parity-check stalks that are obtained by subdividing an arbitrary hypergraph product code \cite{ZTKH2026} support gates between three blocks through Eq.~\eqref{eq:multprop}, but in general they carry no single-block power gate.

\emph{(iv) Algebraic codes work.} Reed--Solomon codes satisfy $\mathrm{RS}_{k_0}^{*n}=\mathrm{RS}_{n(k_0-1)+1}$, since multiplying polynomials adds their degrees, and they keep this property over $\cW_{k+1}$ (Lemma~\ref{lem:grs}). For them Eq.~\eqref{eq:pcycle} is a degree budget, and they are the local codes of the next section. Lifted first-order Reed--Muller codes of length $2^m$ with $m>n$ are a binary alternative.

\section{Symmetric product codes}
\label{sec:rs}

We now carry out the morphism of Sec.~\ref{sec:cpnmorph} with the sheaf codes of Sec.~\ref{sec:sheaf}. The sphere of Sec.~\ref{sec:cpn} is replaced by a two-dimensional sheaf complex $L$, and the three ingredients listed at the end of Sec.~\ref{sec:cpn} are supplied by the sheaf: the classes are those of $H^2(L,\cF)$, the cycles are two-cycles of the Schur power of the lifted sheaf, and the unit is a global section. On the symmetric power $\Sym^n(L)$ the Pontryagin power of the symmetrized class is again the $n$-th power of a pairing on $L$ (Theorem~\ref{thm:closed}). With Reed--Solomon local codes the generalized multiplication property becomes a degree budget, and one obtains quantum LDPC codes in which $\Theta(N^{1/n})$ logical qudits are individually addressed by the gates of Sec.~\ref{sec:products}; for $n=4$ these are the logical $T$, $CS$, and $CCZ$ gates (Theorems~\ref{thm:rs} and~\ref{thm:cs}). The exponent $1/n$ is a counting bound for all symmetric powers; Sec.~\ref{sec:bal} removes it with a balanced version of the construction. Table~\ref{tab:symcodes} summarizes the codes of this section and the primitives of which they are the images.

\begin{table*}[t]
\caption{Symmetric product codes and their underlying topology. $L=G_1\times G_2$ is the product of two $\Delta$-regular expander graphs with $E$ edges each and Reed--Solomon local codes of dimension $k_0$, within the budget $\kappa_n<\Delta/2$; the $\eta_i$ are the normalized two-cycles of $L$, $y_i\in\F_q$ the logical qudits that they address, and $b_i$ their principal qubits. Each row is the image of the listed primitive under the morphism of Sec.~\ref{sec:cpnmorph}. The column ``Pairing'' is the value of $\fP_k(\sigma_{\mathbf 1}(x))$ on the cycle, and the phase of the gate is $2\pi/2^{k+1}$ times its trace against $\gamma$ [Eq.~\eqref{eq:gatetable}]; the gates are listed for the principal qubits, $n=2^k$, the $\alpha_j$ are the parts of a partition of $n$, and with the cycle weight $3$ the gate of type $(2,2)$ is $CS$. The occupancies $\alpha$ by powers of two generate all diagonal gates of the level $k+1$ of the Clifford hierarchy on the principal qubits: $T$, $CS$, and $CCZ$ for $\Sym^4(L)$ (Theorem~\ref{thm:hier} and Table~\ref{tab:generators}). For labelings that satisfy $(\mathrm U_n)$ (Lemma~\ref{lem:Un}), all codes have $N=\Theta(E^{2n})$ qudits, stabilizers of bounded weight, $g=\Theta(N^{1/n})$ addressed logical qudits, $d_X=\Theta(N^{1-1/n})$, and $d_Z=\Theta(N^{1/n})$ when $\delta^\perp-\lambda$ is bounded below by a positive constant (Theorems~\ref{thm:rs}, \ref{thm:cs}, and~\ref{thm:hier}).}
\label{tab:symcodes}
\renewcommand{\arraystretch}{1.3}
\begin{ruledtabular}
\begin{tabular}{llllll}
Code complex & Primitive & Integration cycle & Pairing & Gate & Number of gates\\
\hline
$\Sym^2(L)$ & $\CP^2=\Sym^2(S^2)$ & $\Sym^2\eta_i$ & $\tau(y_i)^2$ & $S_i$ & $g=\Theta(N^{1/2})$\\
\hline
$\Sym^4(L)$ & $\CP^4$ & $\gamma_{(4)}(\eta_i)=\Sym^4\eta_i$ & $\tau(y_i)^4$ & $T_i$ & $g=\Theta(N^{1/4})$\\
 & $\CP^2\times\CP^2$ & $\gamma_{(2,2)}(\eta_i,\eta_j)$ & $6\,\tau(y_i)^2\tau(y_j)^2$ & $CS^\dagger_{ij}$ & all pairs: $\Theta(N^{1/2})$\\
 & $\CP^3\times S^2$ & $\gamma_{(3,1)}(\eta_i,\eta_j)$ & $4\,\tau(y_i)^3\tau(y_j)$ & $CZ_{ij}$ & all pairs\\
 & $\CP^2\times S^2\times S^2$ & $\gamma_{(2,1,1)}(\eta_i,\eta_j,\eta_l)$ & $12\,\tau(y_i)^2\tau(y_j)\tau(y_l)$ & $CCZ_{ijl}$ & all triples: $\Theta(N^{3/4})$\\
 & $(S^2)^4$ & $\gamma_{(1,1,1,1)}(\eta_i,\dots,\eta_m)$ & $24\,\tau(y_i\cdots y_m)\equiv0$ & identity & \\
\hline
$\Sym^{2^k}(L)$ & $\CP^{2^k}$ & $\Sym^n\eta_i$ & $\tau(y_i)^n$ & $R_{k+1}$ on $b_i$ & $g=\Theta(N^{1/n})$\\
 & $\prod_j\CP^{\alpha_j}$ & $\gamma_\alpha(\eta_{i_1},\dots,\eta_{i_r})$ & $\frac{n!}{\prod_j\alpha_j!}\prod_j\tau(y_{i_j})^{\alpha_j}$ & $\big(C^{\,r-1}R_{\,k+2-\sum_js_2(\alpha_j)}\big)^{\rm odd}$ & all $r$-tuples\\
\end{tabular}
\end{ruledtabular}
\end{table*}

\subsection{Symmetric powers of a two-dimensional sheaf complex}
\label{sec:symsheaf}

Let $L$ be a pure two-dimensional ordered simplicial complex with a sheaf $\cF$ whose stalks on the triangles are scalars, and let $T(L)$ be its set of triangles, so that $C^2(L,\cF)=\F_q^{T(L)}$. The main example is the product of two graphs of Eq.~\eqref{eq:L}; its triangles are the triples $(e,e',o)$ of two edges and the order $o$ of the two moves.

\begin{definition}\label{def:symsheaf}
$L^n$ is the $n$-fold product with the sheaf $\cF^{\bx n}$, triangulated as in Sec.~\ref{sec:lattice}, and $\Sym^n(L)=L^n/S_n$ with the cochains $C^\bullet(\Sym^nL,\cF)=C^\bullet(L^n,\cF^{\bx n})^{S_n}$. The code $\cQ_n(L,\cF)$ is the two-form sheaf code of Sec.~\ref{sec:fq} on $\Sym^n(L)$.
\end{definition}

The combinatorics is that of Sec.~\ref{sec:lattice}. A top simplex is a pair $(\mathbf t,s)$ of an $n$-tuple of triangles and a shuffle, $S_n$ acts freely on the simplices of dimension $2n$ and $2n-1$, and Theorem~\ref{thm:sheafpont} applies to $\Sym^n(L)$. What is new is the stalk: a cell of $L^n$ carries the tensor product of the stalks of its $n$ projections, with the symmetric tensors on the cells that are fixed by a permutation. If $c_j$ denotes the number of sequences $v^0\le\dots\le v^j$ of vertices that span a simplex of $L$, each counted with the dimension of the stalk of that simplex, the number of qudits is
\begin{equation}\label{eq:Ncount}
N=\dim C^2(\Sym^nL,\cF)=\sum_{j=0}^{2}(-1)^{j}\binom2j\binom{c_j+n-1}{n},
\end{equation}
which is $\Theta(|T(L)|^n)$ for bounded degree and bounded stalks; the stabilizers then have bounded weight.

\begin{figure*}[t]
\centering
\begin{tikzpicture}[x=1cm,y=1cm,font=\footnotesize]
\begin{scope}
  \node[font=\footnotesize\bfseries,anchor=west] at (-0.3,2.95) {(a) $n$ points on a sheaf complex $L$};
  \fill[acc3!10] (1.8,0) -- (2.75,0.6) -- (2.75,2.4) -- (1.8,1.8) -- cycle;
  \draw[black!40,line width=0.4pt] (1.8,0) -- (2.75,0.6) -- (2.75,2.4) -- (1.8,1.8);
  \draw[black!40,line width=0.4pt] (1.8,0.9) -- (2.75,1.5);
  \fill[white,opacity=0.75] (0,0) rectangle (3.6,1.8);
  \fill[acc!16] (0.9,0.9) rectangle (1.8,1.8);
  \foreach \i in {0,1,2,3,4} \draw[black!50,line width=0.4pt] ({0.9*\i},0) -- ({0.9*\i},1.8);
  \foreach \j in {0,1,2} \draw[black!50,line width=0.4pt] (0,{0.9*\j}) -- (3.6,{0.9*\j});
  \draw[black,line width=1.0pt] (1.8,0) -- (1.8,1.8);
  \foreach \i in {0,1,2,3,4} \foreach \j in {0,1,2} \fill[black!55] ({0.9*\i},{0.9*\j}) circle (1.3pt);
  \node[free] (f) at (1.3,1.38) {};
  \draw[mv] ($(f)+(0.12,0.08)$) to[bend left=30] ($(f)+(0.42,0.26)$);
  \draw[mv] ($(f)+(-0.10,-0.10)$) to[bend left=30] ($(f)+(-0.34,-0.36)$);
  \node[text=acc,anchor=south] at (1.25,1.86) {carries $x(t)$};
  \node[parked] (p1) at (0,0) {};
  \node[parked] (p2) at (3.6,0.9) {};
  \node[anchor=north,text=black!70] at (0.15,-0.08) {parked: $s(v)$};
  \node[anchor=west,text=black!70] at (3.68,0.9) {$s(v')$};
  \node[align=left,anchor=north west] at (-0.3,-0.55) {one point roams and carries the class $x$;\\ the $n-1$ parked points carry a global section $s$};
\end{scope}
\begin{scope}[shift={(7.6,0)}]
  \node[font=\footnotesize\bfseries,anchor=west] at (-0.3,2.95) {(b) degree budget, $\Delta=16$};
  \def\uu{0.36}
  \foreach \row/\kap/\lab/\rate/\col in {0/2/{n=1}/{0.75}/acc,1/3/{n=2}/{0.63}/acc,2/5/{n=4}/{0.38}/acc,3/9/{n=4}/{<0}/acc2} {
    \draw[black!45,line width=0.4pt,fill=black!4] (0,{2.1-0.72*\row}) rectangle ({16*\uu},{2.5-0.72*\row});
    \fill[\col!55] (0,{2.1-0.72*\row}) rectangle ({\kap*\uu},{2.5-0.72*\row});
    \draw[black!45,line width=0.4pt] (0,{2.1-0.72*\row}) rectangle ({16*\uu},{2.5-0.72*\row});
    \node[anchor=east] at (-0.1,{2.3-0.72*\row}) {$\lab$};
    \node[anchor=west] at ({16*\uu+0.1},{2.3-0.72*\row}) {$\rate$};
  }
  \draw[black,dashed,line width=0.6pt] ({8*\uu},2.62) -- ({8*\uu},-0.2);
  \node[anchor=north] at ({8*\uu},-0.2) {$\Delta/2$};
  \node[anchor=north] at (0,-0.2) {$0$};
  \node[anchor=north] at ({16*\uu},-0.2) {$\Delta$};
  \node[anchor=south west,inner sep=1pt] at ({16*\uu+0.02},2.56) {$1-2\kappa_n/\Delta$};
  \draw[decorate,decoration={brace,amplitude=3pt,mirror},line width=0.4pt] (-1.15,2.5) -- (-1.15,0.66);
  \node[anchor=east] at (-1.3,1.58) {$k_0=2$};
  \node[anchor=east] at (-1.3,0.14) {$k_0=3$};
  \node[align=left,anchor=north west] at (-0.3,-0.55) {filled: $\kappa_n=n(k_0-1)+1$, the dimension of the $n$-th Schur power;\\ right: designed rate of the Pontryagin cycles on the graph};
\end{scope}
\end{tikzpicture}
\caption{The symmetric power of a sheaf complex and the degree budget. (a) A patch of a two-dimensional sheaf complex $L$, with an edge line (thick) that lies in three sheets. A point of $\Sym^n(L)$ is a set of $n$ points on $L$. In the class $\sigma_s(x)$ of Eq.~\eqref{eq:sigmas} one point roams over a triangle $t$ and carries the value $x(t)$ of a two-cochain, and the other points are parked and carry the values of a global section $s$, which takes over the role of the unit of Sec.~\ref{sec:cpn}. (b) For Reed--Solomon stalk codes of dimension $k_0$ and length $\Delta$, the $n$-th Schur power has dimension $\kappa_n=n(k_0-1)+1$ (filled), over $\F_q$ and over the Galois rings. The Pontryagin cycles on a graph are the Tanner code of the duals, of designed rate $1-2\kappa_n/\Delta$, so that the gates of the $n$-th power require $\kappa_n<\Delta/2$ (dashed line). The last row violates the budget.}
\label{fig:symsheaf}
\end{figure*}
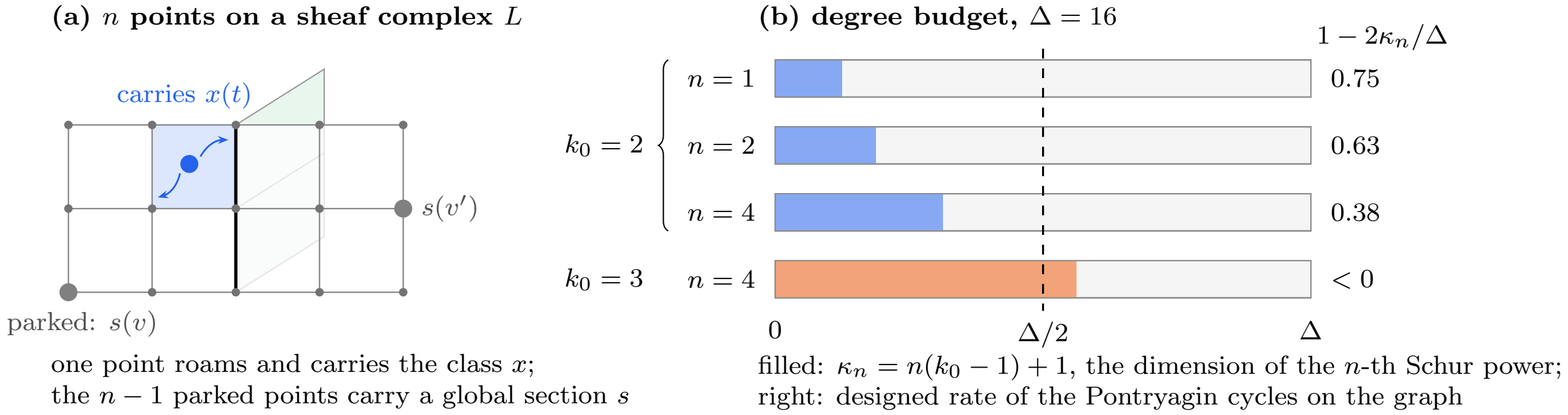

\emph{Classes: one point carries the class, the others a section.} Let $s\in H^0(L,\cF)$ be a global section and $x\in C^2(L,\cF)$. In place of Eq.~\eqref{eq:sigmalattice} we put
\begin{equation}\label{eq:sigmas}
\sigma_s(x)=\sum_{i=1}^{n}\pr_i^*x\,\cup\prod_{j\ne i}\pr_j^*s ,
\end{equation}
that is, on a two-simplex $f$ of $L^n$, the sum over the coordinates $i$ for which $\pr_if$ is a triangle of $x(\pr_if)$, tensored with the values of the section on the projections of $f$ to the other coordinates. This is an $S_n$-invariant cocycle. For the constant sheaf and the unit section $s=\mathbf 1$ it is the cocycle $\sigma(x)$ of Sec.~\ref{sec:lattice}: the global section takes over the role of the unit, and it is what the $n-1$ parked points carry [Fig.~\ref{fig:symsheaf}(a)].

\begin{lemma}[The $\sigma$-sector]\label{lem:sigmasector}
For a non-zero section $s$, the map $x\mapsto\sigma_s(x)$ induces an injection $H^2(L,\cF)\to H^2(\Sym^nL,\cF)$. For a two-cycle $\eta'\in Z_2(L,\cF)$ and a functional $\varepsilon$ on one vertex stalk with $\langle s,\varepsilon\rangle=1$, the chain $\zeta(\eta')$ of $\Sym^n(L)$ in which one point runs over $\eta'$ and the other $n-1$ points are parked at that vertex with the functional $\varepsilon$ is a two-cycle, and
\begin{equation}\label{eq:zetapair}
\big\langle\sigma_s(x),\zeta(\eta')\big\rangle=\langle x,\eta'\rangle .
\end{equation}
\end{lemma}
\begin{proof}
If $\pr_ig$ is a triangle for a three-simplex $g$ of $L^n$, exactly two consecutive faces of $g$ have this projection, and their contributions to $d\sigma_s(x)$ cancel, because the values of a section on the two faces agree. In Eq.~\eqref{eq:zetapair} only the roaming coordinate contributes. Injectivity follows from the duality of $H^2(L,\cF)$ and $Z_2(L,\cF)$.
\end{proof}
The image is the \emph{$\sigma$-sector} of $\cQ_n(L,\cF)$: $\dim H^2(L,\cF)$ logical qudits, with the logical $\Xb$ operators $\sigma_s(x)$ and the logical $\Zb$ operators on the chains $\zeta(\eta')$. As in Ref.~\cite{GTZ2026}, we use the code as a subsystem code: the remaining logical qudits are kept in $\ket0$, and the distances $d_Z$ and $d_X$ below are those of the $\sigma$-sector, the minimum weights of a two-cycle that pairs non-trivially with some $\sigma_s(x)$ and of a two-cocycle that pairs non-trivially with some $\zeta(\eta')$.

\emph{Cycles.} The integration chains are those of Secs.~\ref{sec:lattice} and \ref{sec:bouquet}. A symmetric function $c$ on $T(L)^n$ with values in $\cW_{k+1}$ defines the invariant chain $\mu_c(\mathbf t,s)=\sgn(s)\,c(\mathbf t)$, one simplex taken from every orbit. For a two-chain $\eta$ of $L$, $\Sym^n\eta=\mu_{\eta^{\otimes n}}$; for two-chains $\eta_1,\dots,\eta_r$ and an occupancy vector $\alpha$ with $\sum_j\alpha_j=n$, the polarized chain $\gamma_\alpha(\eta_1,\dots,\eta_r)$ is $\mu_c$ for the sum $c$ of the tensors $\eta_{w_1}\otimes\dots\otimes\eta_{w_n}$ over the $n!/\prod_j\alpha_j!$ words $w$ with $\alpha_j$ letters $j$. These are the cycles $\Gamma_\alpha$ of Sec.~\ref{sec:bouquet}.

\begin{lemma}\label{lem:muc}
Let $n=2^k$ and let $\tilde\cF$ be a lift of $\cF$ to $\cW_{k+1}$. If $\eta_1,\dots,\eta_r$ are two-cycles of the Schur power $\tilde\cF^{[n]}$ on $L$, over $\cW_{k+1}$, then every chain $\mu_c$ with $c$ a symmetric tensor in them, in particular every $\gamma_\alpha(\eta_1,\dots,\eta_r)$, is a Pontryagin cycle of level $k$ on $\Sym^n(L)$.
\end{lemma}
\begin{proof}
On $L^n$ the chain is a combination of products of cycles, the $n$-th Schur power of $\cF^{\bx n}$ is $(\cF^{[n]})^{\bx n}$, and the boundary of a product chain satisfies the Leibniz rule; the walls of $\Sym^n(L)$ have the same stars as those of $L^n$.
\end{proof}
The generalized multiplication property is thereby reduced to the two-dimensional complex, and for $L=G_1\times G_2$, by Eq.~\eqref{eq:kunnethL}, to the two graphs: $\eta=z\otimes z'$ with one-cycles $z$, $z'$ whose restriction to the edges at every vertex is orthogonal to the $n$-th Schur power of the stalk code, over $\cW_{k+1}$.

\begin{theorem}[Closed form]\label{thm:closed}
Let $n=2^k$, let $\tilde\cF$ be a lift of $\cF$ to $\cW_{k+1}$ on $L$, $\tilde s\in C^0(L,\tilde\cF)$ a lift of a section $s$, and $\tilde x\in C^2(L,\tilde\cF)$ a lift of $x$. For every symmetric function $c$ on $T(L)^n$ with values in $\cW_{k+1}$,
\begin{equation}\label{eq:closedsheaf}
\big\langle\fP_k\big(\sigma_{\tilde s}(\tilde x)\big),\mu_c\big\rangle=\sum_{\mathbf t\in T(L)^n}c(\mathbf t)\prod_{i=1}^{n}\tau\big(y(t_i)\big),
\end{equation}
where $y(t)=x(t)\,s(t)^{n-1}\in\F_q$, with $s(t)$ the value of the section on the triangle $t$. In particular
\begin{equation}\label{eq:closedpower}
\big\langle\fP_k\big(\sigma_s(x)\big),\Sym^n\eta\big\rangle=\big\langle\tau(x\,s^{n-1}),\eta\big\rangle^{\,n}\quad\text{in }\cW_{k+1} .
\end{equation}
The same holds on every quotient of $L^n$ by a group that acts freely on the simplices of dimension $2n$ and $2n-1$ and maps product cells to product cells, for the invariant chains of the form $\mu_c$.
\end{theorem}
\begin{proof}
Let $T=(\mathbf t,s)$ be a top simplex with the vertices $w^0<\dots<w^{2n}$; every point makes two moves, along the two edges of its triangle $t_i$, and $s$ is the order of the $2n$ moves.

\emph{Exact sections.} Assume first that $d\tilde s=0$. Then $\sigma_{\tilde s}(\tilde x)$ is closed, the Pontryagin power of its view on $T$ is the $n$-fold cup power, and its value on $T$ is the product over $j=1,\dots,n$ of the values on the two-faces $f_j=(w^{2j-2},w^{2j-1},w^{2j})$. By Eq.~\eqref{eq:sigmas} the value on $f_j$ is zero unless one point $i$ makes both of its moves at the steps $2j-1$ and $2j$, and then it is $\tilde x(t_i)\prod_{l\ne i}\tilde s(t_l)$, with $\tilde s(t)$ the value of the section on the triangle $t$. So the product vanishes unless $T$ is of block type, where it equals $\prod_i\tilde x(t_i)\tilde s(t_i)^{n-1}$; the orbits of the block-type simplices correspond to the ordered tuples $\mathbf t$, and their shuffles are even. This is the argument of Proposition~\ref{prop:lattice}.

\emph{General lifts.} Now let $\tilde s$ be a section modulo $2$ only. For a vertex $v$ of a triangle $t$ let $\tilde s(v)(t)\in\cW_{k+1}$ be the view of $\tilde s(v)$ in $t$; for the three vertices of $t$ these scalars agree modulo $2$. Fix $T$ and consider the prism $T\times[0,1]$, triangulated as a product. Let $\iota_i$ be the two-cocycle of the prism that is pulled back from the indicator of $t_i$ under the $i$-th projection, and $\Phi_i$ the zero-cochain with the value $\prod_{l\ne i}\tilde s(\pr_lw)(t_l)$ at a vertex $w$ of the end $T\times\{1\}$ and the constant value $\prod_{l\ne i}\tilde s(v_0(t_l))(t_l)$ on the end $T\times\{0\}$, where $v_0(t)$ is the first vertex of $t$. Put
\begin{equation*}
\hat A=\sum_{i=1}^nA_i,\qquad A_i=\tilde x(t_i)\,\iota_i\cup\Phi_i .
\end{equation*}
Then $d\hat A\equiv0$ modulo $2$, since $\Phi_i$ is constant modulo $2$; at the end $T\times\{1\}$, $\hat A$ is the view of $\sigma_{\tilde s}(\tilde x)$ on $T$; and at the end $T\times\{0\}$ it is an exact cocycle $\hat a^\flat$ of the kind treated in the first step, with $(\hat a^\flat)^n(T)=\prod_i\tilde y(t_i)$ for block type and $0$ otherwise, where $\tilde y(t)=\tilde x(t)\,\tilde s(v_0(t))(t)^{n-1}$. As in the proof of Theorem~\ref{thm:sheafpont}, $d\,\fP_k(\hat A)\equiv0$ modulo $2^{k+1}$ on every simplex of dimension $2n+1$ of the prism, and summing over these simplices gives
\begin{align*}
&\fP_k(\hat A)(T\times\{1\})-(\hat a^\flat)^n(T)\\
&\qquad=\pm\sum_{r=0}^{2n}(-1)^r\big\langle\fP_k(\hat A),\partial_rT\times[0,1]\big\rangle .
\end{align*}
Multiply by $\mu_c(T)$ and sum over $T$. If the facet $\partial_rT$ merges two moves of different points, it is a facet of exactly one other top simplex $T'=(\mathbf t,s')$, in which these two moves are exchanged; then $\mu_c(T')=-\mu_c(T)$, the incidence signs agree, and the cochains $\hat A$ of $T$ and $T'$ agree on the prism over the common facet, so the two terms cancel. On every other facet, $r=0$, $r=2n$, or two merged moves of one point, some point $j$ is confined to an edge of $t_j$, so $A_j=0$ on $\partial_rT\times[0,1]$. We claim that $\fP_k(\hat A)$ then vanishes on every $2n$-simplex of that prism. Expand $\fP_k(\hat A)$ multilinearly in the $A_i$: every term is a product of $n$ values of cochains $A_i$ or $dA_i=\pm\tilde x(t_i)\,\iota_i\cup d\Phi_i$ on faces of the simplex. Such a value is non-zero only if the point $i$ makes both of its moves inside that face. In a cup product the two factors are evaluated on faces that share one vertex, and in a cup-1 product the second factor is evaluated on a face that the first one crosses in a single interval; by induction over the expression, two factors with the same index $i$ cannot both be non-zero. Since only $n-1$ indices are available, every term vanishes. This proves Eq.~\eqref{eq:closedsheaf} with $\tilde y$ in place of $\tau(y)$.

\emph{Dependence on $y$ only.} Replace $\tilde y$ by $\tilde y+2\tilde y'$. By the symmetry of $c$ the terms with $j\ge1$ factors $2\tilde y'$ are $2^j\binom{2^k}{j}$ times a common sum, and $2^j\binom{2^k}{j}$ is divisible by $2^{j+k-v_2(j)}$, hence by $2^{k+1}$. So the result depends only on $y=\tilde y\bmod2=x\,s^{n-1}$ and may be evaluated at the Teichm\"uller lift.

\emph{Quotients.} On a quotient the computation is made upstairs with an invariant chain. The group acts freely on the simplices of dimension $2n$ and $2n-1$, so a facet that merges two moves of different points is again shared by exactly two top simplices, and nothing else was used.
\end{proof}
Equation~\eqref{eq:closedsheaf} is an identity for every symmetric $c$; the cycle condition of Lemma~\ref{lem:muc} is what makes the left-hand side a function of the class. It is the sheaf version of Eq.~\eqref{eq:general}: the pairing on $\Sym^n(L)$ is the $n$-th power of a pairing on $L$, now with values in the Galois ring.

\emph{Gates.} Let $\eta_i\in Z_2(L,\tilde\cF^{[n]})$, $i\in\cI\subseteq T(L)$, be cycles over $\cW_{k+1}$ that are normalized on the triangles of $\cI$, $\eta_i(i')\,s(i')^{n-1}=\delta_{ii'}$, and let $x=\sum_{i\in\cI}y_i\mathbf 1_i$ with $y_i\in\F_q$. By Theorem~\ref{thm:closed},
\begin{align}\label{eq:gatetable}
&\Big\langle\fP_k\big(\sigma_s(x)\big),\gamma_\alpha(\eta_{i_1},\dots,\eta_{i_r})\Big\rangle\nonumber\\
&\qquad=\mult{n}{\alpha_1,\dots,\alpha_r}\prod_{j=1}^{r}\tau(y_{i_j})^{\alpha_j} .
\end{align}
The classes $[\sigma_s(\mathbf 1_i)]$, $i\in\cI$, are linearly independent, and by Theorem~\ref{thm:sheafpont} the constant-depth circuit $U^\gamma_{\gamma_\alpha}$ multiplies the logical state of the qudits $y_i$ by the phase $\exp\big(\tfrac{2\pi i}{2^{k+1}}\Tr[\gamma\,\cdot\,]\big)$ of the right-hand side. These are the multinomial coefficients of Eq.~\eqref{eq:multinomial}. For bits $y_i=b_i\in\F_2$, where $\tau(b)=b$, and $\Tr\gamma=1$, one obtains the gates of Proposition~\ref{prop:alpha} and Table~\ref{tab:four} on any chosen logical qudits of $\cI$: the logical qudits take the place of the spheres of the bouquet in Fig.~\ref{fig:register}, and the cycles $\eta_i$ that of their fundamental cycles.

\subsection{Reed--Solomon local codes}
\label{sec:rscodes}

\emph{The sheaf.} Let $G$ be a $\Delta$-regular bipartite graph with injective labelings $\ell_v:E(v)\to\F_q$ of the edges at every vertex, $\Delta\le q$, and let $k_0<\Delta$. The Reed--Solomon sheaf $\cR_{k_0}$ on $G$ has the stalk codes
\begin{equation}\label{eq:rsstalk}
\sC_v=\RS(S_v,k_0)=\big\{\big(f(\ell_v(e))\big)_{e\in E(v)}:\ \deg f<k_0\big\},
\end{equation}
with $S_v=\ell_v(E(v))$: the stalk at $v$ is the space of polynomials of degree less than $k_0$, and the co-restriction to an edge is the evaluation at its label. The constants are global sections, so the unit $\mathbf 1$ exists. The lift $\tilde\cR_{k_0}$ to $\cW_j$ consists of the polynomials over $\cW_j$, evaluated at the Teichm\"uller points $\tau(\ell_v(e))$; the unit lifts exactly.

\begin{lemma}[Reed--Solomon codes over Galois rings]\label{lem:grs}
Let $S\subseteq\F_q$ with $|S|=\Delta$ and $\mathsf T=\tau(S)\subseteq\cW_j$.
\textup{(i)} $\RS(\mathsf T,k)$ is a free direct summand of $\cW_j^{\Delta}$ of rank $k$ that lifts $\RS(S,k)$.
\textup{(ii)} $\RS(\mathsf T,k)*\RS(\mathsf T,k')=\RS(\mathsf T,k+k'-1)$ if $k+k'-1\le\Delta$.
\textup{(iii)} $\RS(\mathsf T,k)^\perp=w\odot\RS(\mathsf T,\Delta-k)$, the code $\RS(\mathsf T,\Delta-k)$ rescaled coordinatewise by $w(x)=\prod_{x'\in\mathsf T\setminus\{x\}}(x-x')^{-1}$.
\end{lemma}
\begin{proof}
The differences of distinct Teichm\"uller points are units. Hence Vandermonde determinants are units and Lagrange interpolation holds over $\cW_j$, which gives (i) and (iii) as over a field; (ii) holds because products of monomials span.
\end{proof}

\emph{The degree budget.} By Lemma~\ref{lem:grs}(ii) the Schur powers of the Reed--Solomon sheaf are Reed--Solomon sheaves,
\begin{equation}\label{eq:kappa}
\tilde\cR_{k_0}^{[n]}=\tilde\cR_{\kappa_n},\qquad\kappa_n=n(k_0-1)+1\le\Delta,
\end{equation}
over $\cW_j$ for every $j$: the generalized multiplication property modulo $2^{k+1}$ costs no more than modulo $2$. By Eq.~\eqref{eq:tanner} and Lemma~\ref{lem:grs}(iii), the one-cycles of the Schur power on the graph are a Tanner code of generalized Reed--Solomon codes,
\begin{equation}\label{eq:Zn}
Z_1\big(G,\tilde\cR_{k_0}^{[n]}\big)=\cT\big(G,\{w_v\odot\RS(\mathsf T_v,\Delta-\kappa_n)\}\big),
\end{equation}
of designed dimension $|E|-|V|\kappa_n=|E|(1-2\kappa_n/\Delta)$. A positive rate of Pontryagin cycles therefore requires
\begin{equation}\label{eq:budget}
\kappa_n=n(k_0-1)+1<\Delta/2,
\end{equation}
i.e., a local rate $k_0/\Delta$ below $1/(2n)$ up to $O(1/\Delta)$: below $1/4$ for the Pontryagin square and below $1/8$ for the fourth power [Fig.~\ref{fig:symsheaf}(b)]. This is the single-block form of the tension between rate and multiplication noted in Refs.~\cite{GTZ2026,ZTKH2026}. The logical qudits are less constrained: by Eq.~\eqref{eq:euler}, $\dim H^1(G,\cR_{k_0})\ge|E|(1-2k_0/\Delta)$.

\emph{Lifting the cycles.} A cycle modulo $2$ need not lift to a cycle modulo $2^{k+1}$. For the constant sheaf this is the difference between a complex and an orientable one (Sec.~\ref{sec:Rk}). For a sheaf with a unit it is controlled by the global sections.

\begin{lemma}[Lifting]\label{lem:lift}
Let $\tilde\cG$ be a sheaf on $G$ over the ring of Witt vectors of $\F_q$, whose quotients are the rings $\cW_j$, such that the constants are sections, and let $\cG$ be its reduction modulo $2$. If $H^0(G,\cG)$ consists of the constants only, then for every $j$ the cycles $Z_1(G,\tilde\cG\otimes\cW_j)$ form a free module of rank $|E|-\sum_v\dim\cG_v+1$ that reduces onto $Z_1(G,\cG)$. In particular every information set of the code $Z_1(G,\cG)$ carries a normalized basis of cycles over $\cW_j$.
\end{lemma}
\begin{proof}
Over the discrete valuation ring of Witt vectors the coboundary $d^0$ has a Smith normal form with diagonal entries $2^{a_i}$ and zeros. The kernel of its reduction has dimension $\#\{i:a_i>0\}+\#\{\text{zeros}\}$, which is $1$ by assumption, and there is at least one zero because the unit is an exact section. Hence all $a_i=0$, and the transposed map $\partial_1$ has the same form.
\end{proof}

We apply the lemma to $\tilde\cG=\tilde\cR_{\kappa_n}$, under the following condition on the labelings.

\smallskip
\noindent\emph{Condition $(\mathrm U_n)$.} $H^0(G,\cR_{k_0}^{[n]})$ consists of the constants: the only codewords of the Tanner code with the local codes $\RS(S_v,\kappa_n)$ are the constant words.
\smallskip

\noindent It implies $(\mathrm U_j)$ for $j\le n$ and, by Eq.~\eqref{eq:euler}, the budget $\kappa_n\le\Delta/2+1/|V|$. It is a condition on the labelings and not a consequence of expansion alone. It fails by design for the structured labelings of Refs.~\cite{GTZ2026,TZ2026}, whose Tanner codes have many codewords; there the cycles lift because the codes are free by construction, and the additional sections are the starting point of Sec.~\ref{sec:bal}. For random labelings over a sufficiently large field it holds.

\begin{lemma}[Random labelings]\label{lem:Un}
Let $G$ be a $\Delta$-regular bipartite graph with vertex set $V$ and normalized second singular value at most $\lambda$, and let $2\le\kappa<\Delta/2$ be such that
\begin{align}\label{eq:Uparams}
\beta&=1-2\lambda-\frac{\kappa}{\Delta}>0,\qquad\beta_*=\frac{\beta}{1+\beta},\nonumber\\
\beta_*&\Big(\frac\Delta2-\kappa+1\Big)>1 .
\end{align}
Let $q\ge2\Delta$ be a power of two with
\begin{equation}\label{eq:Ufield}
q^{\,\beta_*(\Delta/2-\kappa+1)-1}\ \ge\ 4\,(2\kappa)^{\beta_*\Delta},
\end{equation}
and let the labelings $\ell_v:E(v)\to\F_q$, $v\in V$, be independent and uniformly distributed among the injective maps. Then, with probability at least $1-2^{-|V|}$, the only codewords of the Tanner code with the local codes $\RS(S_v,\kappa)$ are the constant words. In particular this holds if $\lambda\le1/8$, $\kappa\le\Delta/2-\Delta/j$ for an integer $j$ with $2\le j\le\Delta/10$, and $q\ge4\Delta^{2j}$.
\end{lemma}
\begin{proof}
Let $E$ be the set of edges, $\theta=(\kappa-1)/\Delta$, and let $e(A,B)$ denote the number of edges between two disjoint sets of vertices. For a word $c\in\F_q^E$ let $U(c)$ be the set of the vertices $v$ at which $c$ is not constant on $E(v)$, let $W(c)=V\setminus U(c)$, and let $a_w$ be the value of $c$ on $E(w)$ for $w\in W(c)$. These notions do not involve the labelings.

\emph{Step 1: codewords are admissible.} Call a word $c$ \emph{admissible} if at every vertex $v\in U(c)$ every element of $\F_q$ occurs at most $\kappa-1$ times among the values of $c$ on $E(v)$. A codeword is admissible, whatever the labelings are: at $v\in U(c)$ it is $(f(\ell_v(e)))_{e\in E(v)}$ for a non-constant polynomial $f$ of degree less than $\kappa$, which takes every value at most $\kappa-1$ times, and $\ell_v$ is injective.

\emph{Step 2: an admissible word is constant, or it is not constant at many vertices.} Let $S\subseteq V$ have $s_1$ and $s_2$ vertices on the two sides. By the expander mixing lemma for a bipartite graph with $|V|/2$ vertices on each side, the number of edges inside $S$ is at most $2\Delta s_1s_2/|V|+\lambda\Delta\sqrt{s_1s_2}\le\Delta|S|^2/(2|V|)+\lambda\Delta|S|/2$, and therefore
\begin{equation}\label{eq:edgeexp}
e(S,V\setminus S)\ \ge\ \Delta|S|\Big(1-\lambda-\frac{|S|}{|V|}\Big).
\end{equation}
In particular $G$ is connected, since $\lambda<1/2$. Let $c$ be admissible and not constant, $U=U(c)$ and $W=W(c)$. Then $U\ne\emptyset$, because a word that is constant at every vertex of a connected graph is constant. For $a\in\F_q$ let $W_a=\{w\in W:a_w=a\}$. An edge between two vertices of $W$ carries the value of both, so there is no edge between $W_a$ and $W_b$ for $a\ne b$. An edge between a vertex $u\in U$ and $W_a$ carries the value $a$, so $u$ has at most $\kappa-1$ such edges. Hence
\begin{equation*}
e(W_a,V\setminus W_a)=e(W_a,U)\le(\kappa-1)|U|=\theta\Delta|U| .
\end{equation*}
Apply Eq.~\eqref{eq:edgeexp} to $S=V\setminus W_a$, which contains $U$ and is therefore not empty: $\Delta|S|(1-\lambda-|S|/|V|)\le\theta\Delta|U|\le\theta\Delta|S|$, so that $|S|\ge(1-\lambda-\theta)|V|$ and $|W_a|\le(\lambda+\theta)|V|$. Now apply it to $S=W_a$: $e(W_a,U)\ge\Delta|W_a|(1-2\lambda-\theta)\ge\beta\Delta|W_a|$. The sum over $a$ gives $\beta\Delta|W|\le e(W,U)\le\Delta|U|$, and with $|W|=|V|-|U|$,
\begin{equation}\label{eq:Ularge}
|U(c)|\ \ge\ \beta_*|V| .
\end{equation}

\emph{Step 3: one vertex.} Fix a word $c$ and a vertex $v\in U(c)$. If the restriction of $c$ to $E(v)$ lies in $\RS(S_v,\kappa)$, there is a non-constant polynomial $f$ of degree less than $\kappa$ with $\ell_v(e)\in f^{-1}(c(e))$ for all $e\in E(v)$. There are fewer than $q^\kappa$ polynomials and, for each of them, at most $(\kappa-1)^\Delta$ maps $\ell_v$ with this property, out of $q(q-1)\cdots(q-\Delta+1)\ge(q/2)^\Delta$ injective maps. The probability of this event is therefore at most
\begin{equation}\label{eq:Upv}
p=(2\kappa)^\Delta q^{\,\kappa-\Delta} .
\end{equation}

\emph{Step 4: the first moment.} The labelings at different vertices are independent, so a word $c$ is a codeword with probability at most $p^{|U(c)|}$; and by Steps~1 and~2 this probability is zero unless $c$ is constant or $|U(c)|\ge\beta_*|V|$. A word with $U(c)=U$ is determined by its values on the edges with both ends in $U$, of which there are at most $\Delta|U|/2$, and by the values $a_w$, $w\notin U$, so there are at most $q^{\Delta|U|/2+|V|-|U|}$ such words. With $x=q^{\Delta/2-1}p=(2\kappa)^\Delta q^{-(\Delta/2-\kappa+1)}$, the expected number of codewords that are not constant is at most
\begin{equation*}
\sum_{U:\,|U|\ge\beta_*|V|}q^{|V|}\,x^{|U|}\ \le\ \big(2q\,x^{\beta_*}\big)^{|V|} ,
\end{equation*}
because there are at most $2^{|V|}$ sets $U$ and $x\le1$. By Eq.~\eqref{eq:Ufield}, $2q\,x^{\beta_*}=2(2\kappa)^{\beta_*\Delta}q^{\,1-\beta_*(\Delta/2-\kappa+1)}\le1/2$, which also shows $x\le1$. The expected number is thus at most $2^{-|V|}$, and by Markov's inequality so is the probability that a non-constant codeword exists.

\emph{The last statement.} If $\lambda\le1/8$, then $\beta>1-\tfrac14-\tfrac12=\tfrac14$ and $\beta_*>\tfrac15$. With $\Delta/2-\kappa\ge\Delta/j$ and $\Delta\ge10j$ this gives $\beta_*\Delta/j\ge2$, so the exponent on the left of Eq.~\eqref{eq:Ufield} is at least $\beta_*\Delta/j-1\ge\beta_*\Delta/(2j)\ge1$; this is the third condition of Eq.~\eqref{eq:Uparams}. For $q\ge4\Delta^{2j}$ the left-hand side is then at least $(4\Delta^{2j})^{\beta_*\Delta/(2j)}\ge4\Delta^{\beta_*\Delta}\ge4(2\kappa)^{\beta_*\Delta}$.
\end{proof}

Applied with $\kappa=\kappa_n$ to the two graphs, Lemma~\ref{lem:Un} provides labelings that satisfy $(\mathrm U_n)$. The margin $\Delta/2-\kappa_n>1/\beta$ of Eq.~\eqref{eq:Uparams} and the size of the field are what the first-moment argument needs, and we expect $(\mathrm U_n)$ under the budget \eqref{eq:budget} alone. In exact computations on random $\Delta$-regular bipartite graphs with $16$ to $32$ vertices, $\Delta\in\{8,12\}$, and $8\le q\le32$, random labelings satisfied it in all $96$ trials, including cases with $\kappa=\Delta/2$ and with $q=\Delta$. For comparison, the labeling of the complete bipartite graph $K_{8,8}$ by the opposite vertex, for which the Tanner code is a tensor code, has $\kappa^2=9$ independent sections for $\kappa=3$.

\emph{An example, and a check.} The smallest example is the graph with two vertices and $\Delta=4$ edges, labeled at both vertices by the four elements of $\F_4$, with $k_0=2$ and $n=2$. Over $\cW_2=\GR(4,2)$ the Teichm\"uller points are $0,1,\xi,\xi^2$, and $\sum_{x}x^j=0$ for $j=0,1,2$ but not for $j=3$: the fundamental class $\mathbf 1$ is orthogonal to $\RS_3=\RS_2^{*2}$ and is a Pontryagin cycle of level one, the case $\mu=\mathbf 1$ of Sec.~\ref{sec:mult}. (In general, for $S_v=\F_q$ and $2^{k+1}\mid q$ one has $w\equiv-1$, and the fundamental class of the graph is a Pontryagin cycle as soon as $\kappa_n\le q-1$.)
With these stalk codes we evaluated the Pontryagin square in exact arithmetic over $\GR(4,2)$, with random gauge transformations and random lifts: on the product of four copies of the graph, which has $6144$ four-simplices, the functional \eqref{eq:Qmu} of the fundamental class is constant on classes, as Theorem~\ref{thm:sheafpont} states, whereas for the chain built from $z(x)=x$, which is a cycle of $\cR_2$ but not of $\cR_2^{[2]}$, it changes under every random gauge transformation that we tried; and on $\Sym^2(G\times G)$ it equals $\langle x\,s,\eta\rangle^2$ for random $x$ and random sections $s$ with inexact lifts, as Theorem~\ref{thm:closed} states.

\subsection{The codes and their gates: \texorpdfstring{$T$}{T} and \texorpdfstring{$CS$}{CS}}
\label{sec:TCS}

\begin{theorem}[Symmetric powers of Reed--Solomon products]\label{thm:rs}
Let $n=2^k$ and $q=2^u$. Let $G_1$, $G_2$ be $\Delta$-regular bipartite graphs with $E$ edges each and normalized second singular value at most $\lambda$, with Reed--Solomon sheaves $\cR_{k_0}$ that satisfy $(\mathrm U_n)$ and the budget $\kappa_n<\Delta/2$. Let $L=G_1\times G_2$ and $\cF=\cR_{k_0}\bx\cR_{k_0}$. The code $\cQ_n(L,\cF)$ on $\Sym^n(L)$ has
\begin{enumerate}
\item[\textup{(a)}] $N=\Theta(E^{2n})$ qudits over $\F_q$, given by Eq.~\eqref{eq:Ncount} with $c_j=E^2(2k_0/\Delta+j)^2$; every stabilizer generator acts on a number of qudits, and every qudit lies in a number of generators, that is bounded in terms of $n$ and $\Delta$;
\item[\textup{(b)}] a $\sigma$-sector of $\big(E(1-2k_0/\Delta)+1\big)^2$ logical qudits with distances (write $[r]_+=\max\{r,0\}$ and $\delta^\perp=(k_0+1)/\Delta$)
\begin{align*}
\tfrac2n\big(\delta^\perp[\delta^\perp-\lambda]_+E\big)^2&\le d_Z\le 2E^2,\\
\binom{(2E/\Delta)^2+n-2}{n-1}&\le d_X\le(9E^2)^{n-1};
\end{align*}
\item[\textup{(c)}] among them $g=\big(E(1-2\kappa_n/\Delta)+1\big)^2$ logical qudits $y_i$, $i\in\cI$, on which the constant-depth circuits $U^\gamma_{\gamma_\alpha}$ act by Eq.~\eqref{eq:gatetable}; in particular each of them has its own gate $\exp\big(\tfrac{2\pi i}{2^{k+1}}\Tr[\gamma\,\tau(y_i)^n]\big)$.
\end{enumerate}
Thus, for fixed $n$, $\Delta$, and $k_0$, $\cQ_n(L,\cF)$ is a quantum LDPC code with $\Theta(N^{1/n})$ logical qudits in the $\sigma$-sector, $d_X=\Theta(N^{1-1/n})$, and $\Theta(N^{1/n})$ individually addressable gates of the $n$-th Pontryagin power. If in addition $\lambda<\delta^\perp$, with $\lambda$ fixed along the family, then $d_Z=\Theta(N^{1/n})$. Labelings that satisfy $(\mathrm U_n)$ exist by Lemma~\ref{lem:Un}, for instance if $\lambda\le1/8$, $\kappa_n\le\Delta/4$, $\Delta\ge40$, and $q\ge4\Delta^{8}$. The condition $(\mathrm U_n)$ is used for (c) and, through $(\mathrm U_1)$, for the number of logical qudits in (b) and for the lower bound on $d_X$; the bounds on $d_Z$ and the upper bound on $d_X$ hold without it.
\end{theorem}
\begin{proof}
The chains of $\Sym^n(L)$ with coefficients in the dual sheaf are the duals of the invariant cochains, i.e., the coinvariants of the chains of $L^n$; the weight $|\cdot|$ of a chain or cochain is the number of two-cells of $\Sym^n(L)$, the $S_n$-orbits of two-simplices of $L^n$, on which it is non-zero.

\emph{(a) The number of qudits.} For $j\ge0$ let $M_j$ be the space of $\cF$-valued functions on the sequences $v^0\le\dots\le v^j$ of vertices of $L$ that span a simplex, degenerate sequences included; $\dim M_j=c_j$. The cochains $C^i(L,\cF)$ are the functions on the strictly increasing sequences, and a sequence of length $j+1$ is a strictly increasing sequence of some length $i+1$ together with a surjection $\{0,\dots,j\}\to\{0,\dots,i\}$ that preserves the order, of which there are $\binom ji$. Hence $\dim M_j=\sum_i\binom ji\dim C^i$ and, by inversion, $\dim C^2=\sum_{j=0}^2(-1)^j\binom2j\dim M_j$. A sequence in $L^n$ is an $n$-tuple of sequences in $L$ and its stalk is the tensor product, so the corresponding spaces for $(L^n,\cF^{\bx n})$ are $M_j^{\otimes n}$, on which $S_n$ permutes the factors; the decomposition by surjections is equivariant. The symmetric tensors in the $n$-th tensor power of a space of dimension $c$ have dimension $\binom{c+n-1}{n}$. This proves Eq.~\eqref{eq:Ncount}. A sequence in a graph $G_i$ is constant at a vertex, with a stalk of dimension $k_0$, or it runs along an edge, with a scalar stalk and its jump at one of $j$ places; with $|V_i|=2E/\Delta$ this gives $c_j(G_i)=2k_0E/\Delta+jE$ and $c_j(L)=c_j(G_1)c_j(G_2)=E^2(2k_0/\Delta+j)^2$. With $a=2k_0/\Delta$,
\begin{equation*}
N=\frac{E^{2n}}{n!}\Big[(a+2)^{2n}-2(a+1)^{2n}+a^{2n}\Big]+O\big(E^{2n-2}\big),
\end{equation*}
and the bracket is positive because $x\mapsto x^{2n}$ is strictly convex. A stabilizer generator is $A(\chi)$ or $B(\vartheta)$ of Eq.~\eqref{eq:sheafstab} for a basis element of the stalk of a one-cell or of a three-cell, and it acts on the qudits of the incident two-cells. In $L^n$ a cell has at most $(3\Delta+3)^{2n}$ incident cells, since each of its $2n$ graph coordinates is a vertex, with $\Delta$ incident edges, or an edge with two ends, and can be placed at three steps; the stalks have dimension at most $k_0^{2n}$; and the quotient by $S_n$ does not increase these numbers.

\emph{(b) The $\sigma$-sector.} $(\mathrm U_n)$ implies $(\mathrm U_1)$, so $H^0(G_i,\cR_{k_0})$ is spanned by the unit, and Eq.~\eqref{eq:euler} gives $\dim H^1(G_i,\cR_{k_0})=E-|V_i|k_0+1$. By Eq.~\eqref{eq:kunnethL}, $H^2(L,\cF)$ is the tensor product of these two spaces and $H^0(L,\cF)=\F_q\mathbf 1$. Lemma~\ref{lem:sigmasector} with $s=\mathbf 1$ embeds $H^2(L,\cF)$ in $H^2(\Sym^nL,\cF)$.

\emph{The lower bound for $d_Z$.} Since $\mathbf 1$ is closed, $x\mapsto\sigma_{\mathbf 1}(x)$ of Eq.~\eqref{eq:sigmas} is a cochain map in all degrees, and its transpose $\sigma^{\mathsf T}$ is a chain map from $\Sym^n(L)$ to $L$ with coefficients in the dual sheaves. It sends the two-cell of a two-simplex $f$ of $L^n$ to the sum, over the coordinates $i$ for which $\pr_if$ is a triangle, of that triangle, with the functional contracted against the unit in the other coordinates; there are at most $n$ such coordinates, so $|\sigma^{\mathsf T}\zeta|\le n|\zeta|$. If $\langle\sigma_{\mathbf 1}(x),\zeta\rangle=\langle x,\sigma^{\mathsf T}\zeta\rangle\ne0$ for a two-cycle $\zeta$, then $\sigma^{\mathsf T}\zeta$ is a non-zero two-cycle of $L$. Now let $\eta$ be any non-zero two-cycle of $L$. The diagonal of a square $e\times e'$ has a scalar stalk and lies in the two triangles of the square only, so $\eta$ takes opposite values on them: $\eta$ is a function on $E(G_1)\times E(G_2)$, counted twice. The conditions at the edges $v\times e'$ and $e\times v'$ say that its rows and columns are one-cycles of the two graphs. So $\eta$ is a non-zero word of the tensor product of the Tanner codes $\cT(G_i,\{\sC_v^\perp\})$ of Eq.~\eqref{eq:tanner}, and it is non-zero on at least $d_1d_2$ squares, where $d_i$ is the distance of the $i$-th of them.
The dual of a Reed--Solomon code of dimension $k_0$ is a maximum-distance-separable code of distance $k_0+1=\delta^\perp\Delta$ (Lemma~\ref{lem:grs}). Let $F$ be the support of a non-zero word of $\cT(G_i,\{\sC_v^\perp\})$ and $A$, $B$ the sets of the vertices of the two sides that meet $F$. Every such vertex meets at least $\delta^\perp\Delta$ edges of $F$, so $|F|\ge\delta^\perp\Delta\sqrt{|A||B|}$, and by the expander mixing lemma for a bipartite graph with $E/\Delta$ vertices on each side, $|F|\le\Delta^2|A||B|/E+\lambda\Delta\sqrt{|A||B|}$. Hence $\sqrt{|A||B|}\ge(\delta^\perp-\lambda)E/\Delta$. Since $\sqrt{|A||B|}\ge0$, we obtain the non-negative bound $\sqrt{|A||B|}\ge[\delta^\perp-\lambda]_+E/\Delta$, and thus $d_i\ge\delta^\perp[\delta^\perp-\lambda]_+E$, the positive part of the bound of Ref.~\cite{SipserSpielman1996}. Together, $n|\zeta|\ge|\sigma^{\mathsf T}\zeta|\ge2d_1d_2$ and $d_1d_2\ge\big(\delta^\perp[\delta^\perp-\lambda]_+E\big)^2$, proving the lower bound in (b). For $\lambda\ge\delta^\perp$ the bound is vacuous.

\emph{The upper bound for $d_Z$.} A non-zero class $[x]$ has a two-cycle $\eta'$ of $L$ with $\langle x,\eta'\rangle\ne0$. The chain $\zeta(\eta')$ of Lemma~\ref{lem:sigmasector} pairs non-trivially with $\sigma_{\mathbf 1}(x)$ and has $|\eta'|\le|T(L)|=2E^2$ cells.

\emph{The lower bound for $d_X$.} For a multiset $P=\{p_1,\dots,p_{n-1}\}$ of vertices of $L$ and functionals $\varepsilon_j$ on the stalks at $p_j$ with $\langle\mathbf 1,\varepsilon_j\rangle=1$, let $\zeta_P(\eta')$ be the image in $\Sym^n(L)$ of the product chain $\eta'\times\varepsilon_1@p_1\times\dots\times\varepsilon_{n-1}@p_{n-1}$: one point runs over $\eta'$ and the others are parked at $P$. It is a two-cycle, supported on the cells $(t;P)$ with $t\in T(L)$, and these sets of cells are disjoint for different $P$. We claim that all $\zeta_P(\eta')$ are homologous. Over a field $H_0(L,\cF^\vee)$ is the dual of $H^0(L,\cF)$, which is $\F_q\mathbf 1$ by $(\mathrm U_1)$, so a zero-chain is a boundary if and only if it pairs to zero with the unit. Hence $\varepsilon@p-\varepsilon'@p'=\partial\beta$ for a one-chain $\beta$ whenever both functionals take the value $1$ on the unit, and by the Leibniz rule for product chains, replacing one parked point changes $\zeta_P(\eta')$ by the boundary of the image of $\eta'\times\beta\times\cdots$. Now let $a$ be a two-cocycle with $\langle a,\zeta(\eta')\rangle\ne0$ for some $\eta'$. Then $\langle a,\zeta_P(\eta')\rangle\ne0$ for every $P$, so $a$ is non-zero on a cell $(t;P)$ for every one of the $\binom{|V(L)|+n-2}{n-1}$ multisets $P$, and $|V(L)|=(2E/\Delta)^2$.

\emph{The upper bound for $d_X$.} Let $t$ be a triangle with $[\mathbf 1_t]\ne0$ in $H^2(L,\cF)$. The cocycle $\sigma_{\mathbf 1}(\mathbf 1_t)$ pairs non-trivially with some $\zeta(\eta')$ by Eq.~\eqref{eq:zetapair}, and it is supported on the two-cells in which one coordinate runs over $t$; the other $n-1$ coordinates are sequences of length three in $L$, of which there are $(2E/\Delta+2E)^2\le9E^2$.

\emph{(c) The gates.} By Lemma~\ref{lem:grs} the Schur power $\tilde\cR_{k_0}^{[n]}=\tilde\cR_{\kappa_n}$ is a sheaf of free Reed--Solomon codes over the Witt vectors in which the constants are sections, and its reduction has no other sections by $(\mathrm U_n)$. By Lemma~\ref{lem:lift} the codes \eqref{eq:Zn} are free over $\cW_{k+1}$ of rank $E-|V_i|\kappa_n+1=E(1-2\kappa_n/\Delta)+1$ and reduce onto the cycles modulo $2$. Let $\cI_i\subseteq E(G_i)$ be an information set of the reduction. The projection of the free code to $\cW_{k+1}^{\cI_i}$ is onto modulo $2$, hence onto by Nakayama's lemma, hence an isomorphism of free modules of equal rank: there are cycles $z_e$, $e\in\cI_i$, with $z_e(e')=\delta_{ee'}$ for $e'\in\cI_i$. For $i=(e,e')\in\cI=\cI_1\times\cI_2$ let $\eta_i=z_e\otimes z_{e'}$, with the value $z_e(f)z_{e'}(f')$ on the first triangle of the square $f\times f'$ and the opposite value on the second, and let $\mathbf 1_i$ be the indicator of the first triangle of $e\times e'$. Then $\eta_i$ is a two-cycle of $\tilde\cF^{[n]}$ with $\eta_i(i')=\delta_{ii'}$, the chains $\gamma_\alpha(\eta_{i_1},\dots,\eta_{i_r})$ are Pontryagin cycles by Lemma~\ref{lem:muc}, and for $x=\sum_iy_i\mathbf 1_i$ and $s=\mathbf 1$ one has $\langle\eta_j,\tau(y)\rangle=\tau(y_j)$ in Theorem~\ref{thm:closed}, which is Eq.~\eqref{eq:gatetable}.
The classes $[\sigma_{\mathbf 1}(\mathbf 1_i)]$, $i\in\cI$, are linearly independent: since $\RS(S_v,k_0)\subseteq\RS(S_v,\kappa_n)$, the reductions $\bar\eta_j$ are two-cycles of $\cF$ itself, $\langle\mathbf 1_i,\bar\eta_j\rangle=\delta_{ij}$, so the classes $[\mathbf 1_i]$ are independent in $H^2(L,\cF)$, and Lemma~\ref{lem:sigmasector} applies. So the $y_i$ are $|\cI|=g$ logical qudits of the $\sigma$-sector, and by Theorem~\ref{thm:sheafpont} the circuit $U^\gamma_{\gamma_\alpha}$ multiplies the code state with the class $[\sigma_{\mathbf 1}(x)]$ by the phase of Eq.~\eqref{eq:gatetable}. The case $\alpha=(n)$, $r=1$ is the last statement of (c).

\emph{The exponents.} By (a), $E^2=\Theta(N^{1/n})$. The number of logical qudits of the $\sigma$-sector and $g$ are $\Theta(E^2)$ because $2k_0\le2\kappa_n<\Delta$; the two bounds for $d_Z$ are $\Theta(E^2)$ if $\lambda<\delta^\perp$, since $\delta^\perp-\lambda$ is then a positive constant; and the two bounds for $d_X$ are $\Theta(E^{2n-2})$.
\end{proof}

For $n=2$ these are codes with $\Theta(\sqrt N)$ addressable $S$-type gates on a four-dimensional complex, the sheaf analog of $\CP^2$. For qubits the third level of the Clifford hierarchy needs the fourth power, as in Sec.~\ref{sec:Rk}.

\emph{$T$ and $CS$ on $\Sym^4(L)$.} Let $n=4$, so that $\fP_2=P\circ P$ takes values in $\cW_3=\GR(8,u)$ and $\Sym^4(L)$ is the space of four points on $L$, the sheaf analog of $\CP^4$. By restriction of scalars every logical qudit $y_i\in\F_q$ is $u$ logical qubits. We call the qubit attached to $1\in\F_q$ the \emph{principal qubit} $b_i$: $y_i=b_i$ on the subspace in which the other $u-1$ qubits of $y_i$ are in $\ket0$. On the principal qubits Eq.~\eqref{eq:gatetable} reproduces Table~\ref{tab:four}: with $\Tr\gamma=1$, the cycle $\Sym^4\eta_i=\gamma_{(4)}(\eta_i)$ gives $e^{2\pi ib_i/8}$, a logical $T$; $\gamma_{(2,2)}(\eta_i,\eta_j)$ gives $e^{2\pi i\,6b_ib_j/8}$, a logical $CS^\dagger$; and $\gamma_{(2,1,1)}(\eta_i,\eta_j,\eta_l)$ gives $(-1)^{b_ib_jb_l}$, a logical $CCZ$. Since the pairing is linear in the cycle, these can be combined freely.

\begin{theorem}[$T$, $CS$, and the diagonal third level]\label{thm:cs}
Let $\cQ_4(L,\cF)$ be the code of Theorem~\ref{thm:rs} with $n=4$, and let $b_i$, $i\in\cI$, be its $g=\Theta(N^{1/4})$ principal qubits, with all other logical qubits in $\ket0$.
\begin{enumerate}
\item[\textup{(a)}] For every function
\begin{equation*}
f(b)=\sum_ia_ib_i+2\sum_{i<j}c_{ij}b_ib_j+4\sum_{i<j<l}e_{ijl}b_ib_jb_l\pmod8
\end{equation*}
with integers $a_i$, $c_{ij}$, $e_{ijl}$ there is an integration cycle $\mu_f$ such that the circuit $U^\gamma_{\mu_f}$ with $\Tr\gamma=1$ applies the logical gate $e^{2\pi if(b)/8}$, namely
\begin{align}\label{eq:muf}
\mu_f={}&\sum_ia_i\,\gamma_{(4)}(\eta_i)+3\sum_{i<j}c_{ij}\,\gamma_{(2,2)}(\eta_i,\eta_j)\nonumber\\
&+\sum_{i<j<l}e_{ijl}\,\gamma_{(2,1,1)}(\eta_i,\eta_j,\eta_l) .
\end{align}
These are all diagonal gates of the third level of the Clifford hierarchy on the principal qubits \cite{CGK2017}: logical $T$ on any set of qubits, $CS$ on the edges of any graph, and $CCZ$ on any triples, at the same time.
\item[\textup{(b)}] The depth of $U^\gamma_{\mu_f}$ is bounded by a constant that depends on $\Delta$ only, and not on $f$.
\item[\textup{(c)}] The code has $N=\Theta(E^8)$, stabilizers of bounded weight, and $d_X=\Theta(N^{3/4})$ on the $\sigma$-sector; if $\delta^\perp-\lambda$ is bounded below by a positive constant, then $d_Z=\Theta(N^{1/4})$ on that sector.
\end{enumerate}
\end{theorem}
\begin{proof}
(a) A combination of Pontryagin cycles with coefficients in $\cW_3$ is a Pontryagin cycle, because Eq.~\eqref{eq:pcycle} is linear in $\mu$, and the functional \eqref{eq:Qmu} is linear in $\mu$. So $\mu_f$ is a Pontryagin cycle of level two, and on the class of $x=\sum_ib_i\mathbf 1_i$ Eq.~\eqref{eq:gatetable} with $\tau(b)=b$ and $b^2=b$ gives
\begin{align*}
\big\langle\fP_2(\sigma_{\mathbf 1}(x)),\mu_f\big\rangle=\sum_ia_ib_i&+3\cdot\tfrac{4!}{2!\,2!}\sum_{i<j}c_{ij}b_ib_j\\
&+\tfrac{4!}{2!}\sum_{i<j<l}e_{ijl}b_ib_jb_l ,
\end{align*}
an integer modulo $8$ in which $18\equiv2$ and $12\equiv4$: it is $f(b)$. The trace of $\cW_3$ over $\Z_8$ is $\Z_8$-linear and onto, so there is $\gamma$ with $\Tr\gamma=1$, and then $\Tr[\gamma m]=m$ for every integer $m$. By Theorem~\ref{thm:sheafpont}, $U^\gamma_{\mu_f}$ preserves the code space and multiplies the code state of the class $[\sigma_{\mathbf 1}(x)]$ by $e^{2\pi if(b)/8}$. By (c) of Theorem~\ref{thm:rs} these classes, for $b\in\F_2^{\cI}$, are the states of the principal qubits with the other logical qubits in $\ket0$. Conversely, a diagonal gate on qubits belongs to the third level of the Clifford hierarchy if and only if, up to a global phase, it is $e^{2\pi if(b)/8}$ for a function $f$ of this form \cite{CGK2017}.

(b) By Theorem~\ref{thm:sheafpont}, $U^\gamma_{\mu_f}=\prod_Tu_T$ is a product of commuting diagonal gates, one for every top simplex $T$ of $\Sym^4(L)$, where $u_T$ acts on the qudits of the $\binom93=84$ two-faces of $T$ and depends on $f$ only through the coefficient $(\mu_f)_T$. Every two-cell lies in at most $D_1$ top simplices, with $D_1$ bounded in terms of $\Delta$ as in the proof of Theorem~\ref{thm:rs}(a). The graph on the top simplices in which two of them are joined when they share a two-cell therefore has degree less than $84D_1$ and a proper coloring with $84D_1$ colors. The gates $u_T$ of one color act on disjoint sets of at most $84\,k_0^{8}$ qudits and form one layer; the number of layers is $84D_1$, whatever $f$ is.

(c) is Theorem~\ref{thm:rs} for $n=4$.
\end{proof}

A cycle $\mu_f$ for a pattern with many gates is a dense chain, but the circuit is not deeper. Section~\ref{sec:hierarchy} explains why these cycles generate the whole group, and extends the statement to every level of the hierarchy. One round of $U_{\mu_f}$ on $\ket{+}^{\otimes g}$ prepares, for instance, the encoded $CS$-graph state of any graph on the $g$ principal qubits. Four remarks delimit the statement.

\emph{(i) The full qudits.} On all of $y_i,y_j\in\F_q$ the gate of type $(2,2)$ is $e^{2\pi i\,6\Tr[\gamma\tau(y_iy_j)^2]/8}$, since the Teichm\"uller lift is multiplicative. On the $2u$ qubits of the two qudits this contains $CS$ gates and, through the cross terms of the square, $C^3Z$ gates of the fourth level; this is why Theorem~\ref{thm:cs} is stated for the principal qubits.

\emph{(ii) Why the fourth power.} Within this family no lower power gives a non-Clifford gate on qubits. The Pontryagin square on $\Sym^2(L)$ gives the phases $i^{\Tr[\gamma\tau(y)^2]}$ and $(-1)^{\Tr[\gamma y_iy_j]}$, which are quadratic forms of $S$ and $CZ$ type in the bits, and the cube modulo $2$ on $\Sym^3(L)$ gives $(-1)^{\Tr[\gamma y^3]}$, which is again quadratic in the bits because $y\mapsto y^2$ is $\F_2$-linear. So $CS$ needs the eight-dimensional host $\Sym^4(L)$, and it then comes at no extra cost: the budget, the parameters, and the circuits are those of the $T$ gate.

\emph{(iii) Sizes.} The gates and their number $g$ require the budget \eqref{eq:budget} and $(\mathrm U_n)$. For $n=4$ the budget is $4k_0-3<\Delta/2$: with $k_0=2$ it requires $\Delta\ge11$ and hence $q\ge16$, and already $\Delta=16$ and $E=256$ give $N\approx5\times10^{20}$ with $g=9409$. At such sizes $(\mathrm U_4)$ has to be verified for the chosen labelings, which is a rank computation; Lemma~\ref{lem:Un} guarantees it only with a margin in the budget and over a large field. A positive mixing-based lower bound for $d_Z$ requires in addition $\lambda<\delta^\perp$, with a uniform positive gap for the stated asymptotic scaling. For Ramanujan graphs, with $\lambda=2\sqrt{\Delta-1}/\Delta$, this means $k_0+1>2\sqrt{\Delta-1}$, which is compatible with the budget for $n=4$ only for $\Delta\ge235$ (where $k_0=30$). All hypotheses of Theorems~\ref{thm:rs} and~\ref{thm:cs} hold together, for example, for Ramanujan graphs of degree $\Delta=4096$ with $k_0=200$ and $q=2^{35}$: then $\kappa_4=797$, $\delta^\perp-\lambda\approx0.018$, and Eqs.~\eqref{eq:Uparams} and \eqref{eq:Ufield} are satisfied. The construction is asymptotic. At the smallest sizes the gate identities are checked numerically, with constant coefficients on $\CP^4$ and $\CP^2\times\CP^2$ (Sec.~\ref{sec:lattice}) and with Reed--Solomon coefficients for the Pontryagin square (Sec.~\ref{sec:rscodes}).

\emph{(iv) The other logical qudits.} The distances of Theorem~\ref{thm:rs} are those of the $\sigma$-sector: they bound the weights of the logical operators that act on the qudits of that sector. In general the code $\cQ_n(L,\cF)$ has further logical qudits, which are kept in $\ket0$, and we do not bound the weights of the logical operators that act on these alone. An $X$-type operator of this kind leaves the $\sigma$-sector untouched, but it takes the other qudits out of $\ket0$, and Eq.~\eqref{eq:gatetable} gives the action of the gates only on the classes $[\sigma_{\mathbf 1}(x)]$. A fault-tolerant use of the gates therefore needs, in addition, either a distance for the other sectors or the action of the gates on them; we leave this open. The question does not arise for the codes of Theorem~\ref{thm:main}, whose distances are those of the full code.

\subsection{The full diagonal Clifford hierarchy}
\label{sec:hierarchy}

Theorem~\ref{thm:cs}(a) says more than that $T$ and $CS$ gates exist. A single operator, integrated over different cycles, gives the whole group of diagonal gates of the third level of the Clifford hierarchy on the principal qubits. In this subsection we explain which cycles generate this group, and why exactly these. We then show that the third level is not special: on $\Sym^{2^k}(L)$ the Pontryagin power $\fP_k$ gives all diagonal gates of level $k+1$ (Theorem~\ref{thm:hier}).

\subsubsection{The diagonal hierarchy and its generators}

The Clifford hierarchy of $g$ qubits \cite{GottesmanChuang1999} is defined recursively: $\mathcal C_1$ is the Pauli group, and $\mathcal C_\ell$ consists of the unitaries $U$ with $UPU^\dagger\in\mathcal C_{\ell-1}$ for all Pauli operators $P$. A diagonal gate multiplies the basis state $\ket b$, $b\in\{0,1\}^g$, by a phase $e^{i\theta(b)}$, and a function of $g$ bits has a unique expansion $\theta(b)=\theta_\emptyset+\sum_{S\ne\emptyset}\theta_S\,b_S$ in the monomials $b_S=\prod_{i\in S}b_i$, where $S$ runs over the sets of qubits. The diagonal gates of every level are known \cite{CGK2017}. For qubits the statement and its proof are short, and we include them because the form of the answer is what the cycles will have to match.

\begin{lemma}[Diagonal gates of level $\ell$ \cite{CGK2017}]\label{lem:cgk}
A diagonal gate on $g$ qubits belongs to $\mathcal C_\ell$ if and only if, up to a global phase, it multiplies $\ket b$ by $e^{2\pi if(b)/2^\ell}$ with
\begin{equation}\label{eq:dform}
f(b)=\sum_{S\neq\emptyset}2^{|S|-1}\,c_S\,b_S,\qquad c_S\in\Z .
\end{equation}
These gates form an abelian group $\mathcal D_\ell$.
\end{lemma}
\begin{proof}
Let $\Theta_\ell$ be the set of the phase functions $\theta$ with $\theta_S\in\tfrac{2\pi}{2^\ell}2^{|S|-1}\Z$ modulo $2\pi$ for all $S\neq\emptyset$; these are the functions $2\pi f/2^\ell$ of the lemma, up to a constant. $\Theta_\ell$ is a group under addition, and it is invariant under the substitution $b_j\mapsto1-b_j$, which replaces $b_S$ by $b_{S\setminus j}-b_S$ for $j\in S$. For a diagonal gate $U$ with the phase function $\theta$ and Pauli operators $X^a=\prod_jX_j^{a_j}$ and $Z^c$ one finds $UX^aZ^cU^\dagger=X^aD_aZ^c$, where $D_a$ is the diagonal gate with the phase function $\theta(b\oplus a)-\theta(b)$. By induction on the level, $\mathcal C_\ell$ is invariant under multiplication by Pauli operators. Hence $U\in\mathcal C_\ell$ if and only if $D_a\in\mathcal C_{\ell-1}$ for all $a$.

We show by induction that $U\in\mathcal C_\ell$ if and only if $\theta\in\Theta_\ell$. The diagonal Pauli operators are the $Z^c$, with $\theta=\pi\sum_jc_jb_j$, and these are the functions of $\Theta_1$. Let $\ell\ge2$. For the flip of one bit,
\begin{equation*}
\theta(b\oplus e_j)-\theta(b)=(1-2b_j)\sum_{S\ni j}\theta_S\,b_{S\setminus j} ,
\end{equation*}
and the coefficient of $b_T$ in this function is $\theta_{T\cup j}$ if $j\notin T$ and $-2\theta_T$ if $j\in T$. These coefficients satisfy the conditions of $\Theta_{\ell-1}$ for all $j$ if and only if $\theta\in\Theta_\ell$: the first family gives the condition on $\theta_S$ for $|S|\ge2$, the second for $|S|=1$, and conversely both follow from $\theta\in\Theta_\ell$. So $U\in\mathcal C_\ell$ implies $\theta\in\Theta_\ell$. If $\theta\in\Theta_\ell$, a flip of several bits is a sum of flips of one bit at shifted arguments, and each term lies in $\Theta_{\ell-1}$ by the invariance under substitutions; so every $D_a$ is in $\mathcal C_{\ell-1}$.
\end{proof}

In the notation of Sec.~\ref{sec:products}, the monomial $2^{m-1}b_S$ with $|S|=m$ is the gate $C^{m-1}R_{\ell+1-m}$ on the qubits of $S$: it has $m-1$ controls and the phase $2\pi/2^{\ell+1-m}$. The lemma therefore says that
\begin{align}\label{eq:generators}
\mathcal D_\ell&=\big\langle\,C^{\,m-1}R_{\,\ell+1-m}(S)\,:\ |S|=m,\ 1\le m\le\ell\,\big\rangle\nonumber\\
&\cong\prod_{m=1}^{\ell}\big(\Z_{2^{\ell+1-m}}\big)^{\binom gm} .
\end{align}
There is one type of generator for every number $m\le\ell$ of qubits,
\begin{equation}\label{eq:gentypes}
R_\ell,\quad CR_{\ell-1},\quad C^2R_{\ell-2},\quad\dots,\quad C^{\ell-1}Z ,
\end{equation}
one generator of this type for every set of $m$ qubits, and there are no relations between the generators other than their orders. For $\ell=3$ the generators are $T_i$, $CS_{ij}$, and $CCZ_{ijl}$; for $\ell=4$ they are $\sqrt T_i=R_4$, the controlled $T$ gates, $CCS$, and $C^3Z$. All other diagonal gates of the level are products of powers, $S=T^2$ and $CZ=CS^2$ for example, and the generators of $\mathcal D_{\ell-1}$ are the squares of those of $\mathcal D_\ell$. In the plane of Fig.~\ref{fig:hier}(a), whose axes are the number of qubits and the resolution of the phase, a level is an antidiagonal:
\begin{equation}\label{eq:levelrule}
(\text{number of qubits})+(\text{bits of phase})=\ell+1 .
\end{equation}
Within a level every additional control is paid for with one bit of phase resolution. To obtain all of $\mathcal D_\ell$ on a register it is necessary and sufficient to obtain, for every set $S$ of at most $\ell$ qubits, the generator on $S$ alone. This is the list that the integration cycles have to match.

\newcommand{\hiertree}[8]{%
  \draw[black!45,line width=0.4pt] (0.3,#1)--(0.5,#1+0.3)--(0.7,#1) (1.1,#1)--(1.3,#1+0.3)--(1.5,#1) (0.5,#1+0.3)--(0.9,#1+0.62)--(1.3,#1+0.3);
  \node[circle,fill=#2,inner sep=0pt,minimum size=5pt] at (0.3,#1) {};
  \node[circle,fill=#3,inner sep=0pt,minimum size=5pt] at (0.7,#1) {};
  \node[circle,fill=#4,inner sep=0pt,minimum size=5pt] at (1.1,#1) {};
  \node[circle,fill=#5,inner sep=0pt,minimum size=5pt] at (1.5,#1) {};
  \node[#6] at (0.9,#1+0.62) {};
  \node[#7] at (0.5,#1+0.3) {};
  \node[#8] at (1.3,#1+0.3) {};}
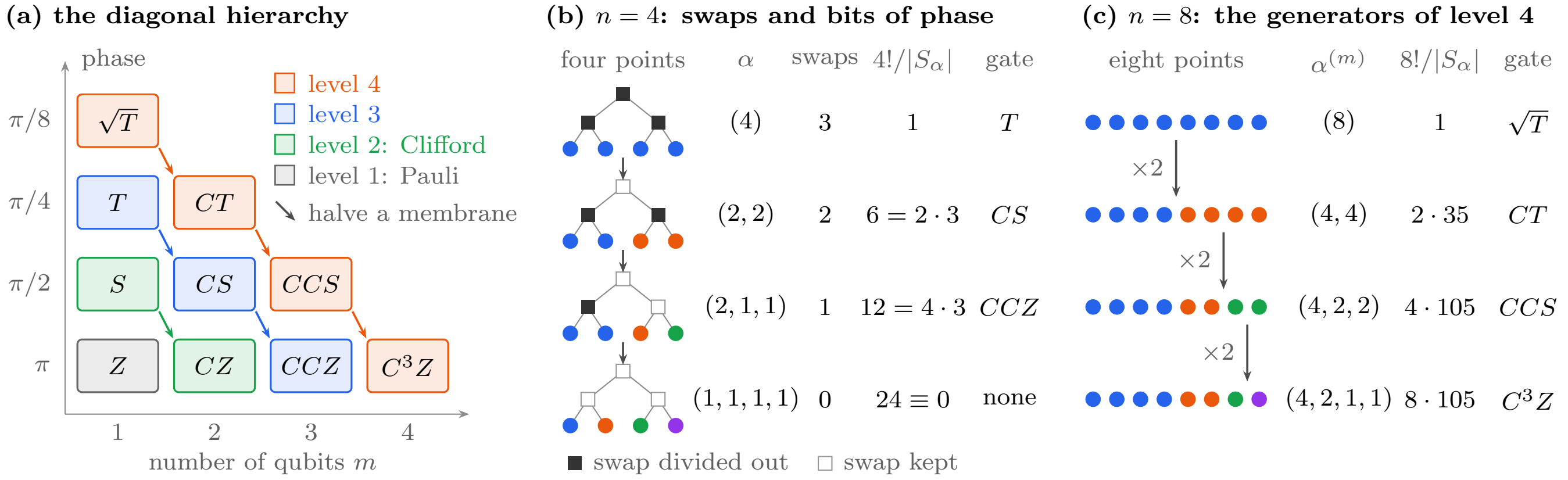
\begin{figure*}[t]
\centering
\begin{tikzpicture}[x=1cm,y=1cm,font=\footnotesize,
  sw/.style={rectangle,fill=black!80,inner sep=0pt,minimum size=4.4pt},
  nosw/.style={rectangle,draw=black!40,fill=white,line width=0.4pt,inner sep=0pt,minimum size=4.4pt}]
\colorlet{hgray}{black!60}
\begin{scope}
\node[anchor=west,font=\footnotesize\bfseries] at (-0.75,4.7) {(a) the diagonal hierarchy};
\foreach \m/\j/\name/\col in {1/1/{Z}/hgray, 1/2/{S}/acc3, 1/3/{T}/acc, 1/4/{\sqrt T}/acc2,
                               2/1/{CZ}/acc3, 2/2/{CS}/acc, 2/3/{CT}/acc2,
                               3/1/{CCZ}/acc, 3/2/{CCS}/acc2, 4/1/{C^3Z}/acc2}
  \node[draw=\col,fill=\col!13,rounded corners=1.5pt,minimum width=0.92cm,minimum height=0.6cm,inner sep=0pt,line width=0.6pt] (c\m\j) at (1.1*\m-0.45,0.93*\j-0.2) {$\name$};
\draw[black!45,line width=0.4pt,-{Stealth[length=3.5pt]}] (0.05,0.18)--(4.65,0.18);
\draw[black!45,line width=0.4pt,-{Stealth[length=3.5pt]}] (0.05,0.18)--(0.05,4.2);
\foreach \m in {1,2,3,4} \node[text=quiet] at (1.1*\m-0.45,-0.02) {\m};
\node[text=quiet] at (2.3,-0.38) {number of qubits $m$};
\foreach \j/\ph in {1/{\pi},2/{\pi/2},3/{\pi/4},4/{\pi/8}} \node[text=quiet,anchor=east] at (0.0,0.93*\j-0.2) {$\ph$};
\node[text=quiet,anchor=west] at (0.12,4.22) {phase};
\draw[acc,line width=0.7pt,-{Stealth[length=3.5pt]}] (c13.south east)--(c22.north west);
\draw[acc,line width=0.7pt,-{Stealth[length=3.5pt]}] (c22.south east)--(c31.north west);
\draw[acc2,line width=0.7pt,-{Stealth[length=3.5pt]}] (c14.south east)--(c23.north west);
\draw[acc2,line width=0.7pt,-{Stealth[length=3.5pt]}] (c23.south east)--(c32.north west);
\draw[acc2,line width=0.7pt,-{Stealth[length=3.5pt]}] (c32.south east)--(c41.north west);
\draw[acc3,line width=0.7pt,-{Stealth[length=3.5pt]}] (c12.south east)--(c21.north west);
\foreach \lv/\col/\txt/\y in {4/acc2/{level 4}/3.95, 3/acc/{level 3}/3.6, 2/acc3/{level 2: Clifford}/3.25, 1/hgray/{level 1: Pauli}/2.9}{
  \node[draw=\col,fill=\col!13,minimum width=0.22cm,minimum height=0.22cm,inner sep=0pt,line width=0.5pt] at (2.55,\y) {};
  \node[anchor=west,text=\col] at (2.7,\y) {\txt};}
\draw[black!70,line width=0.7pt,-{Stealth[length=3.5pt]}] (2.45,2.6)--(2.67,2.38);
\node[anchor=west,text=quiet] at (2.7,2.48) {halve a membrane};
\end{scope}
\begin{scope}[shift={(5.5,0)}]
\node[anchor=west,font=\footnotesize\bfseries] at (-0.1,4.7) {(b) $n=4$: swaps and bits of phase};
\node[text=quiet] at (0.9,4.2) {four points};
\node[text=quiet] at (2.3,4.2) {$\alpha$};
\node[text=quiet] at (3.2,4.2) {swaps};
\node[text=quiet] at (4.2,4.2) {$4!/|S_\alpha|$};
\node[text=quiet] at (5.3,4.2) {gate};
\hiertree{3.2}{acc}{acc}{acc}{acc}{sw}{sw}{sw}
\node at (2.3,3.5) {$(4)$};\node at (3.2,3.5) {3};\node at (4.2,3.5) {$1$};\node at (5.3,3.5) {$T$};
\hiertree{2.15}{acc}{acc}{acc2}{acc2}{nosw}{sw}{sw}
\node at (2.3,2.45) {$(2,2)$};\node at (3.2,2.45) {2};\node at (4.2,2.45) {$6=2\cdot3$};\node at (5.3,2.45) {$CS$};
\hiertree{1.1}{acc}{acc}{acc2}{acc3}{nosw}{sw}{nosw}
\node at (2.3,1.4) {$(2,1,1)$};\node at (3.2,1.4) {1};\node at (4.2,1.4) {$12=4\cdot3$};\node at (5.3,1.4) {$CCZ$};
\hiertree{0.05}{acc}{acc2}{acc3}{acc4}{nosw}{nosw}{nosw}
\node at (2.3,0.35) {$(1,1,1,1)$};\node at (3.2,0.35) {0};\node at (4.2,0.35) {$24\equiv0$};\node at (5.3,0.35) {none};
\foreach \ya/\yb in {3.1/2.84, 2.05/1.79, 1.0/0.74}
  \draw[black!70,line width=0.7pt,-{Stealth[length=3.5pt]}] (0.9,\ya)--(0.9,\yb);
\node[sw] at (0.35,-0.38) {};\node[anchor=west,text=quiet] at (0.45,-0.38) {swap divided out};
\node[nosw] at (3.2,-0.38) {};\node[anchor=west,text=quiet] at (3.3,-0.38) {swap kept};
\end{scope}
\begin{scope}[shift={(11.6,0)}]
\node[anchor=west,font=\footnotesize\bfseries] at (-0.1,4.7) {(c) $n=8$: the generators of level 4};
\node[text=quiet] at (1.1,4.2) {eight points};
\node[text=quiet] at (2.95,4.2) {$\alpha^{(m)}$};
\node[text=quiet] at (4.1,4.2) {$8!/|S_\alpha|$};
\node[text=quiet] at (5.1,4.2) {gate};
\foreach \y/\ca/\cb/\cc/\cd/\ce/\cf/\cg/\ch in {3.5/acc/acc/acc/acc/acc/acc/acc/acc, 2.45/acc/acc/acc/acc/acc2/acc2/acc2/acc2,
     1.4/acc/acc/acc/acc/acc2/acc2/acc3/acc3, 0.35/acc/acc/acc/acc/acc2/acc2/acc3/acc4}
  \foreach \i/\c in {0/\ca,1/\cb,2/\cc,3/\cd,4/\ce,5/\cf,6/\cg,7/\ch}
    \node[circle,fill=\c,inner sep=0pt,minimum size=5pt] at (0.15+0.27*\i,\y) {};
\node at (2.95,3.5) {$(8)$};\node at (4.1,3.5) {$1$};\node at (5.1,3.5) {$\sqrt T$};
\node at (2.95,2.45) {$(4,4)$};\node at (4.1,2.45) {$2\cdot35$};\node at (5.1,2.45) {$CT$};
\node at (2.95,1.4) {$(4,2,2)$};\node at (4.1,1.4) {$4\cdot105$};\node at (5.1,1.4) {$CCS$};
\node at (2.95,0.35) {$(4,2,1,1)$};\node at (4.1,0.35) {$8\cdot105$};\node at (5.1,0.35) {$C^3Z$};
\foreach \x/\ya/\yb in {1.095/3.3/2.65, 1.635/2.25/1.6, 1.905/1.2/0.55}{
  \draw[black!70,line width=0.7pt,-{Stealth[length=3.5pt]}] (\x,\ya)--(\x,\yb);
  \node[text=quiet,anchor=east] at (\x-0.03,\ya*0.5+\yb*0.5) {$\times2$};}
\end{scope}
\end{tikzpicture}
\caption{The diagonal Clifford hierarchy from the occupancies of the points. (a) The gate $C^{m-1}R_j$ acts on $m$ qubits with the phase $2\pi/2^j$ and belongs to level $m+j-1$; a level is an antidiagonal, and its cells are the generator types \eqref{eq:gentypes} of the group $\mathcal D_\ell$ of Eq.~\eqref{eq:generators}. An arrow is the halving of one part of the occupancy: one more qubit, one bit of phase less, the same level. (b) Four points on $L$, colored by the membrane $\eta_{i_j}$ on which they lie. Points on the same membrane are indistinguishable; the two-part of this symmetry is generated by the swaps of the branches of a binary tree. Every swap that is divided out contributes one bit to the phase of the gate, and halving a part removes the swap at the top of its tree. With all swaps removed, the four membranes are distinct and the gate is trivial. (c) The halving chain $\alpha^{(m)}$ of Eq.~\eqref{eq:alpham} for $n=8$. Each step multiplies the intersection number $8!/|S_\alpha|$ by twice an odd number, and the four occupancies give the four generator types of the fourth level.}
\label{fig:hier}
\end{figure*}

\subsubsection{Occupancies and the halving rule}

A polarized cycle $\gamma_\alpha(\eta_{i_1},\dots,\eta_{i_r})$ is described by its \emph{occupancy} $\alpha$: its configurations have $\alpha_j$ of the $n=2^k$ points on the membrane $\eta_{i_j}$. On the principal qubits, where $\tau(b)=b$ and $b^2=b$, the gate table \eqref{eq:gatetable} reads
\begin{align}\label{eq:occgate}
\Big\langle\fP_k\big(\sigma_{\mathbf 1}(x)\big),\gamma_\alpha(\eta_{i_1},\dots,\eta_{i_r})\Big\rangle&=2^{v_\alpha}c_\alpha\;b_{i_1}\cdots b_{i_r},\nonumber\\
v_\alpha&=\sum_{j=1}^{r}s_2(\alpha_j)-1 ,
\end{align}
modulo $2^{k+1}$, with $c_\alpha$ odd [Eq.~\eqref{eq:valuation}]. The gate acts on the $r$ qubits whose membranes are occupied, and its phase has $k+1-v_\alpha$ bits. Since $s_2(\alpha_j)\ge1$, with equality exactly for the powers of two,
\begin{equation}\label{eq:vbound}
v_\alpha\ge r-1,\quad\text{with equality iff every }\alpha_j\text{ is a power of two.}
\end{equation}
By Eq.~\eqref{eq:levelrule} the gate of the occupancy $\alpha$ lies in the level $k+1-(v_\alpha-r+1)$. It never exceeds the level $k+1$, and it is a generator of $\mathcal D_{k+1}$, up to an odd power, exactly when all parts are powers of two (Proposition~\ref{prop:alpha}). The odd factor $c_\alpha$ is removed by a weight on the cycle. Three ways of looking at the number $v_\alpha$ explain why the occupancies reproduce the list \eqref{eq:gentypes}.

\emph{(i) Intersection points.} On $L^n$, as on $(S^2)^n$, the $n$ membranes of the cup power meet in $n!$ points, and the phase $2\pi\,n!/2^{k+1}$ is trivial for $n\ge4$ (for $n=2$ it is the sign of $CZ$). Making the $\alpha_j$ points on one membrane indistinguishable divides this number by $\alpha_j!$. What remains, $n!/\prod_j\alpha_j!$, is the number of ways of distributing the $n$ slots of the cup power over the membranes.

\emph{(ii) Splitting.} Let a part $a+b$ of an occupancy be split into two parts $a$ and $b$: of the $a+b$ points on one membrane, $b$ are moved to a new membrane. The intersection number is multiplied by $\binom{a+b}{a}$, the number of ways of choosing the points that move, and by Kummer's theorem, which follows from Eq.~\eqref{eq:valuation},
\begin{equation}\label{eq:kummer}
v_2\binom{a+b}{a}=s_2(a)+s_2(b)-s_2(a+b)
\end{equation}
is the number of carries in the binary addition of $a$ and $b$. Halving a part $2^j$ produces exactly one carry:
\begin{equation}\label{eq:halving}
\binom{2^j}{2^{j-1}}=2\times\text{odd} .
\end{equation}
\emph{Halving the points of one membrane adds one qubit to the gate and one factor of two to the intersection number.} This is one step along an antidiagonal of Fig.~\ref{fig:hier}(a), by Eq.~\eqref{eq:levelrule}. A split that is not a halving can produce more carries, and then the gate falls below the level: $4=3+1$ has two carries, $\binom41=4$, and the occupancy $(3,1)$ gives $CZ$ where $(2,2)$ gives $CS$. A split without a carry is free: $3=2+1$ and $\binom31=3$, so that $(2,1,1)$ gives $CCZ$, again in the third level.

\emph{(iii) Symmetry.} By Legendre's formula the power of two in $\alpha_j!$ is $2^{\alpha_j-s_2(\alpha_j)}$, the order of a Sylow two-subgroup of $S_{\alpha_j}$. For $\alpha_j=2^j$ this subgroup is the symmetry group of a binary tree with $2^j$ leaves, and it is generated by the swaps of the two branches at the $2^j-1$ nodes of the tree [Fig.~\ref{fig:hier}(b)]; in general it is a product of such groups, one for every binary digit of $\alpha_j$. Let $\mathrm{sw}(\alpha)=n-\sum_js_2(\alpha_j)$ be the number of these swaps in $S_\alpha=\prod_jS_{\alpha_j}$. Then
\begin{equation}\label{eq:swaps}
(\text{bits of phase})=k+1-v_\alpha=\mathrm{sw}(\alpha)-(n-k-2) .
\end{equation}
Every swap that the symmetrization divides out is one bit of phase resolution. For $n=4$ the constant vanishes, and the order of the gate is the order of the two-part of the symmetry group: three swaps and an eighth root of unity for $T$, two swaps for $CS$, one swap and a sign for $CCZ$, and no swap and no gate for four distinct membranes. Halving a part removes one swap, the one at the top of its tree.

The \emph{halving chain} starts with all points on one membrane and halves the last part in every step:
\begin{equation}\label{eq:alpham}
\alpha^{(m)}=\big(2^{k-1},\dots,2^{k-m+2},\,2^{k-m+1},\,2^{k-m+1}\big)
\end{equation}
for $2\le m\le k+1$, and $\alpha^{(1)}=(2^k)$. The occupancy $\alpha^{(m)}$ has $m$ parts, all powers of two, so that by Eq.~\eqref{eq:vbound}
\begin{equation}\label{eq:chainmult}
\mult{n}{\alpha^{(m)}}=2^{m-1}c_m,\qquad c_m\ \text{odd} ,
\end{equation}
which is the monomial $2^{m-1}b_S$ of Eq.~\eqref{eq:dform} up to the odd factor. The chain ends with $\alpha^{(k+1)}=(2^{k-1},\dots,2,1,1)$, which gives $C^kZ$; an occupancy with more than $k+1$ parts has $v_\alpha\ge k+1$ and gives the identity. The chain thus has exactly as many members as the level $k+1$ has types of generators [Fig.~\ref{fig:hier}(c)]. Other occupancies by powers of two, such as $(2,2,2,2)$ for $n=8$, give the same gates as the members of the chain with the same number of parts.

\subsubsection{The third level}

For $n=4$ the chain is $(4)$, $(2,2)$, $(2,1,1)$, with the intersection numbers $1$, $6=2\cdot3$, and $12=4\cdot3$. With the weights $1$, $3$, and $1$ on the cycles these are $1$, $2$, and $4$ modulo $8$: the generators $T_i$, $CS_{ij}$, and $CCZ_{ijl}$ of $\mathcal D_3$, each on any qubit, pair, or triple, and each without any action on the other principal qubits. The cycle $\mu_f$ of Eq.~\eqref{eq:muf} is the general integer combination of these generating cycles, and Theorem~\ref{thm:cs}(a) is the statement that they generate $\mathcal D_3$ (Lemma~\ref{lem:cgk} for $\ell=3$). The two remaining occupancies add nothing. The occupancy $(3,1)$ gives $CZ_{ij}=CS_{ij}^2$, which is already the cycle $6\,\gamma_{(2,2)}(\eta_i,\eta_j)$. The occupancy $(1,1,1,1)$, four points on four distinct membranes, gives $24\equiv0$: without any symmetrization the operation sees nothing, as on $(S^2)^4$. By Eq.~\eqref{eq:generators},
\begin{equation}\label{eq:D3}
\mathcal D_3\cong\Z_8^{\,g}\times\Z_4^{\binom g2}\times\Z_2^{\binom g3},
\end{equation}
so the code has $2^{3g+g(g-1)+\binom g3}$ different logical gates of this kind on its $g=\Theta(N^{1/4})$ principal qubits, with $g+\binom g2+\binom g3=\Theta(N^{3/4})$ independent generators. Each of them is implemented by one circuit $U_{\mu_f}$, of the same bounded depth, and not by a sequence of generators.

\begin{figure*}[t]
\centering
\begin{tikzpicture}[x=1cm,y=1cm,font=\footnotesize]
\begin{scope}
\node[anchor=west,font=\footnotesize\bfseries] at (-0.1,3.85) {(a) one configuration};
\draw[black!35,fill=black!4,rounded corners=6pt,line width=0.5pt] (0,0) rectangle (5.6,3.4);
\node[text=quiet] at (5.3,0.25) {$L$};
\fill[acc!18] (1.05,2.45) ellipse (0.8 and 0.5);\draw[acc,line width=0.5pt] (1.05,2.45) ellipse (0.8 and 0.5);
\fill[acc2!18] (4.45,2.5) ellipse (0.75 and 0.5);\draw[acc2,line width=0.5pt] (4.45,2.5) ellipse (0.75 and 0.5);
\fill[acc3!18] (3.05,0.8) ellipse (0.8 and 0.48);\draw[acc3,line width=0.5pt] (3.05,0.8) ellipse (0.8 and 0.48);
\fill[black!10] (0.95,0.8) ellipse (0.6 and 0.4);\draw[black!35,line width=0.4pt] (0.95,0.8) ellipse (0.6 and 0.4);
\fill[black!10] (2.75,2.2) ellipse (0.5 and 0.36);\draw[black!35,line width=0.4pt] (2.75,2.2) ellipse (0.5 and 0.36);
\fill[black!10] (4.75,1.0) ellipse (0.5 and 0.38);\draw[black!35,line width=0.4pt] (4.75,1.0) ellipse (0.5 and 0.38);
\node[text=acc] at (0.35,3.12) {$\eta_i$};\node[text=acc2] at (5.25,3.1) {$\eta_j$};\node[text=acc3] at (3.95,0.42) {$\eta_l$};
\draw[black!55,line width=0.4pt,densely dashed] (0.8,2.55)--(1.4,2.3)--(3.0,0.85)--(4.4,2.55)--cycle;
\node[circle,fill=acc,inner sep=0pt,minimum size=5.5pt] at (0.8,2.55) {};
\node[circle,fill=acc,inner sep=0pt,minimum size=5.5pt] at (1.4,2.3) {};
\node[circle,fill=acc2,inner sep=0pt,minimum size=5.5pt] at (4.4,2.55) {};
\node[circle,fill=acc3,inner sep=0pt,minimum size=5.5pt] at (3.0,0.85) {};
\node[anchor=north west,text=quiet,align=left] at (-0.1,-0.1) {four points anywhere on $L$: one point\\ of $\Sym^4(L)$, on $\gamma_{(2,1,1)}(\eta_i,\eta_j,\eta_l)$};
\end{scope}
\begin{scope}[shift={(6.5,0)}]
\node[anchor=west,font=\footnotesize\bfseries] at (-0.1,3.85) {(b) every point reads one bit};
\foreach \x/\c/\lab in {0.5/acc/{b_i},1.5/acc/{b_i},2.5/acc2/{b_j},3.5/acc3/{b_l}}{
  \node[circle,fill=\c,inner sep=0pt,minimum size=5.5pt] at (\x,3.05) {};
  \node at (\x,2.62) {$\lab$};}
\foreach \x in {1.0,2.0,3.0} \node[text=quiet] at (\x,2.62) {$\cdot$};
\draw[black!45,line width=0.4pt] (0.2,2.32)--(3.8,2.32);
\node[anchor=west] at (0.1,1.9) {$\dfrac{4!}{2!\,1!\,1!}=12$ \ intersection points};
\node[anchor=west] at (0.1,1.1) {$12\,b_i^2\,b_j\,b_l\equiv4\,b_ib_jb_l\pmod 8$};
\node[anchor=west] at (0.1,0.45) {phase $(-1)^{b_ib_jb_l}$:\quad $CCZ_{ijl}$};
\node[anchor=north west,text=quiet,align=left] at (-0.1,-0.1) {a product of pairings on $L$,\\ one for each point (Theorem~\ref{thm:closed})};
\end{scope}
\begin{scope}[shift={(11.9,0)}]
\node[anchor=west,font=\footnotesize\bfseries] at (-0.1,3.85) {(c) one cycle $\mu_f$, one circuit};
\foreach \i in {1,...,8} \coordinate (q\i) at ({2.0+1.45*cos(45*\i+22.5)},{1.75+1.45*sin(45*\i+22.5)});
\fill[acc3!25] (q2)--(q5)--(q7)--cycle;\draw[acc3,line width=0.5pt] (q2)--(q5)--(q7)--cycle;
\draw[acc2,line width=1.0pt] (q1)--(q4) (q3)--(q8) (q6)--(q8) (q3)--(q4);
\foreach \i in {1,...,8} \node[circle,draw=black!60,fill=white,inner sep=0pt,minimum size=6.5pt,line width=0.5pt] at (q\i) {};
\foreach \i in {1,3,6} \node[circle,draw=acc,fill=acc!25,inner sep=0pt,minimum size=8.5pt,line width=1.1pt] at (q\i) {};
\node[circle,draw=acc,fill=acc!25,inner sep=0pt,minimum size=7pt,line width=1.0pt] at (4.05,3.0) {};\node[anchor=west] at (4.2,3.0) {$T$};
\draw[acc2,line width=1.0pt] (3.9,2.5)--(4.2,2.5);\node[anchor=west] at (4.25,2.5) {$CS$};
\fill[acc3!30] (3.9,1.85)--(4.2,1.85)--(4.05,2.12)--cycle;\draw[acc3,line width=0.5pt] (3.9,1.85)--(4.2,1.85)--(4.05,2.12)--cycle;\node[anchor=west] at (4.25,1.97) {$CCZ$};
\node[circle,draw=black!60,fill=white,inner sep=0pt,minimum size=6.5pt,line width=0.5pt] at (4.05,1.4) {};\node[anchor=west,text=quiet] at (4.2,1.4) {qubit $b_i$};
\node[anchor=north west,text=quiet,align=left] at (-0.1,-0.1) {any pattern of generators on the principal\\ qubits, in one circuit of depth at most $84D_1$};
\end{scope}
\end{tikzpicture}
\caption{Why the gates couple arbitrary sets of logical qubits. (a) The principal qubits $b_i$ belong to membranes $\eta_i$ of the two-dimensional complex $L$ (shaded). A point of $\Sym^4(L)$ is a set of four points of $L$ at arbitrary positions, so a single configuration can lie on any three membranes at once; these configurations form the cycle $\gamma_{(2,1,1)}(\eta_i,\eta_j,\eta_l)$. No geometric relation between the membranes is required. (b) By the closed form of Theorem~\ref{thm:closed} every point contributes the bit of its own membrane, and the intersection number is the number of ways of distributing the four slots of the cup power over the membranes: the phase is that of $CCZ$ on the three qubits. (c) The generating cycles can be added. For every function $f$ of Eq.~\eqref{eq:dform} the cycle $\mu_f$ applies $T$ gates on a set of qubits, $CS$ gates on the edges of a graph, and $CCZ$ gates on the triangles of a hypergraph in one circuit of bounded depth.}
\label{fig:couple}
\end{figure*}
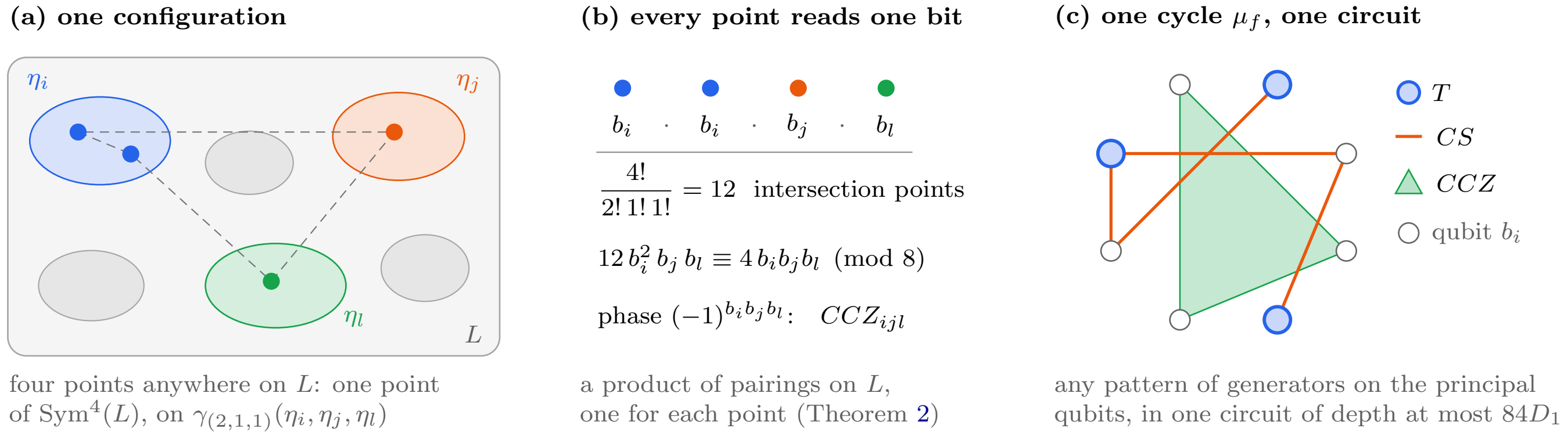

\emph{Why any set of qubits can be coupled.} The principal qubits belong to cycles $\eta_i$ of the two-dimensional complex $L$, the code is LDPC, and yet $CS$ acts on every pair and $CCZ$ on every triple of them. There is no contradiction, because the locality of the code is that of $\Sym^n(L)$ and not that of $L$ [Fig.~\ref{fig:couple}(a)]. A cell of $\Sym^n(L)$ is a configuration of $n$ points of $L$ at arbitrary positions. The configurations with $\alpha_j$ points on $\eta_{i_j}$ form the chain $\gamma_\alpha(\eta_{i_1},\dots,\eta_{i_r})$, the image of $\prod_j\Sym^{\alpha_j}(\eta_{i_j})$ under the map \eqref{eq:iota} that collects the points into one configuration. This chain exists, and is a Pontryagin cycle (Lemma~\ref{lem:muc}), for any choice of the cycles $\eta_{i_j}$, wherever they lie in $L$ and whether or not their supports overlap. The pairing factorizes into pairings on $L$, one for every point (Theorem~\ref{thm:closed}): every point reads the bit of its own membrane, and the configuration multiplies the bits [Fig.~\ref{fig:couple}(b)]. The circuit acts on the qudits of the two-faces of the top simplices of the cycle. Every qudit lies in a bounded number of top simplices, so the depth is bounded although the gate couples distant parts of $L$. The price is the length: the code has a qudit for every configuration, $N=\Theta(E^{2n})$, for a register of $g=\Theta(E^2)$ qubits. The complete connectivity of the register is paid for by the other $n-1$ points.

\subsubsection{Every level}

Let now $n=2^k$ for any $k\ge1$ and $\ell=k+1$. As for $n=4$, the principal qubit $b_i$ of the logical qudit $y_i\in\F_q$ of Theorem~\ref{thm:rs}(c) is the qubit attached to $1\in\F_q$: $y_i=b_i$ on the subspace in which the other $u-1$ qubits of $y_i$ are in $\ket0$.

\begin{theorem}[The full diagonal level $k+1$ on $\Sym^{2^k}(L)$]\label{thm:hier}
Let $k\ge1$, $n=2^k$, and $\ell=k+1$, and let $\cQ_n(L,\cF)$ be the code of Theorem~\ref{thm:rs} with its $g=\Theta(N^{1/n})$ principal qubits $b_i$, $i\in\cI$, and all other logical qubits in $\ket0$. For $1\le m\le\ell$ let $\alpha^{(m)}$ and $c_m$ be as in Eqs.~\eqref{eq:alpham} and \eqref{eq:chainmult}, and let $w_m$ be an integer with $w_mc_m\equiv1$ modulo $2^{\ell+1-m}$. For a set $S=\{i_1<\dots<i_m\}\subseteq\cI$ put
\begin{equation}\label{eq:gammaS}
\gamma_S=w_m\,\gamma_{\alpha^{(m)}}(\eta_{i_1},\dots,\eta_{i_m}) .
\end{equation}
\begin{enumerate}
\item[\textup{(a)}] \emph{Generators.} $\gamma_S$ is a Pontryagin cycle of level $k$, and the circuit $U^\gamma_{\gamma_S}$ with $\Tr\gamma=1$ applies the logical gate $C^{\,m-1}R_{\,\ell+1-m}$ to the principal qubits of $S$ and acts trivially on the other principal qubits.
\item[\textup{(b)}] \emph{The whole group.} For every function $f$ of Eq.~\eqref{eq:dform} the chain
\begin{equation}\label{eq:mufgeneral}
\mu_f=\sum_{1\le|S|\le\ell}c_S\,\gamma_S
\end{equation}
is a Pontryagin cycle, and $U^\gamma_{\mu_f}$ applies the logical gate $e^{2\pi if(b)/2^\ell}$. Every diagonal gate of the level $\ell$ of the Clifford hierarchy on the principal qubits is obtained in this way, and $\mu_f$ and $\mu_{f'}$ give the same gate if and only if $c_S\equiv c'_S$ modulo $2^{\ell+1-|S|}$ for all $S$. The gates form the group \eqref{eq:generators}, with $\sum_{m\le\ell}\binom gm=\Theta\big(N^{(k+1)/2^k}\big)$ independent generators.
\item[\textup{(c)}] \emph{Depth.} The depth of $U^\gamma_{\mu_f}$ is at most $\binom{2n+1}{3}D_1$, where $D_1$ is the largest number of top simplices of $\Sym^n(L)$ that contain a given two-cell. It is bounded in terms of $n$ and $\Delta$, and it does not depend on $f$.
\end{enumerate}
\end{theorem}
\begin{proof}
(a) By Theorem~\ref{thm:rs}(c) and Lemma~\ref{lem:muc} the chains $\gamma_\alpha(\eta_{i_1},\dots,\eta_{i_m})$ are Pontryagin cycles of level $k$, and so are their integer multiples, since Eq.~\eqref{eq:pcycle} is linear in the cycle. For $x=\sum_ib_i\mathbf 1_i$, Eqs.~\eqref{eq:occgate} and \eqref{eq:chainmult} give
\begin{equation*}
\big\langle\fP_k\big(\sigma_{\mathbf 1}(x)\big),\gamma_S\big\rangle=w_m\,2^{m-1}c_m\,b_S=2^{m-1}b_S
\end{equation*}
modulo $2^\ell$, because $w_mc_m=1+2^{\ell+1-m}t$ for an integer $t$. The trace of $\cW_{k+1}$ over $\Z_{2^{k+1}}$ is linear and onto, so there is $\gamma$ with $\Tr\gamma=1$, and $\Tr[\gamma\,m']=m'$ for every integer $m'$. By Theorem~\ref{thm:sheafpont} the circuit multiplies the code state of the class $[\sigma_{\mathbf 1}(x)]$ by $\exp(2\pi i\,b_S/2^{\ell+1-m})$, which is $C^{m-1}R_{\ell+1-m}$ on the qubits of $S$; and by Theorem~\ref{thm:rs}(c) these classes, for $b\in\F_2^{\cI}$, are the states of the principal qubits with the other logical qubits in $\ket0$.

(b) The pairing is linear in the cycle, so $\mu_f$ gives the phase $2\pi\sum_Sc_S2^{|S|-1}b_S/2^\ell$. By Lemma~\ref{lem:cgk} these are all diagonal gates of the level $\ell$. Two functions of $b$ with values in $\Z_{2^\ell}$ agree if and only if the coefficients of their expansions in the monomials $b_S$ agree, which is the stated condition; for $|S|>\ell$ the coefficient $2^{|S|-1}c_S$ vanishes. The number of generators is that of the sets $S$ with $|S|\le\ell$, which is $\Theta(g^{\ell})$, and $g=\Theta(N^{1/n})$.

(c) As in Theorem~\ref{thm:cs}(b): $U^\gamma_{\mu_f}=\prod_Tu_T$ is a product of commuting diagonal gates, one for every top simplex $T$ of $\Sym^n(L)$. The gate $u_T$ acts on the qudits of the $\binom{2n+1}{3}$ two-faces of $T$, and it depends on $f$ only through the coefficient of $\mu_f$ on $T$. The graph in which two top simplices are joined when they share a two-cell has degree less than $\binom{2n+1}{3}D_1$, and the gates $u_T$ of one color class of a proper coloring form one layer.
\end{proof}

\begin{table}[tb]
\caption{The generators of the diagonal Clifford hierarchy on the symmetric product codes (Theorem~\ref{thm:hier}). On $\Sym^{2^k}(L)$ the cycle $w_m\,\gamma_{\alpha^{(m)}}(\eta_{i_1},\dots,\eta_{i_m})$ applies the generator of the level $k+1$ on the $m$ principal qubits $b_{i_1},\dots,b_{i_m}$. The intersection number is written as a power of two times the odd number $c_m$, and $w_m$ is the weight that removes $c_m$. For every level the first primitive is the projective space $\CP^{2^k}$ and the last one has two factors $S^2$.}
\label{tab:generators}
\renewcommand{\arraystretch}{1.15}
\begin{ruledtabular}
\begin{tabular}{llllc}
Level, code & Generator & $\alpha^{(m)}$ & $n!/\prod_j\alpha_j!$ & $w_m$\\
\hline
2,\ \ $\Sym^2(L)$ & $S$ & $(2)$ & $1$ & 1\\
 & $CZ$ & $(1,1)$ & $2$ & 1\\
\hline
3,\ \ $\Sym^4(L)$ & $T$ & $(4)$ & $1$ & 1\\
 & $CS$ & $(2,2)$ & $2\cdot3$ & 3\\
 & $CCZ$ & $(2,1,1)$ & $4\cdot3$ & 1\\
\hline
4,\ \ $\Sym^8(L)$ & $\sqrt T=R_4$ & $(8)$ & $1$ & 1\\
 & $CT$ & $(4,4)$ & $2\cdot35$ & 3\\
 & $CCS$ & $(4,2,2)$ & $4\cdot105$ & 1\\
 & $C^3Z$ & $(4,2,1,1)$ & $8\cdot105$ & 1\\
\hline
5,\ \ $\Sym^{16}(L)$ & $R_5$ & $(16)$ & $1$ & 1\\
 & $CR_4$ & $(8,8)$ & $2\cdot6435$ & 11\\
 & $CCT$ & $(8,4,4)$ & $4\cdot225225$ & 1\\
 & $C^3S$ & $(8,4,2,2)$ & $8\cdot675675$ & 3\\
 & $C^4Z$ & $(8,4,2,1,1)$ & $16\cdot675675$ & 1\\
\end{tabular}
\end{ruledtabular}
\end{table}

Table~\ref{tab:generators} lists the generating cycles for the levels two to five. Theorem~\ref{thm:cs}(a) is the case $k=2$, and for $k=1$ the theorem gives the diagonal Clifford gates $S$ and $CZ$ on $\Sym^2(L)$. We add five remarks.

\emph{(i) One operator, one circuit.} The code fixes the operator, the Pontryagin power $\fP_k$; the gate is chosen by the cycle alone. All elements of the group \eqref{eq:generators} have circuits of the same form and the same depth bound, and a product of many generators is implemented by the sum of their cycles and not by a sequence of circuits. For instance, one round of $U_{\mu_f}$ on $\ket+^{\otimes g}$ prepares an encoded weighted hypergraph state with hyperedges of up to $k+1$ qubits.

\emph{(ii) Lower levels.} Since $\mathcal D_{\ell-1}$ consists of the squares of the elements of $\mathcal D_\ell$, the cycles $2\mu_f$ give the diagonal gates of the level $k$ on the same register, the cycles $4\mu_f$ those of the level $k-1$, and so on. The symmetric power of order $2^k$ contains the diagonal gates of all levels up to $k+1$.

\emph{(iii) Generators and primitives.} The generator of type $m$ is the image of the product of projective spaces
\begin{equation*}
M_{\alpha^{(m)}}=\CP^{2^{k-1}}\times\dots\times\CP^{2^{k-m+2}}\times\CP^{2^{k-m+1}}\times\CP^{2^{k-m+1}}
\end{equation*}
under the morphism of Sec.~\ref{sec:cpnmorph}. The halving chain is a chain of topological primitives, from the projective space $\CP^{2^k}$, with one membrane and the largest self-intersection, to a product with $k+1$ distinct membranes, and the generator types of the diagonal hierarchy are in one-to-one correspondence with its members. The gate table is computed on these primitives (Proposition~\ref{prop:alpha}), and for constant coefficients the statement of Theorem~\ref{thm:hier} is that of Sec.~\ref{sec:bouquet} for a bouquet of spheres. What the code adds is the multiplication property that makes the chains $\gamma_\alpha$ cycles, bounded weights, and distances.

\emph{(iv) The cost of a level.} The length is $N=\Theta(E^{2^{k+1}})$, the register has $g=\Theta(N^{1/2^k})$ qubits, and $d_Z=\Theta(N^{1/2^k})$ for a uniform positive gap $\delta^\perp-\lambda$. The budget \eqref{eq:budget}, $2^k(k_0-1)+1<\Delta/2$, requires a degree $\Delta\ge2^{k+1}+3$ already for $k_0=2$, and the coefficients are in the Galois ring $\cW_{k+1}=\GR(2^{k+1},u)$. The depth is bounded for every fixed $k$, but the bound grows with the number $\binom{2^{k+1}+1}{3}$ of two-faces of a top simplex. Every level is reached, and each further level halves the exponent of the register.

\emph{(v) Scope.} The theorem concerns the principal qubits, with the other logical qubits in $\ket0$. On the full qudits the same cycles give the phases $\Tr[\gamma\prod_j\tau(y_{i_j})^{\alpha_j}]$ of Eq.~\eqref{eq:gatetable}, which contain further gates [remark (i) after Theorem~\ref{thm:cs}]. The gates are diagonal; the non-diagonal Clifford gates that a universal gate set needs in addition are not constructed here. Finally, the multi-qubit generators come from the occupancies with several membranes. The balanced codes of Sec.~\ref{sec:bal} keep only the occupancy $(n)$, with one image of $\CP^n$ for every sheet, and gain the number of gates; there the gates between different qubits survive only inside one qudit (Lemma~\ref{lem:csqudit}).

The arithmetic of this subsection, Eqs.~\eqref{eq:vbound}, \eqref{eq:chainmult} and the weights of Table~\ref{tab:generators}, was checked by computer for $k\le6$, and Lemma~\ref{lem:cgk} was compared with the recursive definition of the hierarchy for all diagonal gates on two qubits with phases in $2\pi\Z/16$ and for random gates on three qubits.

\emph{The exponent $1/n$.} In Theorem~\ref{thm:rs} the classes and the cycles live on the two-dimensional complex $L$, with $\Theta(E^2)$ triangles, whereas the code lives on $\Sym^n(L)$, with $\Theta(E^{2n})$ cells: the $n-1$ parked points of Fig.~\ref{fig:symsheaf}(a) are spectators, and each of them costs a factor $E^2$ in the length. Section~\ref{sec:bal} shows that this is unavoidable for symmetric powers, and how to remove it.

\section{Balanced symmetric product codes}
\label{sec:bal}

The codes of Sec.~\ref{sec:rs} address $\Theta(N^{1/n})$ logical qudits, with $d_Z=\Theta(N^{1/n})$ under the uniform positive gap condition of Theorem~\ref{thm:rs}. In this section we remove the exponent $1/n$. The symmetric product of a large complex is replaced by a \emph{balanced} symmetric product: the two-dimensional complex is a covering $\tilde L\to L_0$ of a small complex with a large abelian group $H$ of deck transformations, and of the $n$ sheets on which the $n$ points sit only the product is retained. A cell is then a cell of $\Sym^n(L_0)$ together with a single element of $H$. The number of cells is linear in $|H|$, the logical qudits are labeled by the sheets, and each of them has its own gate. The result is Theorem~\ref{thm:main}: for every $\epsilon>0$ there are quantum LDPC codes of length $N$ with $N^{1-\epsilon}$ individually addressable logical $T$ gates, and as many $CS$ gates, with distances $d_Z=\Theta(N/\log^3N)$ and $d_X=\Omega(N/\log^3N)$.

The section is organized as follows. Section~\ref{sec:wall} shows that no symmetric power can do better than $N^{1/n}$ and explains what the balancing changes. Sections~\ref{sec:covers} and \ref{sec:balpower} introduce the covers, their character codewords, and the balanced symmetric power. Sections~\ref{sec:balgates} and \ref{sec:marked} derive the gates and count them. Section~\ref{sec:maincodes} defines the codes and states Theorem~\ref{thm:main}; its proof occupies Secs.~\ref{sec:proofgates} (size and number of gates), \ref{sec:dZ} ($Z$-distance), and \ref{sec:dX} ($X$-distance). Three technical ingredients of the $Z$-distance and one of the $X$-distance are proved in Appendices~\ref{app:local}--\ref{app:pairs}. Section~\ref{sec:csbal} adds the $CS$ gates and the passage to qubits. Table~\ref{tab:balcodes} summarizes the codes of this section. In the language of Sec.~\ref{sec:morph}, the passage from the symmetric power of a covering to the balanced symmetric power is one more morphism: the quotient map is a covering, hence a local isomorphism, and it preserves the self-intersection that the Pontryagin power counts.

\begin{table*}[t]
\caption{Balanced symmetric product codes and their underlying topology. $\tilde L=\tilde G_1\times\tilde G_2$ is a covering of a base $L_0$ whose graphs have $t$ vertices on each side, $H$ is the group of sheets, and $K\subseteq H^{2n}$ consists of the tuples with product one. In every row the primitive is $\CP^n=\Sym^n(S^2)$ and the gate is the $n$-th Pontryagin power; what changes is the group by which the configurations of $n$ points on the covering are identified. The first row is the symmetric product code of Sec.~\ref{sec:rs} on the same covering, for comparison.}
\label{tab:balcodes}
\renewcommand{\arraystretch}{1.3}
\begin{ruledtabular}
\begin{tabular}{lllll}
Code & Complex & Underlying topology & Integration cycle and gate & Length, gates, distances\\
\hline
\tcell{2.5cm}{$\cQ_n(\tilde L,\cF)$\\ (Theorem~\ref{thm:rs})} & \tcell{3.0cm}{$\Sym^n(\tilde L)=\tilde L^{\,n}/S_n$} & \tcell{3.3cm}{$n$ free points on the covering} & \tcell{3.7cm}{$\Sym^n\eta_i$: the $n$-th power gate on $y_i$} & \tcell{4.1cm}{$N=\Theta(t^{2n}|H|^{2n})$;\\ $\Theta(N^{1/n})$ gates;\\ $d_Z=\Theta(N^{1/n})$ with a uniform positive gap}\\
\tcell{2.5cm}{$\cQ(Y_n,\cF)$\\ (Definition~\ref{def:bal})} & \tcell{3.0cm}{$Y_n=\tilde L^{\,n}/(K\rtimes S_n)$} & \tcell{3.3cm}{$n$ points on $L_0$ with one common sheet $w\in H$} & \tcell{3.7cm}{$\mu_I$: the gate on every $y_z$, $z\in I$ (Theorem~\ref{thm:balgates}, assuming $(\mathrm N_n)$)} & \tcell{4.1cm}{$N=\Theta(t^{2n}|H|)$;\\ $|\cA|$ addressable logical qudits}\\
\tcell{2.5cm}{$\cQ(Z_n,\cG)$\\ (Eq.~\eqref{eq:Zmarked})} & \tcell{3.0cm}{$Z_n=\tilde L^{\,n}/(K\rtimes S_{n-1})$} & \tcell{3.3cm}{the same, with one marked point} & \tcell{3.7cm}{$\mu_I$ with the polarized power $\fP_k'$ (Theorem~\ref{thm:marked})} & \tcell{4.1cm}{the same}\\
\tcell{2.5cm}{$\cQ_t$, $n=4$\\ (Definition~\ref{def:Qt})} & \tcell{3.0cm}{$Z_4=[X_4\times\Theta^4]/S_3$} & \tcell{3.3cm}{the four-dimensional sheaf complex $X_4/S_3$, thickened by $\Theta^4$} & \tcell{3.7cm}{$\mu_I$: $T$ on any subset $I$ of the principal qubits (Theorem~\ref{thm:main})} & \tcell{4.1cm}{$N=\Theta(t^{4}|H|)$; $\ge N^{1-\epsilon}$ gates;\\ $d_Z=\Theta(N/\log^3N)$,\\ $d_X=\Omega(N/\log^3N)$}\\
\tcell{2.5cm}{$\cQ_t$, two qubits\\ in every qudit} & \tcell{3.0cm}{the same} & \tcell{3.3cm}{the same} & \tcell{3.7cm}{$\sum_{z\in I}\gamma_z\mu_{\{z\}}$: $CS$ on any subset of the pairs (Corollary~\ref{cor:csbal})} & \tcell{4.1cm}{$\ge N^{1-\epsilon}$ $CS$ gates;\\ the same distances}\\
\end{tabular}
\end{ruledtabular}
\end{table*}

\subsection{Why the symmetric power has to be balanced}
\label{sec:wall}

The exponent $1/n$ of Theorem~\ref{thm:rs} is not a weakness of the local codes or of the graphs.

\begin{proposition}[Counting bound]\label{prop:wall}
Let $L$ and $\cF$ be as in Definition~\ref{def:symsheaf}, with non-zero stalks at the vertices and every vertex in at most $D_0$ triangles. For every $n$ and every non-zero section $s$, the $\sigma$-sector of $\cQ_n(L,\cF)$ has at most $|T(L)|$ logical qudits and distance $d_Z\le|T(L)|$, whereas
\begin{equation}\label{eq:wall}
N\ \ge\ |T(L)|\binom{|V(L)|+n-2}{n-1}\ \ge\ \frac{3^{\,n-1}\,|T(L)|^{n}}{D_0^{\,n-1}(n-1)!}.
\end{equation}
Hence the number $g$ of logical qudits that are addressed by the gates of Eq.~\eqref{eq:gatetable} and $d_Z$ are $O(N^{1/n})$, and $g\,d_Z^{\,n-1}=O(N)$.
\end{proposition}
\begin{proof}
The $\sigma$-sector is the image of $H^2(L,\cF)$, a quotient of $C^2(L,\cF)=\F_q^{T(L)}$. If it is non-zero, there are a class $[x]$ and a two-cycle $\eta'$ of $L$ with $\langle x,\eta'\rangle\ne0$; the section is non-zero at some vertex, so the chain $\zeta(\eta')$ of Lemma~\ref{lem:sigmasector} exists, it is a logical $\Zb$ operator of the $\sigma$-sector, and it has at most $|T(L)|$ cells. For the length, the cells in which one point is on a triangle $t$ and the other $n-1$ points are parked at a multiset $P$ of vertices are pairwise distinct two-cells of $\Sym^n(L)$ with non-zero stalks, and there are $|T(L)|\binom{|V(L)|+n-2}{n-1}$ of them. Finally $3|T(L)|\le D_0|V(L)|$, and $\binom{m+n-2}{n-1}\ge m^{n-1}/(n-1)!$.
\end{proof}

The classes and the cycles live on $L$, while the number of cells grows as the $n$-th power of the size of $L$. The cells $(t;P)$ in the proof show where the length goes: the $n-1$ parked points are spectators. Each of them can be parked anywhere on $L$ without changing the class, by the argument for $d_X$ in the proof of Theorem~\ref{thm:rs}, and each of them costs a factor $|V(L)|$ in the length. For $T$ gates ($n=4$) the number $g$ of addressed logical qudits and $d_Z$ are both $O(N^{1/4})$, and $g\,d_Z^3=O(N)$. Theorem~\ref{thm:rs} attains $g=\Theta(N^{1/4})$ within the degree budget, and $d_Z=\Theta(N^{1/4})$ when in addition $\lambda<\delta^\perp$.

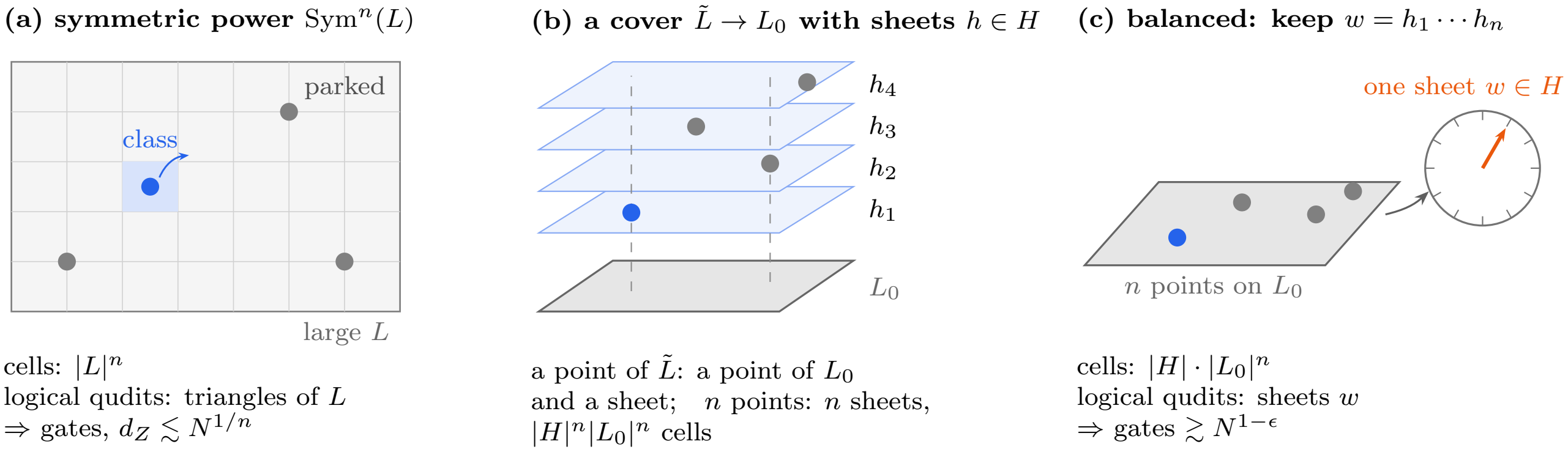
\begin{figure*}[t]
\centering
\begin{tikzpicture}[x=1cm,y=1cm,font=\footnotesize]
\begin{scope}
  \node[font=\footnotesize\bfseries,anchor=west] at (-0.2,3.35) {(a) symmetric power $\Sym^n(L)$};
  \fill[black!4] (0,0.2) rectangle (4.2,2.9);
  \draw[black!50,line width=0.5pt] (0,0.2) rectangle (4.2,2.9);
  \foreach \i in {1,2,3,4,5,6} \draw[black!18,line width=0.3pt] ({0.6*\i},0.2) -- ({0.6*\i},2.9);
  \foreach \j in {1,2,3,4} \draw[black!18,line width=0.3pt] (0,{0.2+0.54*\j}) -- (4.2,{0.2+0.54*\j});
  \fill[acc!18] (1.2,1.28) rectangle (1.8,1.82);
  \node[free] (fa) at (1.5,1.55) {};
  \draw[mv] ($(fa)+(0.10,0.10)$) to[bend left=30] ($(fa)+(0.42,0.34)$);
  \node[parked] at (0.6,0.74) {};
  \node[parked] at (3.0,2.36) {};
  \node[parked] at (3.6,0.74) {};
  \node[anchor=west,text=black!70] at (3.05,2.62) {parked};
  \node[anchor=south,text=acc] at (1.5,1.86) {class};
  \node[anchor=north east,text=black!60] at (4.2,0.2) {large $L$};
  \node[align=left,anchor=north west] at (-0.2,-0.15) {cells: $|L|^{n}$\\ logical qudits: triangles of $L$\\ $\Rightarrow$ gates, $d_Z\lesssim N^{1/n}$};
\end{scope}
\begin{scope}[shift={(5.7,0)}]
  \node[font=\footnotesize\bfseries,anchor=west] at (-0.2,3.35) {(b) a cover $\tilde L\to L_0$ with sheets $h\in H$};
  \fill[black!10] (0,0.2) -- (2.6,0.2) -- (3.4,0.75) -- (0.8,0.75) -- cycle;
  \draw[black!60,line width=0.6pt] (0,0.2) -- (2.6,0.2) -- (3.4,0.75) -- (0.8,0.75) -- cycle;
  \node[anchor=west,text=black!60] at (3.45,0.45) {$L_0$};
  \foreach \k/\op in {0/8,1/8,2/8,3/8} {
    \fill[acc!\op] (0,{1.05+0.45*\k}) -- (2.6,{1.05+0.45*\k}) -- (3.4,{1.55+0.45*\k}) -- (0.8,{1.55+0.45*\k}) -- cycle;
    \draw[acc!55,line width=0.4pt] (0,{1.05+0.45*\k}) -- (2.6,{1.05+0.45*\k}) -- (3.4,{1.55+0.45*\k}) -- (0.8,{1.55+0.45*\k}) -- cycle;
  }
  \draw[black!45,dashed,line width=0.4pt] (1.0,0.42) -- (1.0,2.75);
  \draw[black!45,dashed,line width=0.4pt] (2.5,0.52) -- (2.5,2.8);
  \node[free] at (1.0,1.27) {};
  \node[parked] at (2.5,1.80) {};
  \node[parked] at (1.7,2.20) {};
  \node[parked] at (2.9,2.68) {};
  \node[anchor=west] at (3.45,1.30) {$h_1$};
  \node[anchor=west] at (3.45,1.75) {$h_2$};
  \node[anchor=west] at (3.45,2.20) {$h_3$};
  \node[anchor=west] at (3.45,2.65) {$h_4$};
  \node[align=left,anchor=north west] at (-0.2,-0.15) {a point of $\tilde L$: a point of $L_0$\\ and a sheet;\quad $n$ points: $n$ sheets,\\ $|H|^{n}|L_0|^{n}$ cells};
\end{scope}
\begin{scope}[shift={(11.6,0)}]
  \node[font=\footnotesize\bfseries,anchor=west] at (-0.2,3.35) {(c) balanced: keep $w=h_1\cdots h_n$};
  \fill[black!10] (0,0.7) -- (2.6,0.7) -- (3.4,1.6) -- (0.8,1.6) -- cycle;
  \draw[black!60,line width=0.6pt] (0,0.7) -- (2.6,0.7) -- (3.4,1.6) -- (0.8,1.6) -- cycle;
  \node[free] at (1.0,1.0) {};
  \node[parked] at (2.5,1.25) {};
  \node[parked] at (1.7,1.38) {};
  \node[parked] at (2.9,1.5) {};
  \node[anchor=north,text=black!60] at (1.4,0.7) {$n$ points on $L_0$};
  \draw[black!55,line width=0.6pt] (4.3,1.75) circle (0.62);
  \foreach \a in {0,30,60,90,120,150,180,210,240,270,300,330} \draw[black!55,line width=0.4pt] ($(4.3,1.75)+(\a:0.52)$) -- ($(4.3,1.75)+(\a:0.62)$);
  \draw[acc2,line width=1.1pt,-{Stealth[length=4pt]}] (4.3,1.75) -- ($(4.3,1.75)+(60:0.5)$);
  \node[anchor=south,text=acc2] at (4.1,2.42) {one sheet $w\in H$};
  \draw[arr] (3.25,1.25) to[bend right=15] (3.72,1.5);
  \node[align=left,anchor=north west] at (-0.2,-0.15) {cells: $|H|\cdot|L_0|^{n}$\\ logical qudits: sheets $w$\\ $\Rightarrow$ gates $\gtrsim N^{1-\epsilon}$};
\end{scope}
\end{tikzpicture}
\caption{From the symmetric power to the balanced symmetric power. (a) In $\Sym^n(L)$ one point carries the class and $n-1$ points are parked; the parked points can sit anywhere, so the code has $|L|^n$ cells but only $|L|$ classes (Proposition~\ref{prop:wall}). (b) If $L=\tilde L$ covers a small complex $L_0$ with a group $H$ of deck transformations, each point also carries a sheet. (c) The balanced symmetric power identifies configurations with the same points on $L_0$ and the same product of sheets. A cell is a cell of $\Sym^n(L_0)$ with one element $w$ of $H$; moving any one point to another sheet turns the dial. The logical qudits are labeled by $w$, and the number of cells is linear in $|H|$.}
\label{fig:balance}
\end{figure*}

To do better the spectators must be put to work [Fig.~\ref{fig:balance}]. Suppose that $L=\tilde L$ is a covering of a small complex $L_0$ with a group $H$ of deck transformations, so that a point of $\tilde L$ is a point of $L_0$ together with a sheet $h\in H$. A configuration of $n$ points is then a configuration on the base together with $n$ sheets $h_1,\dots,h_n$. We shall build classes that depend on the sheets only through the product $h_1\cdots h_n$. Then nothing is lost if two configurations with the same base points and the same product of sheets are identified: this is the quotient by the group $K$ of the tuples with $h_1\cdots h_n=1$. In the quotient a parked point is no longer a spectator, because moving it to another sheet changes the total sheet, and with it the logical qudit that a gate addresses. The count becomes
\begin{equation}\label{eq:balcount}
N\sim|H|\cdot|L_0|^{n}\qquad\text{instead of}\qquad N\sim|H|^{n}\cdot|L_0|^{n},
\end{equation}
and the logical qudits will be labeled by $H$. For a base of polylogarithmic size, this is almost linear.
Two things are needed to make this work. With constant coefficients it would be of no use, because the unit is the only section, and it lives in the trivial character sector of $H$; we need a replacement of the unit in every sector. And the distance of the quotient has to be controlled. The first is supplied by the character codewords of Ref.~\cite{TZ2026}; the second is the subject of Secs.~\ref{sec:dZ} and \ref{sec:dX}.

\subsection{Covers and character codewords}
\label{sec:covers}

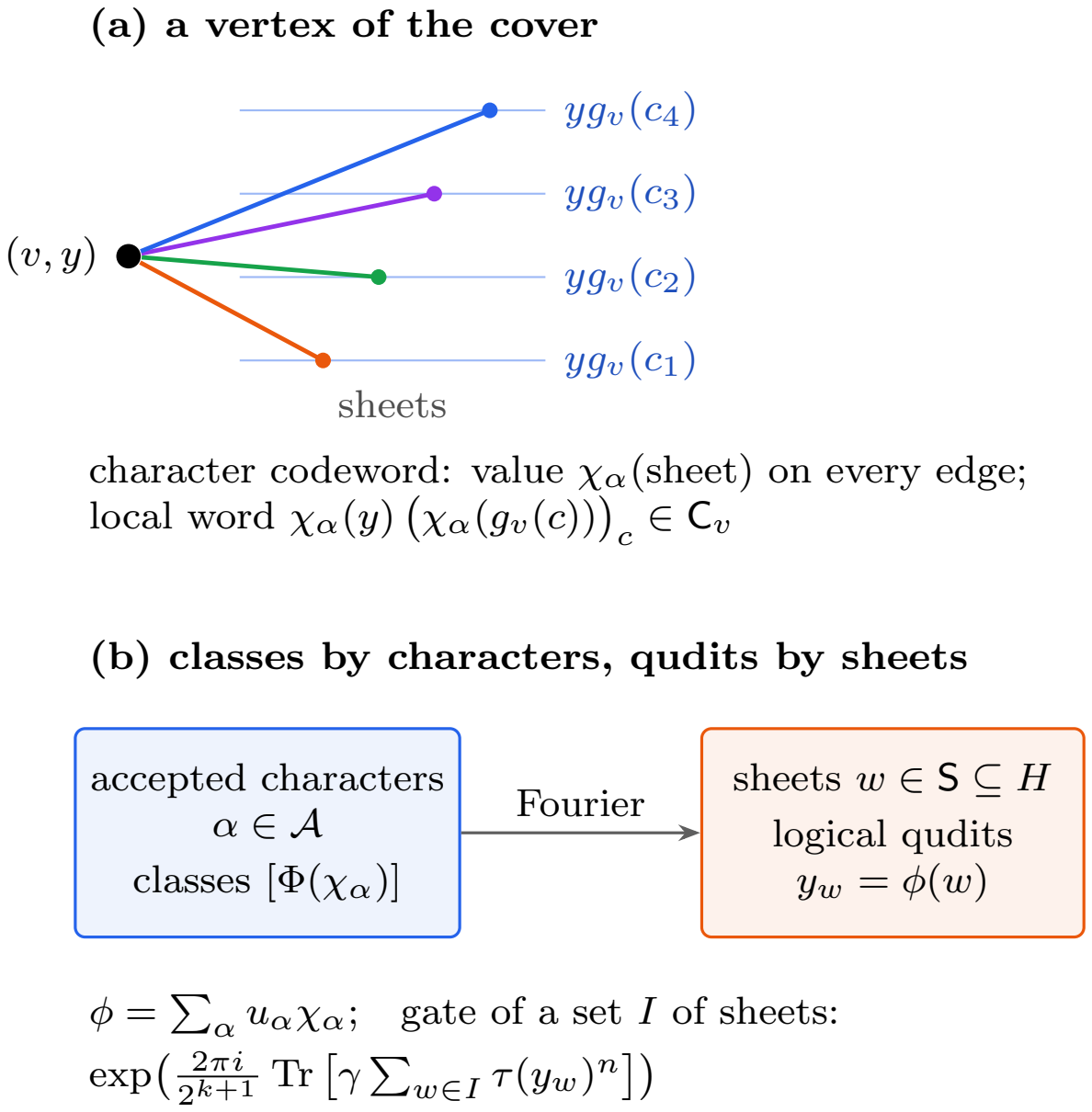
\begin{figure}[tb]
\centering
\begin{tikzpicture}[x=1cm,y=1cm,font=\footnotesize]
\begin{scope}
  \node[font=\footnotesize\bfseries,anchor=west] at (-0.3,3.25) {(a) a vertex of the cover};
  \foreach \k in {0,1,2,3} \draw[acc!45,line width=0.4pt] (0.9,{0.85+0.6*\k}) -- (3.1,{0.85+0.6*\k});
  \node[anchor=west,text=acc!80!black] at (3.12,0.85) {$y g_v(c_1)$};
  \node[anchor=west,text=acc!80!black] at (3.12,1.45) {$y g_v(c_2)$};
  \node[anchor=west,text=acc!80!black] at (3.12,2.05) {$y g_v(c_3)$};
  \node[anchor=west,text=acc!80!black] at (3.12,2.65) {$y g_v(c_4)$};
  \node[circle,fill=black,inner sep=0pt,minimum size=5pt] (v) at (0.1,1.6) {};
  \node[anchor=east] at (0.0,1.6) {$(v,y)$};
  \draw[acc2,line width=0.9pt] (v) -- (1.5,0.85);
  \draw[acc3,line width=0.9pt] (v) -- (1.9,1.45);
  \draw[acc4,line width=0.9pt] (v) -- (2.3,2.05);
  \draw[acc,line width=0.9pt] (v) -- (2.7,2.65);
  \fill[acc2] (1.5,0.85) circle (1.6pt);
  \fill[acc3] (1.9,1.45) circle (1.6pt);
  \fill[acc4] (2.3,2.05) circle (1.6pt);
  \fill[acc] (2.7,2.65) circle (1.6pt);
  \node[anchor=north,text=black!70] at (2.0,0.75) {sheets};
  \node[align=left,anchor=north west] at (-0.3,0.3) {character codeword: value $\chi_\alpha(\text{sheet})$ on every edge;\\ local word $\chi_\alpha(y)\,\big(\chi_\alpha(g_v(c))\big)_{c}\in\sC_v$};
\end{scope}
\begin{scope}[shift={(0,-4.55)}]
  \node[font=\footnotesize\bfseries,anchor=west] at (-0.3,3.25) {(b) classes by characters, qudits by sheets};
  \node[draw=acc,fill=acc!8,rounded corners=2pt,line width=0.6pt,minimum width=2.75cm,minimum height=1.5cm,align=center] (A) at (1.1,2.0) {accepted characters\\ $\alpha\in\cA$\\[2pt] classes $[\Phi(\chi_\alpha)]$};
  \node[draw=acc2,fill=acc2!8,rounded corners=2pt,line width=0.6pt,minimum width=2.75cm,minimum height=1.5cm,align=center] (B) at (5.6,2.0) {sheets $w\in\sS\subseteq H$\\[2pt] logical qudits\\ $y_w=\phi(w)$};
  \draw[arr] (A.east) -- node[above,text=black] {Fourier} (B.west);
  \node[align=left,anchor=north west] at (-0.3,0.95) {$\phi=\sum_\alpha u_\alpha\chi_\alpha$;\quad gate of a set $I$ of sheets:\\[2pt] $\exp\!\big(\tfrac{2\pi i}{2^{k+1}}\Tr\big[\gamma\sum_{w\in I}\tau(y_w)^{n}\big]\big)$};
\end{scope}
\end{tikzpicture}
\caption{Character codewords and addressing. (a) The edges at a vertex $(v,y)$ of an $H$-graph lead to the sheets $y\,g_v(c)$, one for every color $c$. A character codeword takes the value $\chi_\alpha(x)$ on every edge of the sheet $x$, and it exists if and only if the words $(\chi_\alpha(g_v(c)))_c$ are local codewords [Eq.~\eqref{eq:accept}]. (b) The classes of the balanced code are indexed by the accepted characters. In the Fourier-dual basis the logical qudits are the values $y_w=\phi(w)$ of a function $\phi\in\cX_\cA$ on an information set $\sS$ of sheets, and the Pontryagin cycle $\mu_I$ applies the $n$-th power gate to the qudits of any chosen set $I\subseteq\sS$ (Theorem~\ref{thm:balgates}).}
\label{fig:character}
\end{figure}

\emph{Graphs with a group action.} Let $H$ be a finite abelian group of odd order whose exponent divides $q-1$. An \emph{$H$-graph} is a bipartite graph $\tilde G$ with a free action of $H$ that preserves the two sides; it is a cover of the base graph $\bar G=\tilde G/H$, which may have parallel edges. After a choice of one lift of every base vertex and base edge, the vertices of $\tilde G$ are the pairs $(v,x)$ and its edges the pairs $(e,x)$ with $v\in V(\bar G)$, $e\in E(\bar G)$, and $x\in H$, the \emph{sheet}, on which $H$ acts by translation. The edge $(e,x)$ joins the vertices $(v,x\,g_v(e)^{-1})$ for the two ends $v$ of $e$, where the $g_v(e)\in H$ are the \emph{voltages}. We assume that the base graph is $\Delta$-regular and that its edges are colored by a set $S$ of $\Delta$ colors in such a way that every vertex has exactly one edge of each color, and we write $g_v(c)$ for the voltage at $v$ of the edge of color $c$. The edges at the vertex $(v,y)$ are then the edges of color $c$ on the sheets $y\,g_v(c)$, $c\in S$ [Fig.~\ref{fig:character}(a)].

\emph{Invariant Reed--Solomon sheaves.} Let $\zeta:S\to\F_q$, $c\mapsto\zeta_c$, be injective, let $k_0<\Delta$, and let $\varsigma_v:S\to\F_q^\times$ be \emph{multipliers}, one function for every base vertex. The sheaf $\cL$ on $\tilde G$ has at every vertex $(v,x)$ the stalk code
\begin{equation}\label{eq:grsstalk}
\sC_v=\varsigma_v\odot\RS_{k_0}(\zeta)=\big\{\big(\varsigma_v(c)\,f(\zeta_c)\big)_{c\in S}:\ \deg f<k_0\big\},
\end{equation}
a generalized Reed--Solomon code that is the same on all sheets. For $\varsigma\equiv1$ this is the sheaf $\cR_{k_0}$ of Sec.~\ref{sec:rscodes}, with the labels $\zeta_c$. Lemma~\ref{lem:grs} holds with the multipliers, which are units: the lift $\tilde\cL$ evaluates at the Teichm\"uller points with lifted multipliers, and the Schur power $\cL^{[n]}$ has the stalk codes $\varsigma_v^n\odot\RS_{\kappa_n}(\zeta)$. The group $H$ acts on the cochains and chains of $(\tilde G,\cL)$, which are free modules over the group ring $\F_q[H]$.

\emph{Characters.} Under the assumptions on $H$ the characters $\chi_\alpha:H\to\F_q^\times$, with $\alpha$ in the dual group, form a basis of the $\F_q$-valued functions on $H$,
\begin{equation}\label{eq:fourier}
\phi=\sum_\alpha u_\alpha\chi_\alpha,\qquad u_\alpha=\frac1{|H|}\sum_{w\in H}\phi(w)\,\chi_\alpha(w)^{-1},
\end{equation}
and they lift to the characters $\tau\circ\chi_\alpha$ with values in $\cW_j$.

\begin{definition}[Character codewords]\label{def:charcode}
A character $\chi_\alpha$ is \emph{accepted} by $\cL$ if there is a section $s_\alpha\in H^0(\tilde G,\cL)$ whose value on every edge $(e,x)$ is $\chi_\alpha(x)$; this section is the \emph{character codeword} of $\alpha$. We write $\cA$ for the set of accepted characters and $\cX_\cA$ for their span, a space of functions on $H$ of dimension $|\cA|$.
\end{definition}

By the description of the edges at a vertex, the local word of a character codeword at $(v,y)$ is $\chi_\alpha(y)\,\big(\chi_\alpha(g_v(c))\big)_{c\in S}$. Hence
\begin{equation}\label{eq:accept}
\alpha\in\cA\iff\big(\chi_\alpha(g_v(c))\big)_{c\in S}\in\sC_v\ \ \text{for all }v\in V(\bar G).
\end{equation}
Acceptance is a condition on the base graph: the voltages, seen through the character, have to be local codewords. For a trivial cover, $g\equiv1$, it says that the constant word is a local codeword, which is the unit of Sec.~\ref{sec:rscodes} in every character sector. For the covers of Ref.~\cite{TZ2026} the voltages are products of powers of linear functions of the color, Eq.~\eqref{eq:accept} holds when the exponents are small, and this happens for $|H|^{1-\epsilon_0}$ characters (Lemma~\ref{lem:hyp}). A character codeword vanishes nowhere. The character codewords are the units of the balanced construction, one in every accepted character sector.

\subsection{The balanced symmetric power}
\label{sec:balpower}

Let $\tilde G_1$, $\tilde G_2$ be $H$-graphs with invariant Reed--Solomon sheaves $\cL_1$, $\cL_2$ and base graphs $\bar G_1$, $\bar G_2$, and let $\tilde L=\tilde G_1\times\tilde G_2$ with the sheaf $\cL_1\bx\cL_2$ and $L_0=\bar G_1\times\bar G_2$.

\begin{definition}[Balanced symmetric power]\label{def:bal}
Let $X^\uparrow=\tilde L^{\,n}=(\tilde G_1\times\tilde G_2)^n$, with the triangulation of Sec.~\ref{sec:lattice} and the sheaf $\cF=(\cL_1\bx\cL_2)^{\bx n}$. The group $H^{2n}$ acts on $X^\uparrow$ by translation of the sheets of the $2n$ graph coordinates and $S_n$ by permutation of the $n$ points. Let
\begin{equation}\label{eq:Yn}
\begin{gathered}
K=\{h\in H^{2n}:\,h_1h_2\cdots h_{2n}=1\},\\
Y_n=X^\uparrow\big/(K\rtimes S_n),
\end{gathered}
\end{equation}
with the cochains $C^\bullet(Y_n,\cF)=C^\bullet(X^\uparrow,\cF)^{K\rtimes S_n}$. The code $\cQ(Y_n,\cF)$ is the two-form sheaf code of Sec.~\ref{sec:fq} on $Y_n$.
\end{definition}

For $n=1$ this is the balanced (lifted) product $\tilde G_1\times_H\tilde G_2$ of Refs.~\cite{BreuckmannEberhardt2021,PanteleevKalachev2022}. In general $Y_n$ is the quotient by $S_n$ of the balanced product of $2n$ graphs, and we call it the \emph{balanced symmetric power} of the cover $\tilde L\to L_0$.

\begin{proposition}[Structure of $Y_n$]\label{prop:structure}
\textup{(a)} $K\rtimes S_n$ acts freely on the simplices of $X^\uparrow$ of dimension $2n$ and $2n-1$.

\textup{(b)} The group $H=H^{2n}/K$ acts freely on the cells of $Y_n$, and $Y_n/H=\Sym^n(L_0)$. The stabilizer in $K\rtimes S_n$ of a cell of $X^\uparrow$ maps isomorphically onto the stabilizer in $S_n$ of its image in $L_0^{\,n}$.

\textup{(c)} Consequently $Y_n$ has exactly $|H|$ cells over every cell of $\Sym^n(L_0)$, namely that cell with one sheet $w\in H$, the product of the $2n$ sheets of a representative; it has $|H|\,|T(L_0)|^n(2n)!/(2^nn!)$ top simplices; and
\begin{equation}\label{eq:Nbal}
N=\dim C^2(Y_n,\cF)=|H|\cdot N_n(L_0),
\end{equation}
where $N_n(L_0)$ is the number \eqref{eq:Ncount} for the base, with $c_j=\prod_{i=1,2}\big(k_0|V(\bar G_i)|+j|E(\bar G_i)|\big)$. For base graphs with $t$ vertices on each side and fixed $\Delta$, $k_0$, $n$ this is $N=\Theta(t^{2n}|H|)$, and every stabilizer generator acts on a bounded number of qudits.
\end{proposition}
\begin{proof}
A simplex of $X^\uparrow$ is given by a cell of each of the $2n$ graphs, a vertex or an edge, and a step for each edge, as in Sec.~\ref{sec:lattice}. In a simplex of dimension $2n$ all coordinates are edges with distinct steps. In one of dimension $2n-1$ either all coordinates are edges and exactly two of them share a step, or one coordinate is a vertex and the others are edges with distinct steps.

(a) Let $(h,\pi)$ fix such a simplex. If $\pi$ maps a point $i$ to a point $i'\ne i$, the two graph coordinates of the point $i'$ are translates of those of the point $i$: in each of the two graphs the two coordinates are both vertices, or both edges with the same step. This requires two vertices, or two coincidences of steps, or one of each, which do not occur in dimension $2n$ and $2n-1$. So $\pi=\mathrm{id}$, and then $h=1$ because $H$ acts freely on each graph.

(b) Let $g\in H^{2n}$ map the orbit of a cell $c=(c_1,\dots,c_n)$ of $X^\uparrow$ to itself. After multiplying $g$ by an element of $K$ there is a permutation $\pi$ with $c_{\pi(i)}=g_ic_i$ for all points $i$, where $g_i\in H^2$ is the part of $g$ at the point $i$. Following a cycle of $\pi$ gives $c_i=\big(\prod_{l}g_{l}\big)c_i$, the product over the points of the cycle. The action of $H^2$ on the cells of $\tilde L$ is free, so this product is $1\in H^2$ for every cycle, and the product of all $2n$ entries of $g$ is $1$: $g\in K$. So $H^{2n}/K$ acts freely on the cells of $Y_n$, and $Y_n/H=X^\uparrow/(H^{2n}\rtimes S_n)=L_0^{\,n}/S_n$. The same computation shows that for every $\pi$ that fixes the image of $c$ in $L_0^{\,n}$ the unique $g\in H^{2n}$ with $\pi c=gc$ lies in $K$, which is the statement on the stabilizers.

(c) The first statement is (b). $L_0^{\,n}$ has $|E(\bar G_1)|^n|E(\bar G_2)|^n(2n)!$ top simplices, $|T(L_0)|=2|E(\bar G_1)||E(\bar G_2)|$, and $S_n$ acts freely on them. The invariant cochains on the orbit of a cell are the invariants of its stalk under the stabilizer; by (b) these are the same as for the image cell in $\Sym^n(L_0)$ with the stalks of the same dimensions, and $H$ permutes the cells over it freely. This gives Eq.~\eqref{eq:Nbal}, and the proof of Theorem~\ref{thm:rs}(a) gives the count for the base and the bound on the weights.
\end{proof}

The unbalanced symmetric power $\Sym^n(\tilde L)$ of the same cover has $\Theta(t^{2n}|H|^{2n})$ cells; the quotient by $K$ divides this by $|H|^{2n-1}$.

\subsection{Classes, cycles, and gates}
\label{sec:balgates}

\emph{Classes.} Fix marked base edges $b_1\in E(\bar G_1)$, $b_2\in E(\bar G_2)$ and let $\hat b$ be the triangle of the square $b_1\times b_2$ of $L_0$ in which the first coordinate moves first. For $\alpha\in\cA$ let $s_\alpha=s^{(1)}_\alpha\otimes s^{(2)}_\alpha$ be the product of the two character codewords, a section on $\tilde L$ whose value on a triangle with the sheets $(x_1,x_2)$ is $\chi_\alpha(x_1x_2)$, and let $x_\alpha\in C^2(\tilde L,\cL_1\bx\cL_2)$ take the value $\chi_\alpha(x_1x_2)$ on the triangle over $\hat b$ with the sheets $(x_1,x_2)$ and vanish on the triangles that do not lie over $\hat b$. For $\phi=\sum_{\alpha\in\cA}u_\alpha\chi_\alpha\in\cX_\cA$ put
\begin{equation}\label{eq:Phi}
\Phi(\phi)=\sum_{\alpha\in\cA}u_\alpha\,\sigma_{s_\alpha}(x_\alpha),
\end{equation}
with $\sigma_s(x)$ as in Eq.~\eqref{eq:sigmas}. By Sec.~\ref{sec:symsheaf} this is an $S_n$-invariant cocycle on $X^\uparrow$. On a two-face $f$ of a top simplex $T$ whose $2n$ edges have the sheets $x_1,\dots,x_{2n}$, the view of $\sigma_{s_\alpha}(x_\alpha)$ is, by Eq.~\eqref{eq:sigmas}, the number of points $i$ for which $\pr_if$ is a triangle over $\hat b$, times $\chi_\alpha(x_1\cdots x_{2n})$. Therefore
\begin{equation}\label{eq:Phiview}
\begin{gathered}
\Phi(\phi)_T(f)=\phi(w)\cdot\#\{i:\ \pr_if\text{ lies over }\hat b\},\\
w=x_1x_2\cdots x_{2n}:
\end{gathered}
\end{equation}
the views depend on the sheets through the total sheet $w$ only. A cochain is determined by its views, so $\Phi(\phi)$ is invariant under $K$, and it is a two-cocycle of $Y_n$. Here one point carries the function $\phi$ on the total sheet, and the other points carry the character codewords.

\emph{Cycles.} Let $n=2^k$. We consider the following condition on the two sheaves.

\smallskip
\noindent\emph{Condition $(\mathrm N_n)$.} For $i=1,2$ there is a one-cycle $z^{(i)}$ of the lifted Schur power $\tilde\cL_i^{[n]}$ on $\tilde G_i$, over $\cW_{k+1}$, that is \emph{normalized} at the marked edge: $z^{(i)}(b_i,x)=\delta_{x,1}$ for $x\in H$.
\smallskip

\noindent Its translates $z^{(i)}_w(e,x)=z^{(i)}(e,x/w)$, $w\in H$, are cycles with $z^{(i)}_w(b_i,x)=\delta_{x,w}$. For a set $I\subseteq H$ of sheets let
\begin{equation}\label{eq:muI}
\mu^\uparrow_I=\sum_{w\in I}\ \sum_{w_1w_2\cdots w_{2n}=w}z^{(1)}_{w_1}\times z^{(2)}_{w_2}\times\dots\times z^{(1)}_{w_{2n-1}}\times z^{(2)}_{w_{2n}}
\end{equation}
be the sum of the product chains of Eq.~\eqref{eq:EZ} on $X^\uparrow$.

\begin{lemma}[Closed form for several sections]\label{lem:several}
In the situation of Theorem~\ref{thm:closed}, on $L^n$ or on one of its quotients, let $\tilde a=\sum_\alpha\tilde u_\alpha\,\sigma_{\tilde s_\alpha}(\tilde x_\alpha)$ be a finite sum in which the $\tilde s_\alpha$ are sections modulo $2$. For every symmetric $c$,
\begin{equation}\label{eq:several}
\big\langle\fP_k(\tilde a),\mu_c\big\rangle=\sum_{\mathbf t}c(\mathbf t)\prod_{i=1}^{n}\tilde Y_i(\mathbf t),
\end{equation}
with $\tilde Y_i(\mathbf t)=\sum_\alpha\tilde u_\alpha\,\tilde x_\alpha(t_i)\prod_{l\ne i}\tilde s_\alpha(v_0(t_l))(t_l)$, where the sum is over the tuples of triangles, on a quotient over their orbits.
\end{lemma}
\begin{proof}
The first two steps of the proof of Theorem~\ref{thm:closed} apply with $A_i=\sum_\alpha\tilde u_\alpha\,\tilde x_\alpha(t_i)\,\iota_i\cup\Phi_{i,\alpha}$, where $\Phi_{i,\alpha}$ is the zero-cochain $\Phi_i$ of the section $\tilde s_\alpha$. They used only that $A_i$ is a multiple of $\iota_i$ by a zero-cochain that is constant modulo $2$, and on a block-type simplex the product of the $n$ values at the end $T\times\{0\}$ is $\prod_i\tilde Y_i(\mathbf t)$.
\end{proof}

\begin{theorem}[Gates on the balanced symmetric power]\label{thm:balgates}
Let $n=2^k$ and assume $(\mathrm N_n)$.
\begin{enumerate}
\item[\textup{(a)}] The chain $\mu^\uparrow_I$ is invariant under $K\rtimes S_n$ and defines a Pontryagin cycle $\mu_I$ of level $k$ on $Y_n$. Hence $\langle\fP_k(\,\cdot\,),\mu_I\rangle$ is a function on $H^2(Y_n,\cF)$, and $U^\gamma_{\mu_I}$ of Eq.~\eqref{eq:Umu} is a logical gate of $\cQ(Y_n,\cF)$ of bounded depth.
\item[\textup{(b)}] For every $\phi\in\cX_\cA$ and every $I\subseteq H$,
\begin{equation}\label{eq:balgate}
\big\langle\fP_k\big(\Phi(\phi)\big),\mu_I\big\rangle=\sum_{w\in I}\tau\big(\phi(w)\big)^{n}\quad\text{in }\cW_{k+1}.
\end{equation}
\item[\textup{(c)}] The map $\phi\mapsto[\Phi(\phi)]$ from $\cX_\cA$ to $H^2(Y_n,\cF)$ is linear and injective. Let $\sS\subseteq H$ be an information set of $\cX_\cA$, $|\sS|=|\cA|$, and $\phi_z\in\cX_\cA$, $z\in\sS$, the interpolation basis, $\phi_z(z')=\delta_{zz'}$ for $z'\in\sS$. The $|\cA|$ classes $[\Phi(\phi_z)]$ are linearly independent, and for every $I\subseteq\sS$ the gate $U^\gamma_{\mu_I}$ multiplies the code state of the class $\sum_{z\in\sS}y_z[\Phi(\phi_z)]$, $y\in\F_q^{\sS}$, by
\begin{equation}\label{eq:balphase}
\exp\!\Big(\frac{2\pi i}{2^{k+1}}\Tr\Big[\gamma\sum_{z\in I}\tau(y_z)^{n}\Big]\Big).
\end{equation}
\end{enumerate}
\end{theorem}
\begin{proof}
(a) Every summand of Eq.~\eqref{eq:muI} is a product of cycles of the sheaves $\tilde\cL_i^{[n]}$ and hence, as in Lemma~\ref{lem:muc}, a top cycle of the $n$-th Schur power of $\tilde\cF$ on $X^\uparrow$. An element $h\in K$ translates the summand of $(w_1,\dots,w_{2n})$ to that of $(h_1w_1,\dots,h_{2n}w_{2n})$, with the same product, and a permutation of the points permutes the $n$ two-dimensional factors, with the sign $+1$. So $\mu^\uparrow_I$ is invariant, and $\mu_I$ is the chain on $Y_n$ that takes on an orbit the value of $\mu^\uparrow_I$ on its simplices. By Proposition~\ref{prop:structure}(a) the star of a wall of $Y_n$ is the star of any wall above it, so Eq.~\eqref{eq:pcycle} holds on $Y_n$, and Theorem~\ref{thm:sheafpont} applies. The depth is bounded as in Theorem~\ref{thm:cs}(b), by Proposition~\ref{prop:structure}(c).

(b) Choose the lifts $\tilde x_\alpha=\tau\circ x_\alpha$ and lifts $\tilde s_\alpha$ of the character codewords that are equivariant, $\tilde s_\alpha(v,yx)=\tau(\chi_\alpha(x))\,\tilde s_\alpha(v,y)$. Then $\tilde s_\alpha(v_0(t))(t)=\tau(\chi_\alpha(x_1x_2))\,\vartheta_\alpha$ for a triangle $t$ over $\hat b$ with the sheets $(x_1,x_2)$, where $\vartheta_\alpha\equiv1$ modulo $2$ depends on $\alpha$ only. We apply Lemma~\ref{lem:several} on $Y_n$; $\mu_I$ is the chain $\mu_c$ of the symmetric function $c(\mathbf t)=\sum_{w\in I}\sum_{w_1\cdots w_{2n}=w}\prod_i(z^{(1)}_{w_{2i-1}}\otimes z^{(2)}_{w_{2i}})(t_i)$ on the tuples of triangles of $\tilde L$. Since $x_\alpha$ vanishes off the triangles over $\hat b$, only the tuples $\mathbf t$ in which every $t_i$ lies over $\hat b$ contribute. Their $K$-orbits are labeled by the total sheet $w'$, the product of their $2n$ sheets $x_a$, and on them
\begin{align*}
\tilde Y_i(\mathbf t)&=\sum_\alpha\tilde u_\alpha\,\tau\big(\chi_\alpha(w')\big)\,\vartheta_\alpha^{\,n-1}=:\tilde Y(w'),\\
c(\mathbf t)&=\sum_{w\in I}\ \sum_{w_1\cdots w_{2n}=w}\ \prod_{a=1}^{2n}\delta_{x_a,w_a}=\mathbf 1_{w'\in I},
\end{align*}
by the normalization of the cycles. The function $\tilde Y$ does not depend on $i$, and $\tilde Y(w')\equiv\phi(w')$ modulo $2$. Hence the left-hand side of Eq.~\eqref{eq:balgate} is $\sum_{w\in I}\tilde Y(w)^n$, and $(\tau(a)+2r)^{2^k}\equiv\tau(a)^{2^k}$ modulo $2^{k+1}$.

(c) $\Phi$ is linear by Eq.~\eqref{eq:Phi}. If $\Phi(\phi)$ is a coboundary, then by (a) and (b) for $I=\{w\}$ we have $\tau(\phi(w))^n=\langle\fP_k(0),\mu_{\{w\}}\rangle=0$ for every $w\in H$, so $\phi=0$. The characters $\chi_\alpha$, $\alpha\in\cA$, are linearly independent functions on $H$, so $\cX_\cA$ is a code of length $|H|$ and dimension $|\cA|$; it has an information set $\sS$ with an interpolation basis. For $\phi=\sum_zy_z\phi_z$ one has $\phi(w)=y_w$ for $w\in\sS$, and Eq.~\eqref{eq:balphase} is Eq.~\eqref{eq:balgate} in Theorem~\ref{thm:sheafpont}.
\end{proof}

The theorem is the addressing scheme of Fig.~\ref{fig:character}(b). The $|\cA|$ logical qudits $y_z$ are labeled by sheets, and the Pontryagin cycle $\mu_I$ selects those of the set $I$: each of them receives its own gate of the $n$-th power, the same single-qudit gate as in Theorem~\ref{thm:rs}(c), and all other qudits $y_z$ are left alone. The $2^{|\cA|}$ subsets give pairwise different logical gates, and all of them have the same depth. There are no cross terms between different qudits, in contrast to Eq.~\eqref{eq:gatetable}: the multinomial gates on several qudits are traded for the number of single-qudit gates.

\subsection{One marked factor}
\label{sec:marked}

Condition $(\mathrm N_n)$ asks for cycles of the Schur power $\cL_i^{[n]}$ that are concentrated on one sheet over the marked edge. This cannot be taken for granted: the sheaf $\cL_i^{[n]}$ has many global sections, the products of $n$ character codewords, and every section is a linear condition on the values of the cycles over $b_i$. In Ref.~\cite{TZ2026} normalized cycles are obtained from sheaves whose local codes are rescaled by random scalars, one for every half-edge, which removes all global sections. We cannot rescale $\cL_i$ itself, since this would remove the character codewords as well. Instead we rescale it in \emph{one} of the $n$ points, the \emph{marked} point, and let the symmetric group permute the other $n-1$.

Let $\varpi_{i,v}:S\to\F_q^\times$ be \emph{half-edge multipliers}, and let
\begin{equation}\label{eq:PM}
\cP_i=\varpi_i\odot\cL_i,\qquad\cM_i=\cP_i*\cL_i^{[n-1]}=\varpi_i\odot\cL_i^{[n]}
\end{equation}
be the sheaves on $\tilde G_i$ with the stalk codes $\varpi_{i,v}\varsigma_{i,v}\odot\RS_{k_0}(\zeta)$ and $\varpi_{i,v}\varsigma_{i,v}^n\odot\RS_{\kappa_n}(\zeta)$. The \emph{marked} balanced symmetric power is
\begin{equation}\label{eq:Zmarked}
\begin{gathered}
Z_n=X^\uparrow\big/(K\rtimes S_{n-1}),\\
\cG=(\cP_1\bx\cP_2)\bx(\cL_1\bx\cL_2)^{\bx(n-1)},
\end{gathered}
\end{equation}
where $S_{n-1}$ permutes the points $2,\dots,n$, and the code is $\cQ(Z_n,\cG)$. Proposition~\ref{prop:structure} holds for $Z_n$ with $L_0^{\,n}/S_{n-1}$ as the base. The classes are those of Eq.~\eqref{eq:Phi} with the class at the marked point only,
\begin{equation}\label{eq:Phimarked}
\Phi'(\phi)=\sum_{\alpha\in\cA}u_\alpha\ \pr_1^*x_\alpha\cup\prod_{j=2}^{n}\pr_j^*s_\alpha ,
\end{equation}
and they are cocycles of $Z_n$ by Eq.~\eqref{eq:Phiview}.

\emph{The polarized power.} The Pontryagin power of a cochain of $\cG$ would have to be integrated over cycles of $\cG^{[n]}$, which involves $\cP^{[n]}$ and is of no use. We need the power in which every point is the marked one exactly once. For $a\in C^2(Z_n,\cG)$ and a point $i$ let $c_i^*a$ be the pull-back of $a$ under the transposition of the points $1$ and $i$; it is a cochain on $X^\uparrow/K$ with values in the sheaf $\cG_i$ that has the factor $\cP_1\bx\cP_2$ at the point $i$. Let $\mathsf e_1,\dots,\mathsf e_n$ be commuting formal variables with $\mathsf e_i^2=0$. For a lift $\tilde a$ put
\begin{equation}\label{eq:polar}
A=\sum_{i=1}^n\mathsf e_i\,c_i^*\tilde a,\qquad\fP'_k(\tilde a)=\big[\mathsf e_1\mathsf e_2\cdots\mathsf e_n\big]\ \fP_k(A),
\end{equation}
the coefficient of $\mathsf e_1\cdots\mathsf e_n$ in the Pontryagin power of the cochain $A$, whose values lie in the commutative ring $\cW_{k+1}[\mathsf e_1,\dots,\mathsf e_n]/(\mathsf e_i^2)$. It is a top cochain on $X^\uparrow/K$ that is invariant under $S_n$, and for a top chain $\mu$ of $Y_n$ we put $\langle\fP'_k(\tilde a),\mu\rangle=\sum_T\mu_T\,\fP'_k(\tilde a_T)(T)$ as in Eq.~\eqref{eq:Qmu}. For a closed lift, $\fP_k(A)=A^n$ and $\fP'_k(\tilde a)$ is the sum over the permutations $\pi$ of the cup products $c_{\pi(1)}^*\tilde a\cup\dots\cup c_{\pi(n)}^*\tilde a$: the full polarization of the $n$-th power.

\begin{theorem}[Marked balanced symmetric power]\label{thm:marked}
Let $n=2^k$.
\begin{enumerate}
\item[\textup{(a)}] Let $\mu$ be a top cycle of the sheaf $(\tilde\cM_1\bx\tilde\cM_2)^{\bx n}$ on $Y_n$, over $\cW_{k+1}$. Then $\langle\fP'_k(\tilde a),\mu\rangle$ depends only on the class of $\tilde a\bmod2$ in $H^2(Z_n,\cG)$, and
\begin{equation}\label{eq:Umarked}
U'^{\,\gamma}_\mu=\exp\!\Big(\frac{2\pi i}{2^{k+1}}\Tr\Big[\gamma\,\big\langle\fP'_k\big(\ell(\hat a)\big),\mu\big\rangle\Big]\Big)
\end{equation}
is a logical gate of $\cQ(Z_n,\cG)$, a product of commuting diagonal gates, one for every top simplex, of bounded depth.
\item[\textup{(b)}] Let $z^{(i)}$, $i=1,2$, be one-cycles of $\tilde\cM_i$ on $\tilde G_i$ over $\cW_{k+1}$ with $z^{(i)}(b_i,x)=\delta_{x,1}$, and let $\mu_I$ be the chain of Eq.~\eqref{eq:muI} formed with them. Then $\mu_I$ is a cycle as in \textup{(a)}, and for $\phi\in\cX_\cA$ and $I\subseteq H$
\begin{equation}\label{eq:markedgate}
\big\langle\fP'_k\big(\Phi'(\phi)\big),\mu_I\big\rangle=\sum_{w\in I}\tau\big(\phi(w)\big)^{n}.
\end{equation}
\item[\textup{(c)}] Under the hypothesis of \textup{(b)}, the statements of Theorem~\ref{thm:balgates}\textup{(c)} hold for $\cQ(Z_n,\cG)$, the classes $[\Phi'(\phi_z)]$, and the gates $U'^{\,\gamma}_{\mu_I}$: the code has $|\cA|$ logical qudits $y_z$, $z\in\sS$, and for every subset $I\subseteq\sS$ a circuit of bounded depth that applies the $n$-th power gate \eqref{eq:balphase} to the qudits of $I$ and acts trivially on the other qudits $y_z$.
\end{enumerate}
\end{theorem}
\begin{proof}
(a) The identities of Sec.~\ref{sec:pontsheaf} for the cup products and the Pontryagin square hold for cochains with values in any commutative ring, and $A$ is closed modulo $2$. Replacing $\tilde a$ by $\tilde a+d\tilde\chi+2\tilde y$ replaces $A$ by $A+dX+2Y$ with $X=\sum_i\mathsf e_ic_i^*\tilde\chi$ and $Y=\sum_i\mathsf e_ic_i^*\tilde y$. So the proof of Theorem~\ref{thm:sheafpont} applies to $A$ on the prism over $X^\uparrow/K$, and it remains to see that the coefficient of $\mathsf e_1\cdots\mathsf e_n$ of the contribution of a wall $\varrho$ vanishes. This coefficient is $\sum_{T\in\St(\varrho)}[T:\varrho]\,\mu_T\,\varphi(T)$, where $\varphi(T)$ is a sum of products of $n$ values, one of each of the cochains $c_1^*\tilde a,\dots,c_n^*\tilde a$, on cells that contain $\varrho$, viewed from $T$. The views of a value of $c_i^*\tilde a$ form an element of the stalk code of $\tilde\cG_i$ at $\varrho$. The product of the stalk codes of $\tilde\cG_1,\dots,\tilde\cG_n$ is the stalk code of $(\tilde\cM_1\bx\tilde\cM_2)^{\bx n}$, because every point is marked in exactly one of the $n$ sheaves and $\cP_i*\cL_i^{[n-1]}=\cM_i$. So the coefficient vanishes by the cycle condition. The invariance of $\fP'_k(\tilde a)$ under $S_n$ follows from that of $A$ under the simultaneous permutation of the points and of the variables. The statements on the circuit follow as in Theorems~\ref{thm:sheafpont} and~\ref{thm:cs}(b).

(b) The chain $\mu_I$ is a cycle of $(\tilde\cM_1\bx\tilde\cM_2)^{\bx n}$ on $Y_n$ by the proof of Theorem~\ref{thm:balgates}(a). By Eq.~\eqref{eq:Phimarked}, $c_i^*\Phi'(\phi)$ is the $i$-th summand of the class $\Phi(\phi)$ in Eq.~\eqref{eq:sigmas}, so that $A$ is $\Phi(\phi)$ with the $i$-th summand multiplied by $\mathsf e_i$. The proofs of Lemma~\ref{lem:several} and of Theorem~\ref{thm:balgates}(b) apply with $\mathsf e_iA_i$ in place of $A_i$. On a block-type simplex the product of the $n$ values is $\mathsf e_1\cdots\mathsf e_n\prod_i\tilde Y_i(\mathbf t)$, and the terms that were shown to vanish there still vanish. The coefficient of $\mathsf e_1\cdots\mathsf e_n$ is therefore the right-hand side of Eq.~\eqref{eq:balgate}.

(c) The proof of Theorem~\ref{thm:balgates}(c) used only (a) and (b).
\end{proof}

In the marked code the symmetric group is smaller, so $Z_n$ has $n$ times as many cells as $Y_n$, and the gate is a polynomial of the same degree in the qudits. What is gained is that the normalized cycles are now cycles of the rescaled sheaves $\cM_i$, for which they can be proved to exist (Lemma~\ref{lem:hyp}). The construction is the symmetric-product counterpart of a cup product of $n$ different code blocks, of which one carries a cochain and the others carry sections, as in Refs.~\cite{GTZ2026,TZ2026}; here the $n$ blocks are the $n$ points of a single block.

\subsection{The codes and the main theorem}
\label{sec:maincodes}

Theorem~\ref{thm:marked} reduces the gates to two properties of the covers: many accepted characters, and normalized cycles of the rescaled sheaves $\cM_i$. Both hold for the covers of Ref.~\cite{TZ2026}. The distances are a different matter. The $X$-distance can be bounded as in Refs.~\cite{DLV2024,TZ2026}, because pairs of Reed--Solomon codes of low rate are product-expanding \cite{PolishchukSpielman1994}. For the $Z$-distance the known arguments for balanced products \cite{PanteleevKalachev2022,LeverrierZemor2022,DLV2024,TZ2026} need product expansion of the \emph{dual} local codes of the different directions, and here this fails. The $2n$ directions of $Y_n$ carry only two types of graphs, and for two directions of the same type the dual tensor code $(\sC\otimes\sC')^\perp$ contains every word that is supported on the diagonal of $S\times S$ and orthogonal there to the Schur product $\sC*\sC'$; such a word has up to $\Delta$ non-zero entries, no two of them on a common row or column [Fig.~\ref{fig:diagonal}(a)]. The obstruction is tied to the gate: the generalized multiplication property \eqref{eq:pcycle} requires that the Schur powers of the local codes are proper subcodes.
A distance proof therefore has to tolerate the diagonal. We give one for the following variant of the construction, which differs from a direct use of the covers of Ref.~\cite{TZ2026} in four points.

\emph{(M1) The order of $H$ is prime to six.} We take $H=(\sK^\times)^t$ for a field $\sK$ of odd degree over $\F_2$. If $H$ has elements of order three, the walk of three equal points along a common color does not mix over the sheets, and the $Z$-distance drops by the number of solutions of $h^3=1$ in $H$.

\emph{(M2) The evaluation points are roots.} The local codes are Reed--Solomon codes in the variable $\zeta_c=(T_0+c)^{1/D}$, a $D$-th root of a shift of the color $c\in\sK$, for a fixed odd $D$. A character codeword is a polynomial of degree less than $k_0/D$ in $c$, hence of degree less than $k_0$ in $\zeta_c$, so the number of accepted characters is not affected. In the variable $\zeta$ every algebraic curve in $S\times S$ other than the diagonal that could support a light word of a dual tensor code has $D$ times its degree and becomes harmless for large $D$ (Theorem~\ref{d:thm:radical}).

\emph{(M3) The base graph is a doubled Cayley graph generated by involutions.} Then the walk in which several directions move along edges of one common color, which is what a diagonal word forces, is in every component a cover of the base graph, and it expands (Lemma~\ref{d:lem:walk}).

\emph{(M4) The second graph is a trivial cover of a fixed graph.} We take $\tilde G_2=H\times\Theta$ for the graph $\Theta$ with two vertices and three parallel edges. Then all growing directions are of one type, and the two-form code on the eight-dimensional complex is equivalent to a one-form code on a product of four graphs (Theorem~\ref{thm:proj}), which is the case that the filling theorem of Appendix~\ref{app:fill} reaches.

\begin{definition}[The codes $\cQ_t$]\label{def:Qt}
\emph{Local data.} Let $\nu=1/11$. Let $D$ be a power of three and $\theta_*>0$ as in Theorem~\ref{d:thm:radical} for $r_0=4$, $b_0=1$, and the rate $\varkappa_*$ of Appendix~\ref{app:local}. Let $\lambda_1=\min\{\lambda_*,\kappa_\star/8,1/20\}$ with $\lambda_*$ of Theorem~\ref{d:thm:fill} and $\kappa_\star$ of Proposition~\ref{prop:onestep}. Let $q_0$ be a power of two with $\lambda_0=2\sqrt{q_0}/(q_0+1)\le\lambda_1/3$, and $d_0=q_0+1$, $\delta=\lambda_1/3$, $d_s=\lceil34/\delta\rceil$. Let $\rho$ be odd and large and $\sK=\F_{2^\rho}$. Choose $2d_s$ distinct \emph{roots} $a_{\mathsf s,h}\in\sK$, $\mathsf s=\pm$, $1\le h\le d_s$, and disjoint \emph{bundles} $B_1,\dots,B_{d_0}\subseteq\sK$ of $b=\lfloor(2^\rho-2d_s)/d_0\rfloor$ elements that are not roots, with character cancellation $\lambda_{\rm col}=\lambda_1/3$ (Lemma~\ref{d:lem:bundles}). The colors are $S=\bigsqcup_jB_j$, and
\begin{equation*}
\Delta=d_0b,\qquad k_0=\lfloor\Delta/10\rfloor,\qquad\kappa_4=4k_0-3<\Delta/2 ,
\end{equation*}
so that $\nu\Delta\le k_0\le\Delta/10$.
The evaluation points are $\zeta_c=(T_0+c)^{1/D}$, $c\in S$, for an element $T_0$ of an extension of odd degree of $\sK$ as in Corollary~\ref{d:cor:spec}, and $\F'=\sK(T_0)$.

\emph{The growing graph.} Let $\sG$ be a finite group of order $t$ with involutions $\mathsf g_1,\dots,\mathsf g_{d_0}$ such that the normalized adjacency matrix of the Cayley graph has norm at most $\lambda_0$ on the functions of sum zero; the Ramanujan graphs of Ref.~\cite{Morgenstern1994} on $\mathrm{PSL}_2(\F_{q_0^{2e}})$ are of this kind for an unbounded sequence of $t$. Let $G_0$ be its bipartite double cover, with the vertices $(x,\pm)$, $x\in\sG$, and the perfect matchings $M_j:(x,\mathsf s)\leftrightarrow(\mathsf g_jx,-\mathsf s)$, and let $\bar G_1$ be the multigraph with one edge of color $c$ along $M_j$ for every $c\in B_j$; it is $\Delta$-regular with one edge of each color at every vertex. Let $H=(\sK^\times)^t$. For \emph{slopes} $\Lambda_{v,h}\in(\Z/(2^\rho-1))^t$, chosen as in Lemma~\ref{d:lem:walk}, $\tilde G_1$ is the $H$-graph over $\bar G_1$ with the voltages
\begin{equation}\label{eq:voltage}
g_v(c)=\prod_{h=1}^{d_s}\big(c-a_{\mathsf s(v),h}\big)^{\Lambda_{v,h}}\in H,
\end{equation}
where $\mathsf s(v)$ is the side of $v$. For \emph{offsets} $o_{v,h}\in\Z/(2^\rho-1)$ and half-edge multipliers $\varpi_v:S\to\F'^\times$, chosen as in Lemma~\ref{lem:hyp}, the sheaves on $\tilde G_1$ have the stalk codes
\begin{equation}\label{eq:sheavesQt}
\begin{aligned}
\cL_1&:\ \varsigma_v\odot\RS_{k_0}(\zeta),\qquad\varsigma_v(c)=\prod_{h}\big(c-a_{\mathsf s(v),h}\big)^{o_{v,h}},\\
\cP_1&:\ \varpi_v\varsigma_v\odot\RS_{k_0}(\zeta),\qquad\cM_1:\ \varpi_v\varsigma_v^4\odot\RS_{\kappa_4}(\zeta).
\end{aligned}
\end{equation}

\emph{The auxiliary graph.} Let $\Theta$ have two vertices and three edges $e_1,e_2,e_3$ between them, and let $\tilde G_2=H\times\Theta$, with $H$ acting on the first factor. The sheaf $\cL_2$ is the constant sheaf, with the local code $\langle(1,1,1)\rangle$ at both vertices; $\cP_2=\cM_2$ has the local codes $\langle(1,1,1)\rangle$ at the first and $\langle(1,1,a)\rangle$ at the second vertex, for some $a\in\F'\setminus\{0,1\}$.

\emph{The code.} $\cQ_t=\cQ(Z_4,\cG)$ is the code of Eq.~\eqref{eq:Zmarked} for $n=4$ over $\F'$, with the marked edges $b_1$, any edge of $\bar G_1$, and $b_2=e_1$.
\end{definition}

\begin{figure}[tb]
\centering
\begin{tikzpicture}[x=1cm,y=1cm,font=\footnotesize]
\tikzset{gr/.style={draw=acc,fill=acc!10,line width=0.8pt,rounded corners=3pt,minimum width=1.2cm,minimum height=0.95cm,align=center,inner sep=1pt},
         grm/.style={draw=acc2,fill=acc2!12,line width=0.8pt,rounded corners=3pt,minimum width=1.2cm,minimum height=0.95cm,align=center,inner sep=1pt}}
\node[grm] (g1) at (0,0) {$\tilde G_1$\\ $\cP_1$};
\node[gr] (g2) at (1.6,0) {$\tilde G_1$\\ $\cL_1$};
\node[gr] (g3) at (3.2,0) {$\tilde G_1$\\ $\cL_1$};
\node[gr] (g4) at (4.8,0) {$\tilde G_1$\\ $\cL_1$};
\node[draw=black!60,line width=0.6pt,rounded corners=2pt,inner sep=3pt] (K) at (2.4,-1.4) {one sheet: $h_1h_2h_3h_4=w$};
\foreach \g in {g1,g2,g3,g4} \draw[black!55,line width=0.5pt] (\g.south) -- (K.north);
\draw[decorate,decoration={brace,amplitude=4pt},line width=0.5pt] (1.05,0.62) -- (5.35,0.62);
\node[anchor=south] at (3.2,0.78) {$S_3$};
\node[anchor=south,text=acc2] at (0,0.6) {marked};
\node at (5.8,0) {$\times$};
\begin{scope}[shift={(6.6,0)}]
  \draw[black!70,line width=0.7pt] (0,0.5) to[bend right=55] (0,-0.5);
  \draw[black!70,line width=0.7pt] (0,0.5) -- (0,-0.5);
  \draw[black!70,line width=0.7pt] (0,0.5) to[bend left=55] (0,-0.5);
  \fill[black] (0,0.5) circle (1.7pt);
  \fill[black] (0,-0.5) circle (1.7pt);
  \node[anchor=south] at (0,0.6) {$\Theta^4$};
  \node[anchor=north,text=black!70] at (0,-0.6) {$e_1,e_2,e_3$};
\end{scope}
\node[align=center,anchor=north] at (3.0,-1.95) {$X_4/S_3$: four graph directions, one-form code\\[2pt] $H_2(Z_4)\cong H_1(X_4/S_3)$};
\end{tikzpicture}
\caption{The four-dimensional sheaf complex behind the codes $\cQ_t$. Four copies of one growing graph $\tilde G_1$, a cover with deck group $H$, are balanced against each other: a cell of $X_4$ is a tuple of base cells with one sheet. One factor is marked and carries the rescaled sheaf $\cP_1$; the symmetric group $S_3$ permutes the other three, which carry the sheaf $\cL_1$ with its character codewords. The eight-dimensional complex $Z_4$ of the fourth Pontryagin power is this complex thickened by four copies of the fixed graph $\Theta$ with three parallel edges, and its two-form code is equivalent, up to constants, to the one-form code on $X_4/S_3$ (Theorem~\ref{thm:proj}).}
\label{fig:fourgraphs}
\end{figure}
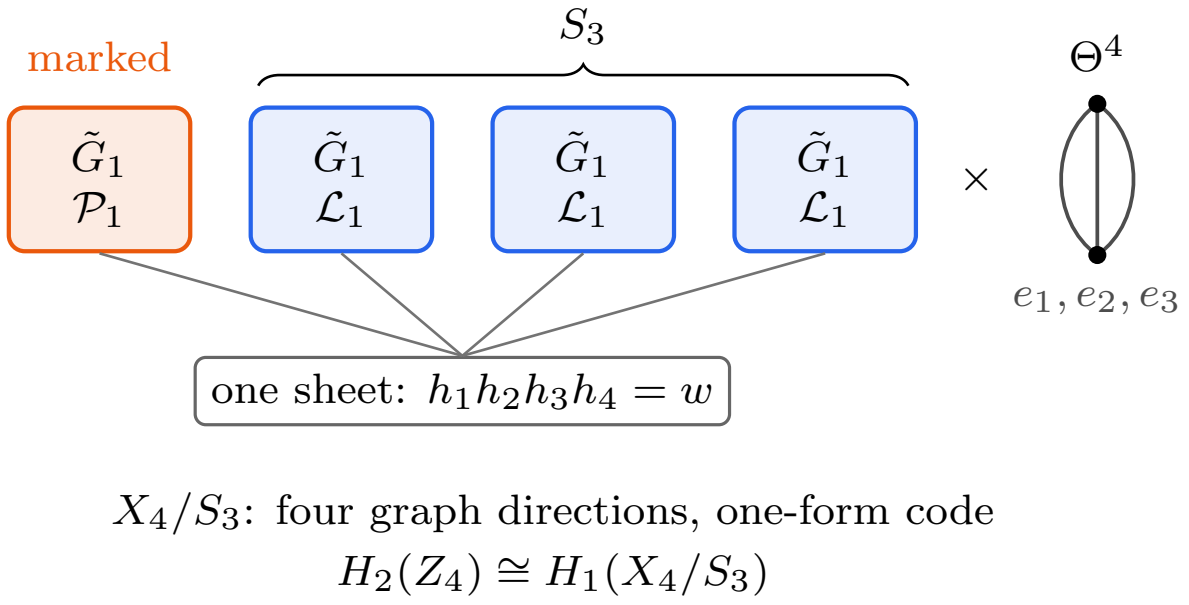

Since the voltages of $\tilde G_2$ are trivial, $\tilde G_1\times_H\tilde G_2=\tilde G_1\times\Theta$, and
\begin{equation}\label{eq:Z4}
Z_4=\big[X_4\times\Theta^4\big]\big/S_3,\qquad X_4=\tilde G_1\times_H\tilde G_1\times_H\tilde G_1\times_H\tilde G_1 .
\end{equation}
Here $X_4$ is the balanced product of four copies of the growing graph, a \emph{four-dimensional sheaf complex} with the sheaf $\cP_1\bx\cL_1\bx\cL_1\bx\cL_1$ of one marked and three unmarked Reed--Solomon factors, and $\Theta^4$ is a fixed finite complex (Fig.~\ref{fig:fourgraphs}).

\begin{theorem}[Addressable $T$ and $CS$ gates with almost linear distances]\label{thm:main}
For every $\epsilon>0$ there are a finite field $\F'$ of characteristic two, a degree $\Delta$, and, for an unbounded sequence of integers $t$, codes $\cQ_t$ as in Definition~\ref{def:Qt} on the complexes $Z_4$ of Eq.~\eqref{eq:Z4}, with deck groups $H$ of order prime to six and $\log|H|=\Theta(t)$, such that
\begin{enumerate}
\item[\textup{(a)}] $\cQ_t$ has $N=\Theta(t^4|H|)$ qudits over $\F'$; every stabilizer generator acts on a bounded number of qudits, and every qudit lies in a bounded number of generators;
\item[\textup{(b)}] $d_Z(\cQ_t)=\Theta(t|H|)=\Theta(N/\log^3N)$;
\item[\textup{(c)}] $d_X(\cQ_t)=\Omega(t|H|)=\Omega(N/\log^3N)$;
\item[\textup{(d)}] $\cQ_t$ has at least $N^{1-\epsilon}$ logical qubits with individually addressable logical $T$ gates: for every subset of them there is a circuit $U'^{\,\gamma}_{\mu_I}$ of bounded depth that applies $T$ to the qubits of the subset and the identity to the others. Likewise it has $N^{1-\epsilon}$ individually addressable $CS$ gates on disjoint pairs of logical qubits.
\end{enumerate}
Here $d_Z$ is the minimum number of two-cells in the support of a two-cycle of $Z_4$ that is not a boundary, and $d_X$ that of a two-cocycle that is not a coboundary: these are the distances of the full code, not only of the addressed logical qubits. The implied constants depend on $\epsilon$ only. After restriction of scalars to $\F_2$ these are qubit CSS codes of constant stabilizer weight with the same parameters up to constants.
\end{theorem}

Theorem~\ref{thm:main} is the sheaf counterpart of the bouquet of Sec.~\ref{sec:bouquet} with almost good parameters: one operator, the fourth Pontryagin power of a single gauge field, addresses $N^{1-\epsilon}$ logical qubits through the choice of the integration cycle, on a code of almost linear distance and constant stabilizer weight. Compared with $\CP^4$, the eight real dimensions that the power needs have been reduced to four growing ones. Three remarks delimit the statement.

\emph{(i) The yield.} The gates of Theorem~\ref{thm:marked} address at most $|H|=\Theta(N/\log^4N)$ logical qudits, the number of sheets; the theorem realizes $|H|^{1-\epsilon_0}$ of them, one for every accepted character.

\emph{(ii) What is not claimed.} We do not prove a lower bound for $d_Z$ for the covers of Ref.~\cite{TZ2026} with their own evaluation sets, for two growing graph types as in Sec.~\ref{sec:balpower}, or for products of five or more graphs of one type. The method of Sec.~\ref{sec:dZ} needs all four modifications.

\emph{(iii) The constants are not practical.} The degree $D$ of (M2) has to exceed $(4/\varkappa)^{3}$ for the smallest rate $\varkappa$ that occurs in the local arguments of Appendix~\ref{app:local}, which is below $10^{-5}$; the degree $\Delta$ has to be large compared with $D$, and the field large compared with $2^{\Delta^4}$. The theorem is an existence statement about the asymptotic parameters.

\subsection{Proof of Theorem~\ref{thm:main}: size and number of gates}
\label{sec:proofgates}

\begin{lemma}[The hypotheses of Theorem~\ref{thm:marked}]\label{lem:hyp}
In Definition~\ref{def:Qt}, for all large $\rho$ and $t$ there are offsets and half-edge multipliers such that:
\begin{enumerate}
\item[\textup{(a)}] the sheaf $\cL_1$ accepts a set $\cA$ of at least $|H|^{1-\epsilon_0}$ characters of $H$, where
\begin{equation}\label{eq:eps0}
\epsilon_0=\frac{2d_s\log(21\,d_sD)}{\log(2^\rho-1)},
\end{equation}
and $\cL_2$ accepts every character;
\item[\textup{(b)}] in every character sector of $H$ the coboundary of $\cM_1$ with the rows of the edges over $b_1$ deleted is injective; hence $H^0(\tilde G_1,\cM_1)=H^0(\tilde G_1,\cP_1)=0$, and there is a one-cycle $z^{(1)}$ of $\tilde\cM_1$ over $\cW_3$ with $z^{(1)}(b_1,x)=\delta_{x,1}$;
\item[\textup{(c)}] $H^0(\Theta,\cP_2)=0$, $H_1(\Theta,\cP_2)$ is spanned by $e_1+e_2$, and $z^{(2)}=e_1-e_2$ on the sheet $1$ is a one-cycle of $\tilde\cM_2$ over $\cW_3$ with $z^{(2)}(b_2,x)=\delta_{x,1}$.
\end{enumerate}
Consequently Theorem~\ref{thm:marked} applies to $\cQ_t$ with this set $\cA$.
\end{lemma}
\begin{proof}
(a) The characters of $H=(\sK^\times)^t$ are $\chi_\alpha(x)=\prod_jx_j^{\alpha_j}$, $\alpha\in(\Z/(2^\rho-1))^t$, with values in $\sK^\times\subseteq\F'^\times$. By Eqs.~\eqref{eq:voltage} and \eqref{eq:sheavesQt}, for a base vertex $v$ and $c\in S$,
\begin{equation*}
\frac{\chi_\alpha(g_v(c))}{\varsigma_v(c)}=\prod_{h=1}^{d_s}\big(c-a_{\mathsf s(v),h}\big)^{e_{v,h}},
\end{equation*}
where $e_{v,h}\in\{0,\dots,2^\rho-2\}$ is the residue of $\alpha\cdot\Lambda_{v,h}-o_{v,h}$; the bases are non-zero elements of $\sK$, so only the residue matters. Suppose that $e_{v,h}<E_0:=\lfloor k_0/(2d_sD)\rfloor$ for all $v$ and $h$. Then $f_{v,\alpha}(X)=\prod_h(X-a_{\mathsf s(v),h})^{e_{v,h}}$ has degree less than $k_0/(2D)$, the polynomial $f_{v,\alpha}(Z^D-T_0)$ has degree less than $k_0$ in $Z$, and its value at $Z=\zeta_c$ is $f_{v,\alpha}(c)$, because $\zeta_c^D=T_0+c$. So $(\chi_\alpha(g_v(c)))_{c}\in\varsigma_v\odot\RS_{k_0}(\zeta)$ for all $v$, and $\alpha$ is accepted by Eq.~\eqref{eq:accept}.
Choose the $2td_s$ offsets independently and uniformly. For a fixed $\alpha$ the residues $e_{v,h}$ are then independent and uniform, so $\alpha$ satisfies the condition with the probability $(E_0/(2^\rho-1))^{2td_s}$, and the expected number of such characters is $|H|\,(E_0/(2^\rho-1))^{2td_s}$. Some choice of the offsets attains at least the mean, as in Ref.~\cite{TZ2026}, Lemma~3.34. Since $\Delta\ge2^\rho-2d_s-d_0$ and $k_0\ge\Delta/10-1$, we have $E_0/(2^\rho-1)\ge1/(21d_sD)$ for large $\rho$, and with $|H|=(2^\rho-1)^t$ the mean is at least $|H|^{1-\epsilon_0}$. On $\tilde G_2=H\times\Theta$ the function with the value $\chi_\alpha(x)$ on the copy $x$ of $\Theta$ is a section of the constant sheaf.

(b) Fix the offsets of (a). The stalk codes of $\cM_1$ are generalized Reed--Solomon codes of length $\Delta$ and dimension $\kappa_4\le0.4\,\Delta$ over $\F'$, and the base multigraph $\bar G_1$ has $2t$ vertices and normalized second eigenvalue $\lambda_0\le1/60$. In the sector of a character $\chi_\alpha$ the coboundary of $\cM_1$ is the edge-agreement matrix of the base graph for these codes with the additional fixed half-edge factors $\chi_\alpha(g_v(c))$. By Ref.~\cite{TZ2026}, Lemma~4.31, for independent uniform half-edge multipliers the probability that this matrix with one row deleted has a non-zero kernel is at most $2^{t\Delta+1}Q^2\vartheta_0^{\lceil2t\kappa_r\rceil}$, where $Q=|\F'|$, $\kappa_r=1-\kappa_4/\Delta-\lambda_0\ge1/2$, and $\vartheta_0=Q^{-(\Delta/2-\kappa_4)}(Q/(Q-1))^{\Delta/2}$, so that $\log\vartheta_0\le-\tfrac{\Delta}{10}\log Q+\tfrac{\Delta}{Q}$. By the union bound over the $|H|=(2^\rho-1)^t$ sectors the probability that the statement fails in some sector is at most
\begin{equation*}
2Q^2\exp\!\Big(t\Delta\Big[\tfrac{\rho\log2}{\Delta}+\log2+\tfrac1Q-\tfrac1{10}\log Q\Big]\Big),
\end{equation*}
which tends to zero with $t$ because $Q\ge2^\rho$ and $\rho$ is large. A non-zero section of $\cM_1$ would lie in the kernel in some sector, so $H^0(\tilde G_1,\cM_1)=0$; and the product of a non-zero section of $\cP_1$ with the cube of a character codeword of (a), which vanishes nowhere, would be a non-zero section of $\cM_1$, so $H^0(\tilde G_1,\cP_1)=0$. For the cycle, lift the multipliers to units of the ring of Witt vectors. The order of $H$ is odd and $\cW_3$ contains the roots of unity of order $2^\rho-1$, so the group ring $\cW_3[H]$ is the product of copies of $\cW_3$, one for every character, and the lifted coboundary splits into matrices over the local ring $\cW_3$ whose reductions are the matrices above. Let $D'$ be such a matrix without its row $D_b$ of the marked edge. Its reduction is injective, so $D'$ has a left inverse $D''$ over $\cW_3$, and the row vector with the entry $1$ at $b_1$ and the entries $-D_bD''$ elsewhere annihilates the full matrix. Assembling these vectors over the characters gives a $\cW_3[H]$-linear functional on the one-chains that vanishes on the coboundaries and takes the value $1$ on the edge $(b_1,1)$: this is the cycle $z^{(1)}$, and its translates are the $z^{(1)}_w$.

(c) A one-chain $(x_1,x_2,x_3)$ of $\Theta$ is a cycle of $\cP_2$ if it is orthogonal to $(1,1,1)$ and to $(1,1,a)$, i.e., $x_3=0$ and $x_1+x_2=0$; over $\cW_3$ the same holds with a lift of $a$, since $a-1$ is a unit. A section has the edge values $y(1,1,1)=y'(1,1,a)$, so it vanishes. The products of a codeword of $\cP_2$ with three codewords of $\cL_2$ are the codewords of $\cP_2$, so $\cM_2=\cP_2$.

The proof of Theorem~\ref{thm:marked} uses the two sheaves only through their stalk codes and the products of these; it does not use that the graphs are connected or that the second sheaf is a Reed--Solomon sheaf. With the cycles of (b) and (c) and the set $\cA$ of (a) its hypotheses hold for $n=4$, where the budget is $\kappa_4<\Delta/2$.
\end{proof}

\begin{proof}[Proof of Theorem~\ref{thm:main}\textup{(a)} and \textup{(d)}]
Given $\epsilon$, choose $\rho$ so large that $\epsilon_0<\epsilon$ in Eq.~\eqref{eq:eps0} and that the requirements of Lemma~\ref{lem:hyp} and of the statements quoted in Definition~\ref{def:Qt} are met; then choose the slopes by Lemma~\ref{d:lem:walk} and the offsets and multipliers by Lemma~\ref{lem:hyp}. All local data are fixed before $t$ grows, $|H|=(2^\rho-1)^t$ is prime to six because $\rho$ is odd, and $\log|H|=\Theta(t)$.

(a) By Proposition~\ref{prop:structure} for $Z_4$, the cells are the cells of the base $(\bar G_1\times\Theta)^4/S_3$ with one sheet. The base graph $\bar G_1$ has $2t$ vertices and $t\Delta$ edges, so the base has $O(t^4)$ cells in every dimension, with stalks of bounded dimension, and $N=O(t^4|H|)$. The two-cells in which the marked point runs over a triangle and the other three points sit at vertices are distinct for distinct base data and sheets, which gives $N=\Omega(t^4|H|)$. Every cell has a bounded number of faces and cofaces, so the stabilizer generators have bounded weight and every qudit lies in a bounded number of them, as in the proof of Theorem~\ref{thm:rs}(a).

(d) By Lemma~\ref{lem:hyp} and Theorem~\ref{thm:marked}(c) the code has $|\cA|\ge|H|^{1-\epsilon_0}$ logical qudits $y_z\in\F'$, $z\in\sS$, and for every $I\subseteq\sS$ the circuit $U'^{\,\gamma}_{\mu_I}$ multiplies the code states by $\exp\big(\tfrac{2\pi i}{8}\Tr[\gamma\sum_{z\in I}\tau(y_z)^4]\big)$. Let $b_z$ be the principal qubit of $y_z$, as in Sec.~\ref{sec:TCS}. On the states with $y_z=b_z\in\F_2$ and $\Tr\gamma=1$ the phase is $\prod_{z\in I}e^{2\pi ib_z/8}$, the gate $T$ on every qubit of $I$ and the identity on the others. By (a), $N\le Ct^4|H|$, so $N^{1-\epsilon}\le(Ct^4)^{1-\epsilon}|H|^{1-\epsilon}\le|H|^{1-\epsilon_0}$ for large $t$, because $|H|^{\epsilon-\epsilon_0}$ grows exponentially in $t$. The $CS$ gates are Corollary~\ref{cor:csbal} below.
\end{proof}

\subsection{Proof of Theorem~\ref{thm:main}: the \texorpdfstring{$Z$}{Z}-distance}
\label{sec:dZ}

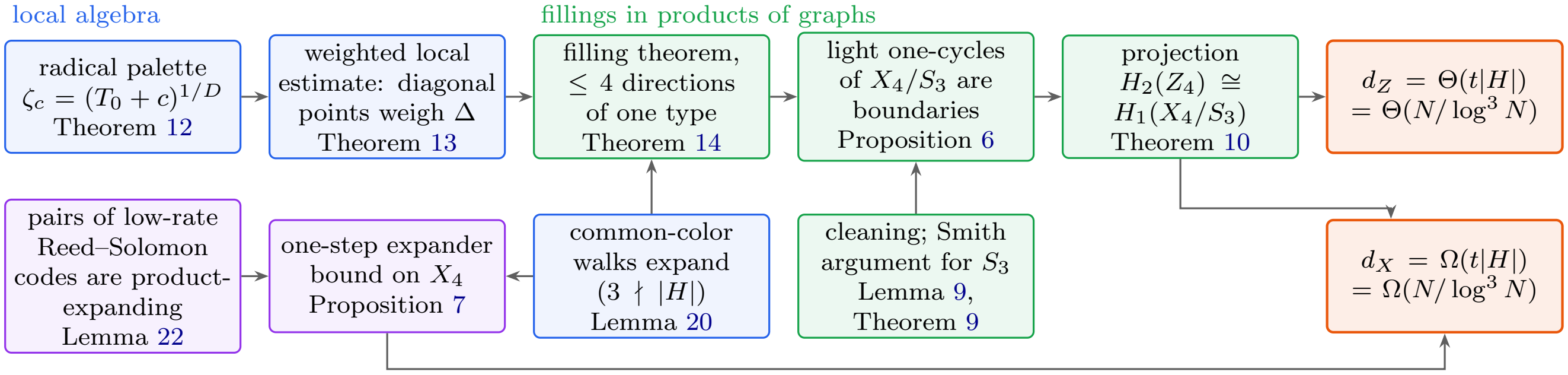
\begin{figure*}[t]
\centering
\begin{tikzpicture}[x=1cm,y=1cm,font=\footnotesize]
\tikzset{bxa/.style={draw=acc,fill=acc!7,line width=0.6pt,rounded corners=2pt,text width=2.45cm,align=center,inner sep=2.5pt,minimum height=1.25cm},
         bxb/.style={draw=acc3,fill=acc3!8,line width=0.6pt,rounded corners=2pt,text width=2.45cm,align=center,inner sep=2.5pt,minimum height=1.25cm},
         bxc/.style={draw=acc2,fill=acc2!10,line width=0.8pt,rounded corners=2pt,text width=2.45cm,align=center,inner sep=2.5pt,minimum height=1.25cm},
         bxd/.style={draw=acc4,fill=acc4!7,line width=0.6pt,rounded corners=2pt,text width=2.45cm,align=center,inner sep=2.5pt,minimum height=1.25cm}}
\node[bxa] (pal) at (0,2.3) {radical palette\\ $\zeta_c=(T_0+c)^{1/D}$\\ Theorem~\ref{d:thm:radical}};
\node[bxa] (loc) at (2.95,2.3) {weighted local estimate: diagonal points weigh $\Delta$\\ Theorem~\ref{d:thm:local}};
\node[bxb] (fil) at (5.9,2.3) {filling theorem,\\ $\le4$ directions of one type\\ Theorem~\ref{d:thm:fill}};
\node[bxb] (four) at (8.85,2.3) {light one-cycles of $X_4/S_3$ are boundaries\\ Proposition~\ref{prop:four}};
\node[bxb] (proj) at (11.8,2.3) {projection\\ $H_2(Z_4)\cong H_1(X_4/S_3)$\\ Theorem~\ref{thm:proj}};
\node[bxc] (dz) at (14.75,2.3) {$d_Z=\Theta(t|H|)$\\ $=\Theta(N/\log^3N)$};
\node[bxa] (walk) at (5.9,0.3) {common-color walks expand ($3\nmid|H|$)\\ Lemma~\ref{d:lem:walk}};
\node[bxb] (smith) at (8.85,0.3) {cleaning; Smith argument for $S_3$\\ Lemma~\ref{lem:clean}, Theorem~\ref{thm:smith}};
\node[bxd] (ps) at (0,0.3) {pairs of low-rate Reed--Solomon codes are product-expanding\\ Lemma~\ref{lem:pairs}};
\node[bxd] (one) at (2.95,0.3) {one-step expander bound on $X_4$\\ Proposition~\ref{prop:onestep}};
\node[bxc] (dx) at (14.75,0.3) {$d_X=\Omega(t|H|)$\\ $=\Omega(N/\log^3N)$};
\draw[arr] (pal) -- (loc);
\draw[arr] (loc) -- (fil);
\draw[arr] (fil) -- (four);
\draw[arr] (four) -- (proj);
\draw[arr] (proj) -- (dz);
\draw[arr] (walk) -- (fil);
\draw[arr] (smith) -- (four);
\draw[arr] (ps) -- (one);
\draw[arr] (one.south) -- ++(0,-0.4) -| (dx.south);
\draw[arr] (proj.south) -- ++(0,-0.55) -| ($(dx.north)+(-0.6,0)$);
\draw[arr] (walk.west) -- (one.east);
\node[anchor=west,text=acc] at (-1.35,3.2) {local algebra};
\node[anchor=west,text=acc3] at (4.55,3.2) {fillings in products of graphs};
\end{tikzpicture}
\caption{Road map of the distance proofs for Theorem~\ref{thm:main}. Blue: properties of the local codes and of the covers (Appendices~\ref{app:local} and \ref{app:walk}). Green: the homological argument, from the filling theorem for at most four graph directions of one type (Appendix~\ref{app:fill}) to the two-cycles of the eight-dimensional complex $Z_4$ (Sec.~\ref{sec:dZ}). Violet: the $X$-distance, which needs only pairs of the primal local codes (Appendix~\ref{app:pairs} and Sec.~\ref{sec:dX}) and the comparison maps of Theorem~\ref{thm:proj}.}
\label{fig:roadmap}
\end{figure*}

The proof has three layers, shown in Fig.~\ref{fig:roadmap}. (i) The two-cycles of the eight-dimensional complex $Z_4$ are compared with the one-cycles of the four-graph complex $X_4/S_3$ (Theorem~\ref{thm:proj}). (ii) The quotient by $S_3$ is removed by an argument in the style of P.~A.~Smith for an involution in characteristic two (Theorem~\ref{thm:smith}). (iii) What remains are fillings of light one-cycles in balanced products of at most four graphs of one type. This is the filling theorem of Appendix~\ref{app:fill}; it rests on a local estimate for dual Reed--Solomon codes in which the points of the diagonals are weighted (Appendix~\ref{app:local}) and on the expansion of the walks along a common color (Appendix~\ref{app:walk}). In this subsection we state the conventions, prove (i) and (ii), and assemble the bound.

\emph{Conventions.} An \emph{$H$-complex} is a chain complex $A$ of free $\F'[H]$-modules that is the direct sum of the \emph{coefficient spaces} of a set of \emph{cells}, where $H$ permutes the cells freely and the coefficient spaces have bounded dimension. The weight $|z|$ of a chain is the number of cells on which it is non-zero. For an $H$-graph $\tilde G$ with an invariant sheaf $\cS$ with the stalk codes $\cS(v)$, we write $C(\cS)$ for the $H$-complex of its chains with coefficients in the dual sheaf,
\begin{equation}\label{eq:CS}
C_1=\F'^{\,E(\tilde G)}\longrightarrow C_0=\bigoplus_v\cS(v)^*,\qquad\partial e=\sum_{v\in e}\pm\,\mathrm{ev}_e@v ,
\end{equation}
where $\mathrm{ev}_e@v$ is the evaluation at the coordinate $e$ as a functional on the stalk code at $v$, the sign is $+$ at the upper and $-$ at the lower end of $e$, and the cells of degree zero are the vertices, with the coefficient spaces $\cS(v)^*$. Its one-cycles are the cycles of the sheaf. The balanced product $A\otimes_HB$ is the total complex of the tensor product over $\F'[H]$; its cells are the $H$-orbits of pairs of cells. For graphs, $C(\cS_1)\otimes_H\dots\otimes_HC(\cS_m)$ is the cubical chain complex of the balanced product of the graphs, and its homology is the homology of the sheaf complexes of Sec.~\ref{sec:balpower} before the quotient by the symmetric group.

For an $H$-complex $A$, an integer $j$, and numbers $w$, $C$ we say that $(\mathrm F_j)(A;w,C)$ holds if every $j$-cycle $\omega$ of $A$ with $|\omega|\le w$ is a boundary $\omega=\partial\beta$ with $|\beta|\le C|\omega|$. For $j$ above the dimension of $A$ this holds trivially, and in the top degree it says that the cycles with at most $w$ cells vanish.

\begin{lemma}[Cleaning]\label{lem:clean}
Let $A$ be an $H$-complex, $\tilde G$ an $H$-graph with a sheaf $\cS$ whose stalk codes have dimension at most $k_0$, $W=A\otimes_HC(\cS)$, and $j\ge1$. If $(\mathrm F_{j-1})(A;w,C)$ and $(\mathrm F_j)(A;(1+2C)w,C')$ hold, then $(\mathrm F_j)(W;w,C+k_0C'(1+2C))$ holds.
\end{lemma}
\begin{proof}
Let $Z$ be a $j$-cycle of $W$ with $|Z|\le w$, and write $Z=Z_{j,0}+Z_{j-1,1}$ with $Z_{j-1,1}\in C_{j-1}(A)\otimes_HC_1(\cS)$. The module $C_1(\cS)$ is free on the edges $(\bar e,1)$ of the sheet $1$, so $Z_{j-1,1}=\sum_{\bar e}\omega_{\bar e}\otimes(\bar e,1)$ with unique $\omega_{\bar e}\in C_{j-1}(A)$ and $|Z_{j-1,1}|=\sum_{\bar e}|\omega_{\bar e}|$. A graph has no two-cells, so the component of $\partial Z$ in $C_{j-2}(A)\otimes_HC_1(\cS)$ is $\sum_{\bar e}\partial\omega_{\bar e}\otimes(\bar e,1)$, and every $\omega_{\bar e}$ is a cycle of $A$ of weight at most $w$. Write $\omega_{\bar e}=\partial\beta_{\bar e}$ with $|\beta_{\bar e}|\le C|\omega_{\bar e}|$ and put $B=\sum_{\bar e}\beta_{\bar e}\otimes(\bar e,1)$, so that $|B|\le C|Z|$. Then $Z'=Z-\partial B$ lies in $C_j(A)\otimes_HC_0(\cS)$, which is free over $C_j(A)$ on the elements $(\bar v,1;l)$, where $\bar v$ runs over the base vertices and $l$ over a basis of $\cS(\bar v)^*$: $Z'=\sum_{\bar v,l}\zeta_{\bar v,l}\otimes(\bar v,1;l)$, and $\partial Z'=0$ gives $\partial\zeta_{\bar v,l}=0$. An edge has two ends, so $|Z'|\le|Z_{j,0}|+2C|Z_{j-1,1}|\le(1+2C)|Z|$, and a cell of $Z'$ contributes at most one cell to each of the at most $k_0$ chains $\zeta_{\bar v,l}$ of its vertex. So every $\zeta_{\bar v,l}$ has at most $(1+2C)w$ cells and $\sum|\zeta_{\bar v,l}|\le k_0(1+2C)|Z|$. Write $\zeta_{\bar v,l}=\partial\beta'_{\bar v,l}$ with $|\beta'_{\bar v,l}|\le C'|\zeta_{\bar v,l}|$. Then $Z=\partial\big(B+\sum_{\bar v,l}\beta'_{\bar v,l}\otimes(\bar v,1;l)\big)$, a filling with at most $(C+k_0C'(1+2C))|Z|$ cells.
\end{proof}
Nothing is assumed about the last factor: no expansion, no distance, and no relation between its local codes and those of $A$. If $A$ has no cells of degree $j$, the cycles $\zeta_{\bar v,l}$ vanish, and the second hypothesis is empty.

\begin{theorem}[Quotient by an involution]\label{thm:smith}
Let $C_\bullet$ be a chain complex of length $m$ over a field of characteristic two with a basis whose elements we call cells, such that the boundary of a cell has at most $c_0$ cells, and let $\tau$ be an involution of $C_\bullet$ that permutes the cells. Let $u=1+\tau$, $I=uC$, $Y=C/I$, and $\mathsf S=\ker u/I$: $Y$ is the complex of the coinvariants, with the $\tau$-orbits of cells as a basis, $I$ has the sums of the orbits with two elements as a basis, and $\mathsf S$ the fixed cells.
Let $i\ge0$. If $(\mathrm F_j)(C;w,c_1)$ holds for all $j\ge i$, $(\mathrm F_j)(\mathsf S;w,c_1)$ for all $j>i$, and every $i$-cycle of $\mathsf S$ with at most $w$ cells is a boundary, then every $i$-cycle of $Y$ with at most $w/c_2$ cells is a boundary, where $c_2$ depends on $c_0$, $c_1$, and $m$ only.
\end{theorem}
\begin{proof}
Since $u^2=0$ in characteristic two, there are exact sequences of complexes
\begin{equation*}
0\to I\to C\xrightarrow{\ \pi\ }Y\to0,\qquad0\to\mathsf S\to Y\xrightarrow{\ \bar u\ }I\to0,
\end{equation*}
with $\bar u[c]=uc$. All four maps send a cell to at most one cell, and the elements of $Y$ and of $I$ have lifts to $C$ and to $Y$ with at most twice as many cells. We show $(\mathrm F_j)(I)$ and then $(\mathrm F_j)(Y)$ by descending induction on $j$, from $j=m+1$, where both hold trivially, to $j=i$; in every step the scale $w$ and the constant change by factors that are bounded in terms of $c_0$ and $c_1$. We call a chain light if its weight is below the current scale.

\emph{The complex $I$.} Let $a\in I_j$ be a light cycle. In $C$ it is $\partial b$ with $b\in C_{j+1}$ light. Then $\pi b$ is a light cycle of $Y_{j+1}$, because $\partial\pi b=\pi a=0$; by $(\mathrm F_{j+1})(Y)$ it is $\partial y$ with $y$ light. For a lift $\tilde y\in C_{j+2}$ of $y$, the chain $b-\partial\tilde y$ lies in $\ker\pi=I$, it is light, and its boundary is $a$.

\emph{The complex $Y$.} Let $z\in Y_j$ be a light cycle. The cycle $\bar uz$ of $I$ is $\partial a'$ with $a'\in I_{j+1}$ light, by the previous step. Lift $a'=\bar uy'$ with $y'\in Y_{j+1}$ light. Then $z-\partial y'$ is a light cycle in $\ker\bar u=\mathsf S$. For $j>i$ fill it in $\mathsf S$; for $j=i$ it suffices that it is a boundary in $\mathsf S$.
\end{proof}

In the applications of Theorem~\ref{thm:smith} the cells of an $H$-complex are refined to the elements of bases of the coefficient spaces, which changes the weights by bounded factors.

\emph{Staircase complexes.} The complexes of our codes are simplicial, not cubical, and the symmetric group acts on the simplices. For an $H$-graph with a sheaf $\cS$, with the vertices of the two sides ordered, let $\mathsf M(\cS)$ be the simplicial $\F'[H]$-module whose $j$-simplices are the sequences $v^0\le\dots\le v^j$ of vertices that span a cell, each with the dual of the stalk of that cell; its normalized chain complex is $C(\cS)$. For sheaves $\cS_1,\dots,\cS_r$ on $H$-graphs the \emph{staircase complex} $\Sc(\cS_1,\dots,\cS_r)$ is the normalized chain complex of the degreewise tensor product over $\F'[H]$ of the $\mathsf M(\cS_i)$. Its cells are the simplices of the product triangulation of the balanced product of the graphs: every coordinate is at a vertex or runs along an edge at one of the steps, every step is used, and there is one sheet. These are the chain complexes of Secs.~\ref{sec:balpower} and~\ref{sec:marked} before the quotient by the symmetric group, and a permutation of equal factors permutes the cells.
The Eilenberg--Zilber maps \cite{EilenbergZilber1953,MacLane1963} between $\Sc(\cS_1,\dots,\cS_r)$ and $\Sc(\cS_1,\dots,\cS_s)\otimes_H\Sc(\cS_{s+1},\dots,\cS_r)$, the Alexander--Whitney map and the shuffle map, and the homotopy between their composition and the identity, are natural in the two simplicial modules. They are sums of compositions of face and degeneracy maps, so in bounded dimension they send a cell to a bounded number of cells and every cell receives from a bounded number; and they commute with every group that acts on one of the two inputs. In particular $\Sc(\cS_1,\dots,\cS_r)$ and the cubical complex $C(\cS_1)\otimes_H\dots\otimes_HC(\cS_r)$ satisfy the same statements $(\mathrm F_j)$ up to constants.

\emph{The fixed cells.} For a sheaf $\cL$ on an $H$-graph with the stalk codes $\sC_v$ and the voltages $g$ let $\cL^{(F)}$ be the sheaf on the $H$-graph over the same base with the voltages $g^2$ and the stalk codes $\sC_v^{(2)}=\{(y_c^2)_{c\in S}:y\in\sC_v\}$. If $\sC_v=\varsigma_v\odot\RS_{k_0}(\zeta)$, then $\sC_v^{(2)}=\varsigma_v^2\odot\RS_{k_0}(\zeta^2)$: the same evaluation points with the Frobenius twist $b=1$ of Appendix~\ref{app:local}.

\begin{lemma}[The fixed complex]\label{lem:fixed}
Let $C=\Sc(\cS_1,\dots,\cS_r,\cL,\cL)$ and let $\tau$ exchange the last two factors. Then the complex $\mathsf S$ of Theorem~\ref{thm:smith} is $\Sc(\cS_1,\dots,\cS_r,\cL^{(F)})$.
\end{lemma}
\begin{proof}
A simplex is mapped to itself by $\tau$ only if its last two coordinates are at the same base vertex, or run along the same base edge at the same step; conversely such a simplex is fixed, because a cell of the balanced product has one sheet, the product of the sheets of its coordinates. The coefficient space of a fixed simplex is $\mathsf A\otimes\mathsf V\otimes\mathsf V$, with $\tau$ exchanging the last two factors; in a basis $(e_i)$ of $\mathsf V$ the basis elements $a\otimes e_i\otimes e_j$ are the cells, and the fixed cells are the $a\otimes e_i\otimes e_i$. A face map acts on the last two factors by $\varphi\otimes\varphi$ for a linear map $\varphi=(\varphi_{ij})$, and
\begin{align*}
(\varphi\otimes\varphi)(e_i\otimes e_i)={}&\sum_j\varphi_{ij}^2\,e_j\otimes e_j\\
&+\sum_{j<l}\varphi_{ij}\varphi_{il}\,(e_j\otimes e_l+e_l\otimes e_j),
\end{align*}
where the last sum lies in $I$. So in $\mathsf S=\ker u/I$ the face maps have the squared matrix entries, which are the face maps for the stalk codes $\sC_v^{(2)}$, and the sheet changes by the square of the voltage. All faces of a fixed simplex are fixed.
\end{proof}
In the algebraic symmetric square of the cubical complex the fixed part is different, since the square of an edge is a two-chain with zero boundary. This is one reason for working with the simplicial quotients of Sec.~\ref{sec:symsheaf}.

\begin{proposition}[Four graphs of one type]\label{prop:four}
Let $\tilde G$ be an $H$-graph as in Lemma~\ref{d:lem:walk} with $\lambda=\lambda_0+\delta+\lambda_{\rm col}$ at most $\lambda_*$ of Theorem~\ref{d:thm:fill} and less than $(k_0+1)/(2\Delta)$, let the evaluation points satisfy \textup{(S3)} of Appendix~\ref{app:fill} for the twists $0$ and $1$, and let $\cP$, $\cL$ be sheaves on $\tilde G$ with stalk codes $\varsigma_v\odot\RS_{k_0}(\zeta)$, $\nu\Delta\le k_0\le\Delta/2$, for arbitrary multipliers. Let $X=\Sc(\cP,\cL,\cL,\cL)$, with $S_3$ permuting the last three factors. There is $c>0$, depending on $\Delta$, such that every one-cycle of the complex of coinvariants $X/S_3$ with fewer than $c\,t|H|$ cells is a boundary; the same holds for $X$ and for the cubical complex $C(\cP)\otimes_HC(\cL)^{\otimes_H3}$.
\end{proposition}
\begin{proof}
Let $A_1=C(\cP)$ and $A_m=A_{m-1}\otimes_HC(\cL)$ for $m\le4$.

\emph{Degree one.} By Corollary~\ref{d:cor:S4}, $A_1$ has no non-zero one-cycle with fewer than $(k_0+1)^2t|H|/(2\Delta)$ edges, and the balanced products of at most four copies of $\tilde G$ are systems in the sense of Appendix~\ref{app:fill} with $\mathsf M=t|H|$. By Theorem~\ref{d:thm:fill} and Lemma~\ref{d:lem:compare}, $(\mathrm F_1)(A_m;c't|H|,C')$ holds for $m=2,3,4$, with constants that depend on $\Delta$.

\emph{Higher degrees.} By Lemma~\ref{lem:clean}, $(\mathrm F_{j-1})(A_{m-1})$ and $(\mathrm F_j)(A_{m-1})$ imply $(\mathrm F_j)(A_m)$ for $j\ge2$, at a scale that is smaller by a bounded factor; in the top degree $j=m$ the second hypothesis is empty. By induction on $m$, $(\mathrm F_j)(A_4)$ holds for $1\le j\le4$ at a scale $c''t|H|$. In the same way $(\mathrm F_j)$ holds for $A'=C(\cP)\otimes_HC(\cL)\otimes_HC(\cL^{(F)})$, $1\le j\le3$, where the degree one uses Theorem~\ref{d:thm:fill} for three directions, one of them with the twist $b=1$ and the squared voltages, which Corollary~\ref{d:cor:S4} covers. These statements pass to the staircase complexes.

\emph{The symmetric group.} Let $\tau$ be the transposition of the last two factors of $X$. By Lemma~\ref{lem:fixed} its fixed complex is $\Sc(\cP,\cL,\cL^{(F)})$, and Theorem~\ref{thm:smith} with $i=1$ shows that the light one-cycles of $X/\langle\tau\rangle$ are boundaries. Finally the transfer $[c]\mapsto\sum_g[gc]$, the sum over representatives $g$ of the three cosets of $\langle\tau\rangle$ in $S_3$, is a chain map from $X/S_3$ to $X/\langle\tau\rangle$ that multiplies the number of cells by at most three, and its composition with the projection $X/\langle\tau\rangle\to X/S_3$ is multiplication by $3=1$. So a light one-cycle of $X/S_3$ that is not a boundary would give one of $X/\langle\tau\rangle$.
\end{proof}

\begin{theorem}[Projection to four graphs]\label{thm:proj}
Let $X=\Sc(\cP_1,\cL_1,\cL_1,\cL_1)$ on $\tilde G_1$, the chain complex of $X_4$, with $S_3$ permuting the last three factors, and assume \textup{(b)} and \textup{(c)} of Lemma~\ref{lem:hyp}. There are chain maps
\begin{gather*}
\Psi:C_\bullet(Z_4,\cG)\to C_{\bullet-1}(X/S_3),\\
\Upsilon:C_{\bullet-1}(X/S_3)\to C_\bullet(Z_4,\cG),
\end{gather*}
which send a cell to a bounded number of cells and receive in every cell from a bounded number, such that $\Psi\Upsilon$ is homotopic to the identity and $\Psi$ induces an isomorphism $H_2(Z_4,\cG)\to H_1(X/S_3)$.
\end{theorem}
\begin{proof}
Let $\cP_\Theta$ be the complex \eqref{eq:CS} of $(\Theta,\cP_2)$ over $\F'$ and $\cE$ that of $(\Theta,\cL_2)$, the cellular chain complex of the graph $\Theta$. The complex of $\tilde G_2$ with $\cP_2$ is $\F'[H]\otimes\cP_\Theta$. Let
\begin{gather*}
D_\Theta=\Sc(\cL_1,\cE,\cL_1,\cE,\cL_1,\cE)/S_3,\\
D_0=\Sc(\cL_1,\cL_1,\cL_1)/S_3
\end{gather*}
be the complexes of the three unmarked points with and without their auxiliary factors, $S_3$ permuting the points. Apply the Eilenberg--Zilber maps first to the auxiliary factor of the marked point against the rest, and then to its growing factor against the unmarked points. By their naturality with respect to $S_3$, which acts on the unmarked points only,
\begin{gather*}
C_\bullet(Z_4,\cG)\simeq\cP_\Theta\otimes_{\F'}\big(C(\cP_1)\otimes_HD_\Theta\big),\\
C_\bullet(X/S_3)\simeq C(\cP_1)\otimes_HD_0,
\end{gather*}
by maps and homotopies that are bounded in both directions. The projection of $\Theta$ to a point in the three auxiliary factors induces a chain map $\mathsf p:D_\Theta\to D_0$, and a vertex of $\Theta$ a chain map $\mathsf i:D_0\to D_\Theta$ with $\mathsf p\,\mathsf i=1$; both are induced by simplicial maps that commute with $S_3$. Let $\F'[1]$ be the complex with $\F'$ in degree one. The evaluation $\varphi:\cP_\Theta\to\F'[1]$ at the edge $e_1$ is a chain map, and so is $\F'[1]\to\cP_\Theta$, $1\mapsto\beta=e_1+e_2$, because $\beta$ is a cycle; and $\varphi(\beta)=1$. Let $\Psi$ and $\Upsilon$ be $\varphi\otimes1\otimes\mathsf p$ and $\beta\otimes1\otimes\mathsf i$, composed with the Eilenberg--Zilber maps. Then $\Psi\Upsilon\simeq1$.

\emph{Homology.} By Lemma~\ref{lem:hyp}(c), $H_0(\cP_\Theta)=0$ and $H_1(\cP_\Theta)=\F'\beta$, so $\varphi$ is a quasi-isomorphism. The ring $\F'[H]$ is semisimple, since $|H|$ is odd, so the K\"unneth formula holds for $\otimes_H$; and $H_0(C(\cP_1))=0$ by Lemma~\ref{lem:hyp}(b). Hence $H_1(C(\cP_1)\otimes_HD)=H_1(C(\cP_1))\otimes_HH_0(D)$ for $D=D_\Theta$ and $D=D_0$. The functor $H_0$ commutes with coinvariants and with tensor products, and $H_0(\cE)=\F'$, so $H_0(\mathsf p)$ is an isomorphism with the inverse $H_0(\mathsf i)$. Therefore
\begin{align*}
\Psi_*:\ H_2(Z_4)&\cong H_1(\cP_\Theta)\otimes H_1\big(C(\cP_1)\otimes_HD_\Theta\big)\\
&\to H_1\big(C(\cP_1)\otimes_HD_0\big)
\end{align*}
is an isomorphism.
\end{proof}
Up to a bounded thickening, the two-form code on the eight-dimensional complex is therefore the one-form code of the four-dimensional sheaf complex $X_4/S_3$. The fourth Pontryagin power is still evaluated on $Z_4$.

\begin{proof}[Proof of Theorem~\ref{thm:main}\textup{(b)}]
\emph{Lower bound.} With the choices of Sec.~\ref{sec:proofgates}, Corollary~\ref{d:cor:spec} gives \textup{(S3)} for the evaluation points $\zeta_c$, Lemma~\ref{d:lem:walk} gives the walks with $\lambda\le\lambda_1\le\lambda_*$, and $\lambda_1\le1/20<(k_0+1)/(2\Delta)$. So Proposition~\ref{prop:four} applies to $\cP_1$ and $\cL_1$: every one-cycle of $X/S_3$ that is not a boundary has at least $c\,t|H|$ cells. Let $\mathsf z$ be a two-cycle of $Z_4$ that is not a boundary. By Theorem~\ref{thm:proj}, $\Psi\mathsf z$ is a one-cycle of $X/S_3$ that is not a boundary, and $|\Psi\mathsf z|\le C|\mathsf z|$. Hence $|\mathsf z|\ge c\,t|H|/C$.

\emph{Upper bound.} Let $\alpha,\beta_1,\beta_2,\beta_3\in\cA$ and let $\bar z$ be the reduction modulo $2$ of the normalized cycle $z^{(1)}_w$ of Lemma~\ref{lem:hyp}(b), for a sheet $w$. The one-chain $\tilde c=\bar z*s_{\beta_1}*s_{\beta_2}*s_{\beta_3}$ of $\tilde G_1$, the product of $\bar z$ with the edge values of three character codewords of $\cL_1$, is a cycle of $\cP_1$: for a local codeword $\psi$ of $\cP_1$ at a vertex, $\langle\tilde c,\psi\rangle=\langle\bar z,\psi*s_{\beta_1}*s_{\beta_2}*s_{\beta_3}\rangle=0$, because the product is a local codeword of $\cM_1$. On the edges over $b_1$ it is $\tilde c(b_1,x)=\delta_{x,w}\chi_{\beta_1+\beta_2+\beta_3}(w)$. Let $\eta'=\tilde c\otimes(e_1+e_2)$, with the second factor on the sheet $1$ of $\tilde G_2$, a two-cycle of $\cP_1\bx\cP_2$ on $\tilde L$, and for $j=2,3,4$ let $\varepsilon_j$ be the evaluation at an edge of color $c_j$ at a vertex $(v_j,1)$ of $\tilde G_1$, tensored with the evaluation at an edge at a vertex of $\Theta$ on the sheet $1$. The image $\zeta$ in $Z_4$ of the product chain in which the marked point runs over $\eta'$ and the other points are parked with the functionals $\varepsilon_j$ is a two-cycle with at most $4|\supp\tilde c|\le4t\Delta|H|$ cells. By Eq.~\eqref{eq:Phimarked}, since a character codeword has the value $\chi_\alpha(x)$ on the edges of the sheet $x$,
\begin{align*}
\big\langle\Phi'(\chi_\alpha),\zeta\big\rangle={}&\chi_{\beta_1+\beta_2+\beta_3}(w)\\
&\times\chi_\alpha\big(w\,g_{v_2}(c_2)g_{v_3}(c_3)g_{v_4}(c_4)\big)\ne0 .
\end{align*}
So $\zeta$ is not a boundary, and $d_Z\le4t\Delta|H|$.
\end{proof}

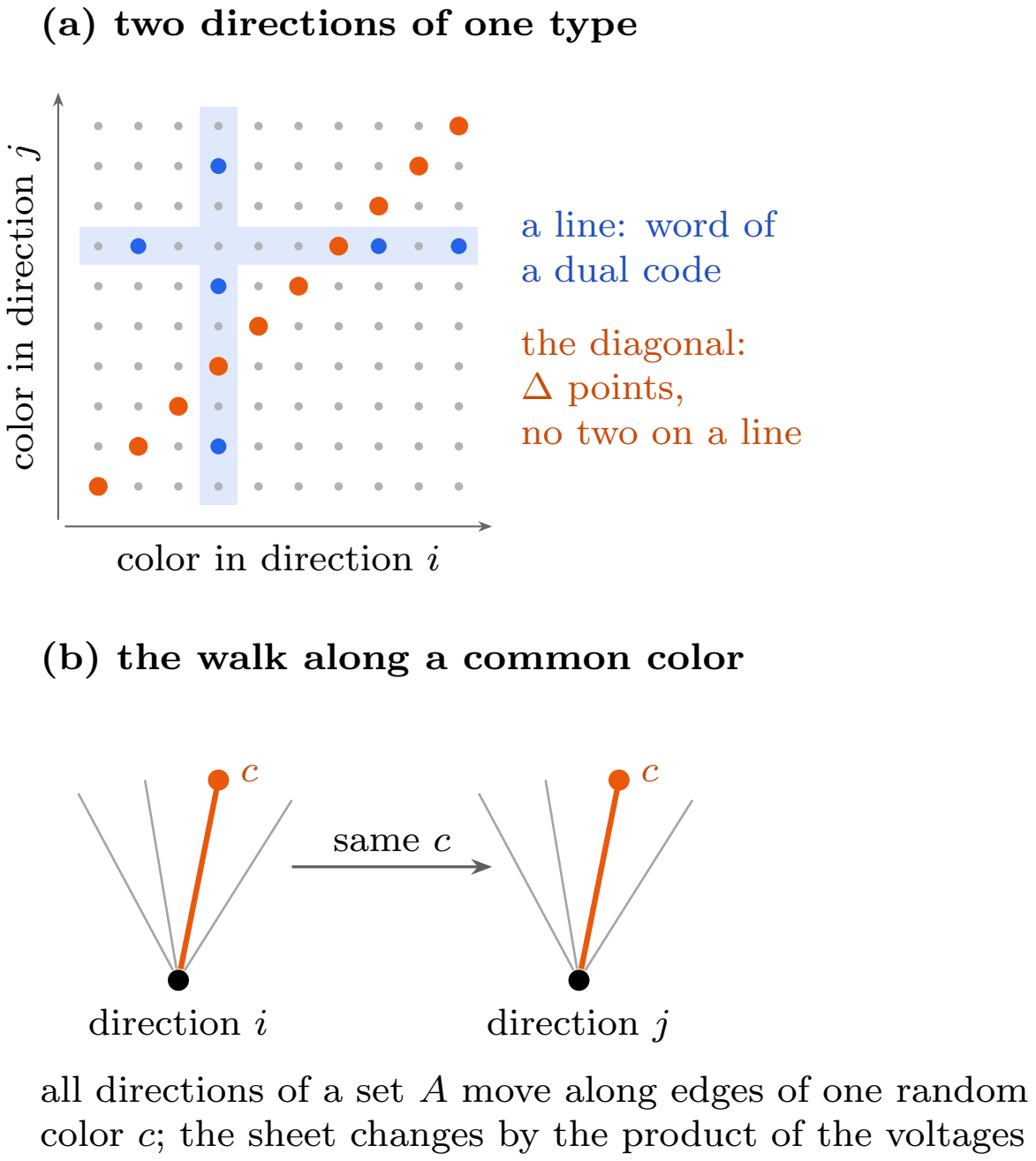
\begin{figure}[tb]
\centering
\begin{tikzpicture}[x=1cm,y=1cm,font=\footnotesize]
\begin{scope}
  \node[font=\footnotesize\bfseries,anchor=west] at (-0.55,3.45) {(a) two directions of one type};
  \fill[acc!14] (-0.14,1.66) rectangle (2.84,1.94);
  \fill[acc!14] (0.76,-0.14) rectangle (1.04,2.84);
  \foreach \i in {0,1,2,3,4,5,6,7,8,9} \foreach \j in {0,1,2,3,4,5,6,7,8,9} \fill[black!30] ({0.3*\i},{0.3*\j}) circle (0.9pt);
  \foreach \i in {0,1,2,3,4,5,6,7,8,9} \fill[acc2] ({0.3*\i},{0.3*\i}) circle (2.0pt);
  \fill[acc] (0.9,2.4) circle (1.7pt);
  \fill[acc] (0.9,0.3) circle (1.7pt);
  \fill[acc] (0.9,1.5) circle (1.7pt);
  \fill[acc] (0.3,1.8) circle (1.7pt);
  \fill[acc] (2.1,1.8) circle (1.7pt);
  \fill[acc] (2.7,1.8) circle (1.7pt);
  \draw[black!60,line width=0.4pt,-{Stealth[length=3pt]}] (-0.25,-0.3) -- (2.95,-0.3);
  \draw[black!60,line width=0.4pt,-{Stealth[length=3pt]}] (-0.3,-0.25) -- (-0.3,2.95);
  \node[anchor=north] at (1.35,-0.32) {color in direction $i$};
  \node[rotate=90,anchor=south] at (-0.32,1.35) {color in direction $j$};
  \node[anchor=west,text=acc!80!black,align=left] at (3.05,1.8) {a line: word of\\ a dual code};
  \node[anchor=west,text=acc2!85!black,align=left] at (3.05,0.75) {the diagonal:\\ $\Delta$ points,\\ no two on a line};
\end{scope}
\begin{scope}[shift={(0,-4.6)}]
  \node[font=\footnotesize\bfseries,anchor=west] at (-0.55,3.3) {(b) the walk along a common color};
  \foreach \x/\nm in {0.6/i,3.6/j} {
    \node[circle,fill=black,inner sep=0pt,minimum size=4.5pt] (u\nm) at (\x,0.9) {};
    \draw[black!35,line width=0.5pt] (u\nm) -- ++(-0.75,1.4);
    \draw[black!35,line width=0.5pt] (u\nm) -- ++(-0.25,1.5);
    \draw[acc2,line width=1.2pt] (u\nm) -- ++(0.3,1.5) node[circle,fill=acc2,inner sep=0pt,minimum size=4.5pt] (w\nm) {};
    \draw[black!35,line width=0.5pt] (u\nm) -- ++(0.85,1.35);
    \node[anchor=north] at (\x,0.8) {direction $\nm$};
    \node[anchor=west,text=acc2!85!black] at ($(w\nm)+(0.05,0.05)$) {$c$};
  }
  \draw[arr] (1.45,1.75) -- node[above,text=black] {same $c$} (2.95,1.75);
  \node[align=left,anchor=north west] at (-0.55,0.3) {all directions of a set $A$ move along edges of one random\\ color $c$; the sheet changes by the product of the voltages};
\end{scope}
\end{tikzpicture}
\caption{The diagonal and how the proof deals with it. (a) The chambers at a face of codimension two are the points of $S\times S$, the pairs of colors of the two free directions. A word of the dual tensor code of two local codes on a common evaluation set can be supported on the diagonal, whose $\Delta$ points lie on $\Delta$ different rows and columns: pairs of dual codes of one type are not product-expanding. In the weighted local estimate (Theorem~\ref{d:thm:local}) a point with two equal colors counts $\Delta$ times, which makes such words expensive instead of exceptional. (b) Globally a diagonal word forces two or more directions to move along edges of the same color. The corresponding random walk on the balanced product is, for the covers of Definition~\ref{def:Qt}, a cover of the base graph, and it expands when $|H|$ is prime to three (Lemma~\ref{d:lem:walk}).}
\label{fig:diagonal}
\end{figure}

\subsection{Proof of Theorem~\ref{thm:main}: the \texorpdfstring{$X$}{X}-distance}
\label{sec:dX}

For cocycles of degree one of a product of graphs, the expander argument needs much less than for cycles: only the stars of the vertices enter, and there robustness follows from product expansion of \emph{pairs} of the primal local codes, which have low rate. For Reed--Solomon codes on arbitrary evaluation points this is the bivariate testing theorem of Polishchuk and Spielman \cite{PolishchukSpielman1994}; we give the statements that we use, with proofs, in Appendix~\ref{app:pairs}. No property of the evaluation points beyond their distinctness is needed, and the diagonal plays no role.

\begin{proposition}[One-step expander bound]\label{prop:onestep}
Let $\tilde G$ be an $H$-graph over a $\Delta$-regular base with $t$ vertices on each side, whose normalized adjacency operator is $\mathsf P_0+\mathsf R$, where $\mathsf P_0$ is the average over the opposite side and $\|\mathsf R\|\le\lambda$. Let $\cS_1,\dots,\cS_4$ be invariant sheaves on $\tilde G$ whose stalk codes are generalized Reed--Solomon codes of dimension $k_0\le\Delta/9$ on $\Delta$ distinct points, and let $\kappa_\star=49/5832$. If $\lambda\le\kappa_\star/8$, every one-cocycle of the balanced product $\tilde G\times_H\tilde G\times_H\tilde G\times_H\tilde G$ with values in $\cS_1\bx\dots\bx\cS_4$ that has fewer than $\kappa_\star t|H|/8$ non-zero cells is a coboundary.
\end{proposition}
\begin{proof}
Let $a\ne0$ be a one-cocycle with the minimum number of non-zero cells in its class, $\Sigma$ its support, and $s(\omega)$ the number of edges of $\Sigma$ at the vertex $\omega$. The edges at $\omega$ are the pairs $(i,c)$ of a direction and a color, with the stalk $\bigotimes_{l\ne i}\sC_l$ of the local codes $\sC_l$ of the four directions at $\omega$, and the squares at $\omega$ are the pairs of two such edges of different directions. The cells that contain $\omega$ thus form the local complex of Lemma~\ref{lem:rob} for four codes of relative distance $\delta_L=(\Delta-k_0+1)/\Delta\ge8/9$, for which that lemma gives a constant $\varrho_\star\delta_L/8\ge\kappa_\star$, with $\varrho_\star=49/648$. Let $a_\omega$ be the restriction of $a$ to the $4\Delta$ edges at $\omega$. Adding to $a$ the coboundary of a zero-cochain $u$ supported at $\omega$ changes it on these edges only, by $d^0u$; by the minimality of $a$ and Lemma~\ref{lem:rob}, the local coboundary $d^1a_\omega$ is non-zero on at least $\kappa_\star\Delta\,s(\omega)$ squares at $\omega$. Let $\square$ be one of them. By the cocycle condition on $\square$, the two sides of $\square$ that do not contain $\omega$ contribute $-d^1a_\omega(\square)\ne0$, so one of them lies in $\Sigma$; it is an edge at a neighbor $\omega'$ of $\omega$, of a direction different from that of the edge $\omega\omega'$, and it determines $\square$. Therefore
\begin{equation}\label{eq:pointwise}
\kappa_\star\,\Delta\,s(\omega)\ \le\ \sum_{\omega'\sim\omega}s(\omega')\qquad\text{for every vertex }\omega ,
\end{equation}
the sum over the edges at $\omega$. Multiply by $s(\omega)$ and sum over $\omega$. The edges of one direction form disjoint copies of $\tilde G$, which is bipartite with $m=t|H|$ vertices on each side. For a function $f\ge0$ on one copy, with the parts $f_\pm$ on the two sides, the entries of $\mathsf P_0$ are at most $1/m$, so
\begin{align*}
\sum_{\omega\sim\omega'}f(\omega)f(\omega')&=2\Delta\langle f_-,(\mathsf P_0+\mathsf R)f_+\rangle\\
&\le2\Delta\Big(\frac{\|f_-\|_1\|f_+\|_1}{m}+\lambda\|f_-\|_2\|f_+\|_2\Big)\\
&\le\Delta\Big(\frac{|\supp f|}{2m}+\lambda\Big)\|f\|_2^2 .
\end{align*}
With $Y=\supp s$, summing over the copies and the four directions gives $\kappa_\star\Delta\|s\|_2^2\le4\Delta(\lambda+|Y|/2m)\|s\|_2^2$, hence $|Y|\ge(\kappa_\star-4\lambda)m/2\ge\kappa_\star m/4$, and $|\Sigma|\ge|Y|/2$.
\end{proof}

\begin{theorem}[$X$-distance]\label{thm:dx}
In the situation of Theorem~\ref{thm:main}, every two-cocycle of $Z_4$ with values in $\cG$ that is not a coboundary has at least $c\,t|H|$ non-zero cells, for a constant $c>0$.
\end{theorem}
\begin{proof}
Let $B=C(\cP_1)\otimes_HC(\cL_1)^{\otimes_H3}$ be the cubical chain complex of $X_4$, and $\mathsf q:B\to X/S_3$ the comparison of cubical and staircase chains followed by the projection to the coinvariants. On homology, $\mathsf q$ is the surjection of $H_1(\cP_1)\otimes_HH_0(\cL_1)^{\otimes_H3}$ onto $H_1(\cP_1)\otimes_H\big(H_0(\cL_1)^{\otimes_H3}\big)_{S_3}$, by the computation in the proof of Theorem~\ref{thm:proj}, and $\Upsilon_*$ is the inverse of the isomorphism $\Psi_*$. So $J=\Upsilon\mathsf q:B_\bullet\to C_{\bullet+1}(Z_4,\cG)$ is surjective from $H_1(B)$ to $H_2(Z_4)$.
Let $\mathsf a$ be a two-cocycle of $Z_4$ that is not a coboundary. Over a field there is a two-cycle $\mathsf z$ with $\langle\mathsf a,\mathsf z\rangle\ne0$, and we may take $\mathsf z=J\mathsf x$ for a one-cycle $\mathsf x$ of $B$. Then the transpose $J^*\mathsf a$ is a one-cocycle of $X_4$ with $\langle J^*\mathsf a,\mathsf x\rangle\ne0$, so it is not a coboundary, and $|J^*\mathsf a|\le C|\mathsf a|$, because every cell of $Z_4$ receives from a bounded number of cells under $J$.
The stalk codes of $\cP_1$ and $\cL_1$ are generalized Reed--Solomon codes of dimension $k_0\le\Delta/10$ on the $\Delta$ distinct points $\zeta_c$, and by Lemma~\ref{d:lem:walk} for one coordinate the normalized adjacency operator of $\tilde G_1$ is $\mathsf P_0+\mathsf R$ with $\|\mathsf R\|\le\lambda_1\le\kappa_\star/8$. Proposition~\ref{prop:onestep} gives $|J^*\mathsf a|\ge\kappa_\star t|H|/8$.
\end{proof}

This completes the proof of Theorem~\ref{thm:main}, up to the $CS$ gates and the passage to qubits. The asymmetry between the two distances is instructive. The primal local codes have rate $1/10$; pairs of them are product-expanding on every set of evaluation points, and the cocycles of the code are controlled by pairs. The dual local codes have rate $9/10$, their pairs of one type are not product-expanding, and the diagonal enters only in $d_Z$, which is the distance that protects against the $Z$-type faults of the diagonal gates.

\subsection{\texorpdfstring{$CS$}{CS} gates, qubits, and discussion}
\label{sec:csbal}

In Theorems~\ref{thm:balgates} and \ref{thm:marked} every logical qudit has its own gate and there are no gates between different qudits. A $CS$ gate between two logical \emph{qubits} is nevertheless available, inside one qudit.

\begin{lemma}[Third-level gates inside one qudit]\label{lem:csqudit}
Let $\beta_1,\beta_2\in\F_q$, $q=2^u$, with $\beta_1/\beta_2\notin\F_4$, and for $\gamma\in\cW_3$ let
\begin{equation*}
f_\gamma(b_1,b_2)=\Tr\big[\gamma\,\tau(b_1\beta_1+b_2\beta_2)^4\big]\bmod8,\qquad b_1,b_2\in\F_2 .
\end{equation*}
Then $\gamma\mapsto f_\gamma$ is onto the functions $a_1b_1+a_2b_2+2c\,b_1b_2$ with $a_i\in\Z_8$ and $c\in\Z_4$, the diagonal gates of the third level on two qubits. In particular some $\gamma$ gives exactly $CS$ on $(b_1,b_2)$. If $\beta_1/\beta_2\in\F_4$, every $f_\gamma$ with odd $c$ has an odd $a_1$ or $a_2$, and $CS$ is not obtained.
\end{lemma}
\begin{proof}
The fourth power of a lift modulo $8$ does not depend on the lift, so with lifts $\hat\beta_i\in\cW_3$ of $\beta_i$ and $b_i^2=b_i$,
\begin{align*}
f_\gamma={}&\Tr[\gamma\hat\beta_1^4]\,b_1+\Tr[\gamma\hat\beta_2^4]\,b_2\\
&+\Tr\big[\gamma(4\hat\beta_1^3\hat\beta_2+6\hat\beta_1^2\hat\beta_2^2+4\hat\beta_1\hat\beta_2^3)\big]\,b_1b_2 ,
\end{align*}
and the last coefficient is $2c$ with $c\equiv\Tr[\gamma(2\hat\beta_1^3\hat\beta_2+3\hat\beta_1^2\hat\beta_2^2+2\hat\beta_1\hat\beta_2^3)]$ modulo $4$. The map $\gamma\mapsto(a_1,a_2,c)$ is a homomorphism of $\Z_8$-modules, and modulo $2$ it is $\bar\gamma\mapsto\big(\Tr[\bar\gamma\beta_1^4],\Tr[\bar\gamma\beta_2^4],\Tr[\bar\gamma\beta_1^2\beta_2^2]\big)$. The trace form of $\F_q$ is non-degenerate, so this is onto $\F_2^3$ exactly when $\beta_1^4$, $\beta_2^4$, $\beta_1^2\beta_2^2$ are linearly independent over $\F_2$; squaring is $\F_2$-linear and bijective, so exactly when $\beta_1^2$, $\beta_2^2$, $\beta_1\beta_2$ are, i.e., when $\beta_1/\beta_2$ is not a root of a polynomial of degree at most two over $\F_2$: when $\beta_1/\beta_2\notin\F_4$. A homomorphism to $\Z_8\times\Z_8\times\Z_4$ whose reduction modulo $2$ is onto is onto, by Nakayama's lemma. If $\beta_1/\beta_2\in\F_4$, then $\beta_1^2\beta_2^2$ is a combination of $\beta_1^4$ and $\beta_2^4$, so $c$ is odd only if $a_1$ or $a_2$ is.
\end{proof}

\begin{corollary}[$CS$ on the balanced codes]\label{cor:csbal}
In the code of Theorem~\ref{thm:marked} with $n=4$ and $u\ge3$, fix $\beta_1,\beta_2$ as in Lemma~\ref{lem:csqudit} and encode two logical qubits in every logical qudit, $y_z=b_{z,1}\beta_1+b_{z,2}\beta_2$, $z\in\sS$, with the other $u-2$ qubits of $y_z$ and all other logical qudits in $\ket0$. For every $I\subseteq\sS$ and every choice of diagonal gates $g_z$ of the third level on the pairs $(b_{z,1},b_{z,2})$, $z\in I$, there is a circuit of bounded depth that applies $\prod_{z\in I}g_z$ and nothing else. In particular the codes $\cQ_t$ have $|\cA|\ge N^{1-\epsilon}$ individually addressable logical $CS$ gates on disjoint pairs of logical qubits.
\end{corollary}
\begin{proof}
For $\gamma_z\in\cW_3$ the chain $\mu=\sum_{z\in I}\gamma_z\,\mu_{\{z\}}$ is a cycle as in Theorem~\ref{thm:marked}(a), since the cycle condition is linear over $\cW_3$. By Theorem~\ref{thm:marked}(b) and the linearity of the pairing in the cycle, the circuit $U'^{\,1}_\mu$ multiplies the code states by $\exp\big(\tfrac{2\pi i}{8}\sum_{z\in I}\Tr[\gamma_z\tau(y_z)^4]\big)$; choose $\gamma_z$ by Lemma~\ref{lem:csqudit} for $g_z$. The circuit is that of one chain, so its depth does not depend on $I$ or on the gates. For $\cQ_t$ the field $\F'$ has odd degree at least three over $\F_2$, so it does not contain $\F_4$, and any $\beta_1/\beta_2\notin\F_2$ will do.
\end{proof}

\emph{Qubits.} The field $\F'$ has $2^{u}$ elements. By restriction of scalars, as in Ref.~\cite{TZ2026}, Proposition~6.2, every qudit is $u$ qubits, the Pauli operators $X(\varepsilon)$ and $Z(\vartheta)$ of Eq.~\eqref{eq:fqpauli} for the elements of an $\F_2$-basis of $\F'$ generate the same stabilizer group, and the code becomes a qubit CSS code with $uN$ qubits in which the weights of the generators have grown by a factor of at most $u$. The logical operators are the same cycles and cocycles, now over $\F_2$, and the number of qubits in their support is between the number of cells and a bounded multiple of it. So all parameters of Theorem~\ref{thm:main} are preserved up to constants. The gates are diagonal in the computational basis of the qubits, with phases that are polynomials of degree at most four in the bits of the two-faces of one top simplex, and the logical qubits of (d) are the principal qubits.

\emph{Discussion.} The codes of this section realize, for the fourth Pontryagin power, the scheme set out at the end of Sec.~\ref{sec:cpn}: classes, cycles, and a unit. The classes are indexed by the accepted characters of a large abelian group; the cycles are the Pontryagin cycles $\mu_I$, concentrated on chosen sheets; and the unit is replaced by the character codewords. The balancing uses the sheets of all $n$ points, which removes the exponent $1/n$ of the symmetric powers, at the price of a distance proof that has to handle several graph directions of one type. For the codes $\cQ_t$ this proof reduces the two-form code on an eight-dimensional complex to a one-form code on a four-dimensional sheaf complex, and it uses three properties that are specific to the construction: evaluation points that are roots of the colors, a deck group of order prime to six, and base graphs for which the walks along a common color expand. Whether the unmodified balanced symmetric powers of Sec.~\ref{sec:balpower} with two growing graphs have a comparable $Z$-distance, and whether the constants can be made practical, is open.

\section{Outlook}
\label{sec:outlook}

We have extended the classification of logical gates by cohomology operations \cite{HKZ2024} from manifolds to more general qLDPC codes that are built from classical codes including the quantum sheaf codes. The extension rests on one principle: a gate is fixed by a cohomology operation and by the topology of a primitive, and a morphism that preserves intersections carries it into the code. For the higher Pontryagin powers the primitive is the symmetric product $\CP^n=\Sym^n(S^2)$, the codes are symmetric products of two-dimensional sheaf complexes, and the gates generate the full diagonal Clifford hierarchy. We end with the questions that we consider most important.

\emph{Non-diagonal gates and universality.} All gates of this paper are diagonal. A universal set needs in addition non-diagonal Clifford gates, such as the Hadamard gate, on the same logical qubits. Candidates are the cohomology operations that involve both the gauge field and its dual, which give non-diagonal gates on manifolds \cite{HKZ2024}; code switching \cite{GCZ2025,THL2025}; and logical measurements by code surgery or by gauging \cite{CKBB2022,CHRY2024,WilliamsonYoder2026}. Which of these is compatible with the symmetric product structure is open.

\emph{The other logical qudits.} For the symmetric product codes of Sec.~\ref{sec:rs} the gates and the distances are established on the sector of the addressed logical qudits, with the remaining logical qudits in $\ket0$ [remark (iv) after Theorem~\ref{thm:cs}]. A fault-tolerant use requires a distance bound for the other sectors, or the action of the gates on them, or a treatment of these qudits as the gauge qudits of a subsystem code, as in Ref.~\cite{GTZ2026}. We also expect the condition $(\mathrm U_n)$ on the labelings to hold under the degree budget alone, and for explicit labelings; Lemma~\ref{lem:Un} proves it for random labelings, with a margin in the budget.

\emph{Higher levels with almost linear parameters.} Theorem~\ref{thm:main} concerns the fourth power and the generators with one membrane, the $T$ gates, together with the $CS$ gates inside one qudit. Two extensions would be of interest: balanced symmetric product codes for $n=2^k\ge8$, which would give $R_{k+1}$ gates at almost linear parameters, and balanced codes that retain the generators with several membranes, and with them the full group \eqref{eq:generators} between different logical qudits. Both need distance proofs for balanced products with more than four graph directions of one type, which the argument of Sec.~\ref{sec:dZ} does not cover; the known proofs for high-dimensional products \cite{DLV2024,KalachevPanteleev2025} rely on product expansion of the local codes, which fails here for directions of the same type (Sec.~\ref{sec:maincodes}). It is also open whether the unmodified balanced symmetric powers of Sec.~\ref{sec:balpower} have a comparable $Z$-distance and whether the constants can be made practical. Asymptotically good codes, with constant rate and linear distance, are constructed in the companion paper~\cite{HZ2026}: on arithmetic complexes they carry a linear number of addressable $T$, $CS$, and $CCZ$ gates and, at every fixed level $\ell\ge3$, of the rotations $R_\ell$ and their controlled versions.

\emph{The cost of a level.} In our construction the level $k+1$ requires a complex of dimension $2^{k+1}$, and on symmetric product codes each further level halves the exponent of the number of addressed qubits. For the cup product the cost is linear, one factor of the product for every level. The exponential growth of the dimension is not intrinsic to gates that act within one code block and contain the rotations $R_{k+1}$: the companion paper~\cite{HZ2026} reaches the level $\ell$ on arithmetic complexes of dimension $2\ell$, which grows linearly with the level, the scaling of the Bravyi--K\"onig bound for topological codes \cite{BravyiKoenig2013}. Those codes do not yet realize the full diagonal group of the level: at the third level their gates act within disjoint triples of logical qubits and not on every set of qubits of the register. Whether the full group \eqref{eq:generators} can be obtained at a dimension that is linear in the level is open. Bounds of the Bravyi--K\"onig type \cite{BravyiKoenig2013} for product codes and qLDPC codes \cite{FZLL2025,Rowshan2026} would clarify what can be expected. With physical single-qubit diagonal gates the full diagonal group of level $\ell=k+1$ on $g$ logical qubits requires $\Theta(g^{\ell})$ physical qubits \cite{KohEtAl2026}, with an exponent that is linear in the level, whereas Theorem~\ref{thm:hier} uses $\Theta(g^{2^{\ell-1}})$. Whether qLDPC codes with growing distances can approach this bound, and whether the bound extends to circuits of constant depth, are natural questions.

\emph{Other operations and other primitives.} The classification of Table~\ref{tab:classify} has more rows to fill. On manifolds, Ref.~\cite{HKZ2024} obtains logical gates from Steenrod squares, from Pontryagin powers for $\Z_N$ qudits, from the real projective spaces, and from manifolds with boundaries, where a boundary operation generalizes the folding of color codes. Each of these has a primitive, and each poses the question of this paper: what is the morphism into a complex with local codes, and what multiplicative condition does it impose on the local codes?

\emph{Magic state fountain}. One round of the circuit $U_{\mu_f}$ on $\ket+^{\otimes g}$ prepares an encoded hypergraph state, a resource state for the gate $e^{2\pi if/2^{k+1}}$; for the balanced codes this means $N^{1-\epsilon}$ encoded $T$ states at almost linear distance in one code block. It is natural to ask whether these codes yield distillation protocols \cite{BravyiHaah2012} with a small overhead exponent, as the codes of Refs.~\cite{GTZ2026,TZ2026} do for $CCZ$, and magic state fountains in the sense of Refs.~\cite{Zhu2025,ZKH2026,ZTKH2026,TZ2026}. The physical circuits consist of diagonal gates on the qubits of one top simplex and not of single-qubit rotations, so the answer depends on how these gates are compiled and on the errors that they propagate. It would also be interesting to gauge the symmetries constructed here, in the spirit of the non-Abelian and Clifford-hierarchy stabilizer codes of Refs.~\cite{HKZ2024nonabelian,ZKH2026,ZTKH2026,KZH2026}.

\emph{Algorithm-efficient gates.} Small-angle and controlled rotations are the gates of the quantum Fourier transform and of phase estimation \cite{NielsenChuang2010}. With the full group $\mathcal D_{k+1}$ available on one register, an entire layer of commuting diagonal gates of a logical circuit is a single circuit of constant depth. How much this saves in the compilation of algorithms, given the cost of a level, remains to be quantified.

\emph{Fault tolerance and decoding.} We have bounded the depth of the circuits and the distances of the codes, but we have not analyzed decoders for symmetric product codes or thresholds for the gates. The two-form codes considered here live on complexes of dimension at least four. On manifolds of these dimensions higher-form homological codes are self-correcting and allow single-shot error correction \cite{HKZ2024}; whether the symmetric product codes inherit such properties is a natural question.

\begin{acknowledgments}
We thank Shi Jie Samuel Tan, Louis Golowich, and Itzhak Tamo for collaboration on previous related projects.

\emph{AI disclosure.} The authors developed the research program and all ideas for this paper. Large language models (Claude, Anthropic, and ChatGPT, OpenAI) have been used to improve the writing and making figures, as well as assisting the development of the distance proof of the balanced symmetric product codes.
\end{acknowledgments}

\appendix

\section{Sparse interpolation and the weighted local estimate}
\label{app:local}

This appendix contains the local input of the filling theorem. Theorem~\ref{d:thm:radical} shows that for evaluation points that are $D$-th roots, a word of the dual of a tensor product of Reed--Solomon codes cannot be supported on a sparse set of points with pairwise distinct labels. Theorem~\ref{d:thm:local} turns this into a decomposition of an arbitrary dual word into words on lines, in which a point with coinciding labels is weighted. In the main text the labels are the colors $c\in S$, and the palette is the map $c\mapsto\zeta_c$ of Definition~\ref{def:Qt}.

\subsection{Sparse interpolation off the diagonals}\label{d:sec:palette}
\emph{Palettes.} A \emph{palette} is an injective map $\zeta$ from a set $S$ of $\Delta$ \emph{labels} (the colors) to a field of characteristic two. For \emph{twists} $\mathbf b=(b_1,\dots,b_r)$, $0\le b_i\le b_0$, the $i$-th coordinate function is $x_i(c)=\zeta_c^{2^{b_i}}$; it is injective.
For $\mathbf k=(k_1,\dots,k_r)$ let $\Pol_{\mathbf k}$ be the polynomials in $X_1,\dots,X_r$ of degree less than $k_i$ in $X_i$, evaluated on $S^r$ by $f(u)=f(x_1(u_1),\dots,x_r(u_r))$; the image is the tensor code $\RS_{k_1}(x_1)\otimes\dots\otimes\RS_{k_r}(x_r)$, and a \emph{dual word} is an element of its dual, that is of $\sum_i\RS_{k_i}(x_i)^\perp\otimes\F^{S^{r-1}}$.
The twist $b_i=1$ occurs for the Frobenius-twisted factor of Sec.~\ref{sec:dZ}; otherwise $b_i=0$.

A \emph{flat} $F=F(I,a)$ is given by a set $I\subseteq[r]$ of fixed coordinates and an \emph{anchor} $a\in S^I$: $F=\{u\in S^r:u_I=a\}$; its dimension is $r-|I|$ and its volume $\Delta^{r-|I|}$. A tuple is \emph{off-diagonal} if its entries are pairwise distinct.
A set $T\subseteq S^r$ is \emph{$\theta$-sparse} if $|T\cap F|\le\theta\,\Delta^{\dim F}$ for every flat $F$ of positive dimension, including $F=S^r$.

\begin{definition}\label{d:def:I}
The palette has the property $\mathrm I(r,\varkappa,\theta)$ if for all twists $\mathbf b\in\{0,\dots,b_0\}^r$ and all $\mathbf k$ with $k_i\ge\varkappa\Delta$, every function on a $\theta$-sparse set $T\subseteq S^r$ of off-diagonal tuples is the restriction of a polynomial in $\Pol_{\mathbf k}$.
Equivalently: no non-zero dual word is supported in such a set $T$.
\end{definition}
The property passes to subsets of $S$ (with $\Delta$ unchanged in the bounds), to smaller $\theta$ and to larger $\varkappa$. For $r=1$ it holds with $\theta=\varkappa$ for every palette. For $r=2$ and a palette of colors that fill a subfield it fails for every $\theta>0$ and every $\varkappa<1/2$: the points $(c,c+\beta)$ of a translate of the diagonal, of which there are $\Delta$, form a $\theta$-sparse off-diagonal set for $\Delta\ge1/\theta$,
and polynomials of bidegree less than $(k,k)$ restrict to it as polynomials of degree at most $2k-2<\Delta-1$ in one variable.

\begin{lemma}[Independent radicals]\label{d:lem:kummer}
Let $c_1,\dots,c_\Delta$ be distinct elements of a finite field $\Bbbk$ of characteristic two, $\bar\Bbbk$ its algebraic closure, $D$ odd, and $\mathbb K=\bar\Bbbk(T)(\zeta_1,\dots,\zeta_\Delta)$ with $\zeta_j^D=T+c_j$.
Then $[\mathbb K:\bar\Bbbk(T)]=D^{\Delta}$, and for every $\omega\in\boldsymbol{\varkappa}_D^{\Delta}$ there is an automorphism of $\mathbb K$ over $\bar\Bbbk(T)$ with $\zeta_j\mapsto\omega_j\zeta_j$ for all $j$.
\end{lemma}
\begin{proof}
$D$ is prime to the characteristic and $\bar\Bbbk$ contains $\boldsymbol{\varkappa}_D$, so this is Kummer theory: the classes of the $T+c_j$ in $\bar\Bbbk(T)^\times/(\bar\Bbbk(T)^\times)^D$ generate a subgroup isomorphic to $(\Z/D)^{\Delta}$, because a product $\prod_j(T+c_j)^{e_j}$ of powers of distinct primes of $\bar\Bbbk[T]$ is a $D$-th power only if $D$ divides every $e_j$.
\end{proof}

\begin{theorem}[Radical palettes]\label{d:thm:radical}
For every $r_0\ge1$, $\varkappa_0>0$ and $b_0\ge0$ there is an integer $D_0$ such that for every odd $D\ge D_0$ there are $\theta>0$ and $\Delta_0$ with the following property. For every $\Delta\ge\Delta_0$ and all distinct $c_1,\dots,c_\Delta$ in a finite field of characteristic two,
the palette $j\mapsto \zeta_j$ of Lemma~\ref{d:lem:kummer} has the property $\mathrm I(r,\varkappa_0,\theta)$ for all $r\le r_0$.
\end{theorem}
\begin{proof}
We prove by induction on $s$ the statement $\mathrm P(s)$: \emph{for every $\varkappa>0$ there is $D_0(s,\varkappa)$ such that for every odd $D\ge D_0(s,\varkappa)$ there are $\theta_s(D,\varkappa)>0$ and $\Delta_s(D,\varkappa)$ with $\mathrm I(s,\varkappa,\theta_s)$ for $\Delta\ge\Delta_s$.}
$\mathrm P(1)$ holds with $D_0=1$ and $\theta_1=\varkappa$. Let $s\ge2$, assume $\mathrm P(s-1)$, and put
\begin{align*}
\varkappa'&=\frac{\varkappa}{8s},\\
D_0(s,\varkappa)&=\max\Big\{D_0(s-1,\varkappa'),\Big\lfloor\Big(\frac4\varkappa\Big)^{s-1}\Big\rfloor+1\Big\},\\
\theta_s(D,\varkappa)&=\min\Big\{\theta_{s-1}(D,\varkappa'),\frac{\varkappa}{8D}\Big\}.
\end{align*}
Fix an odd $D\ge D_0(s,\varkappa)$, twists, $\mathbf k$ with $k_i\ge\varkappa\Delta$, and suppose that $M\ne0$ is a dual word whose support $U$ is $\theta_s$-sparse and consists of off-diagonal tuples. We derive a contradiction for large $\Delta$. All polynomials have coefficients in $\mathbb K$.

\emph{Step 1: a polynomial that isolates $p$.} For $p\in U$ let $U^0_p$ be the set of the $u\in U$ none of whose entries is an entry of $p$. We construct $H_p$ of degree less than $\varkappa\Delta/3$ in every variable with $H_p(p)\ne0$ and $H_p=0$ on $U\setminus(U^0_p\cup\{p\})$.
The polynomial $\prod_{i}\prod_{j\ne i}(X_i-x_i(p_j))$ vanishes at every $u$ that has an entry of $p$ in a wrong position, and not at $p$, because $p$ is off-diagonal and the $x_i$ are injective.
For $j\le s$ the slice $U_j=\{u\in U:u_j=p_j\}$, with the coordinate $j$ dropped, is a $\theta_{s-1}(D,\varkappa')$-sparse set of off-diagonal tuples in $S^{s-1}$: its intersections with flats are intersections of $U$ with flats of the same dimension.
By $\mathrm I(s-1,\varkappa',\cdot)$ there is a polynomial $h_j$ in the variables $X_i$, $i\ne j$, of degree less than $\varkappa'\Delta+1$ in each, that is $1$ at $p$ and $0$ on $U_j\setminus\{p\}$. Put $H_p=\prod_i\prod_{j\ne i}(X_i-x_i(p_j))\cdot\prod_jh_j$.
Its degree in each variable is less than $(s-1)(\varkappa'\Delta+2)<\varkappa\Delta/3$ for large $\Delta$. A point $u\in U\setminus\{p\}$ with an entry of $p$ in the right position $j$ lies in $U_j\setminus\{p\}$.

\emph{Step 2.} Let $h=\lfloor\varkappa\Delta/2\rfloor$ and let $G$ be a polynomial of degree less than $h$ in every variable that vanishes on $U^0_p$. Then $GH_p\in\Pol_{\mathbf k}$, so $0=\sum_uM(u)G(u)H_p(u)=M(p)G(p)H_p(p)$, and $G(p)=0$.

\emph{Step 3: rotations.} Let $\omega\in\boldsymbol{\varkappa}_D^{s}$ and let $\vartheta$ be the automorphism of Lemma~\ref{d:lem:kummer} that multiplies $\zeta_{p_i}$ by $\omega_i$ and fixes the other $\zeta_j$; this is possible because the labels $p_1,\dots,p_s$ are distinct.
The coordinates of the points of $U^0_p$ are fixed by $\vartheta$. So if $G$ vanishes on $U^0_p$, then so does the polynomial $G^{\vartheta}$ with the conjugate coefficients, and by Step~2 $G^\vartheta(p)=0$, that is $G(\vartheta^{-1}p)=0$, where $\vartheta^{-1}p$ is the point with the coordinates $\omega_i^{-2^{b_i}}x_i(p_i)$.
As $\omega\mapsto(\omega_i^{2^{b_i}})_i$ is a bijection of $\boldsymbol{\varkappa}_D^s$: \emph{every $G$ of degree less than $h$ that vanishes on $U^0_p$ vanishes at the $D^s$ points $\omega\cdot x(p)$, $\omega\in\boldsymbol{\varkappa}_D^s$.}

\emph{Step 4: two ranks.} Let $\widetilde U=\{\omega\cdot x(p):p\in U,\ \omega\in\boldsymbol{\varkappa}_D^s\}\subset\mathbb K^s$, and for a finite set $V$ of points let $\mathrm{rk}_h(V)$ be the rank of the evaluation of the polynomials of degree less than $h$ on $V$.
A polynomial of degree less than $h$ that vanishes on $U$ vanishes on every $U^0_p$, hence on $\widetilde U$ by Step~3. Therefore
\begin{equation}\label{d:eq:rk1}
\mathrm{rk}_h(\widetilde U)=\mathrm{rk}_h(U)\le|U| .
\end{equation}
On the other hand let $h_D=\lfloor h/D\rfloor$ and $w_i(j)=x_i(j)^D=(T+c_j)^{2^{b_i}}$; the $w_i$ are injective, so the $D^s$ points over different $p$ are different and $\widetilde U\cong U\times\boldsymbol{\varkappa}_D^s$.
For $0\le e_i<D$ and $f$ of degree less than $h_D$ the polynomial $X^{\mathbf e}f(X_1^D,\dots,X_s^D)$ has degree less than $h$ and the value $\omega^{\mathbf e}\,x(p)^{\mathbf e}f(w(p))$ at $\omega\cdot x(p)$.
For different $\mathbf e$ these functions lie in different isotypic components of $\boldsymbol{\varkappa}_D^s$, and for fixed $\mathbf e$ they span a space of dimension $R_{h_D}$, the rank on the points $w(p)$, $p\in U$, of the polynomials of degree less than $h_D$ in $w$. So $\mathrm{rk}_h(\widetilde U)\ge D^sR_{h_D}$.
To bound $R_{h_D}$ choose sets $A_1,\dots,A_{s-1}\subseteq S$ of size $h_D$ and let $U'=U\cap(A_1\times\dots\times A_{s-1}\times S)$. Every line in the last direction contains at most $\theta_s\Delta\le h_D$ points of $U$ (for $\Delta\ge8D/\varkappa$ we have $h_D\ge\varkappa\Delta/(4D)$),
so every function on $U'$ is of the form $\sum_{a}\ell_a(X_1,\dots,X_{s-1})g_a(X_s)$ with the Lagrange polynomials $\ell_a$ of $\prod A_i$ and $g_a$ of degree less than $h_D$: the rank on $U'$ is $|U'|$. Averaging over the choice of the $A_i$,
\begin{align}\label{d:eq:rk2}
\mathrm{rk}_h(\widetilde U)&\ \ge\ D^sR_{h_D}\ \ge\ D^s\Big(\frac{h_D}{\Delta}\Big)^{s-1}|U|\nonumber\\
&\ \ge\ D\Big(\frac\varkappa4\Big)^{s-1}|U|\ >\ |U| ,
\end{align}
by the choice of $D_0(s,\varkappa)$. This contradicts Eq.~\eqref{d:eq:rk1}. The theorem follows from $\mathrm P(r)$, $r\le r_0$, with $D_0=\max_rD_0(r,\varkappa_0)$.
\end{proof}
The mechanism is a count: the support $U$ has $|U|$ points, the conjugates of each of them are $D^s$ points that cannot be told apart from $U$ by polynomials of degree less than $h$, and in the compressed variables $\zeta^D$, where the conjugates fall together, the degree drops by $D$ in each of the $s$ variables, but the rank drops only by $D^{s-1}$, because a sparse set is cheap in one direction.
Step~3 needs distinct labels: for a point on a diagonal the rotations of two coordinates are tied, and only $D^{s-1}$ conjugates remain.

\begin{corollary}[Palettes over finite fields]\label{d:cor:spec}
Let $r_0,\varkappa_0,b_0$ be given and let $D\ge D_0$ be a power of three, $\theta$ and $\Delta\ge\Delta_0$ as in Theorem~\ref{d:thm:radical}. Let $\mathsf K$ be a finite field of odd degree over $\F_2$ and $c_1,\dots,c_\Delta\in\mathsf K$ distinct.
For all but finitely many $T_0$ in the union $\mathsf K^{\rm odd}$ of the finite extensions of odd degree of $\mathsf K$, the palette $\zeta_j=(T_0+c_j)^{1/D}\in\mathsf K(T_0)$ has the property $\mathrm I(r,\varkappa_0,\theta)$ for all $r\le r_0$.
\end{corollary}
\begin{proof}
A finite field of odd degree over $\F_2$ has $2^{\rm odd}-1\not\equiv0\pmod 3$ non-zero elements, so the $D$-th power is a bijection on it, and $\zeta_j$ is well defined in $\mathsf K(T_0)$.
The property $\mathrm I(r,\varkappa_0,\theta)$ says that for finitely many $(\mathbf b,\mathbf k,T)$, with $k_i=\lceil\varkappa_0\Delta\rceil$ and $T$ a maximal sparse off-diagonal set, the matrix of the evaluation $\Pol_{\mathbf k}\to\F^T$ has a non-zero minor of size $|T|$.
By Theorem~\ref{d:thm:radical} these minors are non-zero elements of $\mathbb K$, the function field of a curve over $\bar\Bbbk$ on which $T$ is a non-constant function; each has finitely many zeros and poles. Every $T_0\in\mathsf K^{\rm odd}$ with $T_0\ne c_j$ is the $T$-coordinate of a point of this curve with coordinates in $\mathsf K(T_0)$, and for all but finitely many of them no minor vanishes there.
\end{proof}

\subsection{Covers by flats and the weighted local estimate}\label{d:sec:flats}
In this subsection $r\le r_0$ and $\nu>0$ are fixed, the palette has the property $\mathrm I(s,\varkappa_*,\theta_*)$ for all $s\le r_0$, where $\varkappa_*=\varkappa_*(r_0,\nu)>0$ is the smallest rate that occurs below, and $\Delta$ is large. Constants depend on $r_0$, $\nu$, $b_0$ and $\theta_*$.
A family $\mathfrak F$ of flats of $S^r$ has \emph{anchor sets} $A_I=\{a:F(I,a)\in\mathfrak F\}\subseteq S^I$; it is \emph{$\theta$-sparse} if every $A_I$, $I\ne\emptyset$, is a $\theta$-sparse subset of $S^I$, and \emph{off-diagonal} if all anchors are off-diagonal tuples. Its volume is $\mathrm{vol}(\mathfrak F)=\sum_{F}\Delta^{\dim F}$.

\begin{lemma}[Sparsification]\label{d:lem:sparsify}
For every off-diagonal family $\mathfrak F$ and $\theta>0$ there is a $\theta$-sparse off-diagonal family $\mathfrak F'$ with $\bigcup\mathfrak F\subseteq\bigcup\mathfrak F'$ and $\mathrm{vol}(\mathfrak F')\le\theta^{-r}\,\mathrm{vol}(\mathfrak F)$.
\end{lemma}
\begin{proof}
Treat the sets $I$ in the order of decreasing size. While $A_I$ has more than $\theta\Delta^j$ points in a flat $G$ of $S^I$ of dimension $j\ge1$, with the fixed coordinates $I'\subset I$ and anchor $a'$, replace the flats $F(I,a)$, $a\in A_I\cap G$, by the one flat $F(I',a')$, which contains them.
Its volume is less than $\theta^{-1}$ times the volume removed, and it is treated later; a flat is replaced at most $r$ times along a chain.
\end{proof}

\begin{lemma}[Covering the off-diagonal support]\label{d:lem:cover}
Let $k_i\ge\nu\Delta$. For every dual word $M$ on $S^r$ the off-diagonal points of $\supp M$ are covered by an off-diagonal family of flats of positive dimension and of volume at most $C\,|\supp M|$.
\end{lemma}
\begin{proof}
Let $\nu_1=\nu/(2^{r}+2)$. Apply Lemma~\ref{d:lem:sparsify} with $\theta=\theta_*/2$ to the off-diagonal points of $\supp M$, as flats of dimension zero, and let $E$ be the set of the points that remain and lie on no flat of positive dimension of the new family $\mathfrak F'$. We show $E=\emptyset$. If $S^r\in\mathfrak F'$ this is clear.
Otherwise let $I\ne\emptyset,[r]$ with $A_I\ne\emptyset$. For $p\in E$ the tuple $p_I$ is off-diagonal and not in $A_I$, and $A_I\cup\{p_I\}$ is $\theta_*$-sparse for $\Delta\ge2/\theta_*$. By $\mathrm I(|I|,\nu_1,\theta_*)$ there is a polynomial of degree less than $\nu_1\Delta+1$ in the variables $X_I$ that vanishes on $A_I$ and not at $p_I$.
Over an infinite field the polynomials of that degree vanishing on $A_I$ are not the union of finitely many proper subspaces, so, after an extension of scalars, there is one, $g_I$, with $g_I(p_I)\ne0$ for all $p\in E$. For $i<j$ let $\pi_{ij}=X_i^{2^{b_j-b_i}}-X_j$ if $b_i\le b_j$ and $X_i-X_j^{2^{b_i-b_j}}$ otherwise; it vanishes at $u$ exactly when $u_i=u_j$. Put
\[
G=\prod_{i<j}\pi_{ij}\cdot\prod_Ig_I .
\]
The word $GM$ is a dual word for the dimensions $k_i-\deg_iG\ge\nu\Delta-2^r(\nu_1\Delta+1)-r2^{b_0}\ge\nu_1\Delta$. $G$ vanishes on all points with a repeated label and on all flats of positive dimension of $\mathfrak F'$, and nowhere on $E$; so $\supp(GM)=E$.
$E$ is $\theta_*$-sparse and off-diagonal, and $\mathrm I(r,\nu_1,\theta_*)$ gives $GM=0$, hence $E=\emptyset$. The flats of positive dimension of $\mathfrak F'$ are the cover.
\end{proof}

\begin{lemma}[Extension from a union of flats]\label{d:lem:ext}
There are $\theta_2>0$ and $\Delta_0$ such that for $\Delta\ge\Delta_0$, every $\theta_2$-sparse off-diagonal family $\mathfrak F$ of flats of $S^r$ and all $\mathbf k$ with $\nu\Delta\le k_i\le\Delta$:
a function on $\bigcup\mathfrak F$ is the restriction of a polynomial in $\Pol_{\mathbf k}$ if and only if its restriction to every $F\in\mathfrak F$ is the restriction of a polynomial in $\Pol_{\mathbf k}$.
\end{lemma}
\begin{proof}
Induction on $r$; for $r=0$ there is nothing to prove. Let $h=\lfloor\nu_1\Delta\rfloor$ with $(2^r+4)\nu_1<\nu/2$, and let $\theta_2\le\theta_*$ be so small that $2^r\theta_2$ is admissible for the lemma in all smaller dimensions with the rate $\nu_1$ in place of $\nu$.
Remove from $\mathfrak F$ the flats contained in other ones and impose the remaining flats one after the other; if $S^r\in\mathfrak F$ there is nothing to prove. Suppose a polynomial $Q_0\in\Pol_{\mathbf k}$ has the prescribed restrictions on the flats treated so far, and let $F=F(I,a')$ be the next flat, $J=[r]\setminus I$.
We construct $Q\in\Pol_{\mathbf k}$ that vanishes on the earlier flats and equals, on $F$, the difference $d(X_J)$ of the prescribed polynomial and $Q_0$.

\emph{The trace of the earlier flats on $F$.} An earlier flat $F(I',a'')$ meets $F$ if and only if $a''=a'$ on $I\cap I'$, and then in the flat of $F\cong S^J$ with the fixed coordinates $I'\cap J\ne\emptyset$ and the anchor $a''|_{I'\cap J}$. Let $\mathfrak Z$ be the family of these flats of $S^J$ and $Z$ their union; $d$ vanishes on $Z$.
The anchors of $\mathfrak Z$ with a given set of fixed coordinates come from at most $2^r$ sets $I'$, and for each $I'$ from the points of $A_{I'}$ in a flat of $S^{I'}$; so $\mathfrak Z$ is $2^r\theta_2$-sparse and off-diagonal, and the induction hypothesis applies to it for all degrees between $h$ and $\Delta$.

\emph{Lowering the degrees.} Let $K_j=k_j-1$ and let $\cV(\mathbf m)$ be the space of the polynomials in $X_J$ of degree at most $m_j$ in $X_j$ that vanish on $Z$. We claim: if $m_i>h+1$ and $m_j\ge h+1$ for all $j$, then $\cV(\mathbf m)=\cV(\mathbf m-\mathbf e_i)+X_i\,\cV(\mathbf m-\mathbf e_i)$.
Indeed let $p\in\cV(\mathbf m)$ and write $p=p_0+X_ip_1$ with $p_0,p_1$ of degree at most $m_i-1$ in $X_i$. On a flat of $\mathfrak Z$ on which $X_i$ is free, $p$ vanishes as a polynomial in the free variables, since its degrees are less than $\Delta$; so $X_ip_1=-p_0$ there, and $p_1$ has degree at most $m_i-2$ in $X_i$ on this flat.
On the flats on which $X_i$ is fixed this holds trivially. By the induction hypothesis there is a polynomial $v$ of degree at most $m_i-2$ in $X_i$ and at most $m_j$ in the other variables with $v=p_1$ on $Z$. Then $p=(p_0+X_iv)+X_i(p_1-v)$, and both brackets lie in $\cV(\mathbf m-\mathbf e_i)$.
Applying the claim repeatedly, $d$ is a sum of terms $X^{\mathbf n}g$ with $g\in\cV(h+1,\dots,h+1)$ and $n_j\le K_j-(h+1)$.

\emph{One term.} As a polynomial on $S^r$ that does not depend on $X_I$, $g$ vanishes on every earlier flat that meets $F$, because the projection of such a flat to $S^J$ is its trace on $F$. For the earlier flats disjoint from $F$ we use, for each set $I'$ with $I\cap I'\ne\emptyset$, a polynomial
\[
\mathcal U_{I'}=M_{I'}-\sum_{i\in I\cap I'}\big(X_i-x_i(a'_i)\big)A_i(X_{I'}),
\]
where $M_{I'}$ is a monomial in the variables $X_{I'\cap J}$ and the $A_i$ have degree less than $h$: at an anchor $a''\in A_{I'}$ that differs from $a'$ in some coordinate $i_0\in I\cap I'$ we prescribe $A_{i_0}(a'')=M_{I'}(a'')/(x_{i_0}(a''_{i_0})-x_{i_0}(a'_{i_0}))$ and $A_i(a'')=0$ for the other $i$, and we interpolate by $\mathrm I(|I'|,\nu_1,\theta_*)$.
Then $\mathcal U_{I'}$ vanishes on the flats with fixed coordinates $I'$ that are disjoint from $F$, and equals $M_{I'}$ on $F$. For $I'$ with $I\cap I'=\emptyset$ put $\mathcal U_{I'}=M_{I'}$. Choose the monomials with $\prod_{I'}M_{I'}=X^{\mathbf n}$, with a separate factor $X_j^{n_j}$ for the $j$ that lie in no $I'$, giving each factor at most $h$ powers of $X_j$ before one of them takes the rest.
The product $g\cdot\prod_{I'}\mathcal U_{I'}$ equals $X^{\mathbf n}g$ on $F$, vanishes on all earlier flats, and has degree at most $h+1+\max(n_j,2^rh)\le K_j$ in $X_j$, $j\in J$, and at most $2^rh\le K_i$ in $X_i$, $i\in I$. Summing over the terms gives $Q$.
\end{proof}

For a tuple $v$ of labels let $e(v)$ be its length minus the number of its distinct entries. A point $p\in S^r$ has the \emph{weight} $\Delta^{e(p)}$; a line $\ell$ has the weight $\Delta^{e(\ell)}$, where $e(\ell)=e(v)$ for the tuple $v$ of its $r-1$ fixed labels.

\begin{theorem}[Weighted local estimate]\label{d:thm:local}
There is $C$ such that for $\Delta\ge\Delta_0$, all $\mathbf k$ with $\nu\Delta\le k_i\le\Delta$ and every dual word $M$ on $S^r$ there are a set $\mathfrak L$ of lines and words $M_\ell$ of the dual line codes, supported on $\ell\in\mathfrak L$, with
\[
M=\sum_{\ell\in\mathfrak L}M_\ell\qquad\text{and}\qquad \sum_{\ell\in\mathfrak L}\Delta^{e(\ell)}\ \le\ \frac C\Delta\sum_{p\in\supp M}\Delta^{e(p)} .
\]
The same holds for the palette restricted to any set of at least $\Delta-r_0$ labels.
\end{theorem}
\begin{proof}
Cover the off-diagonal points of $\supp M$ by Lemma~\ref{d:lem:cover}. For a point $p$ of the support with repeated labels fix, for each of its distinct labels, the first coordinate that carries it: this gives a flat through $p$ with an off-diagonal anchor, of dimension $e(p)\ge1$ and volume $\Delta^{e(p)}$.
Apply Lemma~\ref{d:lem:sparsify} with $\theta=\theta_2$ to all these flats. The result $\mathfrak F$ is $\theta_2$-sparse and off-diagonal, covers $\supp M$, and has volume at most $C_1\sum_p\Delta^{e(p)}$.
By Lemma~\ref{d:lem:ext} the restriction of the tensor code to $V=\bigcup\mathfrak F$ is the intersection of the conditions on the single flats. Taking annihilators in $\F^V$, the word $M$ is a sum of words $M_F$, $F\in\mathfrak F$, where $M_F$ is supported on $F$ and annihilates the tensor code of the free coordinates of $F$;
and such a word is a sum of words of the dual line codes on lines in $F$.
For the cost we count all lines in all flats. A flat of dimension $s$ with the anchor $a$ has $s\,\Delta^{s-1}$ lines; a line with the fixed labels $(a,w)$, $w\in S^{s-1}$, has $e(\ell)=s-1-l$ if $w$ has $l$ distinct labels outside $a$, and there are at most $C_2\Delta^l$ such $w$.
So the lines of the flat have total weight at most $C_3\Delta^{s-1}$, which is $C_3/\Delta$ times its volume.
\end{proof}
For $r=2$ and one palette the theorem says that an element $M$ of the dual tensor code is a sum of words on at most $(C/\Delta)(|M_{\rm off}|+\Delta|M_{\rm diag}|)$ rows and columns. For a row or column codeword this is the usual bound.

\section{The filling theorem}
\label{app:fill}

This appendix proves the filling theorem that is used in Proposition~\ref{prop:four}: in a balanced product of at most four graphs of one type, light cocycles of the complex of the dual local codes are coboundaries of light cochains. It is formulated for an abstract system that records what the proof uses. The chambers and panels of this appendix are the cubes of top dimension and their facets; they are not the top cells and walls of Sec.~\ref{sec:mult}.

\emph{The setting.} Let $2\le d\le4$. A \emph{system} consists of the following.
\begin{itemize}
\item[(S1)] A finite set $\cV$ with a free action of a finite abelian group $H$, a set $S$ of $\Delta$ colors, and for $i\in[d]$, $c\in S$ an involution $\mo_{i,c}$ of $\cV$ that commutes with $H$, such that $\mo_{i,c}$ and $\mo_{j,c'}$ commute for $i\ne j$.
For $A\subseteq[d]$ and $c\in S^A$ put $\mo_{A,c}=\prod_{i\in A}\mo_{i,c_i}$; the $2^{|A|}$ vertices $\mo_{B,c}v$, $B\subseteq A$, are assumed to be distinct, and they are the \emph{corners} of the \emph{face} $(v;A,c)$ of dimension $|A|$ with the \emph{axes} $A$ and the colors $c$. \emph{Chambers} are the faces of dimension $d$, \emph{panels} those of dimension $d-1$.
\item[(S2)] For every $i$ and $v$ a code $\sC_i(v)=\varsigma_{i,v}\odot\RS_{k_i}(x_i)\subseteq\F^S$, with $\nu\Delta\le k_i\le\Delta/2$, multipliers $\varsigma_{i,v}:S\to\F^\times$ and the coordinate functions $x_i$ of a palette on $S$ with twists; $\sC_i(hv)=\sC_i(v)$ for $h\in H$ and $\sC_i(\mo_{j,c}v)=\sC_i(v)$ for $j\ne i$.
\item[(S3)] The palette has the property $\mathrm I(s,\varkappa_*,\theta_*)$ for $s\le4$, with $\varkappa_*=\varkappa_*(4,\nu/2)$ as in Appendix~\ref{app:local}.
\item[(S4)] For every non-empty $A\subseteq[d]$ the \emph{common-color walk} $\sT_A=\Delta^{-1}\sum_{c\in S}\mo_{A,(c,\dots,c)}$, a symmetric doubly stochastic matrix on $\cV$, is $\mathsf P_0+\mathsf R$ with $0\le(\mathsf P_0)_{vw}\le1/\mathsf M$ for all $v,w$ and $\|\mathsf R\|\le\lambda$.
\end{itemize}
For the fully balanced product of $d$ graphs with $H$-action, $\cV$ is the set of the tuples of vertices modulo $K$, and $\mo_{i,c}$ moves the $i$-th vertex along its edge of color $c$; in (S4) all directions in $A$ move along edges of the \emph{same} color, chosen at random.
For $A=\{i\}$ this is the graph of the direction $i$. If the $d$ graphs are equal, $\sT_A$ for $|A|\ge2$ is the walk of Fig.~\ref{fig:diagonal}(b).

For a panel $f$ let $i(f)$ be the axis that is not an axis of $f$; the chambers that contain $f$ correspond to the colors $c\in S$ of that axis, and $\sC_{i(f)}(f)$ is the code of (S2) at any corner of $f$. Similarly a face $g$ of dimension $d-2$ has two missing axes $i,j$ and its chambers correspond to $S\times S$. Let
\begin{align*}
\cK^{d-2}&=\bigoplus_g\sC_i(g)^\perp\otimes \sC_j(g)^\perp\ \xrightarrow{\ \delta\ }\\
\cK^{d-1}&=\bigoplus_f\sC_{i(f)}(f)^\perp\ \xrightarrow{\ \delta\ }\ \cK^d=\F^{\{\text{chambers}\}} ,
\end{align*}
where $(\delta w)(q)=\sum_{f\subset q}w_f(q)$, the sum over the $2d$ panels of the chamber $q$, with $w_f(q)$ the entry of $w_f$ at the color of $q$ on $i(f)$; and $\delta y$ restricts $y_g\in\F^{S\times S}$ to the rows and columns, which are the panels through $g$. In characteristic two $\delta\delta=0$.
A panel or face is \emph{active} for a cochain if its coefficient is not zero, and $|\cdot|$ counts active cells.

\begin{lemma}[Chains and cochains]\label{d:lem:compare}
Let $\mathsf A_1,\dots,\mathsf A_d$ be the chain complexes of the $d$ graphs with the sheaves of local codes $\sC_i(v)$ \textup{(}Sec.~\ref{sec:dZ}\textup{)}. There are chain maps between $\mathsf A_1\otimes_H\dots\otimes_H\mathsf A_d$ and the complex $\cK_j=\cK^{d-j}$, inverse to each other up to homotopy, such that the maps and the homotopies send a cell to at most $C(d,\Delta)$ cells.
In particular, if every cocycle $w\in\cK^{d-1}$ with $|w|<\mathsf w$ is $\delta y$ with $|y|\le C|w|$, then $(\mathrm F_1)(\mathsf A_1\otimes_H\dots\otimes_H\mathsf A_d;\ \mathsf w/C',C'')$ holds with constants depending on $C$, $d$, $\Delta$.
\end{lemma}
\begin{proof}
For one graph let $U$ be the module of edges, $D$ that of the flags (vertex, incident edge), $V=\bigoplus_v\sC(v)^*$, $g:U\to D$ the map that sends an edge to its two flags and $p:D\to V$ the sum of the maps $\F^{E(v)}\to \sC(v)^*$; the complex of the graph is $[U\xrightarrow{pg}V]$.
$g$ is injective, $p$ is surjective with the kernel $\mathsf N=\bigoplus_v\sC(v)^\perp$, and $D/gU$ has one coordinate per edge. The complex $[U\oplus\mathsf N\to D]$, $(u,h)\mapsto gu+h$, maps onto $[U\to V]$ with the kernel $[\mathsf N\xrightarrow{=}\mathsf N]$ and onto $[\mathsf N\to D/gU]$ with the kernel $[U\xrightarrow{g}gU]$.
Both kernels are contractible, by maps that are local at a vertex resp.\ at an edge, and both surjections have local sections in every degree; correcting a section in degree one by the contraction gives a chain map. So $[U\to V]$ and $[\mathsf N\to D/gU]$ are homotopy equivalent by local maps, and this passes to tensor products over $\F[H]$.
The $d$-fold product of $[\mathsf N\to D/gU]$ is $\cK_\bullet$.
\end{proof}

\begin{theorem}[Filling]\label{d:thm:fill}
Let $2\le d\le4$, $\nu>0$, $b_0$ and the constants of \textup{(S3)} be given. There are $\lambda_*>0$ and $\Delta_0$, and for every $\Delta\ge\Delta_0$ constants $c_\Delta,C_\Delta>0$, such that in every system \textup{(S1)--(S4)} with $\Delta$ colors and $\lambda\le\lambda_*$:
every cocycle $w\in\cK^{d-1}$ with $|w|<c_\Delta\mathsf M$ is $\delta y$ for some $y\in\cK^{d-2}$ with $|y|\le C_\Delta|w|$.
\end{theorem}
The constants $\lambda_*,\Delta_0$ do not depend on $H$, $\cV$ or $\mathsf M$. The rest of this appendix is the proof. $C_d$ denotes constants that depend on $d$ only, and $C_1\ge1$ the constant of Lemma~\ref{d:lem:localineq}.

\emph{Masses, norms, local minimality.} For a face $f$ let $r(f)$ be the number of distinct colors on its axes. The \emph{mass} of a set $\mathcal X$ of panels is $\mass(\mathcal X)=\sum_{f\in\mathcal X}\Delta^{-r(f)}$; a chamber $q$ has the weight $\Delta^{-r(q)}$. A panel $g$ lies in $\Delta$ chambers, one for each color of the axis $i(g)$, and
\begin{equation}\label{d:eq:ext}
\sum_{q\supset g}\Delta^{-r(q)}\ \le\ d\,\Delta^{-r(g)} ,
\end{equation}
since the additional color is new, or one of at most $d-1$ old ones. For $0<\varrho\le1$ with $\varrho\Delta\ge1$ the \emph{norm} of a cochain $w\in\cK^{d-1}$ is $\|w\|_\varrho=\sum_{f\text{ active}}(\varrho\Delta)^{d-1-r(f)}$: a panel with repeated colors costs $\varrho\Delta$ per repetition.
The weights are chosen so that the panels of each equality pattern of colors have the same total mass, and so that the chambers that contain two given corners $v,v'$ are counted by a product of walks $\sT_A$, one for each color class of the axes in which $v$ and $v'$ differ.

Let $p$ be a face of dimension $l\le d-2$ with the free axes $J=[d]\setminus A(p)$, $m=|J|\ge2$. The chambers that contain $p$ are the points of $S^J$, the panels that contain $p$ are the lines of $S^J$, and
\[
D_p=\sum_{f\supseteq p}w_f\ \in\F^{S^J}
\]
is a dual word of the tensor code $\bigotimes_{j\in J}\sC_j(p)$, given as a sum of words of the dual line codes. For a vertex $p=v$ this is the local view of $w$ at $v$; in general $D_p(q)$ is the part of $(\delta w)(q)$ that comes from the panels through $p$.
Any other such decomposition of $D_p$ differs from the given one by $\delta y$ for some $y$ supported on the faces of dimension $d-2$ that contain $p$, because the relations between dual line words are generated by the elements of $\sC_i^\perp\otimes \sC_j^\perp$ on the planes of $S^J$.
We call $w$ \emph{locally minimal} if for every face $p$ of dimension at most $d-2$ no change of the decomposition of $D_p$ decreases $\|w\|_\varrho$. A change at $p$ involves at most $m\Delta^{m-1}$ panels, so the norm takes values in a discrete set and decreases by at least $c(\Delta,\varrho)>0$ in every such step. Hence every $w$ is $w'+\delta y$ with $w'$ locally minimal, $\|w'\|_\varrho\le\|w\|_\varrho$ and $|y|\le C(\Delta,\varrho)|w|$.
For a cocycle, $D_p(q)\ne0$ implies that $q$ has an active panel that does not contain $p$.

\begin{lemma}[Local inequalities]\label{d:lem:localineq}
There is $C_1$, depending on $\nu$, $b_0$ and the constants of \textup{(S3)} only, such that for $\Delta\ge\Delta_0$ and every locally minimal $w$:

\textup{(a)} for every vertex $v$,\quad $\displaystyle\sum_{f\ni v\ \mathrm{active}}\varrho^{d-1-r(f)}\,\Delta^{-r(f)}\ \le\ C_1\sum_{q\ni v,\ D_v(q)\ne0}\Delta^{-r(q)}$;

\textup{(b)} for every face $p$ of dimension $1\le l\le d-1$ with the set $I$ of colors and the free axes $J$, $m=d-l$: if $n_p$ is the number of active panels $f\supseteq p$ whose colors on $J$ are pairwise distinct and not in $I$, then
\[
n_p\ \le\ C_1\,\varrho\,\Delta^{m-1}+C_1\,\Delta^{m-1}\sum_{q}\Delta^{-r_J(q)} ,
\]
the sum over the chambers $q\supseteq p$ with $D_p(q)\ne0$ whose colors on $J$ are not in $I$; $r_J(q)$ is the number of distinct colors of $q$ on $J$.
\end{lemma}
\begin{proof}
The multipliers $\varsigma_{j,p}$ may be absorbed: multiplying $D_p$ by $\prod_j\varsigma_{j,p}(c_j)$ maps line words to line words and preserves supports. So let $\sC_j(p)=\RS_{k_j}(x_j)$.

(a) By Theorem~\ref{d:thm:local} for $r=d$, $D_v=\sum_{\ell\in\mathfrak L}M_\ell$ with $\sum_{\mathfrak L}\Delta^{e(\ell)}\le(C/\Delta)\sum_{q\in\supp D_v}\Delta^{d-r(q)}$. The panel of the line $\ell$ has $d-1-r(f)=e(\ell)$, and $(\varrho\Delta)^{e}\le\Delta^{e}$. By local minimality $\sum_{f\ni v\text{ active}}(\varrho\Delta)^{d-1-r(f)}\le\sum_{\mathfrak L}\Delta^{e(\ell)}$; divide by $\Delta^{d-1}$.

(b) For $m=1$, $p$ is a panel, $n_p\le1$, and a non-zero word of $\sC^\perp$ has more than $\nu\Delta$ non-zero entries, so the sum is at least $\nu-d/\Delta$. Let $m\ge2$ and $a=|I|\le3$.
The panel of a line $\ell$ of $S^J$ with the fixed labels $v$ has $r(f)=a+(\text{number of distinct labels of $v$ outside $I$})$, so its norm is $(\varrho\Delta)^{l-a}(\varrho\Delta)^{e_I(\ell)}$, where $e_I(\ell)$ is $m-1$ minus that number; the panels counted by $n_p$ are those with $e_I(\ell)=0$.
Let $S'=S\setminus I$, $\rho_j(X_j)=\prod_{c\in I}(X_j-x_j(c))$ and $D'=(\prod_{j\in J}\rho_j)\,D_p$, restricted to $S'^J$. It is a dual word for the dimensions $k_j-a\ge\nu\Delta/2$ and the palette on $S'$.
By Theorem~\ref{d:thm:local}, $D'=\sum_{\ell'\in\mathfrak L'}D'_{\ell'}$ with lines $\ell'$ of $S'^J$ and $\sum_{\mathfrak L'}\Delta^{e(\ell')}\le C\Delta^{m-1}\sum_{u\in\supp D'}\Delta^{-r_J(u)}$.
For a line $\ell'$ in the direction $j$ with the fixed labels $v$, divide $D'_{\ell'}$ by $\rho_j(x_j(c))\prod_{i\ne j}\rho_i(x_i(v_i))$ and extend the result to the $a$ points of $I$ on the line $\ell\supset\ell'$ of $S^J$ in the unique way that makes it orthogonal to $\RS_{k_j}(x_j)$;
this is possible because it is orthogonal to $\rho_j\cdot\F[X_j]_{<k_j-a}$ and $\F[X_j]_{<k_j}=\rho_j\,\F[X_j]_{<k_j-a}\oplus\F[X_j]_{<a}$. Let $\widetilde M_\ell$ be the word obtained. Then $R=D_p-\sum_\ell\widetilde M_\ell$ is a dual word that vanishes on $S'^J$: it is supported on the $ma$ slices $\{u_j=c\}$, $j\in J$, $c\in I$.
These slices are a sparse off-diagonal family of flats, so by Lemma~\ref{d:lem:ext}, as in the proof of Theorem~\ref{d:thm:local}, $R$ is a sum of dual line words on lines inside the slices. Such a line has $e_I\ge1$, and there are at most $C_d\Delta^{m-1-e}$ of them with $e_I=e$; so all of them together cost at most $C_d\,\varrho\Delta^{m-1}$ in units of $(\varrho\Delta)^{l-a}$.
The lines $\ell\supset\ell'$ have $e_I(\ell)=e(\ell')$ and cost at most $\sum_{\mathfrak L'}\Delta^{e(\ell')}$. Local minimality, and $n_p\le\sum_{\ell\text{ active}}(\varrho\Delta)^{e_I(\ell)}$, give (b); $\supp D'$ is the set of the $q$ in the statement.
\end{proof}

\begin{lemma}[Walks]\label{d:lem:mix}
Let $\Pi=\Pi_1\sT_A\Pi_2$, where $A\ne\emptyset$ and $\Pi_1,\Pi_2$ are products of matrices $\mo_{B,c}$ and $\sT_B$. For all $U,V\subseteq\cV$,
$\langle\mathbf 1_U,\Pi\mathbf 1_V\rangle\le|U||V|/\mathsf M+\lambda\sqrt{|U||V|}$.
\end{lemma}
\begin{proof}
$\Pi_1,\Pi_2$ are doubly stochastic, so the entries of $\Pi_1\mathsf P_0\Pi_2$ are at most $1/\mathsf M$ and $\|\Pi_1\mathsf R\Pi_2\|\le\lambda$.
\end{proof}

\emph{Hubs.} A \emph{pattern} $\pi=(A,\varphi)$ consists of a set $A\subseteq[d]$ of $l$ axes, $1\le l\le d-1$, and a surjection $\varphi:A\to[\mathsf k]$; its \emph{type} is $(\mathsf k,l)$. For $v\in\cV$ and an injective $c:[\mathsf k]\to S$ this defines the face $p(v,\pi,c)=(v;A,c\circ\varphi)$ with the set of colors $I=c([\mathsf k])$.
A \emph{hub system} $\mathfrak B$ consists of sets $B_\emptyset\subseteq\cV$ and $B_\pi(c)\subseteq\cV$ for all $\pi$, $c$; its \emph{size} is $|\mathfrak B|=|B_\emptyset|+\sum_\pi\Delta^{-\mathsf k(\pi)}\sum_c|B_\pi(c)|$.
A panel $f$ is \emph{assigned} in $\mathfrak B$ if it has a corner in $B_\emptyset$, or a corner $v\in B_\pi(c)$ for some $(\pi,c)$ such that $f\supseteq p(v,\pi,c)$ and the colors of $f$ on its axes outside $A(\pi)$ are not in $I$; the pair $(v,\pi,c)$ is then a \emph{root} of $f$, and $A(\pi)$ is the set of the axes of $f$ with a color in $I$.
We order the types: $(\mathsf k,l)$ comes before $(\mathsf k',l')$ if $\mathsf k>\mathsf k'$, or $\mathsf k=\mathsf k'$ and $l<l'$; let $\mathsf t_1,\dots,\mathsf t_h$ be the list of the types in this order.

\begin{proposition}[Covering by corners]\label{d:prop:hub}
For every $0<\delta<1$ there are $\varrho(\delta)>0$ and $C(\delta)$, and for every $R\ge1$ there are $\lambda(\delta,R)>0$ and, for large $\Delta$, $\vartheta(\delta,R,\Delta)>0$, with the following property.
Let $w$ be a cocycle that is locally minimal for some $\varrho\le\varrho(\delta)$, $\mathsf M_x$ the mass of its active panels, $B^0\subseteq\cV$, $\mathcal W$ the set of the active panels without a corner in $B^0$ and $W=\mass(\mathcal W)>0$.
If $|B^0|+\mathsf M_x\le RW$, $\lambda\le\lambda(\delta,R)$ and $\mathsf M_x\le\vartheta\mathsf M$, there is $B^+\subseteq\cV$ with $|B^+|\le C(\delta)W$ such that the panels of $\mathcal W$ without a corner in $B^+$ have mass at most $\delta W$.
\end{proposition}
\begin{proof}
For $1\le j\le h+1$ let $\mathrm S_j$ be the statement of the proposition with constants $\varrho_j,\mathsf c_j,\lambda_j,\vartheta_j$ in place of $\varrho,C,\lambda,\vartheta$ and the conclusion: \emph{there is a hub system $\mathfrak B$ with $|\mathfrak B|\le\mathsf c_j(\delta)W$ and $B_\pi=\emptyset$ for the patterns of the types $\mathsf t_1,\dots,\mathsf t_{j-1}$, such that the panels of $\mathcal W$ that are not assigned in $\mathfrak B$ or by a corner in $B^0$ have mass at most $\delta W$.}
$\mathrm S_{h+1}$ is the proposition. $\mathrm S_1$ holds with $\mathsf c_1(\delta)=1$: choose a corner $v$ of every $f\in\mathcal W$, let $c$ list the colors of $f$ and $\pi$ be the pattern of all its axes, and put $v$ into $B_\pi(c)$; the size is $\sum_f\Delta^{-r(f)}=W$.

\emph{From $\mathrm S_j$ to $\mathrm S_{j+1}$.} Let $\mathsf t_j=(\mathsf k,l)$ and $m=d-l$. Apply $\mathrm S_j$ with $\delta/8$; let $\mathfrak B^1$ be the hub system and $C_0=\mathsf c_j(\delta/8)$. Choose for every assigned panel one root, of the latest possible type; the \emph{targets} are the panels of $\mathcal W$ whose root $(v,\pi,c)$ has the type $\mathsf t_j$.
For a root of this type let $p=p(v,\pi,c)$, $J=[d]\setminus A(\pi)$. A panel $f\supseteq p$ whose colors on $J$ avoid $I$ has a \emph{shape}: its axis $i(f)\in J$ and the equality pattern of its $m-1$ colors on $J$, with $s$ distinct colors; its mass is $\Delta^{-\mathsf k-s}$, and there are at most $\Delta^{s}$ panels of a given shape through $p$.

\emph{Light roots.} Let $\beta=\delta/(8C_dC_0)$. A root is \emph{light} for a shape if fewer than $\beta\Delta^s$ active panels of this shape contain $p$. The targets of a shape for which their root is light have mass at most $\sum_{\text{roots}}\Delta^{-\mathsf k}C_d\beta\le C_d\beta|\mathfrak B^1|\le\delta W/8$.

\emph{Heavy roots have witnesses.} Let the root be heavy for some shape. We claim that
\begin{equation}\label{d:eq:kappa}
\sum_{q}\Delta^{-r_J(q)}\ \ge\ \beta_1:=\frac{\beta\nu}{16C_1},
\end{equation}
the sum over the chambers $q\supseteq p$ with $D_p(q)\ne0$ whose colors on $J$ avoid $I$, provided that $C_1\varrho\le\beta\nu/16$. If the colors of the shape are pairwise distinct, then $s=m-1$, $n_p\ge\beta\Delta^{m-1}$, and this is Lemma~\ref{d:lem:localineq}(b).
A panel has at most three axes, so the only other case is $d=4$, $l=1$: $p$ is an edge of a color $a_0$, and at least $\beta\Delta$ active panels $f_b\supset p$ have the colors $(b,b)$ on two axes of $J$, $b\ne a_0$.
The word $w_{f_b}$ has more than $\nu\Delta-2$ non-zero entries at colors $c\ne a_0,b$; let $q$ be the corresponding chamber, with the colors $(b,b,c)$ on $J$. If $D_p(q)=0$, another panel through $p$ in $q$ is active; it has the colors $(b,c)$ on $J$, so it is counted by $n_p$, and it lies in only one chamber of this form.
So either $n_p\ge\beta\Delta(\nu\Delta-2)/4\ge(\beta\nu/8)\Delta^2$, and Lemma~\ref{d:lem:localineq}(b) gives Eq.~\eqref{d:eq:kappa}, or $D_p(q)\ne0$ for at least $\beta\Delta(\nu\Delta-2)/2$ chambers with $r_J(q)=2$.

Every chamber $q$ in Eq.~\eqref{d:eq:kappa} has an active panel $g\not\supseteq p$, a \emph{witness}. Apply $\mathrm S_j$ a second time, with an accuracy $\delta'$ to be chosen, and let $\mathfrak B^2$ be its hub system, $C_0'=\mathsf c_j(\delta')$.
A witness is \emph{covered} if it has a corner $v'\in B^0\cup B^2_\emptyset$ (put $I'=\emptyset$) or a root $(v',\pi',c')$ in $\mathfrak B^2$, of a type $(\mathsf k',l')$ that is $\mathsf t_j$ or later (put $I'=c'([\mathsf k'])$). The witnesses that are not covered have mass at most $\delta' W$.
For a covered witness in $q$ let $u$ be the corner of $p$ that agrees with $v'$ on the axes of $p$; then $v'=\mo_{B,c_q}u$ for a set $B\subseteq J$ and the colors $c_q$ of $q$, which on $B$ are not in $I$, and $u$ lies in $\widehat B_\pi(c)=\bigcup_{B''\subseteq A(\pi)}\mo_{B'',c\circ\varphi}B^1_\pi(c)$, a set of at most $2^l|B^1_\pi(c)|$ vertices.
The data $(\pi,\pi',B)$, the corner positions and the equality pattern of all colors of $q$ form a \emph{configuration}; there are at most $C_d$ of them.

\emph{Case 1: a color of $c_q$ on $B$ is not in $I'$.} Fix the configuration. The weight of the pairs (root, chamber) in this case, $\sum\Delta^{-\mathsf k}\Delta^{-r_J(q)}$, is at most the expectation, over independent uniform values of the distinct colors of the configuration, of the number of pairs $u\in\widehat B_\pi(c)$, $v'\in V$ with $v'=\mo_{B,c_q}u$,
where $V=B^2_{\pi'}(c')$ or $V=B^0\cup B^2_\emptyset$. Given the colors in $I\cup I'$, the sets $\widehat B_\pi(c)$ and $V$ are fixed, the moves in colors of $I'$ are fixed matchings, and the axes of $B$ of each color outside $I'$ move together in one uniform color: the number of pairs is $\langle\mathbf 1_{\widehat B},\Pi\mathbf 1_V\rangle$ with $\Pi$ as in Lemma~\ref{d:lem:mix}.
By that lemma, the Cauchy--Schwarz inequality for the expectation, $|V|\le\Delta^{d}(|\mathfrak B^2|+|B^0|)$ and $W\le\mathsf M_x\le\vartheta\mathsf M$, the weight in Case~1 is at most
\begin{equation}\label{d:eq:case1}
C_d\Big(\lambda\sqrt{C_0(C_0'+R)}+C_0(C_0'+R)\,\Delta^{d}\vartheta\Big)W .
\end{equation}

\emph{Case 2: all colors of $c_q$ on $B$ are in $I'$} (this includes $B=\emptyset$). Then $u$ lies in the set $\mo_{B,c'}B^2_{\pi'}(c')$, which depends on $c'$ and the configuration only. Let $\Xi=I\cap I'$.

\emph{$\Xi=I$ is impossible.} Then $\mathsf k'\ge \mathsf k$, so $\mathsf k'=\mathsf k$, $I'=I$ and $l'\ge l$ by the order of the types. The colors on $B$ are in $I'=I$ and not in $I$, so $B=\emptyset$ and $v'=u\in p$. A panel $g\ni u$ of $q$ with $g\not\supseteq p$ has $i(g)\in A(\pi)$, and its axes with colors in $I$ are those of $A(\pi)\setminus\{i(g)\}$. So $l'=l-1$, a contradiction.

\emph{$|\Xi|<\mathsf k$.} If $I'=\emptyset$, then $u=v'\in B^0\cup B^2_\emptyset$. Otherwise let, for a threshold $\xi$ to be chosen,
\begin{align*}
B^{\mathfrak c}(c_\Xi)=\Big\{u\in\cV:\ &\Delta^{-(\mathsf k'-|\Xi|)}\,\#\big\{c'|_{I'\setminus \Xi}:\\
&u\in \mo_{B,c'}B^2_{\pi'}(c')\big\}\ \ge\ \xi\Big\}
\end{align*}
for the configuration $\mathfrak c$, where the colors $c_\Xi$ are kept fixed. Summing over $c_\Xi$, $\Delta^{-|\Xi|}\sum_{c_\Xi}|B^{\mathfrak c}(c_\Xi)|\le\xi^{-1}|\mathfrak B^2|$.
Put $B^{\mathfrak c}(c_\Xi)$ into the hub $B_{\pi_\Xi}(c_\Xi)$ of the pattern $\pi_\Xi$ given by the axes of $A(\pi)$ with a label in $\Xi$, if $\Xi\ne\emptyset$, and into $B_\emptyset$ if $\Xi=\emptyset$. The type of $\pi_\Xi$ has $|\Xi|<\mathsf k$ and comes after $\mathsf t_j$.
If a corner $u$ of $p$ lies in such a set, or in $B^0\cup B^2_\emptyset$, then $u$ is a corner of every target $f\supseteq p$ of the root, the axes of $f$ with a color in $\Xi$ are those of $\pi_\Xi$, and $f$ is assigned in the new system or by a corner in $B^0$.
Otherwise call the root \emph{failing}. For a failing root, a corner $u$ of $p$ and a configuration, the colors of $I'\setminus \Xi$ are colors of $q$ on $J$, and the chambers of Case~2 with these data have weight less than $\xi$; so their total weight at this root is at most $C_d\xi$.

\emph{Accounting.} At a failing root that is heavy for some shape, Eq.~\eqref{d:eq:kappa} is at most the weight of its chambers whose witness is not covered, plus that of Case~1, plus $C_d\xi$.
Multiply by $\Delta^{-\mathsf k}$ and sum over the failing heavy roots. By Eq.~\eqref{d:eq:ext}, and since a chamber belongs to at most $C_d$ pairs (root, $p$) and $\mathsf k+r_J(q)=r(q)$, the first part is at most $C_d\delta' W$ (a hub $B_\pi(c)$ with a non-injective $c$ is empty by convention, so sums over colors may be extended to all tuples); the second is Eq.~\eqref{d:eq:case1}; the third is at most $C_d\xi C_0W$.
The targets of a root have mass at most $C_d\Delta^{-\mathsf k}$. So the targets of failing heavy roots have mass at most
\[
\frac{C_d^2}{\beta_1}\Big(\delta'+\xi C_0\Big)W+\frac{C_d}{\beta_1}\cdot[\text{Eq.~\eqref{d:eq:case1}}].
\]
Choose $\delta'$ and $\xi$ so that the first term is $\delta W/4$, then $\lambda_{j+1}$ and $\vartheta_{j+1}$ so that the second is at most $\delta W/4$.
The new hub system consists of the hubs of $\mathfrak B^1$ of types after $\mathsf t_j$, of $B^1_\emptyset\cup B^2_\emptyset$, and of the sets $B^{\mathfrak c}(c_\Xi)$; its size is at most $(C_0+C_0'+C_d\xi^{-1}C_0')W$.
Not assigned are: panels not assigned in $\mathfrak B^1$ ($\delta W/8$), targets of light roots ($\delta W/8$), targets of failing heavy roots ($\delta W/2$).
The constants $\beta,\beta_1,\delta',\xi$ depend on $\delta$, $C_0$, $C_1$, $\nu$ only, so $\mathsf c_{j+1}(\delta)=C_0+C_0'+C_d\xi^{-1}C_0'$ does not depend on $\varrho$, and $\varrho_{j+1}(\delta)=\min\{\varrho_j(\delta/8),\varrho_j(\delta'),\beta\nu/(16C_1)\}$ is admissible.
\end{proof}
Two covers are used so that the density $\beta$ of the targets does not depend on the size of the cover of the witnesses.

\emph{End of the proof of Theorem~\ref{d:thm:fill}.} Let $\varrho=\varrho(1/4)$, $\mathsf b=\tfrac43C(1/4)$ and $\delta^{*}=\min\{\tfrac12,\ \varrho^{d-2}/(2^{d+4}dC_1)\}$, $R=(1+\mathsf b)/\delta^{*}$.
Let $w\ne0$ be a locally minimal cocycle with $\mathsf M_x\le\vartheta\mathsf M$, where $\lambda\le\lambda_*$ and $\vartheta$ are specified below. Apply Proposition~\ref{d:prop:hub} with $\delta=1/4$ repeatedly, starting with $B^0=\emptyset$ and adding $B^+$ to $B^0$ each time, as long as $W>\delta^{*}\mathsf M_x$.
The masses $W$ decrease by the factor $4$, so the final set $B$ has $|B|\le\mathsf b\,\mathsf M_x$, the hypothesis $|B^0|+\mathsf M_x\le RW$ holds in every step, and the active panels without a corner in $B$ have mass at most $\delta^{*}\mathsf M_x$.
Sum Lemma~\ref{d:lem:localineq}(a) over $v\in B$. The left side is at least $\varrho^{d-2}(1-\delta^{*})\mathsf M_x$, because $r(f)\ge1$. On the right, every chamber $q\ni v$ with $D_v(q)\ne0$ has an active panel $g\not\ni v$.
The chambers for which $g$ has no corner in $B$ contribute at most $2^dd\,\delta^{*}\mathsf M_x$, by Eq.~\eqref{d:eq:ext} and because a chamber has $2^d$ corners. The others contain a second corner $v'\in B$; for a fixed set of axes in which $v$ and $v'$ differ and a fixed equality pattern of the colors, their weight is at most $\langle\mathbf 1_B,\Pi\mathbf 1_B\rangle$ with $\Pi$ a product of walks $\sT_A$, one for each color class.
By Lemma~\ref{d:lem:mix} they contribute at most $C_d(\lambda+|B|/\mathsf M)|B|$. Altogether
\[
\tfrac12\varrho^{d-2}\mathsf M_x\ \le\ C_1\Big(2^{d}d\,\delta^{*}+C_d\,\mathsf b\,\lambda+C_d\,\mathsf b^2\vartheta\Big)\mathsf M_x .
\]
With $\lambda_*=\min\{\lambda(1/4,R),\ \varrho^{d-2}/(8C_1C_d\mathsf b)\}$ and $\vartheta=\min\{\vartheta(1/4,R,\Delta),\ \varrho^{d-2}/(8C_1C_d\mathsf b^2)\}$ the right side is at most $\tfrac38\varrho^{d-2}\mathsf M_x$, so $\mathsf M_x=0$: a contradiction.
So a locally minimal cocycle with $\mathsf M_x\le\vartheta\mathsf M$ is zero. For an arbitrary cocycle $w$ with $|w|<c_\Delta\mathsf M$, $c_\Delta=\vartheta\Delta^{3-d}$, the locally minimal $w'=w+\delta y$ has $\mathsf M_x(w')\le\Delta^{-1}\|w'\|_\varrho\le\Delta^{-1}\|w\|_\varrho\le\Delta^{d-3}|w|<\vartheta\mathsf M$, hence $w'=0$ and $w=\delta y$. \qed

\section{Walks along a common color}
\label{app:walk}

We use the covers of Definition~\ref{def:Qt}: a group $\sG$ of order $t$ with involutions $\mathsf g_1,\dots,\mathsf g_{d_0}$ whose Cayley graph has normalized second eigenvalue at most $\lambda_0$; its bipartite double cover $G_0$ with the matchings $M_j$; the field $\sK$ with $q_{\sK}=2^\rho$ elements; the group $H=(\sK^\times)^t$; the roots $a_{\mathsf s,h}$, the bundles $B_j$ of colors, the slopes $\Lambda_{v,h}$, and the voltages $g_v(c)$ of Eq.~\eqref{eq:voltage}. This is one of the covers of Ref.~\cite{TZ2026}, Definition~3.3, with the colors and the roots in one field. We say that the bundles have \emph{character cancellation} $\lambda_{\rm col}$ if
\begin{equation*}
\Big|\frac1b\sum_{c\in B_j}\ \prod_{\mathsf s,h}\psi_{\mathsf s,h}(c-a_{\mathsf s,h})\Big|\le\lambda_{\rm col}
\end{equation*}
for every $j$ and every tuple of characters $\psi_{\mathsf s,h}$ of $\sK^\times$ that are not all trivial.

\begin{lemma}[Bundles]\label{d:lem:bundles}
For fixed $d_0,d_s$ and $\lambda_{\rm col}>0$ and all large $\rho$ there are roots and disjoint bundles of size $b=\lfloor(q_{\sK}-2d_s)/d_0\rfloor$ with character cancellation $\lambda_{\rm col}$.
\end{lemma}
\begin{proof}
The product is $\psi(f(c))$ for a generator $\psi$ of the character group and $f=\prod(X-a_{\mathsf s,h})^{e_{\mathsf s,h}}$, which is not a $(q_{\sK}-1)$-th power; by Weil's bound \cite{LidlNiederreiter1997} the sum over all $c\in\mathsf K$ that are not roots has absolute value at most $(2d_s-1)\sqrt{q_{\sK}}$.
Choose the bundles as consecutive blocks of a uniformly random ordering of the non-roots and apply Hoeffding's inequality for sampling without replacement to the real and imaginary parts, as in Ref.~\cite{TZ2026}, Lemma~3.20: the probability of a deviation $\lambda_{\rm col}/2$ in some bundle for some of the at most $q_{\sK}^{2d_s}$ tuples is at most $4d_0q_{\sK}^{2d_s}e^{-b\lambda_{\rm col}^2/16}\to0$.
\end{proof}

Let $r\le4$ and $m_1,\dots,m_r\in\{1,2\}$ with $\sum m_i\le4$. On $V(G_0)^r\times H$ let $\sT_{\mathbf m}$ be the walk that moves all $r$ vertices along their edges of one uniformly random color $c$ and multiplies the sheet by $\prod_i(g_{v_i}(c)g_{v_i'}(c)^{-1})^{m_i}$, the product of the $m_i$-th powers of the $r$ voltages.
For $m_i=1$ this is the common-color walk on the fully balanced product of $r$ copies of $\tilde G$; $m_i=2$ belongs to a factor with squared voltages (Sec.~\ref{sec:dZ}).

\begin{lemma}[Common-color walks]\label{d:lem:walk}
Let $q_{\sK}-1$ be prime to three, $\delta>0$ and $d_s\ge34/\delta$, and let the bundles have character cancellation $\lambda_{\rm col}$. For independent uniform slopes the following holds with probability tending to $1$ as $t\to\infty$, for all $r$, $\mathbf m$ as above.
The walk $\sT_{\mathbf m}$ preserves the sets $\Omega\times H$, where $\Omega$ is an orbit of $V(G_0)^r$ under the simultaneous moves along the matchings; every $\Omega$ has $2t$ elements; and on $\Omega\times H$
\begin{gather*}
\sT_{\mathbf m}=\mathsf P_0+\mathsf R,\qquad 0\le(\mathsf P_0)_{vw}\le\frac1{t|H|},\\
\|\mathsf R\|\le\lambda_0+\delta+\lambda_{\rm col}.
\end{gather*}
\end{lemma}
\begin{proof}
\emph{Orbits.} The matching $M_j$ sends $((x_i,\mathsf s_i))_i$ to $((\mathsf g_jx_i,-\mathsf s_i))_i$. Writing $x_i=xa_i$, the orbit is $\{((xa_i,\iota\mathsf s_i))_i:x\in \sG,\ \iota=\pm\}$ for fixed $a_i\in \sG$, $\mathsf s_i$; it is a copy of $G_0$, with the two sides $\iota=\pm$, and the base walk on it is the biadjacency of $G_0$, which is $\mathsf J/t$ plus a matrix of norm at most $\lambda_0$.

\emph{Character blocks.} Decompose the functions on $\Omega\times H$ by the characters $\hat\chi_\alpha$ of $H$, as in Ref.~\cite{TZ2026}, Section~3.2. With $\beta_{v,h}=\alpha\cdot \Lambda_{v,h}$ and
\[
F(x,\iota)_{\mathsf s,h}=\sum_{i:\ \iota\mathsf s_i=\mathsf s}m_i\,\beta_{(xa_i,\mathsf s),h}\ \in\Z/(q_{\sK}-1),
\]
the block of $\sT_{\mathbf m}$ at $\alpha$ has, at $((x,\iota),(\mathsf g_jx,-\iota))$, the entry
\[
\frac1\Delta\sum_{c\in B_j}\ \prod_{\mathsf s,h}\psi(c-a_{\mathsf s,h})^{F(x,\iota)_{\mathsf s,h}-F(\mathsf g_jx,-\iota)_{\mathsf s,h}} ;
\]
every factor $c-a_{\mathsf s,h}$ occurs with the sum of the exponents of the vertices on the side $\mathsf s$.
The entry is $1/d_0$ if $F(x,\iota)=F(\mathsf g_jx,-\iota)$ and has modulus at most $\lambda_{\rm col}/d_0$ otherwise. For $\alpha=0$ the block is the base walk.

\emph{Fibers.} Let $\alpha\ne0$ have the order $s$; $s$ divides $q_{\sK}-1$, so it is prime to six. The $\beta_{v,h}$ are independent and uniform on a cyclic group of order $s$. Fix the orbit, $\iota$, and a sign $\mathsf s$ with $\{i:\iota\mathsf s_i=\mathsf s\}\ne\emptyset$.
In $F(x,\iota)_\mathsf s\in(\Z/s)^{d_s}$ every vertex occurs with a coefficient in $\{1,2,3,4\}$, a unit modulo $s$; so $F(x,\iota)_\mathsf s$ is uniform, and it is independent of $F(x',\iota)_\mathsf s$ unless $x'=xa_ia_j^{-1}$ for some $i,j$. Among any $\lceil\delta t\rceil$ elements of $\sG$ there are $\delta t/17$ whose sets of vertices are pairwise disjoint, so that their values are independent,
and the probability that $F(\cdot,\iota)_\mathsf s$ takes a given value on all of them is at most $s^{-d_s\delta t/17}\le s^{-2t}$. There are at most $2^t$ subsets of $\sG$, $s^t$ characters of order $s$, $s^{d_s}$ values and $C\,t^4$ orbits and signs.
So with probability $1-o(1)$ all fibers of all maps $F(\cdot,\iota)$, for all $\alpha\ne0$, have at most $\delta t$ elements.

\emph{Norm.} The entries with $F(x,\iota)=F(\mathsf g_jx,-\iota)$ form the direct sum, over the values $\phi$, of the base biadjacency restricted to $F(\cdot,+)^{-1}(\phi)\times F(\cdot,-)^{-1}(\phi)$, of norm at most $\lambda_0+\delta$ by the fiber bound; the other entries are dominated by $\lambda_{\rm col}$ times the base walk.
So every block with $\alpha\ne0$ has norm at most $\lambda_0+\delta+\lambda_{\rm col}$. Let $\mathsf P_0$ be $\mathsf J/t$ in the block $\alpha=0$ and zero in the others: it averages over the opposite side of $\Omega$ and all sheets.
\end{proof}
The pairs $((x,-),(\mathsf g_jx,+))$, on which the two voltages cancel along the matching $j$, are among the entries with $F(x,\iota)=F(\mathsf g_jx,-\iota)$; they need no separate treatment, because the fibers are small. If $3$ divided $s$, the coefficient $3$ of three equal vertices would annihilate the exponents $\beta_{v,h}$: this is the only place where the condition that $|H|$ is prime to three enters.

\begin{corollary}\label{d:cor:S4}
Under the conclusion of Lemma~\ref{d:lem:walk}, every fully balanced product of at most four graphs, each of them $\tilde G$ or its version $\tilde G^{(F)}$ with squared voltages, at most one of the latter and then at most three graphs, satisfies \textup{(S1)} and \textup{(S4)} with $\mathsf M=t|H|$ and $\lambda=\lambda_0+\delta+\lambda_{\rm col}$.
A sheaf on $\tilde G$ whose local codes have dual distance at least $k_0+1$ has no non-zero $1$-cycle with fewer than $(k_0+1)^2t|H|/(2\Delta)$ edges if $\lambda<(k_0+1)/(2\Delta)$.
\end{corollary}
\begin{proof}
A walk $\sT_A$ of (S4) acts on the coordinates in $A$ and the sheet; for fixed other coordinates it is $\sT_{\mathbf m}$. For the last statement let $S_\pm$ be the sets of vertices of the two sides that meet the cycle; every such vertex meets at least $k_0+1$ of its edges,
so $(k_0+1)\sqrt{|S_+||S_-|}\le\#\text{edges}\le\Delta\big(|S_+||S_-|/(t|H|)+\lambda\sqrt{|S_+||S_-|}\big)$.
\end{proof}

\section{Pairs of Reed--Solomon codes of low rate}
\label{app:pairs}

This appendix contains the local input of Proposition~\ref{prop:onestep}: pairs of generalized Reed--Solomon codes of dimension at most $\Delta/9$ are product-expanding on every set of $\Delta$ evaluation points, and this implies robustness of the local complex of any number of such codes in degree one. The first statement is a form of the bivariate testing theorem of Polishchuk and Spielman \cite{PolishchukSpielman1994}; we include the proofs because we need them over an arbitrary field, with values in a vector space, and with explicit constants. Throughout, $\F$ is a field, $S$ a set of $\Delta$ points of $\F$, and $|Y|$ the number of non-zero entries of an array.

\begin{lemma}[Divisibility]\label{lem:div}
Let $e,m\ge0$ be integers and $S_1,S_2\subseteq\F$ sets of $\Delta>2e+2m$ elements. Let $E\in\F[x,y]$ be non-zero of degree at most $e$ in each variable and $\Pi\in\F[x,y]$ of degree at most $e+m$ in each variable. Suppose that for every $y_0\in S_2$ there is $c_{y_0}\in\F[x]$ of degree at most $m$ with $\Pi(x,y_0)=E(x,y_0)\,c_{y_0}(x)$, and for every $x_0\in S_1$ there is $r_{x_0}\in\F[y]$ of degree at most $m$ with $\Pi(x_0,y)=E(x_0,y)\,r_{x_0}(y)$. Then $\Pi=EQ$ for a polynomial $Q$ of degree at most $m$ in each variable.
\end{lemma}
\begin{proof}
We may assume $\Pi\ne0$. Let $G=\gcd(E,\Pi)$, $E=GE'$, $\Pi=G\Pi'$, and let $(\beta,\alpha)$ and $(b,a)$ be the degrees in $(x,y)$ of $G$ and of $E'$; thus $b\le e-\beta$, $a\le e-\alpha$, and $E'$ and $\Pi'$ are coprime. For all but at most $\alpha$ elements $y_0\in S_2$ the polynomial $G(x,y_0)$ is not identically zero, since otherwise $y-y_0$ divides $G$; cancelling it gives $\Pi'(x,y_0)=E'(x,y_0)\,c_{y_0}(x)$ for $y_0$ in a set $S_2'$ of at least $\Delta-\alpha$ elements. Likewise $\Pi'(x_0,y)=E'(x_0,y)\,r_{x_0}(y)$ for $x_0$ in a set $S_1'$ of at least $\Delta-\beta$ elements.

\emph{Degrees.} For $i>b+m$ the coefficient of $x^i$ in $\Pi'$ is a polynomial in $y$ of degree at most $e+m-\alpha$ that vanishes on $S_2'$, and $|S_2'|>e+m-\alpha$. Hence $\Pi'$ has degree at most $b+m$ in $x$, and likewise at most $a+m$ in $y$.

\emph{A resultant.} Suppose $b\ge1$. Let $M(y)$ be the matrix, with entries in $\F[y]$, of the map $(U,V)\mapsto UE'+V\Pi'$ from the pairs of polynomials in $x$ of degrees less than $b+m$ and less than $b$ to the polynomials in $x$ of degree less than $2b+m$, and let $R=\det M\in\F[y]$. Over the field $\F(y)$ this map is injective: $UE'=-V\Pi'$ forces $E'$ to divide $V$, since $E'$ and $\Pi'$ remain coprime in $\F(y)[x]$ by Gauss's lemma, and $V$ has degree less than $b$ in $x$. So $R\ne0$. The $b+m$ columns of $M$ that belong to $U$ have entries of degree at most $a$ in $y$, and the $b$ columns that belong to $V$ have entries of degree at most $a+m$; hence $\deg R\le(b+m)a+b(a+m)$. For $y_0\in S_2'$ the kernel of $M(y_0)$ contains the pairs $(-c_{y_0}V,V)$ with $V$ of degree less than $b$, a space of dimension $b$, so $(y-y_0)^b$ divides $R$. Counting zeros,
\begin{equation*}
b\,(\Delta-\alpha)\le2ab+m(a+b),
\end{equation*}
and symmetrically $a\,(\Delta-\beta)\le2ab+m(a+b)$ if $a\ge1$. If $b\ge a$ and $b\ge1$, the first inequality gives $\Delta\le2a+2m+\alpha\le2e+2m$; if $a\ge b$ and $a\ge1$, the second gives $\Delta\le2b+2m+\beta\le2e+2m$. Both contradict $\Delta>2e+2m$, so $a=b=0$: $E'$ is a non-zero constant, $Q=\Pi'/E'$, and the degree bounds for $\Pi'$ are those claimed for $Q$.
\end{proof}

\begin{lemma}[Pairs]\label{lem:pairs}
Let $\sC,\sC'\subseteq\F^S$ be generalized Reed--Solomon codes of dimension $k_0\le\Delta/9$ on the points of $S$, and $V$ a finite-dimensional vector space over $\F$. Every array $Y\in\sC\otimes\F^S\otimes V+\F^S\otimes\sC'\otimes V$ can be written as $Y=Y_{\rm c}+Y_{\rm r}$, where the columns of $Y_{\rm c}$ lie in $\sC\otimes V$, the rows of $Y_{\rm r}$ lie in $\sC'\otimes V$, and
\begin{align}\label{eq:pairs}
&\Delta\cdot\#\{\text{non-zero columns of }Y_{\rm c}\}\nonumber\\
&\quad+\Delta\cdot\#\{\text{non-zero rows of }Y_{\rm r}\}\le\varrho_\star^{-1}\,|Y|,
\end{align}
with $\varrho_\star=49/648$.
\end{lemma}
\begin{proof}
Let $s=|Y|$. If $s>49\Delta^2/324$, any decomposition will do, since there are at most $2\Delta$ lines. Otherwise put $e=\lfloor\sqrt s\rfloor\le7\Delta/18$ and $m=k_0-1$, so that $2e+2m<\Delta$; after rescaling the coordinates we may assume that $\sC$ and $\sC'$ are the Reed--Solomon codes of the polynomials of degree at most $m$. Write $Y=C+R$, where $C(\cdot,y)$ is a $V$-valued polynomial of degree at most $m$ for every $y\in S$ and $R(x,\cdot)$ is one for every $x\in S$. Since $(e+1)^2>s$, there is a non-zero $E\in\F[x,y]$ of degree at most $e$ in each variable that vanishes on the support of $Y$. Then $EC=-ER$ on $S\times S$. This array has columns of degree at most $e+m$ in $x$ and rows of degree at most $e+m$ in $y$, so it is the table of a $V$-valued polynomial $\Pi(x,y)$ of degree at most $e+m<\Delta$ in each variable. For every $y\in S$ the polynomials $\Pi(\cdot,y)$ and $E(\cdot,y)C(\cdot,y)$ agree at $\Delta$ points, hence are equal; likewise $\Pi(x,\cdot)=-E(x,\cdot)R(x,\cdot)$ for every $x\in S$. So on each of the $\Delta$ lines in either direction $\Pi$ is $E$ times a polynomial of degree at most $m$, and Lemma~\ref{lem:div}, applied to the coordinates of $V$, gives $\Pi=EQ$ with $Q$ of degree at most $m$ in each variable.
At most $e$ values of $y$ have $E(\cdot,y)\equiv0$; for all other $y$, $C(\cdot,y)=Q(\cdot,y)$, and symmetrically $R(x,\cdot)=-Q(x,\cdot)$ for all but at most $e$ values of $x$. So $Y_{\rm c}=C-Q$, $Y_{\rm r}=R+Q$ is a decomposition with at most $e$ non-zero columns and at most $e$ non-zero rows. A non-zero column of $Y_{\rm c}$ is non-zero in at least $\Delta-m$ positions, of which at least $\Delta-m-e>\Delta/2$ lie outside the non-zero rows of $Y_{\rm r}$, where $Y=Y_{\rm c}$. Hence $Y_{\rm c}$ has fewer than $2s/\Delta$ non-zero columns, $Y_{\rm r}$ fewer than $2s/\Delta$ non-zero rows, and $4<\varrho_\star^{-1}$.
\end{proof}

\begin{lemma}[Robustness in degree one]\label{lem:rob}
Let $\sC_1,\dots,\sC_r\subseteq\F^S$, $r\ge2$, be generalized Reed--Solomon codes of dimension at most $\Delta/9$ and minimum distance at least $\delta_\star\Delta$. In the local complex $\bigotimes_i(\sC_i\to\F^S)$ a one-cochain $x$ assigns to each \emph{line} $(i,c)$, $c\in S$, an element $x_i(c)\in\bigotimes_{l\ne i}\sC_l$; for $u\in\bigotimes_l\sC_l$, $(d^0u)_i(c)$ is the restriction of $u$ to the coordinate $c$ of the factor $i$; and $(d^1x)(i,c;j,c')=x_i(c)|_{j:c'}+x_j(c')|_{i:c}$ on the \emph{square} $(i,c;j,c')$, up to a sign. With $|\cdot|$ the number of non-zero lines, respectively squares,
\begin{equation}\label{eq:rob}
\min_u\,|x+d^0u|\le\frac{|d^1x|}{\kappa\,\Delta},\qquad\kappa=\frac{\varrho_\star\,\delta_\star}{2r}.
\end{equation}
\end{lemma}
\begin{proof}
For $i<j$ let $Y_{ij}$ be the restriction of $d^1x$ to the squares of the directions $i$ and $j$, an array on $S\times S$ with values in $V_{ij}=\bigotimes_{l\ne i,j}\sC_l$. It is the sum of the table $X_i$ of $x_i$, whose rows lie in $\sC_j\otimes V_{ij}$, and the table $X_j$ of $x_j$, whose columns lie in $\sC_i\otimes V_{ij}$, with a relative sign. Lemma~\ref{lem:pairs} gives $Y_{ij}=R+C$ with the rows of $R$ in $\sC_j\otimes V_{ij}$, the columns of $C$ in $\sC_i\otimes V_{ij}$, and $\Delta(\lambda^{ij}_i+\lambda^{ij}_j)\le\varrho_\star^{-1}|Y_{ij}|$, where $\lambda^{ij}_i$ and $\lambda^{ij}_j$ count the non-zero rows of $R$ and the non-zero columns of $C$. Then $U_{ij}=X_i-R=\pm(X_j-C)$ has its rows in $\sC_j\otimes V_{ij}$ and its columns in $\sC_i\otimes V_{ij}$, i.e., $U_{ij}\in\bigotimes_l\sC_l$, and $x_i=(d^0U_{ij})_i+R$, $x_j=\pm(d^0U_{ij})_j+C$.

If $|Y_{ij}|\ge\varrho_\star\delta_\star\Delta^2/2$ for some pair, then $|d^1x|\ge\kappa\Delta\cdot r\Delta\ge\kappa\Delta\,|x|$, and $u=0$ will do. Otherwise every $\lambda^{ij}_i$ is smaller than $\delta_\star\Delta/2$. For $j\ne j'$ the element $U_{ij}-U_{ij'}$ of $\sC_i\otimes\bigotimes_{l\ne i}\sC_l$ then vanishes on all but fewer than $\delta_\star\Delta$ coordinates of the factor $i$, hence it is zero. Any two pairs are linked through pairs that share an index, so all $U_{ij}$ are equal to one $U$, up to the signs of the complex, and $x-d^0U$ has exactly $\lambda_i=\lambda_i^{ij}$ non-zero lines in the direction $i$, independently of $j$. Covering the directions by $\lceil r/2\rceil$ pairs,
\begin{equation*}
|x-d^0U|=\sum_i\lambda_i\le\frac1{\varrho_\star\Delta}\sum_{i<j}|Y_{ij}|=\frac{|d^1x|}{\varrho_\star\Delta}\le\frac{|d^1x|}{\kappa\,\Delta}.\qedhere
\end{equation*}
\end{proof}
The lemma uses the codes only in pairs. This is why the cocycles of degree one, and with them the $X$-distance, are not affected by the failure of product expansion for the dual codes that is described in Sec.~\ref{sec:maincodes}.

\bibliography{refs}

\end{document}